\documentclass[10pt]{article}
\usepackage{graphicx} 
\usepackage{authblk}
\usepackage{amstext}
\usepackage{amsmath,amssymb}
\usepackage{amsfonts}
\usepackage{mathtools}
\usepackage[utf8]{inputenc}
\usepackage{color}
\usepackage{appendix}
\usepackage{fullpage}
\usepackage{url}
\usepackage{csquotes}
\usepackage[colorlinks,allcolors=black]{hyperref}
\usepackage{subcaption}
\usepackage{float}

\newcommand{\cA}{\mathcal A}
\newcommand{\cO}{\mathcal O}
\newcommand{\cU}{\mathcal U}
\newcommand{\cB}{\mathcal B}

\newcommand{\mink}{\mathbb M}

\newcommand{\rmin}{r_{\mathrm{min}}}

\newcommand{\vmin}{V_{\mathrm{min}}}

\newcommand{\vminp}{V_{\mathrm{min}}^+}

\newcommand{\dmm}{d_{\mathrm{mm}}}
\newcommand{\dmin}{d_{\mathrm{min}}}
\newcommand{\dmax}{d_{\mathrm{max}}}
\newcommand{\dminp}{d_{\mathrm{min}}^+}

\newcommand{\bB}{\mathbb B} 
\newcommand{\emin}{e_{\mathrm{min}}}
\newcommand{\emax}{e_{\mathrm{max}}}
\newcommand{\emm}{e_{\mathrm{mm}}}

\newcommand{\Dmin}{D_{\mathrm{min}}}
\newcommand{\Dmax}{D_{\mathrm{max}}}
\newcommand{\dS}{\mathrm{dS}}
\newcommand{\vol}{\mathrm{vol}}

\newcommand{\av}[1]{\langle #1 \rangle}
\newcommand{\dimm}{\mathbf d}

\newcommand{\fut}{\mathrm {Fut}}
\newcommand{\past}{\mathrm {Past}} 
\newcommand{\Ifut}{\mathrm{I}\fut}

\newcommand{\minn}{\mathrm{min}}
\newcommand{\maxx}{\mathrm{max}}

\newcommand{\avr}{\mathrm{av}}
 
\newcommand{\las}{l_{\mathrm{AS}}}
\newcommand{\lass}{\tilde{l}_{\mathrm{AS}}}

\newcommand{\lms}{l_{\mathrm{MS}}}

\newcommand{\cR}{\mathcal{R}}
\newcommand{\bH}{\mathbb H}
\newcommand{\cont}{\mathrm{cont}} 
\newcommand{\dcont}{d_{\cont}}

\newcommand{\amin}{a_{\mathrm{min}}}
\newcommand{\amax}{a_{\mathrm{max}}}
\newcommand{\bmin}{b_{\mathrm{min}}}
\newcommand{\bmax}{b_{\mathrm{max}}}

\title{Induced spatial geometry  in   continuum-like causal sets. }
\author{Varun Kher, Anish Mandyam, Sumati Surya \\ Raman Research Institute,
  CV Raman Avenue, \\ Sadashivanagar, Bengaluru, 560080}
\date{\today} 

\begin{document}

\maketitle
\begin{abstract}
It is a challenge to reconstruct  spatial geometry from causal sets which are approximated by continuum
spacetimes. The analogue of a separating spatial hypersurface $\Sigma$ in a continuum-like causal set $C$ is
an inextendible  antichain $\cA \subset C$ which contains no intrinsic information but its cardinality. The geometric and topological information in $\cA$ must therefore be induced from its embedding in $C$.  Following up on earlier work in this direction  \cite{homology, esv} we propose new candidates
for the induced predistance estimators  on $\cA$ for continuum-like
causal sets,  obtained from a min-max construction, as well as time-symmetrisation, with the goal  of  minimising  the errors.    We use  extensive numerical simulations for  causal sets  approximated by a suite of spacetimes in dimensions $\dimm=2$ and $\dimm=3$ to test these new candidate predistance estimators. We find that the predistance function  $\dmax$  obtained from both min-max and   time-symmetrisation  gives the  smallest errors.  Next, we construct estimates for the  induced spatial geometric invariants on $\cA$.  We begin with a volume estimator for open balls $\bB_\delta$ of radius $\delta$ in $\cA$,  using the construction of \cite{bdjs}.  This is used to estimate the spatial Ricci curvature $R$ when $R \delta^2 <<1$.  Using the construction in \cite{bdjs} we then obtain estimates of the trace of the local extrinsic curvature $K$. Under the assumptions of local homogeneity, this gives us  an estimator for the trace of the Gauss-Codazzi equation.  
\end{abstract}

\section{Introduction} 

In the causal set approach to quantum gravity, the spacetime continuum 
is assumed to be an approximation of an underlying discrete
substructure, a  random causal set which is a  locally finite
partially ordered set \cite{blms,lvr,cstbook}.  Motivated by theorems in Lorentzian geometry
\cite{hkm,m,kp}, a continuum spacetime $(M,g)$ is approximated by a
random  causal set $C$ via an injective \enquote{faithful
embedding} or Poisson point process $\phi_\rho: C \hookrightarrow
(M,g)$ which preserves not only the causal order, but also
the spacetime volume measure, at a given  discreteness scale $\rho^{-1}$. 
Thus,  the order theoretical structure of $C$ encodes the continuum geometry 
above the discreteness scale.   Remarkably, despite discreteness, continuum-like causal sets are locally Lorentz invariant \cite{lli}, but are non-local in the sense that  they are not  fixed  valency graphs in finite spacetime volumes.   

One of  the more challenging aspects of the discrete-continuum correspondence in causal set theory (CST) is the \enquote{geometric
reconstruction} of the induced spatial geometry.  The analogue of a spatial hypersurface $\Sigma$ in $C$ is
an inextendible antichain $\cA$ or a maximally unrelated set of
elements in $C$. The only intrinsic information contained in $\cA$ is its cardinality which is related to the spatial volume of $\Sigma$ \cite{bdjs}. In order to obtain further intrinsic geometric and
topological information about $\Sigma$, one must use the embedding of $\cA$ in $C$. In \cite{homology} a nerve simplicial
complex was constructed from a ``thickened''  neighbourhood $\mathcal{T}_\cA$ of $\cA$ to estimate the homology groups of $\Sigma$, while in
\cite{bdjs} $\mathcal{T}_\cA$ was used to estimate the
Gibbons-Hawking-York (GHY) term on $\Sigma$  as well as its volume. 

The neighbourhood of $\cA$ can be used to extract more geometric information. In \cite{esv,mes, fleurthesis} a predistance function $\dmin^+$ on $\cA$ was  constructed as follows. For every pair $e_1, e_2  \in \cA$ the predistance was defined as $\dminp = \eta_\dimm (\vminp)^{\frac{1}{\dimm}} $, where $\eta_\dimm$ is a  dimension dependent constant and $\vminp$ is the infimum of the past volume upto $\cA$ over elements in the common future of $e_1$ and $e_2$. Numerical simulations of $\dminp$ for causal sets approximated by Minkowski spacetimes  $\mink^\dimm$ in  $\dimm=2,3$ and flat and hyperbolic $\Sigma$, showed reasonable agreement with large continuum distances $\dcont$.  However, for $\dcont<\lass$, an asymptotic silence scale, there is a relatively large overestimation due to fluctuations.

In this work we propose new predistance functions with the aim of reducing errors,  by combining  the above construction with a volume maximisation procedure (a type of min-max construction) along with  time-symmetrisation.  We study the   different predistance functions using extensive numerical simulations on continuum-like causal sets which are approximated by a suite  of $\dimm=2$ and $\dimm=3$ flat and curved spacetimes. We pick maximal  antichains in these causal sets which are approximated by spatial hypersurfaces  with non-vanishing intrinsic and extrinsic curvatures. We find a predistance function $\dmax$ with the smallest errors at large $\dcont$. At small $\dcont$ however, $\dmax$ shows large errors: it can either vanish, i.e.,  highly underestimate $\dcont$ or it can highly overestimate it. We define $\las$ as the scale of asymptotic sound or  silence!

To find the distance function $D(p,q)$ one must minimise the predistance over all possible paths between $p$ and $q$ that lie in $\cA$. This is essential if we want $D$  to satisfy the triangle inequality.  For $\dmax$ however, there is a possibility of significant underestimation -- at distances below $\las$, $\dmax$ can also be zero between distinct elements in $\cA$.   Hence,   the process of   minimising the path length can lead to a significant underestimation of the distance.  This is not the case for $\dmin$ where such underestimations are relatively rare, and $\dmin$ never vanishes for distinct points. In order to take care of this, we only consider discrete paths $\gamma(p,q) = \{ x_0=p, x_1, \ldots x_{k-1}, x_k=q\} $  in $\cA$ between $p$ and $q$ where the minimum predistance between  consecutive elements $d(x_i, x_{i+1}) > \las $.  Moreover, because of curvature effects, the scale of validity of either of the predistance functions has an upper bound which we refer to as the mesoscale $\lms$.    Equipped with these bounds we  use the \enquote{stepping into the light} (SIL)  algorithm of \cite{esv,fleurthesis} to find the shortest paths between elements in $\cA$ and hence the distance estimators \footnote{Note that our construction is for estimating the {\it{induced}} spatial distance on $\Sigma$. Estimates for spatial distances (in spacetime) have been made in \cite{rw,bk}, which are independent of $\Sigma$.}. Comparing the resulting distance functions $\Dmin$ and $\Dmax$  we find that   $\Dmin$ still fares better than $\Dmax$ especially at larger distances. This suggests that even if they are not common, the shortest distance paths will be the ones for which the predistance is highly underestimated by  $\dmax$.  
 
The predistance and distance functions can be used to define an open  ball  $\cB_\delta$ in $\cA$ of fixed radius $\delta$,  whose  volume  $\vol(\delta) \propto |\cB_\delta|$  \cite{bdjs}. When $\cB_\delta$ lies in a  Riemann normal neighbourhood (RNN)  in $\Sigma$, i.e., with   $R \delta^2 << 1 $, where $R$ is  the intrinsic scalar curvature of $\Sigma$, volume comparison gives a discrete  local scalar curvature estimator on $\cA$.  
For completeness, we use the construction of  \cite{bdjs} to estimate   the local trace of the  extrinsic curvature $K$ from  a thickened neighbourhood $\mathcal{T}_\cA$ of $\cA$.  Our  numerical results on this suite of geometries  reproduces the  continuum values with reasonable accuracy for the $R$ estimates but the $K$ estimates are relatively poorer. Nevertheless, putting  together  estimators  for $R$ and $K$ for spatial hypersurfaces $\Sigma$ of  constant extrinsic curvature in  constant curvature spacetimes, gives us an  estimator for the trace form of the Gauss-Codazzi relation. Importantly, this  is constructed not just from $\cA$ but also $\mathcal{T}_\cA$, which acts as a proxy for the Cauchy hypersurface.  As a bonus, for such $\Sigma$, moreover, one can also  construct an estimator of the vacuum initial value constraints.   

 It is important to understand the potential value of such a construction, despite the large numerical errors. Because of the non-locality of $C$,  $\cA$ is unlike a Cauchy hypersurface in a globally hyperbolic spacetime -- causal set elements in the past $\past(\cA)$ of $\cA$ can be nearest neighbours with those in the future $\fut(\cA)$ of $\cA$. Thus $\cA$ is more like a \enquote{sieve}, and not a summary of its past.   However,  one expects that at scales much larger than the discrete scale that the initial value constraints should be approximately satisfied. We view this work as an important first step in this direction.

In Section \ref{spatialgeom.sec}  we define  the various estimators for reconstructing the spatial geometry. We begin by recalling some basic definitions in causal set theory in Section \ref{prelims.ssec}.  In Section \ref{distance.ssec} we present the main new ideas in this work, namely the construction of the  new predistance functions on $\cA$ and their associated distance functions. In Section \ref{volume.ssec} we go over the construction of \cite{bdjs} for obtaining the spatial volume estimator. We use the predistance to define balls $\cB_\delta$ of radius $\delta $, whose volume we wish to estimate.   In Section \ref{ricci.ssec} we use this volume estimator to  define an  estimator for the scalar curvature $R$ of $\Sigma$ in an RNN.  In Section \ref{K.ssec} we review the construction of \cite{bdjs} for the GHY  estimator from which we can extract an estimate for the trace of the local extrinsic curvature of  $\Sigma$.  In Section \ref{gc.ssec} we write down the trace form of the Gauss-Codazzi relation for $\Sigma$ with constant extrinsic and intrinsic curvatures.  Section \ref{numerics.sec} contains our main results.  In Section \ref{sptregions.ssec} we define the suite of various spacetime regions and spatial hypersurfaces in  $\dimm=2$ and $\dimm= 3$ that  will be used for our simulations, while in Section \ref{sprinklings.sssec}   we describe the corresponding Poisson sprinkling algorithms. Section \ref{results.ssec} shows the results of our numerical simulations.  In Section \ref{discussion.sec} we discuss the broader context of this work.

\section{Discrete  Spatial Geometry } \label{spatialgeom.sec}

In this section we define  various intrinsic geometric quantities on inextendible antichains $\cA \subset C$. Although we take our cue from the continuum, these quantities are intrinsic, namely they are defined independently of the continuum.  We begin with a brief recap of definitions in causal set theory relevant to this work. We then discuss the predistance, distance, induced scalar curvature, induced trace of the extrinsic curvature and Gauss-Codazzi relation.   

\subsection{Preliminaries} \label{prelims.ssec} A causal set $C$ is a set equipped with an order relation  $\prec$, which for every $x, y$ and $z \in C$ satisfies 
\begin{itemize}
	\item Acyclicity: $x \prec y \Rightarrow  y \nprec x$
	\item Transitivity: $x \prec y, y \prec z \Rightarrow x \prec z$
    \item Local finiteness: $|\text{I}(x,y)| < \infty$, where $\text{I}(x,y) \equiv \fut(x) \cap \past(y)$, 
\end{itemize} where $|.|$ denotes the cardinality of the set and \begin{align}
	\fut(x) \equiv \left\{w \in C \;|\; x \prec w \right\} \\
	\past(y) \equiv \left\{w \in C \;|\; w \prec y \right\}.
\end{align}
$C$ is therefore a locally finite partially ordered set.
The interval  
\begin{equation}
    \text{I}(x,y) \equiv \fut(x) \cap \past(y)
\end{equation} 
is the discrete analogue of the Alexandrov interval in the continuum. We will also need to use the inclusive past and future sets where
\begin{align}
	\mathrm{I}\fut(x) \equiv \left\{w \in C \;|\; x \preceq w \right\} \\
	\mathrm{I}\past(y) \equiv \left\{w \in C \;|\; w \preceq y\right\}.
\end{align}
Underlying every causal spacetime $(M,g)$ and a discreteness scale $\rho^{-\frac{1}{\dimm}}$ is a random causal set $C$ which is obtained from a Poisson sprinkling into $(M,g)$. The probability that a spacetime region of volume $V$ contains $n$ elements is given by 
\begin{equation}
    P_V(n) = \frac{(\rho V)^n}{n!}\exp(-\rho V), 
\end{equation}
which ensures that $\av{n} = \rho V$, namely that the number to volume correspondence holds in the large.   A feature of a continuum-like  random causal set is that it exhibits non-locality while preserving local Lorentz invariance.  The non-locality manifests itself as a graph with non-fixed or infinite valency, depending on whether $V$ is finite or infinite.  

In this work we will focus our attention on the analogue of a spatial hypersurface in the causal set.  An antichain is a set of unrelated elements in $C$. An inextendible  antichain $\cA \subseteq C$ is an antichain such that every element in $C$ is either in $\cA$ or in $\fut(\cA) \cup \past(\cA)$. Thus,  if $S(A)$ denotes the set of elements of a subcausal set $A \subseteq C$, 
\begin{align}
    S(C) = S(\cA) \bigsqcup S(\fut(\cA)) \bigsqcup S(\past(\cA)),
    \label{eq:cauchycausalset} 
\end{align}
where $\bigsqcup$ denotes disjoint union. An inextendible antichain $\cA$ is the discrete analog of a spatial hypersurface $\Sigma$. However, unlike a Cauchy hypersurface in a globally hyperbolic spacetime $\cA$, it  is not a summary of its past in $C$ because of non-locality. In other words, we cannot rewrite Eqn. \eqref{eq:cauchycausalset} as a statement about $C$ and $\cA$ since it does not capture all the causal relations.

\subsection{Estimators for the predistance and Distance function on $\cA$. } 
\label{distance.ssec} 

In \cite{esv, mes} a predistance function $\dmax$ on $\cA$ was defined, by considering the following construction in the continuum.   

Let $(\Sigma, h)$  be a Cauchy hypersurface in a globally hyperbolic spacetime or spacetime region $(M,g)$ with induced spatial metric $h$.  Consider a Riemann normal neighbourhood (RNN)  $\cU \subset \Sigma$ such that $\cU$ also lies in an RNN $\cO$ in $(M,g)$.  For every pair $p,q \in \cU$,  let   $\rmin^+(p,q)   \in  J^+(p) \cap J^+(q)$ such that  
\begin{equation}
\vol(\rmin^+) = \inf_{r \in  J^+(p) \cap J^+(q)}   \vol(J^-(r) \cap J^+(\Sigma)). 
\end{equation} 
In Minkowski spacetime $\mink^d$ with a inertial flat hypersurface $\Sigma$, the diameter of the base of the cone $J^-(\rmin^+) \cap J^+(\Sigma)$  is the induced spatial distance  between $p$ and $q$ on $\Sigma$, namely  
\begin{align}\label{eq:flatpredistance_cont}
    d_0(p,q) = 2 \left(\frac{\vol_0(\rmin^+)}{\zeta_\dimm}\right)^{1/\dimm}, 
\end{align} 
where 
\begin{align}\label{eq:zeta}
    \zeta_d = \frac{\pi^{(\dimm-1)/2}}{\dimm \; \Gamma\left(\frac{(\dimm+1)}{2}\right)}.
\end{align} 
In a globally hyperbolic spacetime $(M,g)$ for the RNN $\cU \subset \Sigma$,  
\begin{equation} \label{eq:volrmin} 
\vol(\rmin^+) = \vol_0(\rmin^+) \left( 1 + \frac{\dimm}{2(\dimm+1)} K T\right) ,
 \end{equation} 
 where $K$ is the trace of the extrinsic curvature in $\cU$ (constant to leading order)  and $T$  is the height of the past lightcone of $\rmin^+$ upto $\Sigma$.    For small enough $T$, or equivalently $p$ and $q$ close enough on $\Sigma$, we define  the approximating induced distance by  
 \begin{align}\label{eq:predistance_cont}
 d(p,q) = 2 \left(\frac{\vol(\rmin^+)}{\zeta_\dimm}\right)^{1/\dimm}. 
\end{align} 

The advantage of this  expression  is that it is constructed purely from the causal
structure and the spacetime volume, thus making it amenable to a
causal set construction as discussed in \cite{esv}. In analogy with
Eqn. \eqref{eq:predistance_cont}, for $e_1,e_2 \in \cA$ we define
$e_\minn^+ \in \fut(e_1) \cap \fut(e_2)$ such that $
|\past(e_\minn^+) \cap \Ifut(\cA)|$ is minimised. The corresponding volume  
\begin{equation}
  \vol(e_\minn^+) = \rho^{-1} |\past(e_\minn^+) \cap \Ifut(\cA)| 
\end{equation}
can then be used to define the discrete predistance estimator 
\begin{equation}\label{eq:dmin}
\dmin^+(e_1,e_2) = 2 \left(\frac{\vol(e_\minn^+)}{\zeta_\dimm}\right)^{1/\dimm}, 
\end{equation} 
which as defined here,  is a  dimensionful quantity.     As observed in \cite{esv,mes}, at small distances, $\dmin^+$ will considerably overestimate the continuum distance due to large relative fluctuations  at this scale, with  $e_\minn^+$ will typically being much  further to the future than $\rmin^+$. However, one expects for large enough $\rho$ compared to the curvature scale, this effect will reduce the errors considerably as was shown in \cite{esv}.

\begin{figure}[H]
    \centering
    \includegraphics[width=0.6\linewidth]{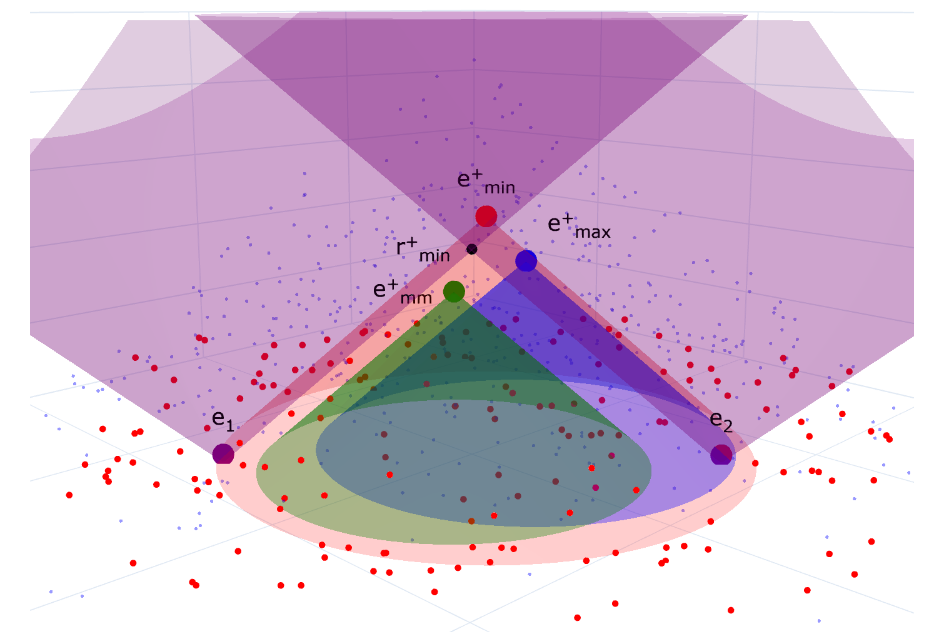}
    \caption{ This figure illustrates the idea behind the construction of the predistance functions for the two antichain elements $e_1$ and $e_2$.  Here we show the different  past sets of  $\emin^+$, $\emax^+$  and $e_{mm}^+$ upto $\cA$ which are used to construct the various  predistance functions. These sets differ  from the continuum past set from $\rmin^+$.}
    \label{eminemax.fig}
\end{figure}

While  $\dmin^+$ is a useful induced predistance estimator, it is not necessarily the most  optimal one as we will see.  Fig. \ref{eminemax.fig}  shows the different choices we can make, given $\emin^+$ . The most obvious choice is a simple  min-max  construction.  Let  $\emax^+ \in \past(\emin^+) \cap \fut(\cA)$  be chosen to maximise  $|\past(\emax^+) \cap \Ifut(\cA)|$, and define  
the predistance 
\begin{equation}\label{eq:dmax}
\dmax^+(e_1,e_2) = 2 \left(\frac{\vol(\emax^+)}{\zeta_\dimm}\right)^{1/\dimm}. 
\end{equation} 

We can also define other  refinements. Instead of just searching in the past of  $\emin^+$, define $\emm^+ \in \past\left(\emin^+ \cap \fut(\cA)\right) \cap ( \fut(e_1)
\cup  \fut(e_2))^c$, such that it maximises its past  volume 
$|\past(\emm^+) \cap \Ifut(\cA)|$.   By removing
$\fut(e_1)$ and $\fut(e_2)$ the idea is to exclude the possibility that 
$\emm^+$ does not lie in the past of  $\rmin^+$ in the embedding.  The
associated predistance is labeled as $\dmm^+$. Next,  define  $d_{\avr_1}^+$   constructed  from the  average  of the past volumes of  
$\emin^+$ and $\emax^+$ and  $d_{\avr_2}^+$ constructed from   the average of $\emin^+$
and $\emm^+$. 

So far we have only considered the future  of $\cA$, but all  the quantities defined above can be replaced by their past counterparts.   In the continuum,  $\rmin^- \in   J^-(p) \cap J^-(q)$  such that 
\begin{equation}
\vol(\rmin^-) = \inf_{r \in  J^-(p) \cap J^-(q)}   \vol(J^+(r) \cap J^-(\Sigma)). 
\end{equation} 
The counterpart of Eqn. \eqref{eq:volrmin} is  
\begin{equation} 
\vol(r_\minn^-) = \vol_0(r_\minn^-) \left( 1 - \frac{\dimm}{2(\dimm+1)} K T \right),  
 \end{equation} 
where the sign of $K$ has been changed.  Taking the average of these volumes therefore leaves only the flat spacetime contribution to $\cO(T)$.   

The analogous construction in the causal set  produces the  predistance functions  $\dmin^-$, $\dmax^-$,$\dmm^-$, etc.  for the same $\cA$, and the corresponding averaged 
or time symmetrised  predistance functions $\dmin$, $\dmax$,$\dmm$, etc.   In what follows,  $d^+, d^-$ and $d$ will denote  generic future, past and time-symmetrised predistance functions, respectively.  

To define the distance function $D(e_1,e_2)$ on $\cA$, which satisfies the triangle inequality,  must minimise the cumulative predistance over all joined  paths between $e$ and $e'$ in $\cA$.   A $k$-path  $\gamma$ from $e$ to $e'$ is a sequence $\{e_1=e, e_2,  \ldots  e_k=e'\} $ with 
\begin{equation}
d_\gamma(e,e')= \sum_{i=1}^{k-1} d(e_i,e_j)  
\end{equation} 
However, as mentioned earlier, while $\dmin^+$ and $\dmin$ typically overestimates the continuum induced distance when it is $< \las$, $\dmax^+$ and $\dmax$ can also underestimate it quite  often.   The reason for this is as follows.  Near the discreteness scale, $\vol(\emax^+)$ and $\vol(\emax)$ can be zero, even for non-zero continuum distances, which leads to an error of $\pm 100 \%$.  The overestimation on the other hand is similar to the overestimation due to $\dmin^+$ and $\dmin$.  

The underestimation means that a minimisation procedure can  lead to a large error in  the estimation of the shortest path. This is not only for small distances but also at large distances, since the underestimation can be  cumulative.  Hence it is important that we only consider paths $\gamma$ from $e$ to $e'$ such that   $\dmax(e_i,e_{i+1})  > \las$. Additionally, remembering that in general  $d$  is a good predistance estimator 
only for a RNN, we also impose an upper bound, namely that $d(e_i,e_{i+1})  < \lms$,  which is a mesoscale.

\subsection{Induced Spatial Volume Estimators}
\label{volume.ssec}

A family of volume estimators was constructed in \cite{bdjs} and shown to limit to the continuum volume at infinite density. We review this construction below. 

For a spatial hypersurface $\Sigma$ let $\cA_{0}^+$ denote the antichain just above $\Sigma$ and $\cA_{0}^-$ denote the antichain just below $\Sigma$.  We define the following family of antichains to the future of $\cA_0^+$ as 
\begin{equation} 
\cA_k^+ = \{e \in \fut(\cA)|  |\past(e) \cap \Ifut(\cA)|=k \},  \quad
P_k = |\cA_k^+|.  
\end{equation} 
$\cA_k^-$ can similarly be defined to the past of $\cA$ with $F_k= |\cA_k^-|$. The volume estimators are given by 
\begin{equation}\label{eq:spatialvol}
\vol_{\vec p' , \vec q'}(\cA) \equiv \rho^{-\frac{\dimm-1}{\dimm}} b_\dimm  \left( \sum_m p'_m F_m + \sum_n q'_n P_n \right),  
  \end{equation} 
  where 
  \begin{equation}
b_\dimm = \dimm \biggl( \frac{S_{{\dimm}-2}}{\dimm(\dimm-1)}  \biggr)^{\frac{1}{\dimm}},
    \end{equation} 
 with $S_{{\dimm}-2}$ being volume of the $\dimm-2$ unit sphere and 
$\vec p, \vec q$  satisfying 
    \begin{equation} \label{eq:vol-constraints}
\sum_m p'_m \frac{\Gamma(\frac{1}{\dimm} +m) }{m!} + \sum_n q'_n \frac{\Gamma(\frac{1}{\dimm} +n) }{n!} =1. 
      \end{equation} 
Note that the indices $m$  and $n$  in Eqn. \eqref{eq:spatialvol} can take on any set of values as long as these constraints are satisfied.   As shown in \cite{bdjs}, 
      \begin{equation}
 \lim_{\rho \rightarrow \infty}  
 \vol_{\vec p', \vec q'}(\cA) = \vol(\Sigma). 
        \end{equation} 
        
The simplest choice is to consider only  the zeroth layer, namely $\cA_0^+$ or $\cA_0^-$. For our purposes, we will pick $\cA = \cA_0^+$.  This gives   the volume estimator 
        \begin{equation} \label{eq:simplevolestimator}
\vol(\cA) =  \rho^{-\frac{\dimm-1}{\dimm}} b_\dimm  \Gamma\biggl(\frac{1}{\dimm}\biggr)^{-1} F_0 \equiv \rho^{-\frac{\dimm-1}{\dimm}} \chi_\dimm F_0. 
\end{equation}   
Using the  distance function in an RNN, we then define  open balls $\bB_\delta(e)$ of radius $\delta$ centered at $e$  
\begin{equation} \label{eq:volestimator} 
\bB_\delta(e) = \{ e' \in \cA| d(e,e') < \delta\} , \quad \mathrm{vol}(\delta) \equiv \rho^{-\frac{\dimm-1}{\dimm}} \chi_\dimm |\bB_\delta(e)|. 
\end{equation} 
The volume of $\bB_\delta(e)$ can thus be estimated using Eqn. \eqref{eq:simplevolestimator}.

\subsection{Induced Spatial Curvature $R$} \label{ricci.ssec}

The volume of a ball $\bB_\delta(p)$ centered at $p$ in an RNN  $\cU \subset \Sigma$, is 
\begin{equation}\label{Volume.eq}
	\mathrm{V}(\delta) = \mathrm{V}_0(\delta) \bigl( 1 + \alpha R \delta^2 \bigr), 
\end{equation}
where  $\mathrm{V}_0(\delta)$ is the euclidean volume of $\bB_\delta$, $\alpha=-\frac{1}{6(\dimm+1)}$  and $R$ is the scalar curvature at $p$.  

We can therefore use the  discrete  volume estimator Eqn. \eqref{eq:volestimator}  to obtain an induced  scalar curvature estimator on $\cA$.
\begin{equation}\label{eq:curvestimator} 
R=\frac{1}{\delta^2} \frac{\vol(\delta) - \vol_0(\delta)}{\alpha \vol_0(\delta)}. 
\end{equation} 
The numerical and systematic errors in $\delta$ and $\mathrm{V}(\delta)$ are important in determining this estimate. We will find that our new predistance function $\dmax$ reduces these errors considerably.

\subsection{Extrinsic Curvature $K$}
\label{K.ssec} 

The $P_k$'s and $F_k$'s defined in Section \ref{ricci.ssec}, combined with the volume estimator, can also be used to obtain the trace of the local  induced extrinsic curvature estimator  \cite{bdjs}.  
In  the continuum, one begins with a  Gaussian Normal neighbourhood (GNN) of $(\Sigma,h)$  containing  an  RNN $\cO$ of $(M,g)$, which in turn contains  an RNN $\cU$ in $(\Sigma,h)$, such that the   trace of the extrinsic curvature  $K$ is constant to  leading order in $\cU$.   
Hence for a ball $\bB_\delta$ of radius $\delta$ in $\cA$ one can use the local form of the discrete Gibbon-Hawking-York (GHY)  boundary term of  \cite{bdjs} to define 
\begin{equation}\label{eq:GHY_fullK_1}
K \times \mathrm{vol}(\delta) =\rho^{-\frac{\dimm-2}{\dimm}} a_\dimm \left( \sum_m
p_m  F_m  + \sum_n q_n   P_n  \right) 
\end{equation} 
where  $\vol(\delta)$ is the volume estimator of $\bB_\delta$ and 
 \begin{align} \label{eq:GHY_constraints}
&\sum_m p_m \frac{\Gamma(\frac{1}{\dimm}+m)}{m!} + \sum_n q_n  \frac{\Gamma(\frac{1}{\dimm}+n)}{n!}= 0, \notag \\
&\sum_m p_m \frac{\Gamma(\frac{2}{\dimm}+m)}{m!} - \sum_n q_n \frac{\Gamma(\frac{2}{\dimm}+n)}{n!} = 1  
\end{align} 
and 
\begin{equation}\label{eq:volume_prefactor}
a_\dimm =  \frac{\dimm(\dimm+1)}{\dimm +2} \biggl(
\frac{S_{\dimm-2}}{\dimm(\dimm-1)} \biggr)^{\frac{2}{\dimm}}.
\end{equation} 
In \cite{bdjs} the $\cA^\pm_k$ layers were determined with respect to the embedded $\Sigma$. However, this is not necessary.  One can instead start with $\cA$ and define $\cA^\pm_k$ wrt to $\cA$, with $\cA_0^\pm$ being the inextendible antichains  immediately to the future and past of $\cA$ respectively. As in the case of the volume estimators,  $m$ and $n$ can take on any value as long as Eqns. \eqref{eq:GHY_constraints}  are satisfied.  The simplest choices are to use  only two layers, which  gives the set of possibilities 
\begin{align}
\label{eq: Ktwolayers}
	&K \times \mathrm{vol}(\delta) =   \rho^{-\frac{\dimm-2}{\dimm}} a_\dimm \frac{1}{\Gamma(\frac{2}{d})} \left(P_0  - \dimm  P_1 \right) \\
	&K \times \mathrm{vol}(\delta) =  \rho^{-\frac{\dimm-2}{\dimm}} a_\dimm \frac{1}{\Gamma(\frac{2}{d})} \left( F_0   -  \dimm  F_1  \right) \notag \\ 
	&K \times \mathrm{vol}(\delta)  = \rho^{-\frac{\dimm-2}{\dimm}} a_\dimm \frac{1}{2 \Gamma(\frac{2}{d})} \left(P_0  -   F_0 \right) \notag
\end{align}
\subsection{ The  traced Gauss-Codazzi Relation} \label{gc.ssec}

In the continuum, the  Gauss-Codazzi (GC) equation relates the curvature of $(M,g)$ to the intrinsic and extrinsic curvatures of $\Sigma$. It also plays an important role in the initial value formulation for general relativity.   Given the   induced metric $ h_{ab}= g_{ab} + n_a n_b$  where $n^a$ is the time-like normal to $\Sigma$ the GC equation is 
\begin{equation}
R_{abc}{}^d = h_c^f h_b^e h_a^s \cR_{sef}{}^d - K_{ac}K_b^d + K_{bc}K_a^d, 
\end{equation}
where $R_{abc}{}^d$ is Riemann curvature  of  $(\Sigma,h)$ and $\cR_{abc}{}^d$ is that of $(M,g)$.  
Taking the trace 
\begin{equation}
R=  \cR + 2 \cR_{ab}n^an^b - K^2+ K_{ab}K^{ab}. 
\end{equation}
For a constant curvature spacetime,  $\cR_{ab}= \frac{1}{\dimm}  \cR g_{ab}$, while for a constant extrinsic curvature $\Sigma$,  $K_{ab}=\frac{1}{\dimm-1}Kh_{ab}$. For such spacetimes the traced GC equation simplifies to 
\begin{equation}\label{eq: Traced Gauss Codacci}
\cR = \frac{\dimm}{\dimm-2} \biggl(  R + \frac{\dimm-2}{\dimm-1} K^2 \biggr). 
\end{equation}
We can therefore use the induced scalar curvature  and trace of the extrinsic curvature estimators in a causal set to estimate $\cR$ in such spacetimes. 

Next, we notice that the vacuum initial value constraints 
\begin{equation} 
	R + K^2 - K_{ab}K^{ab} = 0,  \quad   	D_bK_a^b - D_aK = 0, 
\end{equation}
for  a $(\Sigma, h)$ with  constant extrinsic curvature  reduces to 
\begin{align}
	R + \frac{\dimm-2}{\dimm-1}K^2 = 0,
\end{align}
with the second equation being trivially satisfied. Our estimators for $K$ and $R$ in $\mathcal{T}_\cA$ for such $\Sigma$ can thus be used to estimate these constraints. Although we have started with a globally hyperbolic region of spacetime to construct $C$, we really only need a collar neighbourhood of $\Sigma$ to extract a thickened antichain $\mathcal{T}_\cA $   and hence the local induced geometry on $\cA$.  Thus in a very specific  sense, we expect that  $\mathcal{T}_\cA$ is approximated by a Cauchy hypersurface which can support initial data. 

\section{Numerical Simulations} 
\label{numerics.sec}
In this section we discuss the details of our numerical simulations for the predistance, distance, volume and curvature estimators defined above, as well as the Gauss-Codazzi relation. 
Our results needed  extensive computations -- the data generated to produce the  results presented here took around 250 compute hours. However, prelimininary numerical experiments  that were conducted expended at least ten times as many compute hours.  

\subsection{Spacetime Regions} \label{sptregions.ssec}

Although the constructions above work for any globally hyperbolic spacetimes, for our numerical simulations we consider  causal sets that are approximated by the following suite of  $\dimm=2$ and $\dimm=3$ spacetime
geometries and co-dimension one spatial hypersurfaces.  
\begin{enumerate}
    \item A causal diamond in Minkowski spacetime $\mink^\dimm$ for 
    \begin{enumerate}
        \item  $\Sigma$ with  $K=0$ 
        \item $\Sigma$ with $K=\pm 2$  
    \end{enumerate}
    \item A causal diamond in conformally flat de Sitter spacetime $\dS_\dimm$ with  $K=\pm 2$ 
    \item A causal diamond in the following  FRW spacetimes 
    \begin{enumerate}
        \item  $a(\eta)=\eta$ with   $K=\pm 2$ 
        \item  $a(\eta)=\eta^2$ with   $K=\pm 2$
    \end{enumerate}
    \end{enumerate}

A spatial hyperbola  $\bH^1 \subset \mink^2$  with positive extrinsic curvature satisfies  $t^2 - x^2 = c^2$, and has induced metric $d\tilde{s}^2 = c^2 d \alpha^2$ where 
the hyperbolic polar coordinates $t = r\;\text{cosh}\alpha $, $x = r\;\text{sinh}\alpha$. 
Thus the induced distance between two points $(c,\alpha_1)$ and $(c,\alpha_2)$ on $\bH^1$  is 
\begin{equation}
    d_h = c \int_{\alpha_1}^{\alpha_2} d\alpha = c(\alpha_2 - \alpha_1)=c \left( \text{sinh}^{-1}\biggl(\frac{x_a}{c}\biggr) - \text{sinh}^{-1}\biggl(\frac{x_b}{c}   \biggr) \right). 
\end{equation}
$\bH^1$  has no intrinsic curvature and its extrinsic curvature is  $K  =  1/c$.  

A spatial hyperboloid $\bH^2 \subset \mink^3 $  with positive extrinsic curvature satisfies   $ t^2 - x^2 - y^2 = c^2$  and has induced metric 
\begin{equation}
     d\tilde{s}^2 = c^2 \left( d\alpha^2 + \sinh^2{\alpha} d\theta^2 \right), 
\end{equation}
where in  hyperbolic polar coordinates $    t  = r\;\text{cosh}\alpha $, $ x = r\;\text{sinh}\alpha\;\text{cos}\theta $, $  y = r\;\text{sinh}\alpha\;\text{sin}\theta $.  The trace of the extrinsic curvature of $\bH^2$ is 
$K = \frac{2}{c}$ and the intrinsic Ricci curvature of $\bH^2$ is then  $R  =  -\frac{2}{c^2}$. 

 The  geodesic distances between points on $\bH^2$ can be obtained from  the  induced metric by varying 
\begin{equation} 
    S =  \int \left(\sqrt{1+\sinh^2\alpha\left(\theta' \right)^2} \right)d\theta , 
\end{equation}
where $\theta'=\frac{d\theta}{d\alpha}$.  Setting $\delta S=0$, 
\begin{align}
    \theta' \sinh^2{\alpha}  \left( \sqrt{1 + (\theta')^2 \sinh^2{\alpha} }\right)^{-1} = {\kappa} \Rightarrow \theta = \int \frac{\kappa}{\sinh{\alpha}\sqrt{\sinh^2{\alpha} \ - \kappa^2 }}d\alpha =\arccos\left(\frac{u}{a}\right) + \theta_0
\end{align} 
where $\kappa$ is a constant,  $u = \coth{\alpha}$ and  $a = \frac{\sqrt{1+\kappa^2}}{\kappa}$.  
For a geodesic between the points $(c,\alpha_1,\theta_1)$ and $(c,\alpha_2,\theta_2)$ on $\bH^2$
\begin{align}
    \tan{\theta_0} = \frac{\coth{\alpha_2}\cos{\theta_1} -\coth{\alpha_1}\cos{\theta_2}}{\coth{\alpha_1}\sin{\theta_2} -\coth{\alpha_2}\sin{\theta_1}}, \quad a = \frac{\coth{\alpha_1}}{\cos(\theta_1 - \theta_0)}.
\end{align} 
Thus the  induced distance between these two  points is 
\begin{align}\label{eq: induced distance mathematica}
    d_h = c \left(  \tanh^{-1} \left[\frac{\tan(\theta_0 - \theta_2)}{\sqrt{-1+a^2}}\right] - \tanh^{-1} \left[\frac{\tan(\theta_0 - \theta_1)}{\sqrt{-1+a^2}}\right] \right).
\end{align}

In FRW  spacetimes, we use the conformal coordinates 
\begin{equation}
    ds^2 = a(\eta)^2\left(-d\eta^2 + \sum_{i=1}^{d-1}(dx^i)^2 \right), 
\end{equation} 
where $\eta$ is the conformal time. In $\dS_d$ with a scale factor $a(\eta) = \left( 1 - \frac{\eta}{\ell}\right)^{-1}$, a constant $\eta$ slice has $K=\pm 2$, for $\ell= \frac{1}{2}$ in $\dimm = 2$ and $\ell = 1$ in $\dimm=3$. We choose the spatial hypersurface at $\eta=0$. For  $a(\eta)=\eta $, $K=\pm 2$ for $\dimm=2$ when $\eta=\sqrt{\frac{1}{2}} $   and for $\dimm=3$ when $\eta= 1$.  For  $a(\eta)=\eta^2 $, $K=\pm 2$ for $\dimm=2$ when $\eta=1$   and for $\dimm=3$ when $\eta = \sqrt[3]{2}$.
 
\subsubsection{Sprinkling Algorithms} 
\label{sprinklings.sssec} 
The simulated causal sets are obtained via Poisson sprinklings  into these geometries, with the probability of finding $n$ elements in a region of volume $V$ given by 
\begin{equation}
   P_V(n) = \frac{(\rho V)^n}{n!}\exp(-\rho V)
\end{equation}
where $\rho$ is the sprinkling density which is uniform with respect to the spacetime volume. 

In $\mink^d$ we start with  a box of size $L$ where each coordinate runs from $-\frac{L}{2}$ to $\frac{L}{2}$. For a  density  $\rho$  we pick $N'$  which is Poisson distributed such that $\av{N'} = \rho \times L^\dimm$. We sprinkle points into the box as follows. First we  generate a  random number $r^i$ between $0$ and $1$ for each $i=1, \ldots, \dimm$  and  obtain the sprinkled point  at the  coordinates $x_i = -\frac{L}{2} + r^iL$. We  repeat this $N'$ times. We then define a causal diamond contained in the box, rejecting all other elements. 
We pick $\Sigma$ to be a spatial  hypersurface in this causal diamond and define $\cA$ as the inextendible antichain that lies either immediately to the future of $\Sigma$ or to its past. 

In the FRW and de Sitter spacetimes we use Monte Carlo rejection sampling. Let $\eta \in (\eta_{min}, \eta_{max})$ be the region of the spacetime and let $V$ denote its volume.   The probability density for an an event $\textbf{x}$ in a spacetime $(M,g)$ to be realised in the Poisson sprinkling is
\begin{equation}
    p(\textbf{x}|(M,g)) = \frac{1}{\text{vol}_g(M)}\sqrt{-g(\textbf{x})}
\end{equation} 
The $\eta$ dependent part of the probability  is  $p_\eta = {V}^{-1}  a(\eta)^\dimm$, 
where $V= \int_{\eta_{min}}^{\eta_{max}} a(\eta)^\dimm \mathrm{d}\eta$.

For the FRW and deSitter spacetimes we consider, the probability density $p_{\eta}$ monotonically increases with $\eta$.  As in $\mink^d$, for a  density  $\rho$  we pick $N'$  to be  Poisson distributed such that $\av{N'} = \rho \times V $.
In order to perform Monte Carlo rejection sampling, we first  pick a value at random for $\eta' \in (\eta_{min}, \eta_{max})$. We then generate a random number $r'$ between $0$ and $1$, and accept the value $\eta'$ if
\begin{equation}
    r' \times p_{\eta}(\eta_{max}) < p_{\eta}(\eta') \Rightarrow     r' \times a(\eta_{max})^\dimm < a(\eta')^\dimm.
\end{equation}
The spatial coordinates are then chosen uniformly at random.  We continue this process until the acceptance criterion is met, and the overall process is repeated until there are $N'$ acceptances. If $\Sigma$ is a  hypersurface  at $\eta=\eta_0$, which lies well inside the region, we  can then select the  elements that lie in a  causal diamond generated by  $\left(\eta_0 - \frac{L}{2} , 0 ,0 ...\right)$ and $\left(\eta_0 + \frac{L}{2} , 0 ,0 ...\right)$ where $\eta_0-\frac{L}{2} > \eta_{min}$  and  $\eta_0+\frac{L}{2} < \eta_{max}$.

\begin{figure}[H]
\centering
\begin{subfigure}[t]{0.48\textwidth}
    \includegraphics[width=\linewidth]{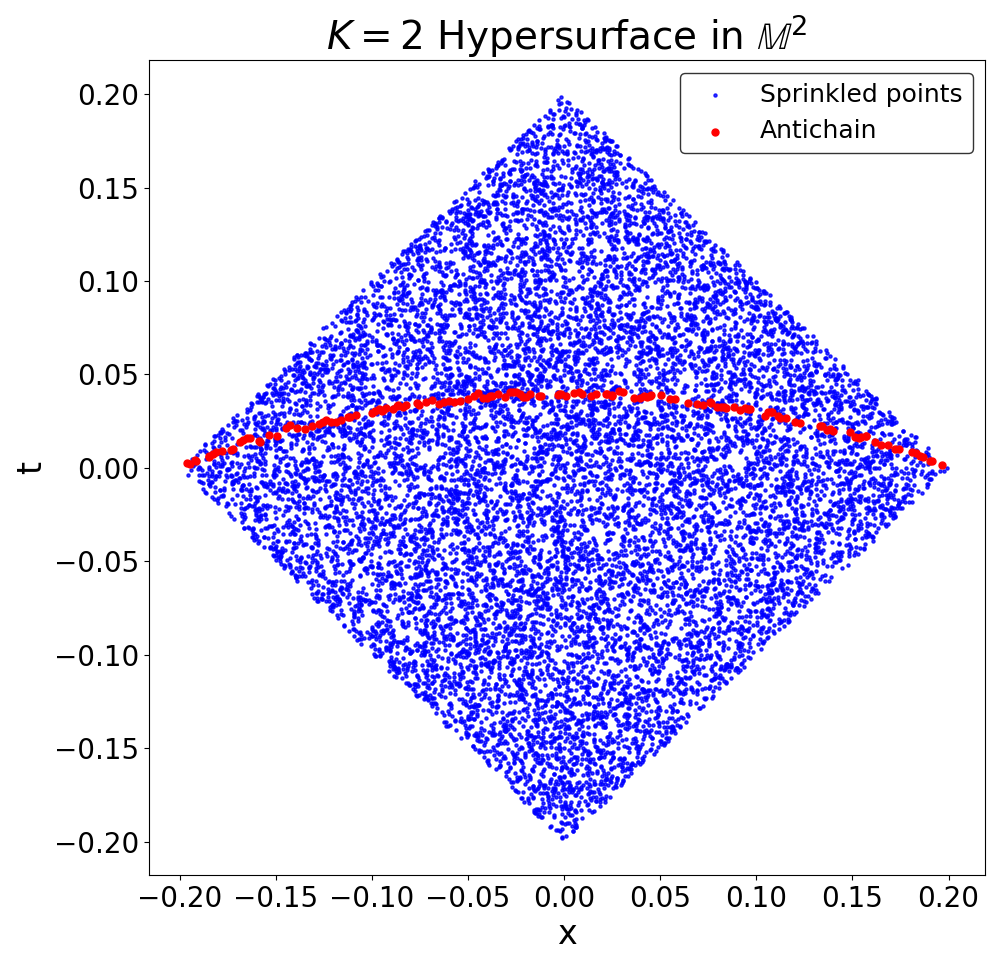}
\end{subfigure}
\hfill
\begin{subfigure}[t]{0.48\textwidth}
    \includegraphics[width=\linewidth]{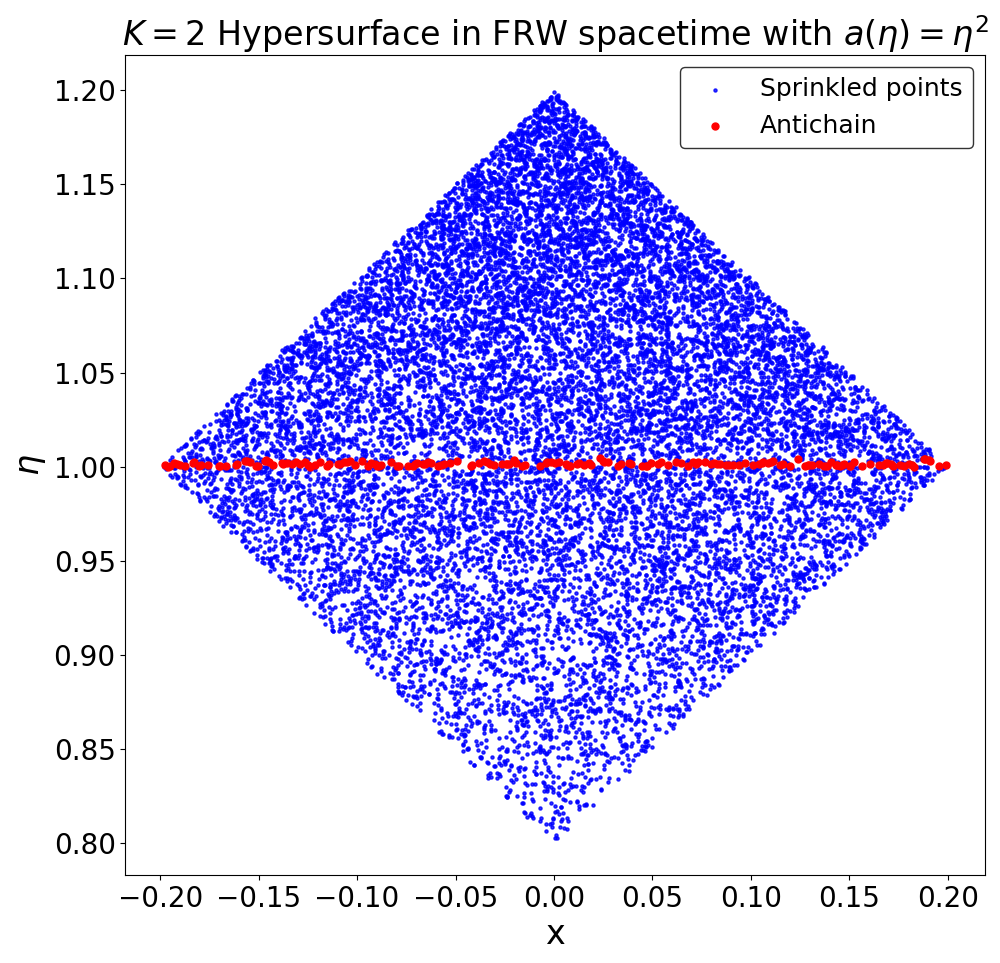}
\end{subfigure}
\vspace{0.3cm}
\begin{subfigure}[t]{0.48\textwidth}
    \includegraphics[width=\linewidth]{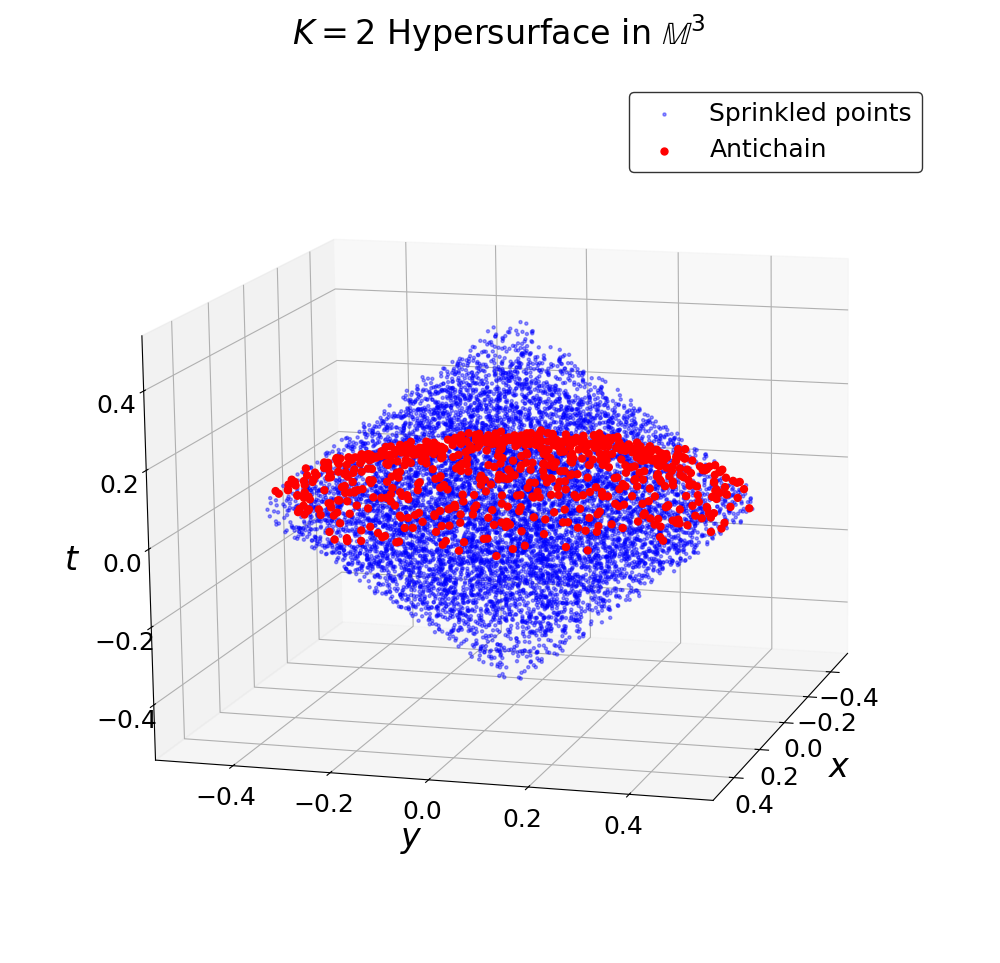}
\end{subfigure}
\hfill
\begin{subfigure}[t]{0.48\textwidth}
    \includegraphics[width=\linewidth]{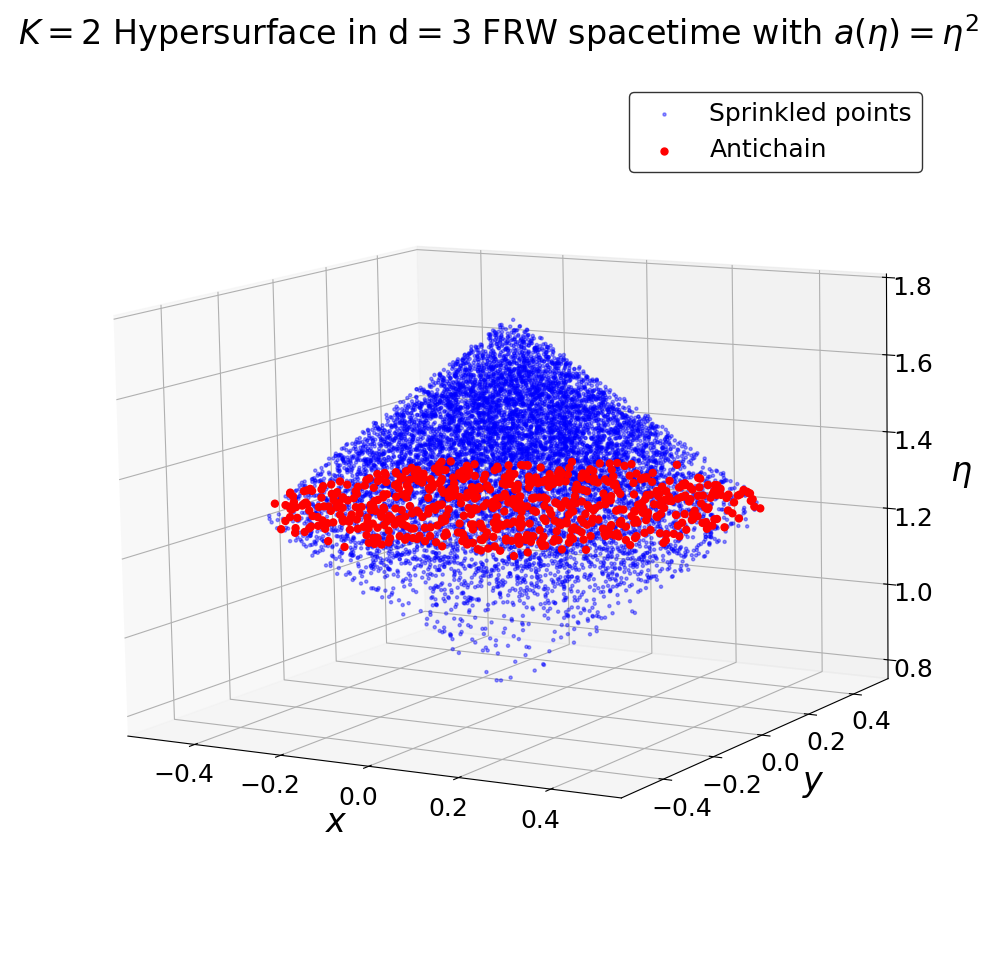}
\end{subfigure}
\caption{Examples of antichains obtained from sprinklings into flat and FRW spacetimes with $a(\eta)=\eta^2$ for $\dimm = 2$ and $\dimm = 3$.}
\label{fig:sprinklings2D}
\end{figure}

Fig. \ref{fig:sprinklings2D}  shows  examples of sprinklings and the corresponding antichains obtained. 

\subsection{Results} 
\label{results.ssec}

We now present the results of our simulations for causal sets $C$ and inextendible antichains $\cA \subset C$ that are approximated by the suite of  spacetimes and spatial hypersurfaces in Section \ref{sptregions.ssec}. We note that there are edge effects as the points approach the boundary of the region. This is evident in the predistance and the distance estimators. For the volume and curvature estimators we use regions that are  away from the boundary to avoid these edge effects. In most of our simulations we  pick the antichain that lies just to the future of $\Sigma$ or just to the past, even in the time-symmetrised constructions. In the simulations for $K$, however,   we pick both antichains.

In what follows, we first present results for the predistance function for $\rho$  of  upto $10^9$ in $\dimm=2$ and upto  $\sim 5 \times 10^{11}$ in $\dimm=3$.  At these densities and for the curvatures we wish to capture, the box sizes we consider are of order  $\delta = 0.02$  in the units in which the $K$ and $R$  values are $\pm 2$.  Note that the only dimension-free quantities are $K \delta  $ and $R \delta^2$.   For these values,  the RNN and  GNN requirements,   $R\delta^2 << 1 $  and  $K \delta << 1 $, are satisfied.  However, for these  very small $\delta$  values,  inverting the expressions to find $K$ and $R$ leads to large errors.  In the calculation of curvature invariants, therefore we  consider larger values of  $\delta$,  which however  still satisfy the RNN and GNN criteria.

For the values of $\rho$ we consider, the corresponding  antichains are of  size $\sim 500$ in $\dimm=2$ and  $\sim 10^4$ in $\dimm=3$. Typical single run times for the predistance computation in $\dimm=2$ are of the order of an hour, while those for $\dimm=3$ are of the order of 7 hours. When averaging over multiple sprinklings in the other geometric estimates, the run-times for a single parameter can go upto 2-3 days. The simulations were performed on HPC clusters using around 32-64 cpus per run. We found that the limitations of memory more than speed, restricted the largest size of our simulations.  

\subsubsection{Induced Spatial Distance}\label{numpredistance.sec}

In the continuum, for a globally hyperbolic spacetime where 
$p,q \in \Sigma$  are sufficiently close, the  $\rmin^\pm$ are each realised uniquely.   However, in a causal set  $\rmin^\pm $ occurs with measure zero, and hence  the volume minimising  elements  $\emin^\pm \in C$,  grossly  overestimates the volume (and hence  $\dcont$) at separations close to the discreteness scale. This gives rise  to the  asymptotic silence scale $\lass$.  However, as the separation between $e_1$ and $e_2$ grows, the error reduces considerably.  On the other end, when  the separation between $e_1$ and $e_2$ is too large, i.e., it violates the condition $K \delta^2<<1$,  again $\dmin^+$ fails to estimate the induced spatial distance in the continuum accurately.  
  
The predistance function function $\dmin^+$ was studied  in \cite{esv,fleurthesis}  in  $\mink^2$ for  non-zero $K$, i.e., for Case 1(a) and (b), and in $\mink^3$ for $K=0$. In \cite{esv}, most simulations for $\dmin$ were performed for  $\dimm=2$ for Cases 1(a) and 1(b). While the errors in $\dmin$ are smaller for separations larger than  $\las$, they were still  fairly large (of
order 5-10\%). This can in part be attributed to  the limited size of the
antichains, with  $|\cA| \sim 200$ or less. In  $\dimm=3$  the simulations were restricted to case $1(a)$ with $|\cA| \sim 1500$. 

It is therefore of interest to understand how well $\dmin^+$  fares for a wider range of geometries and densities.  Moreover,  as discussed in Sec \ref{distance.ssec}  one can  construct alternative  predistance functions on $\cA$, starting with
$\emin^+$.  The main motivation for exploring  these possibilities is to see whether there is a significant  reduction in the error,  which in turn is important for the volume and curvature  estimators. 

\begin{figure}[H]
	\begin{center} 
		\begin{subfigure}{.4\textwidth}
			\includegraphics[width=\linewidth]{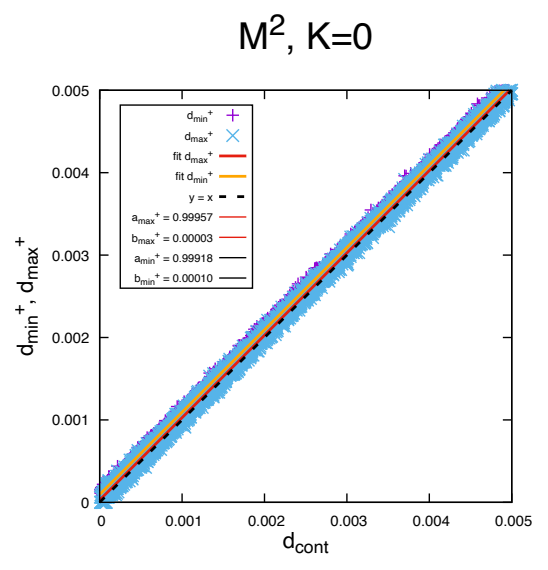}
		\end{subfigure} \hspace{1cm} 
		\begin{subfigure}{.4\textwidth}
			\includegraphics[width=\linewidth]{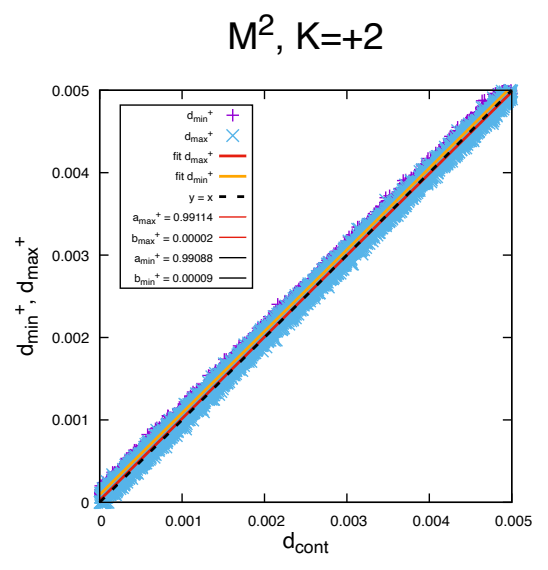}
		\end{subfigure}
		\begin{subfigure}{.4\textwidth}
			\includegraphics[width=\linewidth]{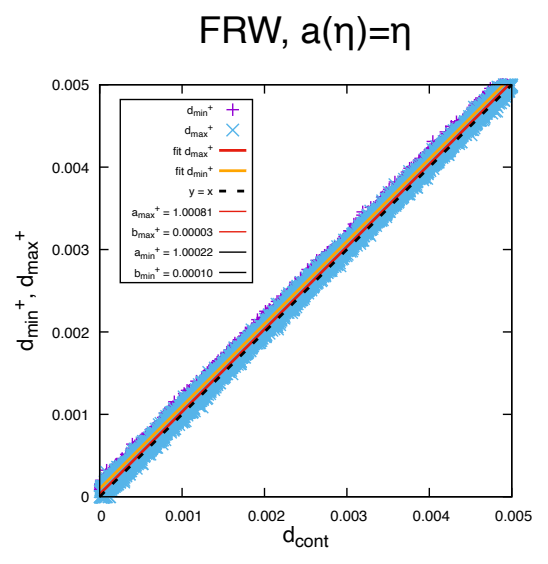}
			\end{subfigure}\hspace{1cm} 
		\begin{subfigure}{.4\textwidth}
			\includegraphics[width=\linewidth]{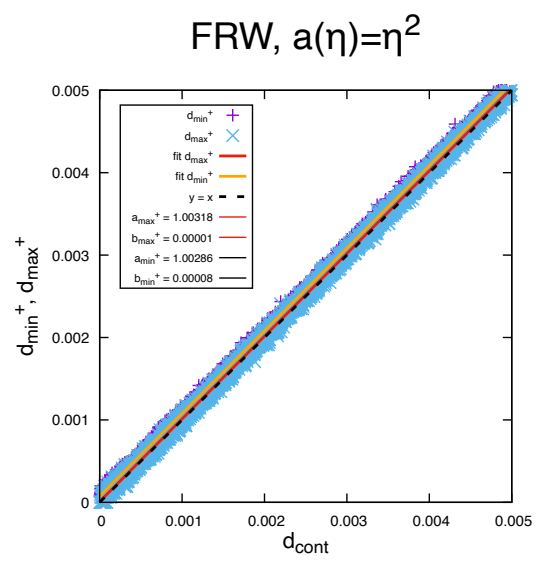}
			\end{subfigure}
		\begin{subfigure}{.4\textwidth}
			\includegraphics[width=\linewidth]{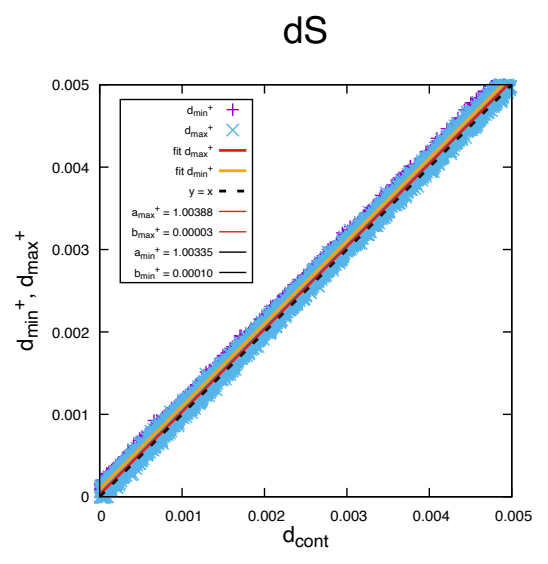}	 
			\end{subfigure}
		\caption{$d_{\minn}^+$ and $d_\maxx^+$ as functions of $\dcont$ for the various cases in $\dimm=2$, along with their  fitting functions.}
		\label{2DdmindmaxvsdcontFut.fig} 
	\end{center} 
\end{figure}

\begin{figure}[H]
	
	\begin{center} 
		\begin{subfigure}{.4\textwidth}
			\includegraphics[width=\linewidth]{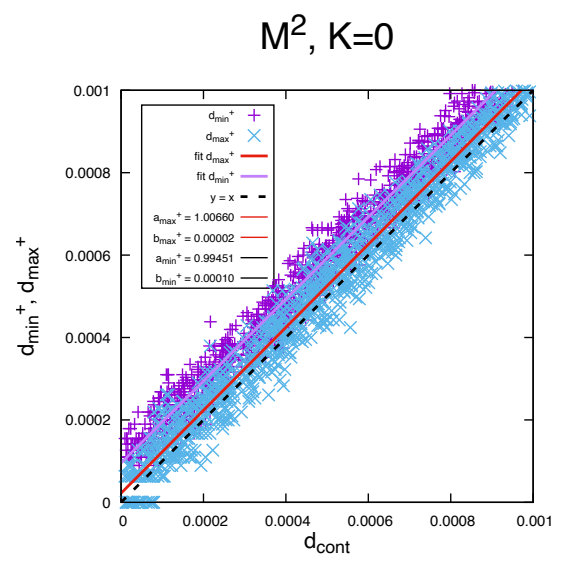}
			\end{subfigure} \hspace{1cm} 
		\begin{subfigure}{.4\textwidth}
			\includegraphics[width=\linewidth]{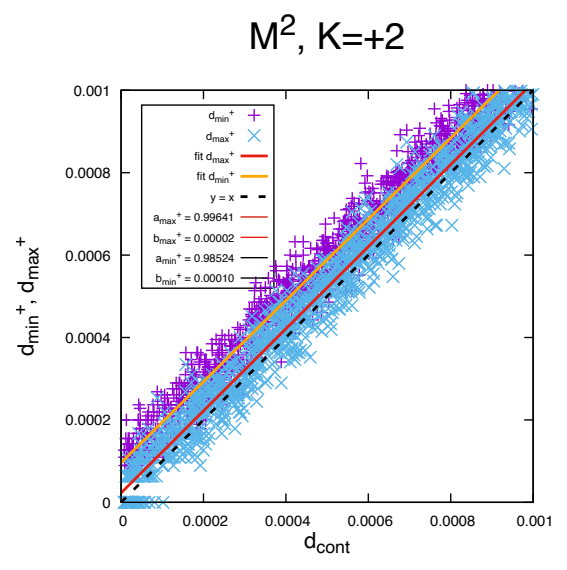}
			\end{subfigure}
		\begin{subfigure}{.4\textwidth}
			\includegraphics[width=\linewidth]{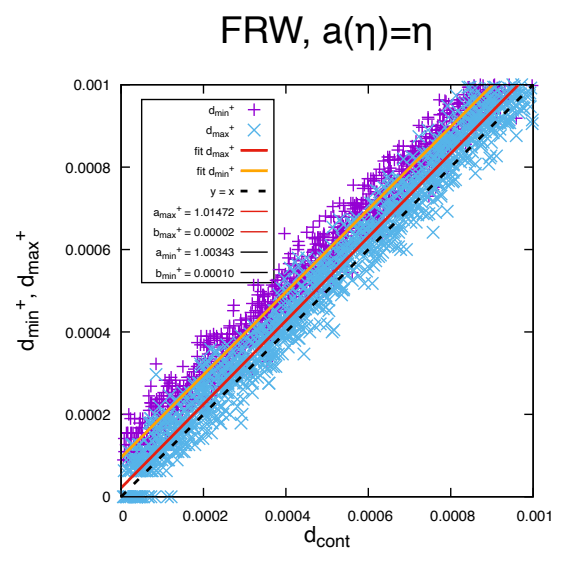}
			\end{subfigure}\hspace{1cm} 
		\begin{subfigure}{.4\textwidth}
			\includegraphics[width=\linewidth]{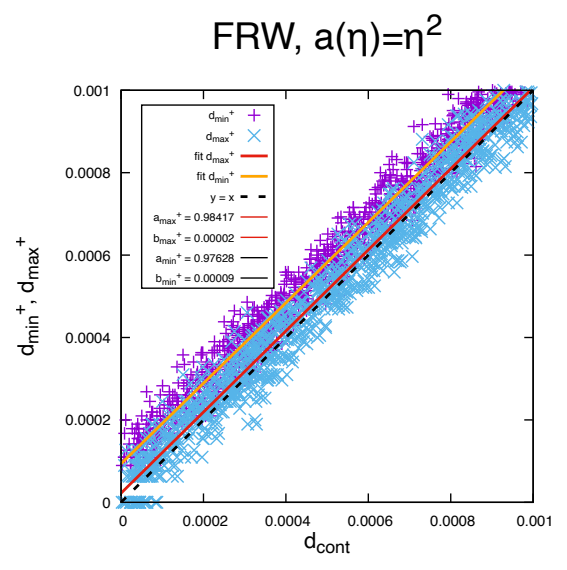}
		\end{subfigure}
		\begin{subfigure}{.4\textwidth}
			\includegraphics[width=\linewidth]{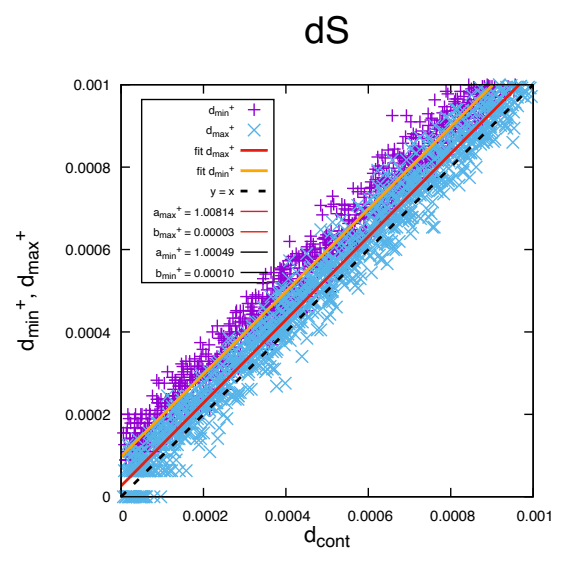}
			\end{subfigure}
		\caption{A zoomed out version of Fig.  \ref{2DdmindmaxvsdcontFut.fig} }
		\label{2Ddmindmaxvsdcont-zoomedFut.fig} 
	\end{center} 
\end{figure}

\begin{figure}[H]
	
	\begin{center} 
		\begin{subfigure}{0.4\textwidth}
			\includegraphics[width=\linewidth]{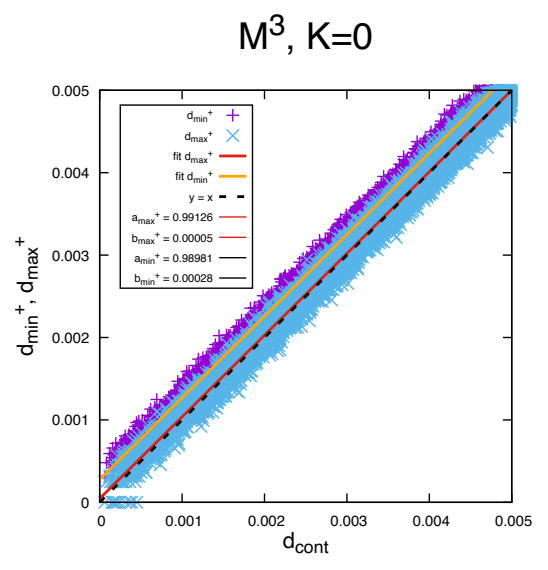}
		\end{subfigure} \hspace{1cm} 
		\begin{subfigure}{0.4\textwidth}
			\includegraphics[width=\linewidth]{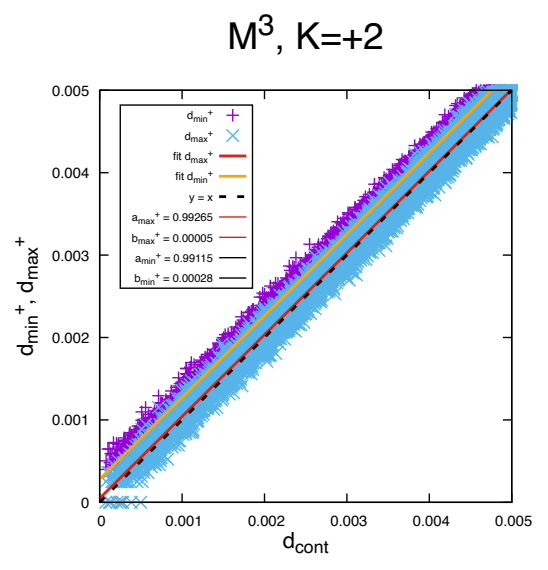}
		\end{subfigure} 
		\begin{subfigure}{0.4\textwidth}
			\includegraphics[width=\linewidth]{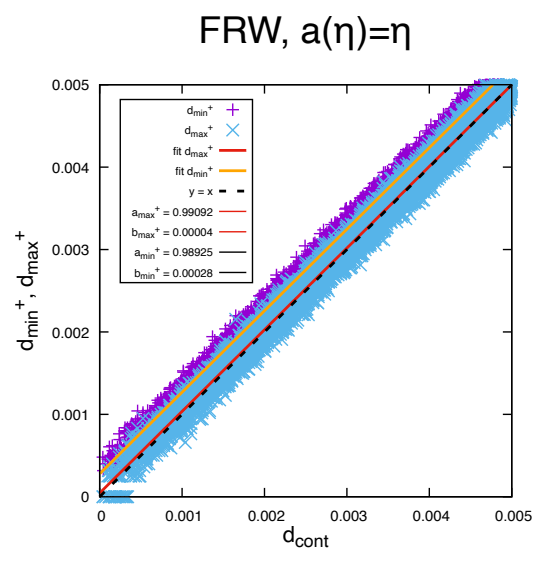}
		\end{subfigure}\hspace{1cm} 
		\begin{subfigure}{0.4\textwidth}
			\includegraphics[width=\linewidth]{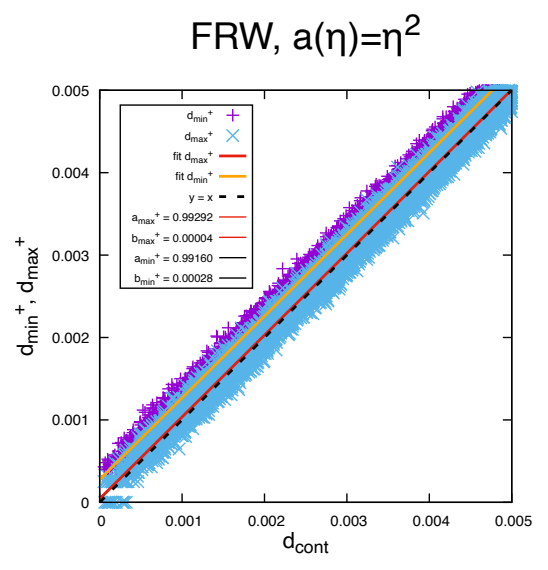}
		\end{subfigure}  
		\begin{subfigure}{0.4\textwidth}
			\includegraphics[width=\linewidth]{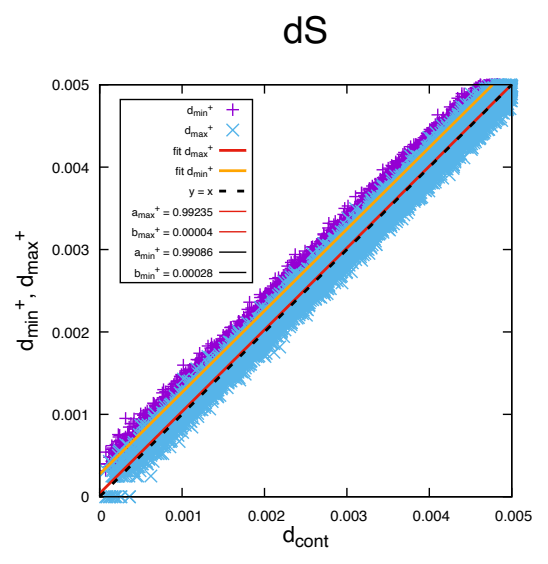}
		\end{subfigure}
		\caption{$d_{\minn}^+$ and $d_\maxx^+$ as functions of $\dcont$ for the various cases in $\dimm=3$, along with their  fitting functions. }
		\label{3DdmindmaxvsdcontFut.fig} 
	\end{center} 
\end{figure}

\begin{figure}[H]
	
	\begin{center} 
		\begin{subfigure}{0.4\textwidth}
			\includegraphics[width=\linewidth]{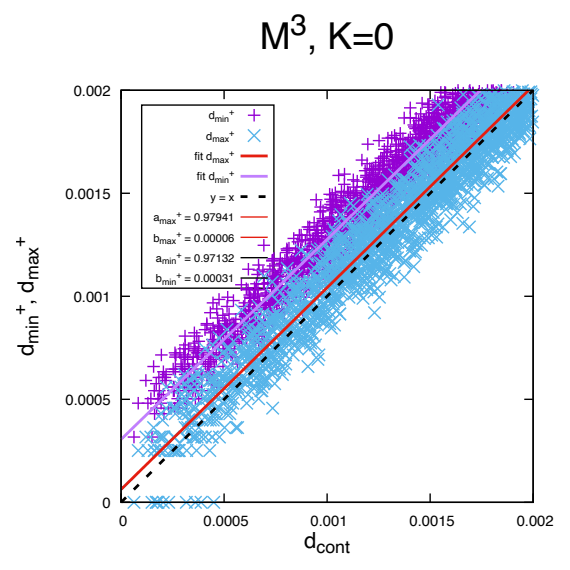}
		\end{subfigure} \hspace{1cm} 
		\begin{subfigure}{0.4\textwidth}
			\includegraphics[width=\linewidth]{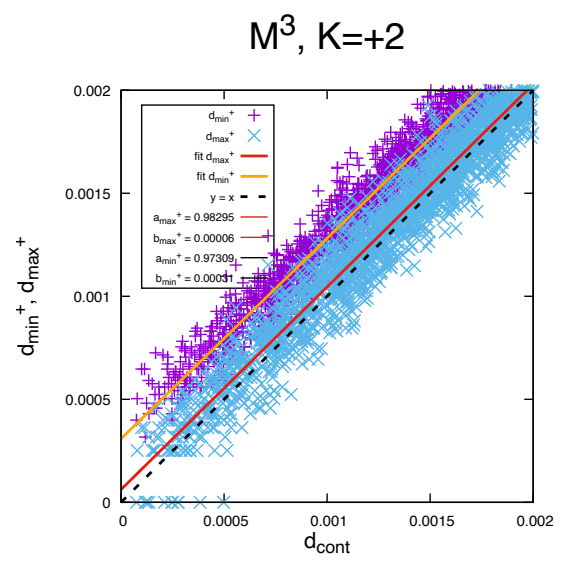}
		\end{subfigure} 
		\begin{subfigure}{0.4\textwidth}
			\includegraphics[width=\linewidth]{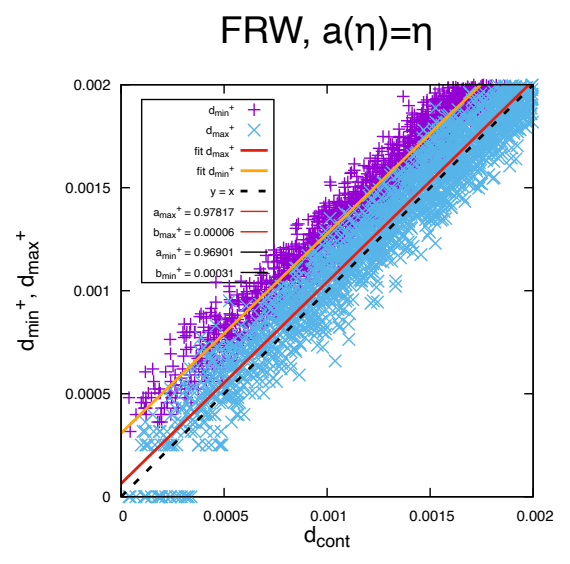}
		\end{subfigure}\hspace{1cm} 
		\begin{subfigure}{0.4\textwidth}
			\includegraphics[width=\linewidth]{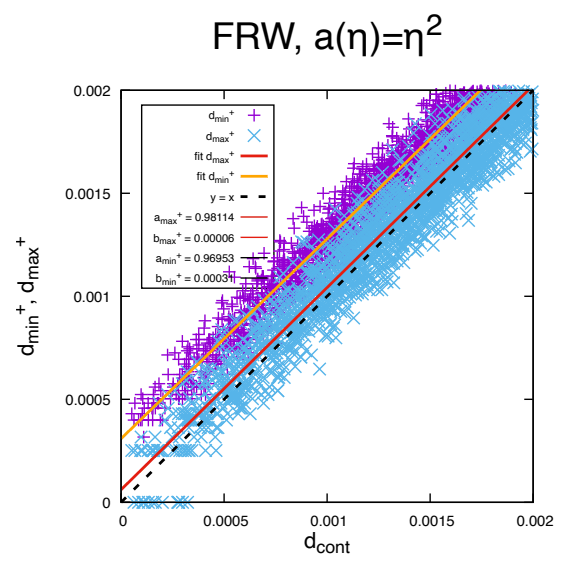}
		\end{subfigure} 
		\begin{subfigure}{0.4\textwidth}
			\includegraphics[width=\linewidth]{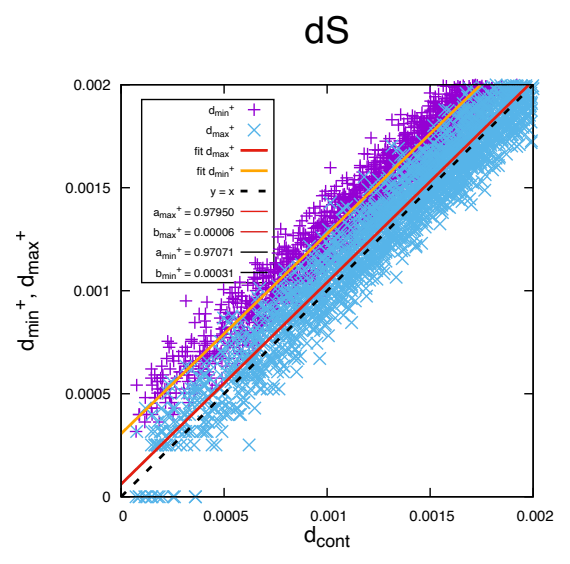}
		\end{subfigure}
		\caption{A zoomed out version of Fig. \ref{3DdmindmaxvsdcontFut.fig} .}
		\label{3Ddmindmaxvsdcont-zoomedFut.fig} 
	\end{center} 
	\end{figure}

\begin{figure}[H]
\begin{center} 
	\begin{subfigure}{0.4\textwidth}
		\includegraphics[width=\linewidth]{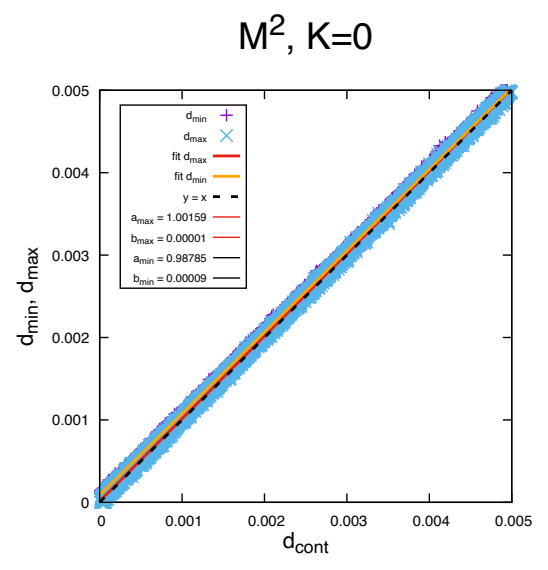}
	\end{subfigure} \hspace{1cm} 
	\begin{subfigure}{0.4\textwidth}
		\includegraphics[width=\linewidth]{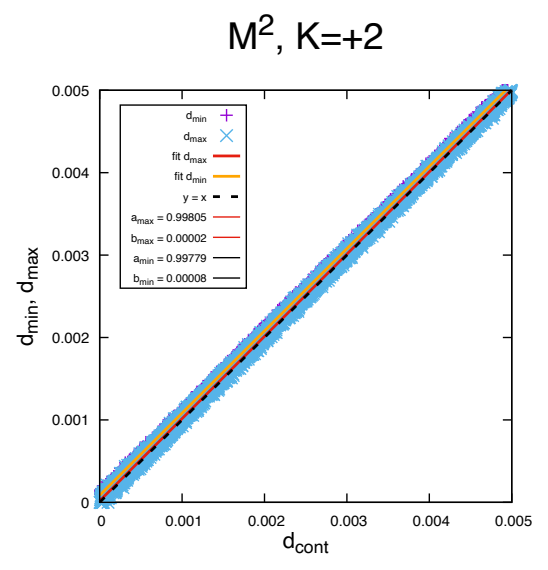}
	\end{subfigure} 
		\begin{subfigure}{0.4\textwidth}
		\includegraphics[width=\linewidth]{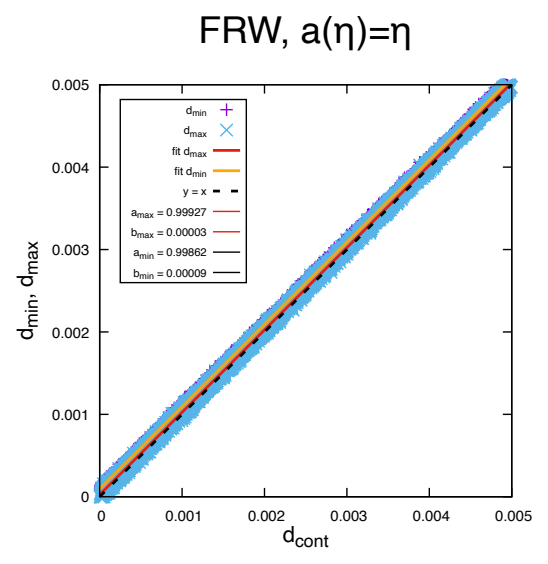}
	\end{subfigure}\hspace{1cm} 
	\begin{subfigure}{0.4\textwidth}
		\includegraphics[width=\linewidth]{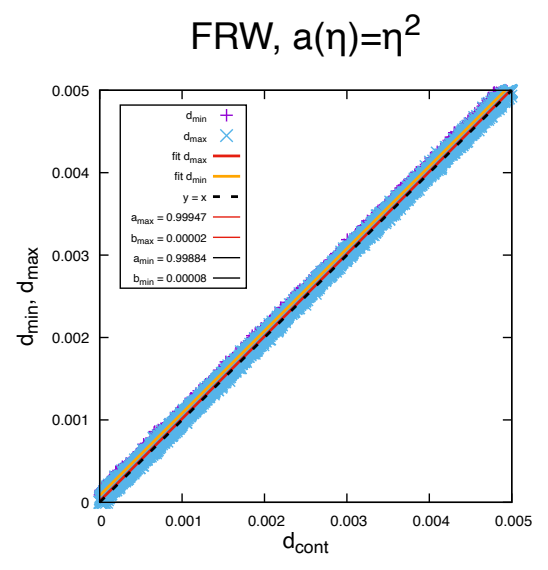}
	\end{subfigure}
		\begin{subfigure}{0.4\textwidth}
		\includegraphics[width=\linewidth]{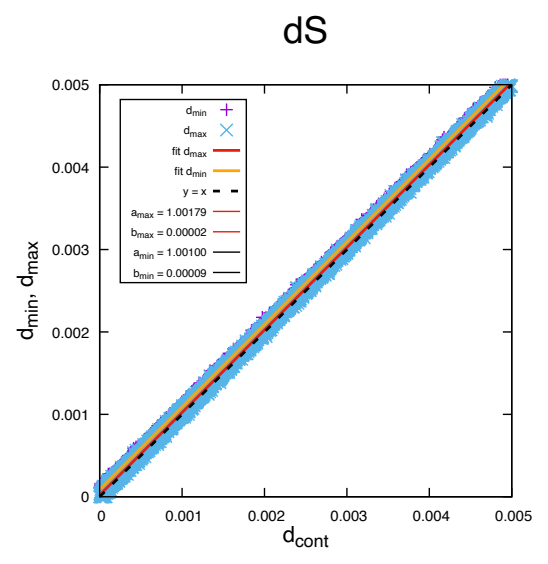}	 
	\end{subfigure}
\caption{$\dmin $ and $\dmax$ as functions of $\dcont$ for the various cases in $\dimm=2$, along with their  fitting functions.}
\label{2Ddmindmaxvsdcont.fig} 
		\end{center} 
\end{figure}

\begin{figure}[H]
	
	\begin{center} 
		\begin{subfigure}{0.4\textwidth}
			\includegraphics[width=\linewidth]{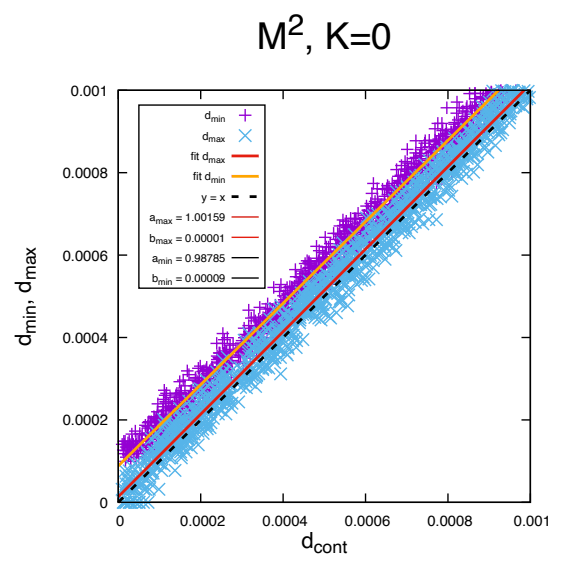}
		\end{subfigure} \hspace{1cm} 
		\begin{subfigure}{0.4\textwidth}
			\includegraphics[width=\linewidth]{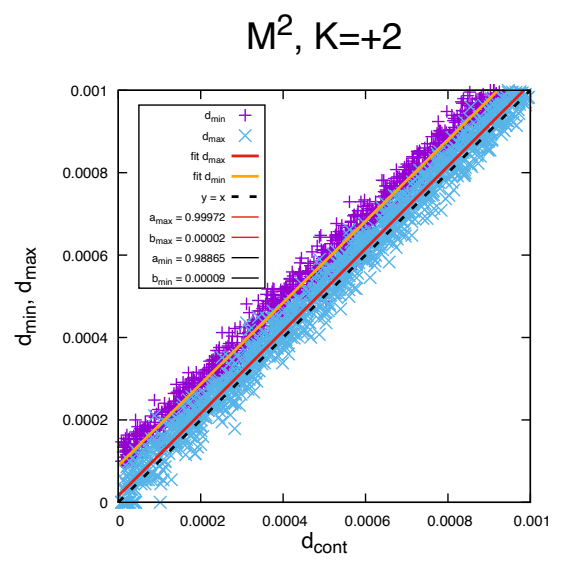}
		\end{subfigure} 
		\begin{subfigure}{0.4\textwidth}
			\includegraphics[width=\linewidth]{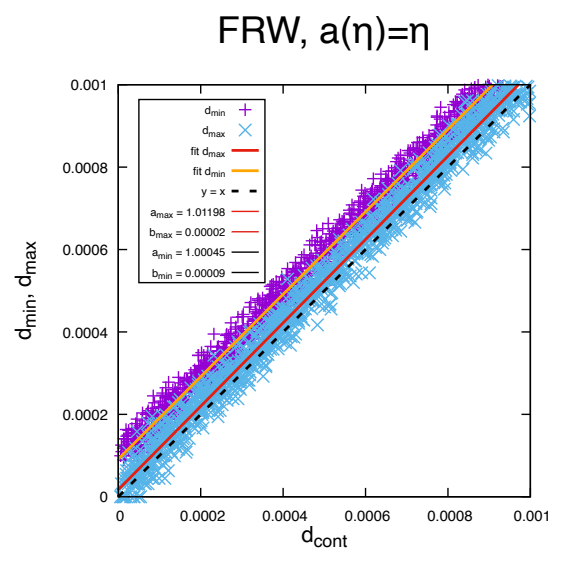}
		\end{subfigure} \hspace{1cm} 
		\begin{subfigure}{0.4\textwidth}
			\includegraphics[width=\linewidth]{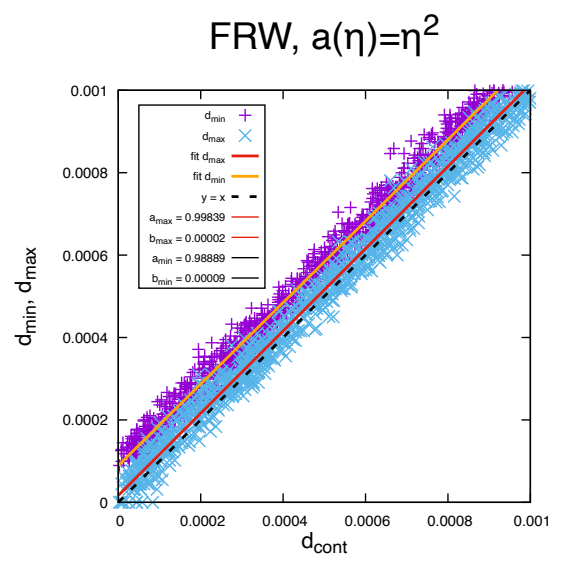}
		\end{subfigure} 
		\begin{subfigure}{0.4\textwidth}
			\includegraphics[width=\linewidth]{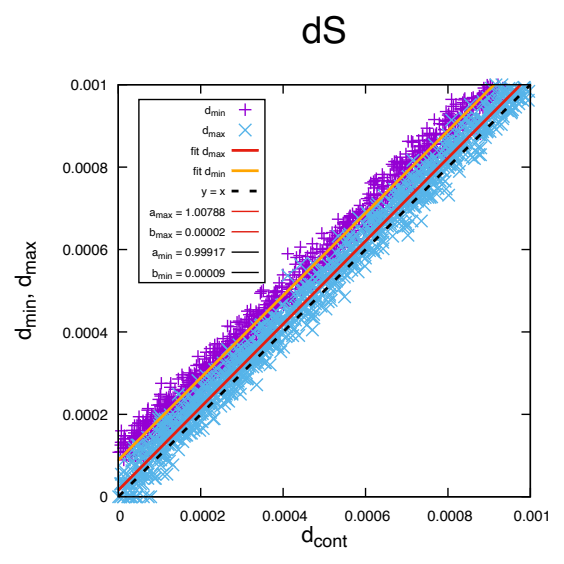}
		\end{subfigure}
		\caption{A zoomed out version of Fig. \ref{2Ddmindmaxvsdcont.fig}.}
		\label{2Ddmindmaxvsdcont-zoomed.fig} 
	\end{center} 
\end{figure}

\begin{figure}[H]
	
	\begin{center} 
		\begin{subfigure}{0.4\textwidth}
			\includegraphics[width=\linewidth]{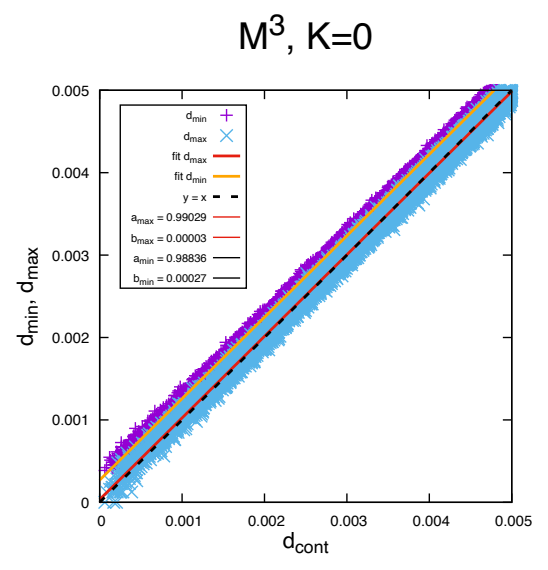}
		\end{subfigure}  \hspace{1cm} 
		\begin{subfigure}{0.4\textwidth}
			\includegraphics[width=\linewidth]{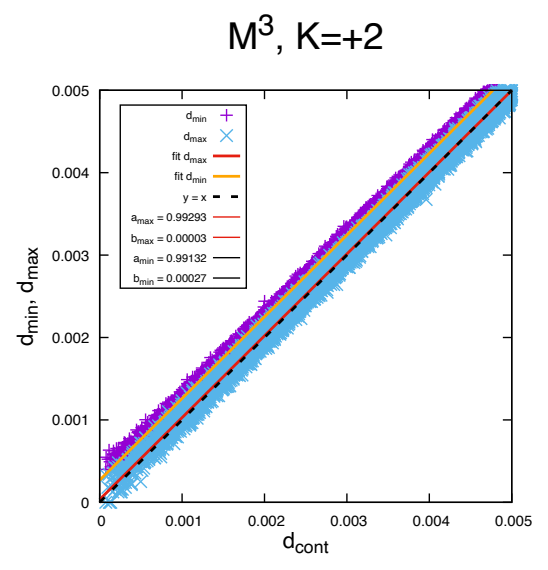}
		\end{subfigure} 
		\begin{subfigure}{0.4\textwidth}
			\includegraphics[width=\linewidth]{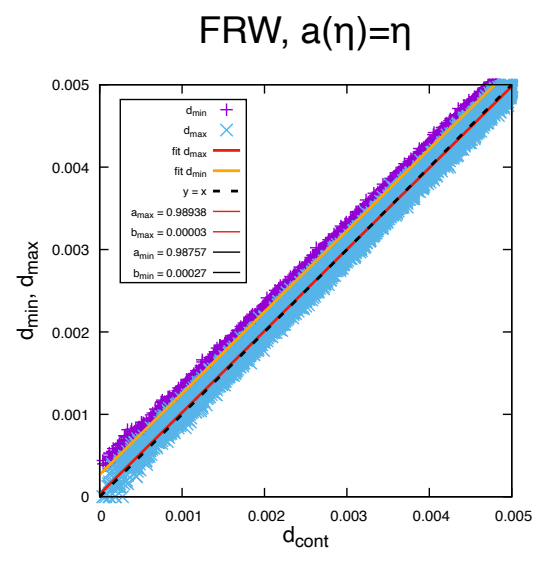}
		\end{subfigure} \hspace{1cm} 
		\begin{subfigure}{0.4\textwidth}
			\includegraphics[width=\linewidth]{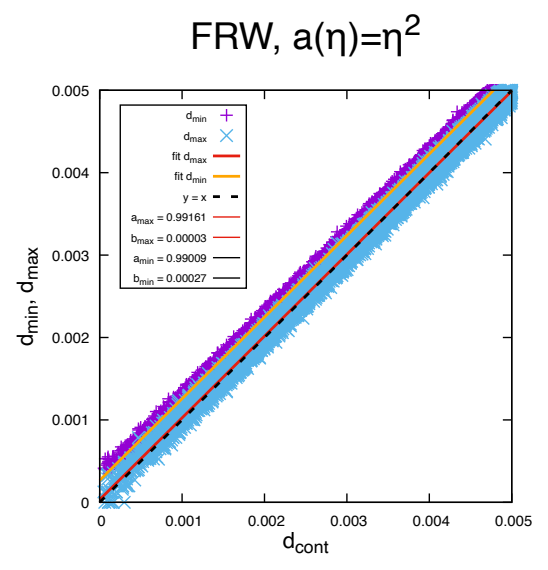}
		\end{subfigure} 
		\begin{subfigure}{0.4\textwidth}
			\includegraphics[width=\linewidth]{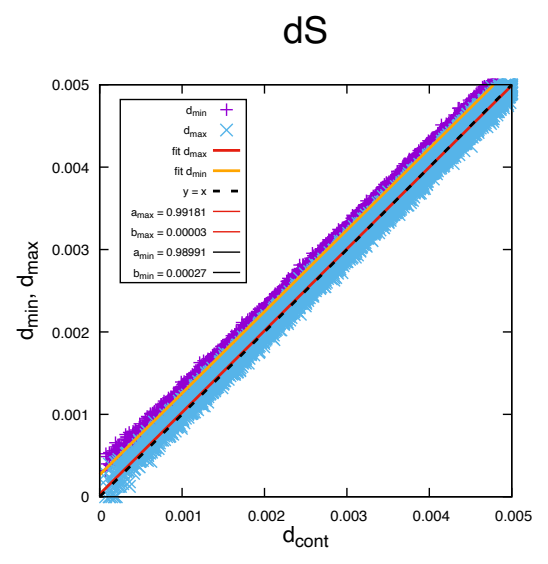}
		\end{subfigure}
		\caption{ $\dmin $ and $\dmax$ as functions of $\dcont$ for the various cases in $\dimm=3$, along with their  fitting functions.}
		\label{3Ddmindmaxvsdcont.fig} 
	\end{center} 
\end{figure}

\begin{figure}[H]

\begin{center} 
	\begin{subfigure}{0.4\textwidth}
		\includegraphics[width=\linewidth]{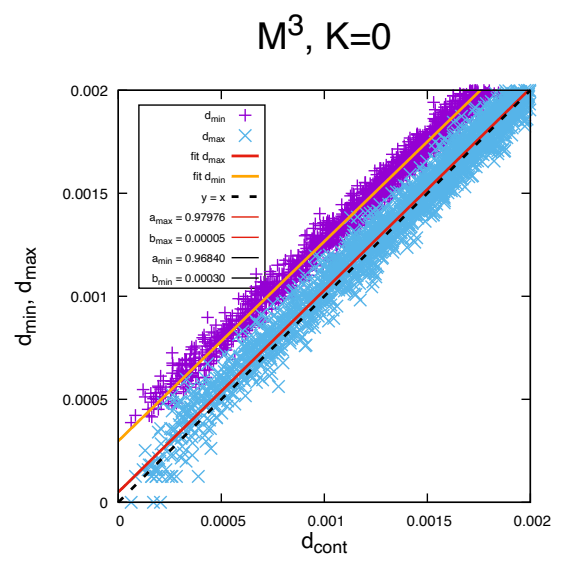}
	\end{subfigure}  \hspace{1cm} 
	\begin{subfigure}{0.4\textwidth}
		\includegraphics[width=\linewidth]{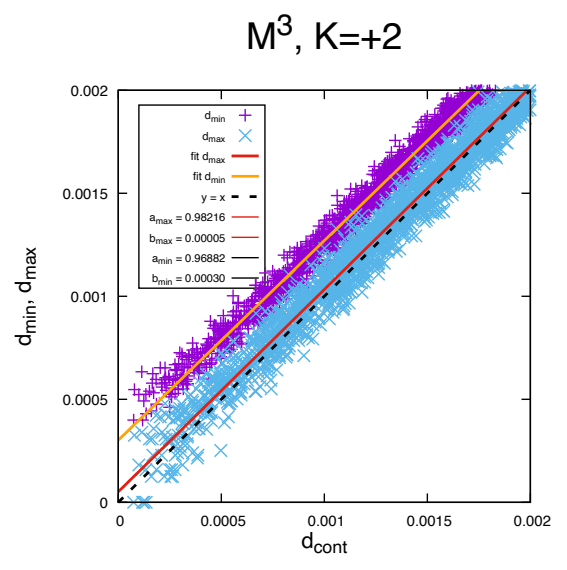}
	\end{subfigure} 
	\begin{subfigure}{0.4\textwidth}
		\includegraphics[width=\linewidth]{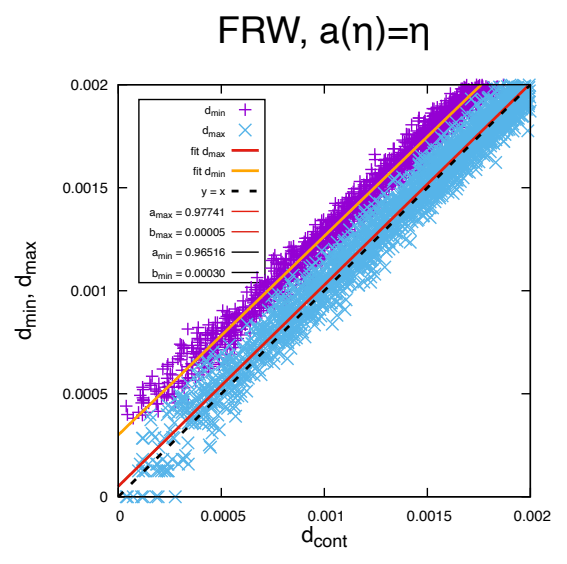}
	\end{subfigure} \hspace{1cm} 
	\begin{subfigure}{0.4\textwidth}
		\includegraphics[width=\linewidth]{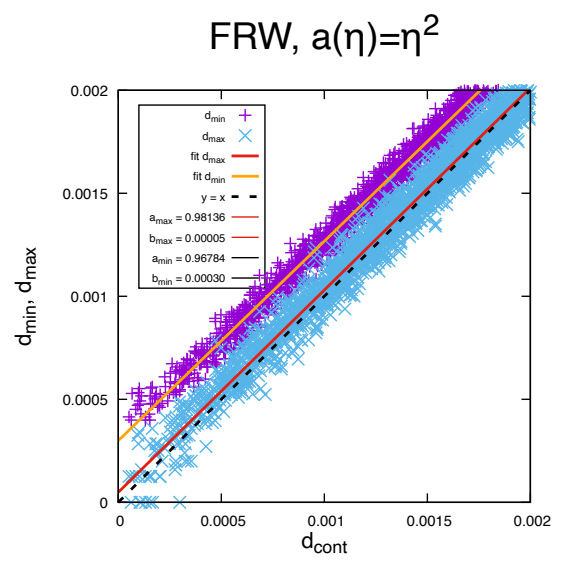}
	\end{subfigure}
	\begin{subfigure}{0.4\textwidth}
		\includegraphics[width=\linewidth]{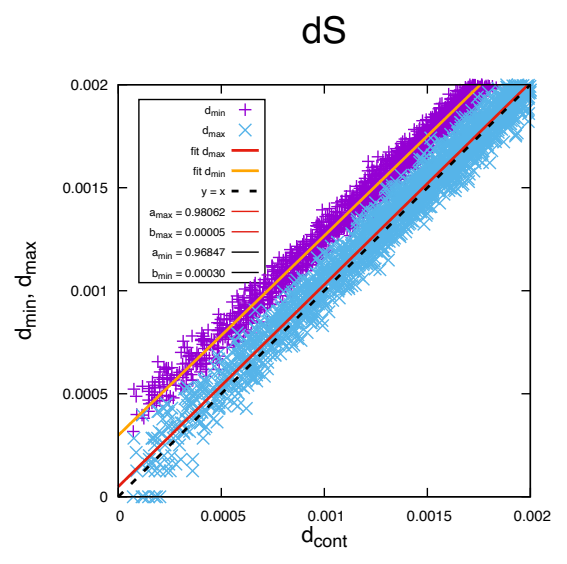}
	\end{subfigure}
\caption{A zoomed out version of Fig. \ref{3Ddmindmaxvsdcont.fig}.}
\label{3Ddmindmaxvsdcont-zoomed.fig} 
		\end{center} 
		 
\end{figure}

In Figs. \ref{2DdmindmaxvsdcontFut.fig}-\ref{3Ddmindmaxvsdcont-zoomed.fig}   we show how   {$\dmin^+$, $ \dmax^+$, $\dmin$ and  $\dmax$ }  change as a function of the continuum distance $\dcont$ for  all the cases, in $\dimm=2,3$. While the agreement is remarkable for all cases, on closer inspection we notice several important features. 

In Figs. \ref{2DdmindmaxvsdcontFut.fig}  we show $\dmin^+$, $ \dmax^+$ as a function of $\dcont$ in $\dimm=2$, for $\dcont \leq 0.005$ while in Figs.  \ref{2Ddmindmaxvsdcont-zoomedFut.fig} we have zoomed into the region  $\dcont \leq 0.001$.  In the first set of figures there is no discernable difference in the scatter plots, but the difference begins to show in the latter set of figures with  $\dmax^+$   performing   better overall than $\dmin^+$.  Next, we notice that there is an overall,  almost constant bias which can be modelled with the best fit lines $\dmin^+ = \amin^+ \dcont + \bmin^+$,  and  $\dmax^+ = \amax^+ \dcont + \bmax^+$, respectively,  whose parameters change only slightly between the two sets of figures.  In the first set of figures, while the differences in the scatter plots for $\dmin^+$ and $\dmax^+$ appear negligible, the fitting function is still discernably different. Examining $\dmin^+$  in the second set of figures  we see that the $\dmax^+$  values can go to zero even for non-zero $\dcont$.  This modification at small distances has consequences for the distance function as we will later see. 

In Figs. \ref{3DdmindmaxvsdcontFut.fig}  and \ref{3Ddmindmaxvsdcont-zoomedFut.fig} show these plots in $\dimm=3$, where we zoom into the region $\dcont \leq 0.002$,   while Figs.  \ref{2Ddmindmaxvsdcont.fig}-\ref{3Ddmindmaxvsdcont-zoomed.fig} show similar figures for $\dmin$,  and $ \dmax$ as a function of $\dcont$ in $\dimm=2,3$ using similar best fit lines. 

Comparing $\dmin^+$ with $\dmin$ and $\dmax^+$ with $\dmax$ we also see that the latter, time-symmetrised predistance functions perform better than the unsymmetrised forms. Overall, $\dmax$ shows the best performance and will be our predistance of choice in what follows.

\begin{figure}[H]
\begin{center} 
	\begin{subfigure}{.4\textwidth}
		\includegraphics[width=\linewidth]{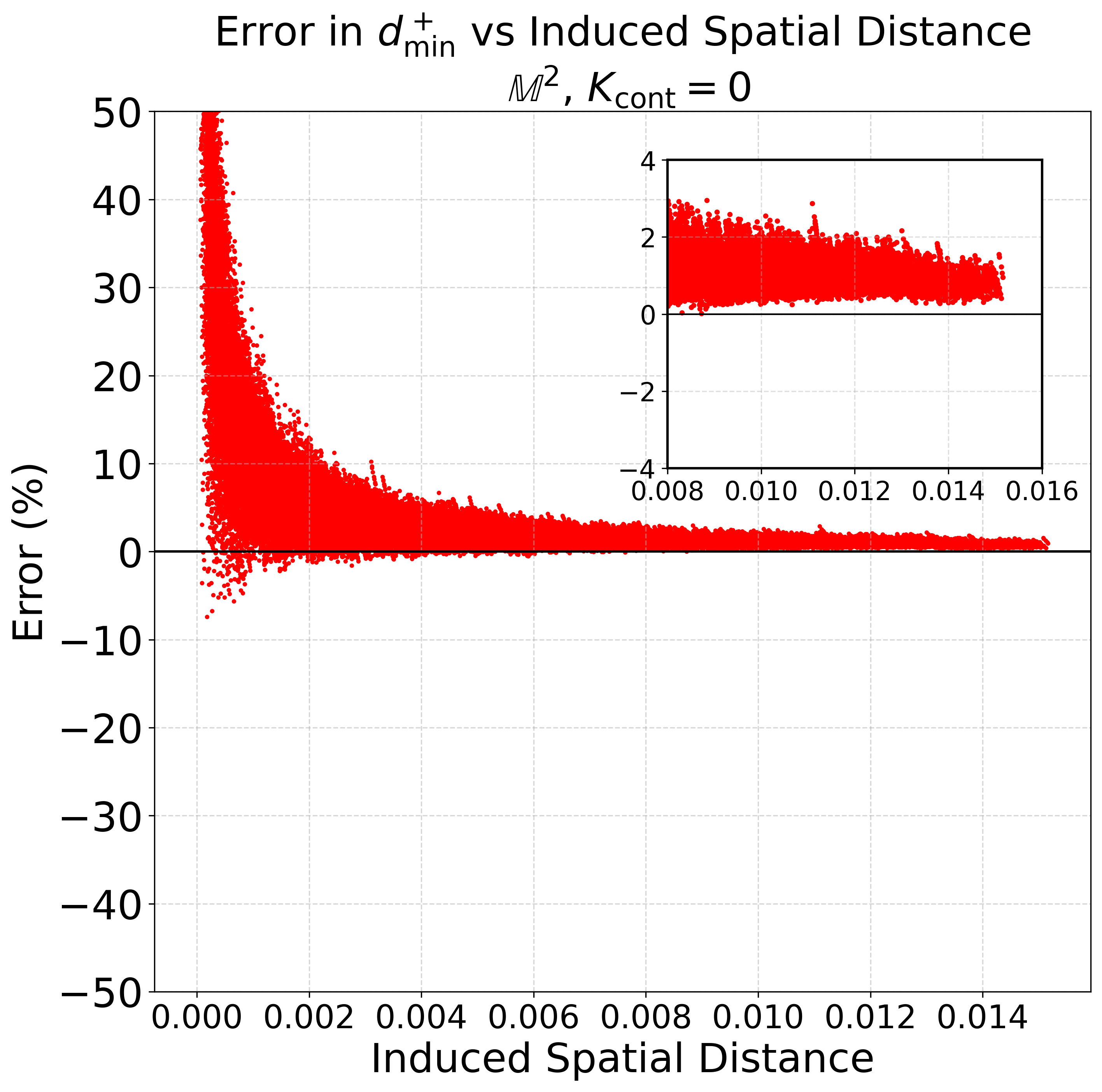}
		\label{dmin2D.fig}
	\end{subfigure} \hspace{2cm}
	\begin{subfigure}{.4\textwidth}
		\includegraphics[width=\linewidth]{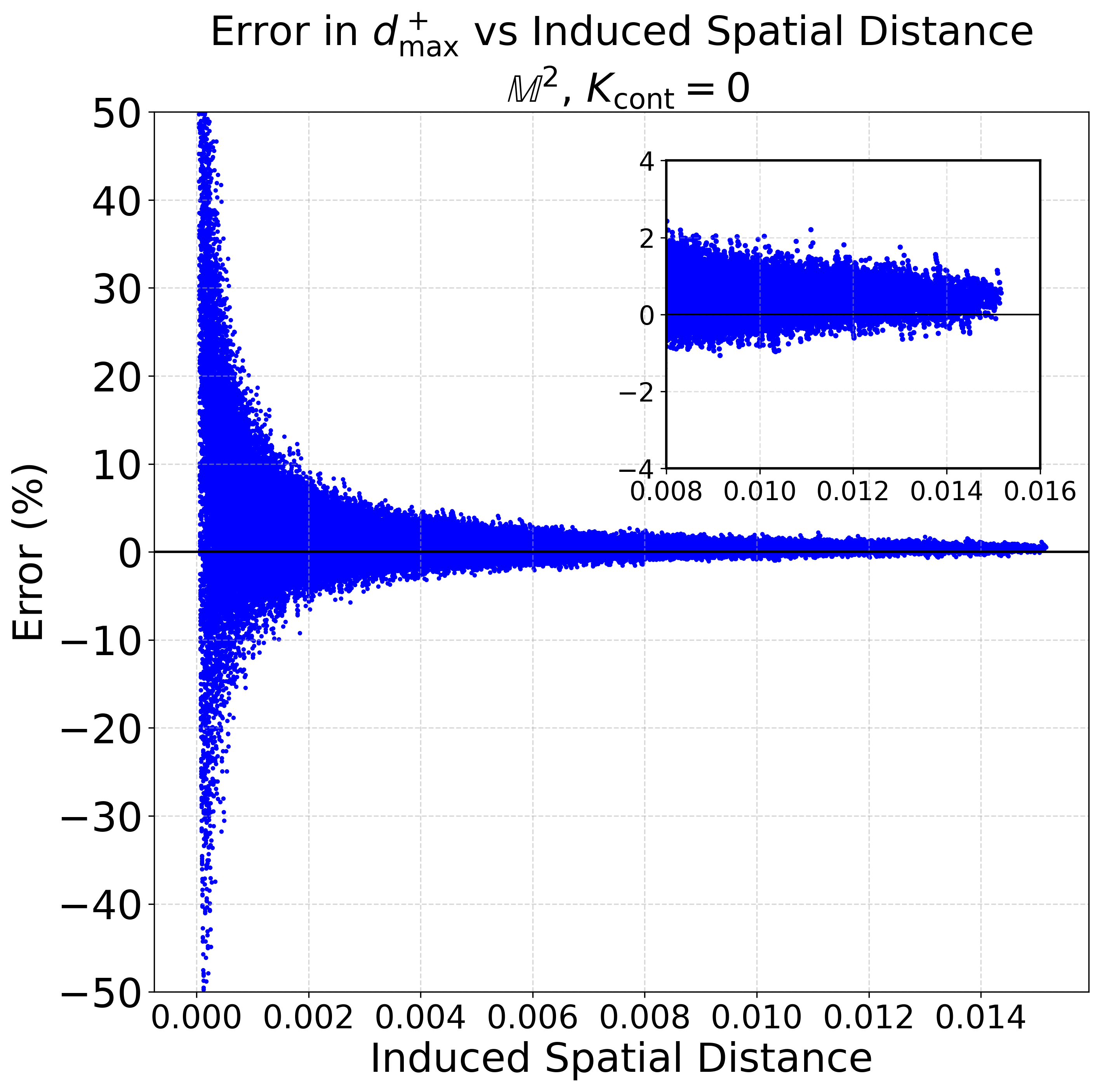}
		\label{dmax2D.fig}
	\end{subfigure}
	
	\vspace{1cm}
	
		\begin{subfigure}{.4\textwidth}
		\includegraphics[width=\linewidth]{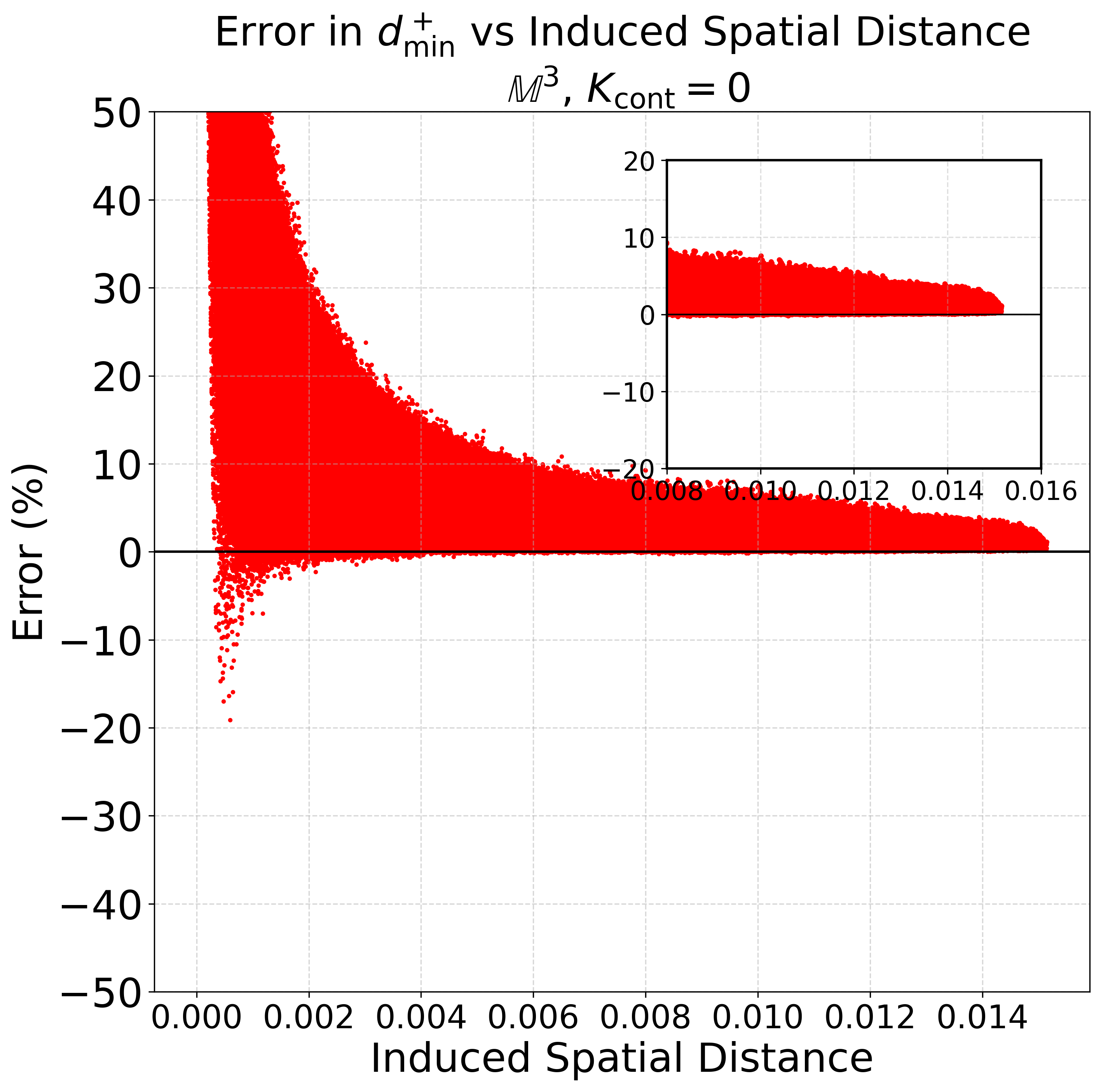}
		\label{dmin3D.fig}
	\end{subfigure} \hspace{2cm}
	\begin{subfigure}{.4\textwidth}
		\includegraphics[width=\linewidth]{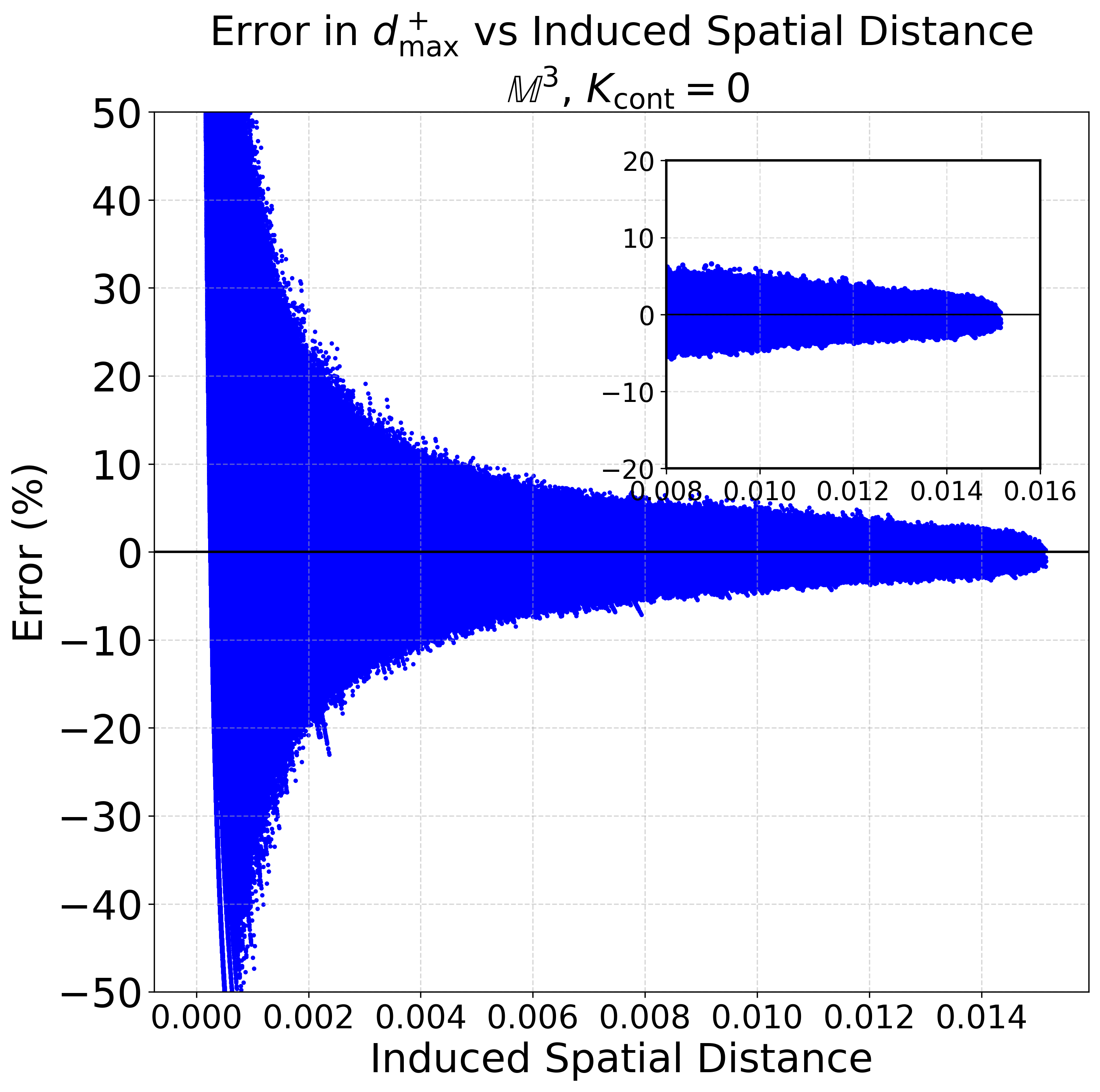}
		\label{dmax3D.fig}
	\end{subfigure}
	\caption{Scatter plot of errors in the predistance functions $d_{\minn}^+$ and $d_\maxx^+$ for $\mink^2$ and $\mink^3$, $K=0$ (Case 1(a)).}
	\label{scatterpdflatflatfut.fig} 	
	\end{center} 
\end{figure}

\begin{figure}[H]
\begin{center} 
	\begin{subfigure}{.4\textwidth}
		\includegraphics[width=\linewidth]{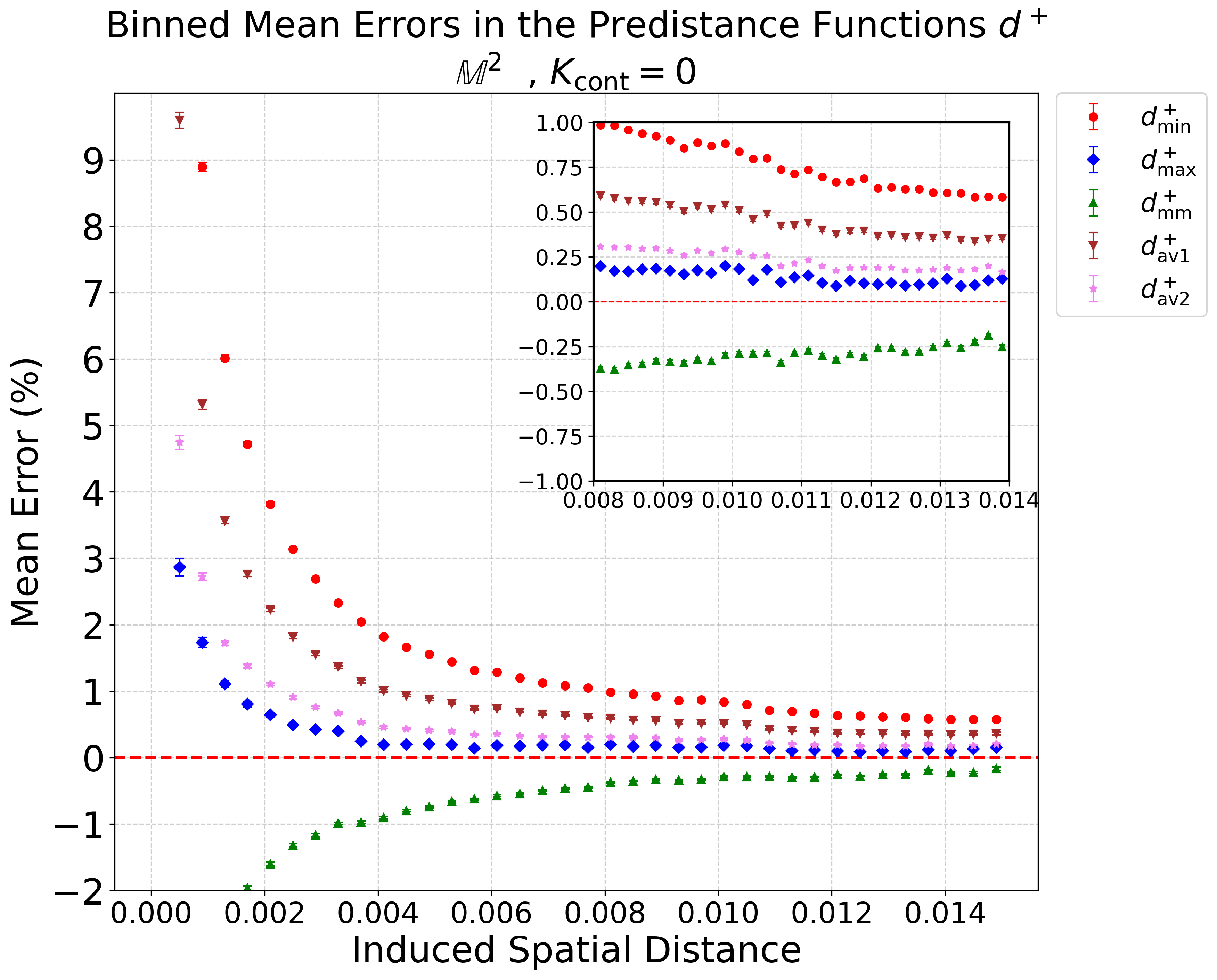}
		\caption{$\mink^2$}
		\label{2Dbinned.fig}
	\end{subfigure} \hspace{2cm}
	\begin{subfigure}{.4\textwidth}
		\includegraphics[width=\linewidth]{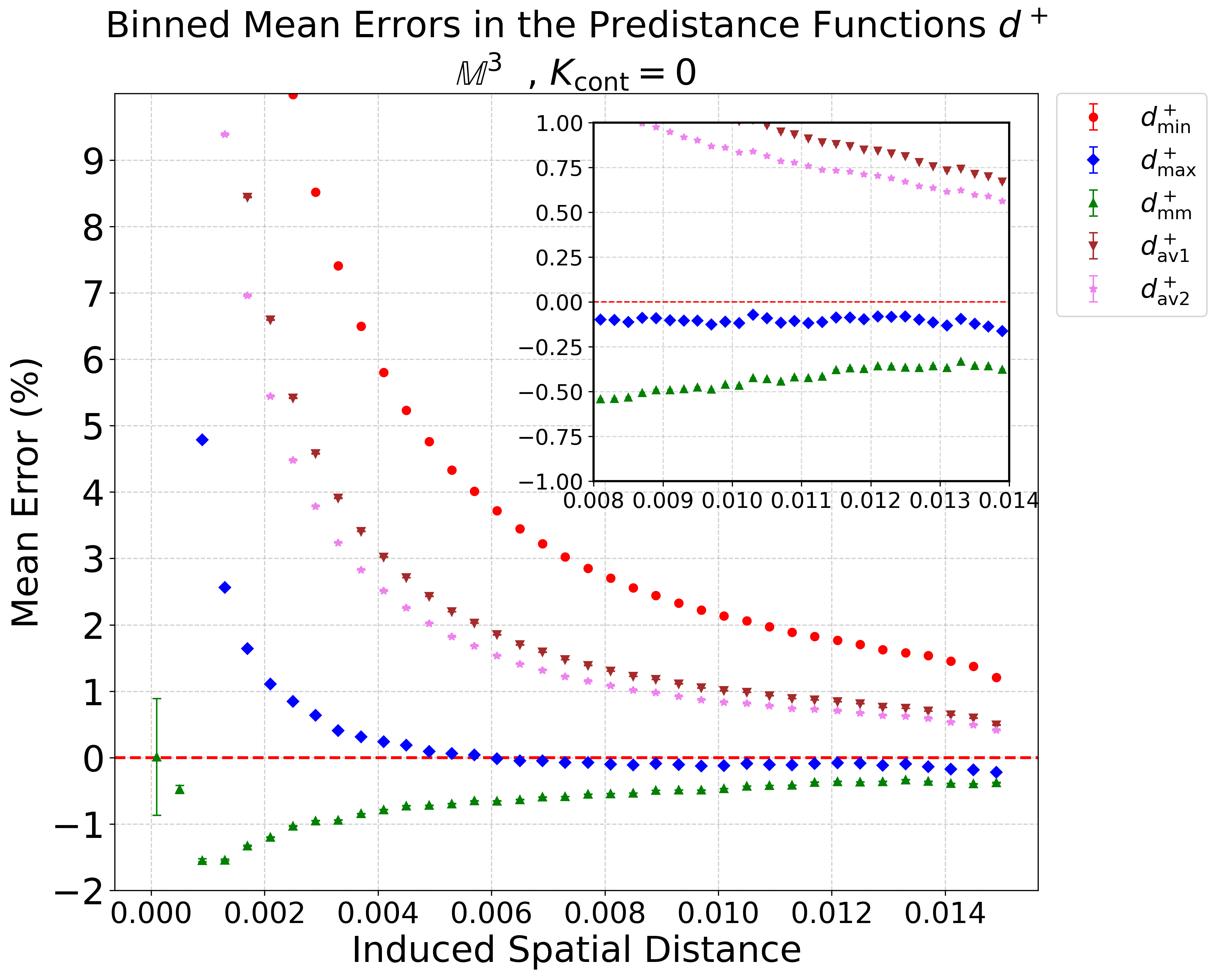}
		\caption{$\mink^3$}
		\label{3Dbinned.fig}
	\end{subfigure}
	\caption{Binned Average Errors in the various candidate predistance functions in $\mink^2$ and $\mink^3$ for Case 1(a).}
	\label{binnedpdflatflat.fig} 	\end{center} 

\end{figure}

\begin{figure}[H]
	\begin{center} 
		\begin{subfigure}{.3\textwidth}
			\includegraphics[width=\linewidth]{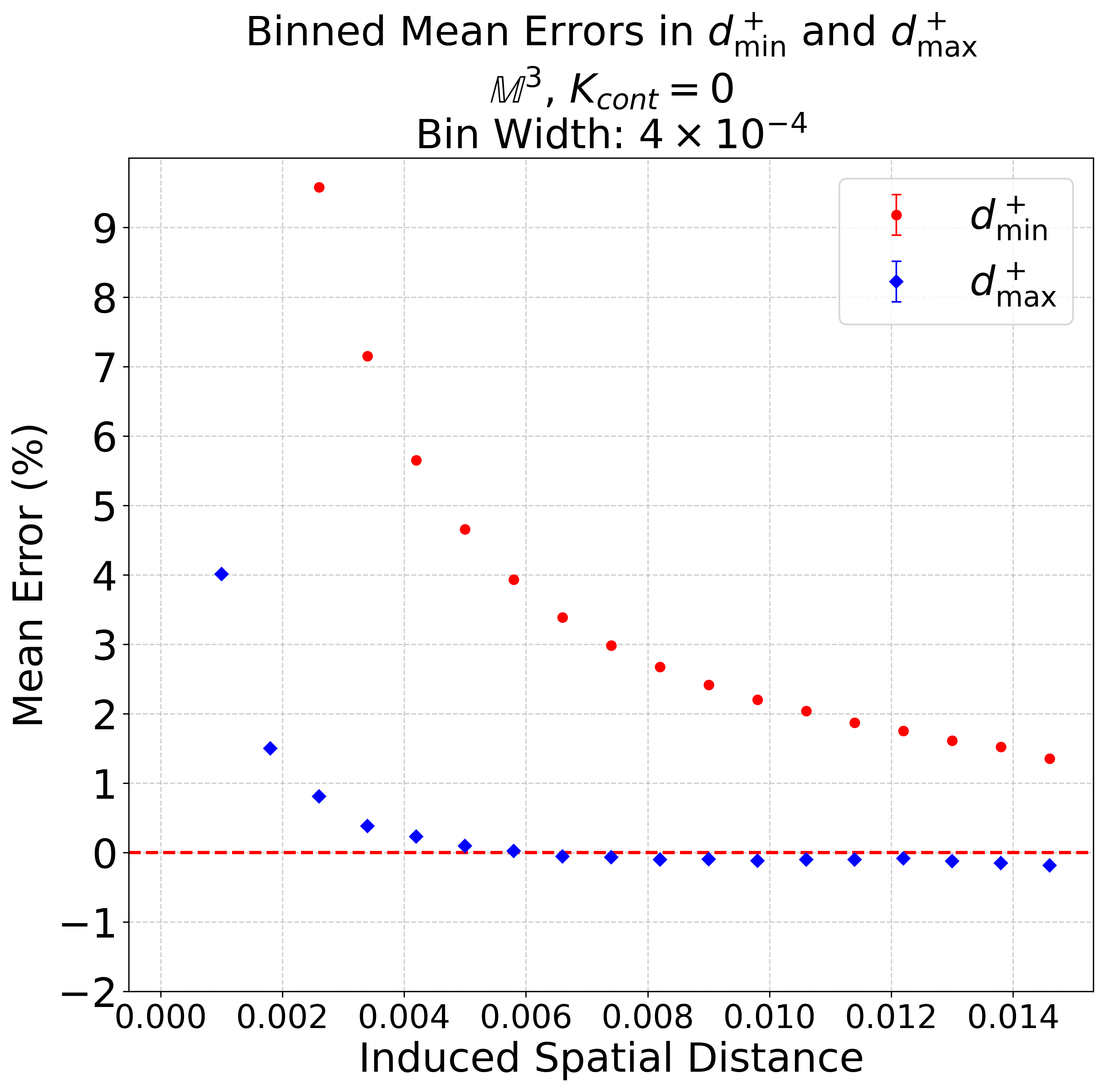}
		\end{subfigure} 
		\begin{subfigure}{.3\textwidth}
			\includegraphics[width=\linewidth]{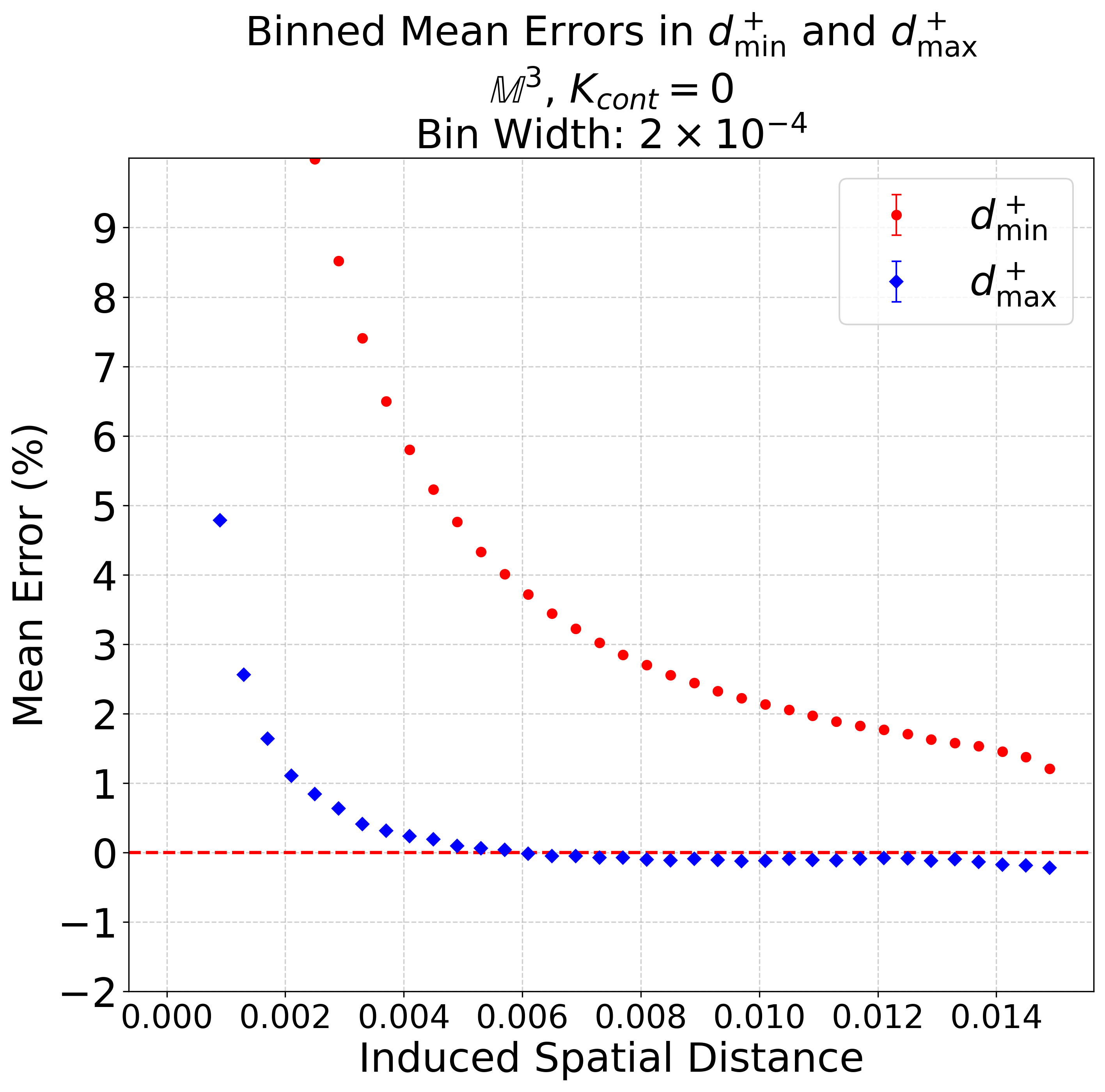}	
		\end{subfigure}
		\begin{subfigure}{.3\textwidth}
			\includegraphics[width=\linewidth]{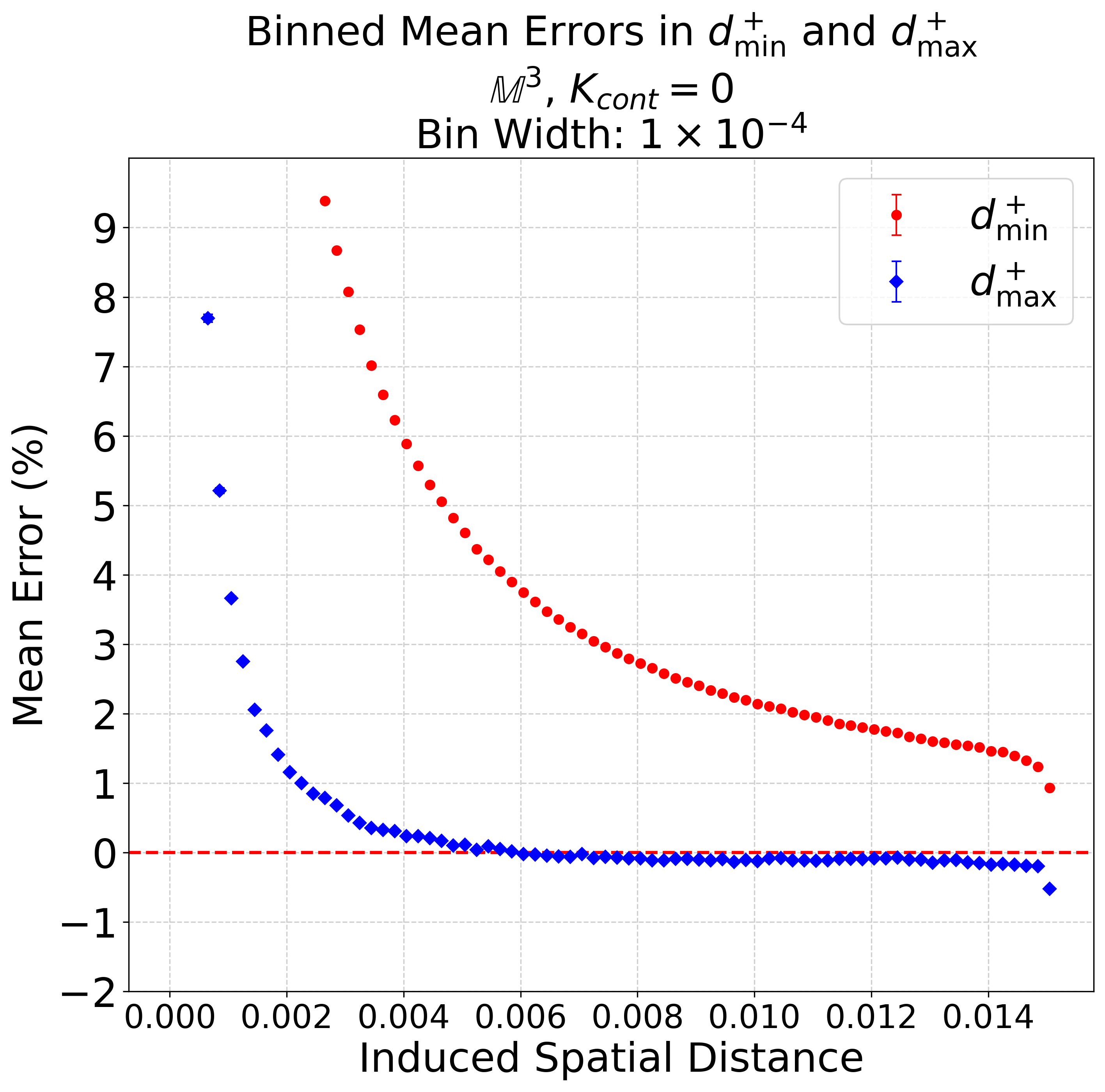}
			
		\end{subfigure}
		\caption{Binned Average Errors in $\dmin$ and $\dmax$ for different bin widths in Case 1(a), $\dimm = 3$.}
		\label{binsizes.fig} 	\end{center} 
	
\end{figure}

These differences become very apparent when one looks at the plot of the errors in the predistance function wrt $\dcont$.  Fig. \ref{scatterpdflatflatfut.fig}  show the scatter plot of the \% errors in the predistance functions $\dmin^+$ and $\dmax^+$ in $\mink^2$ and $\mink^3$ with $K=0$, which demonstrates what we  surmised from the $\dmin$ and $\dmax$ versus $\dcont$  plots.  In Fig. \ref{binnedpdflatflat.fig} the binned average errors for the various predistance functions are shown which illustrate the comparisons more clearly. Here we also show the errors from the other candidate predistance functions.  In Fig. \ref{binsizes.fig} we see that using different bin-widths does not affect the overall values of the binned averages.  The standard errors have also been plotted, but are relatively small.

\begin{figure}[H]
	\begin{center} 
		\begin{subfigure}{.24\textwidth}
			\includegraphics[width=\linewidth]{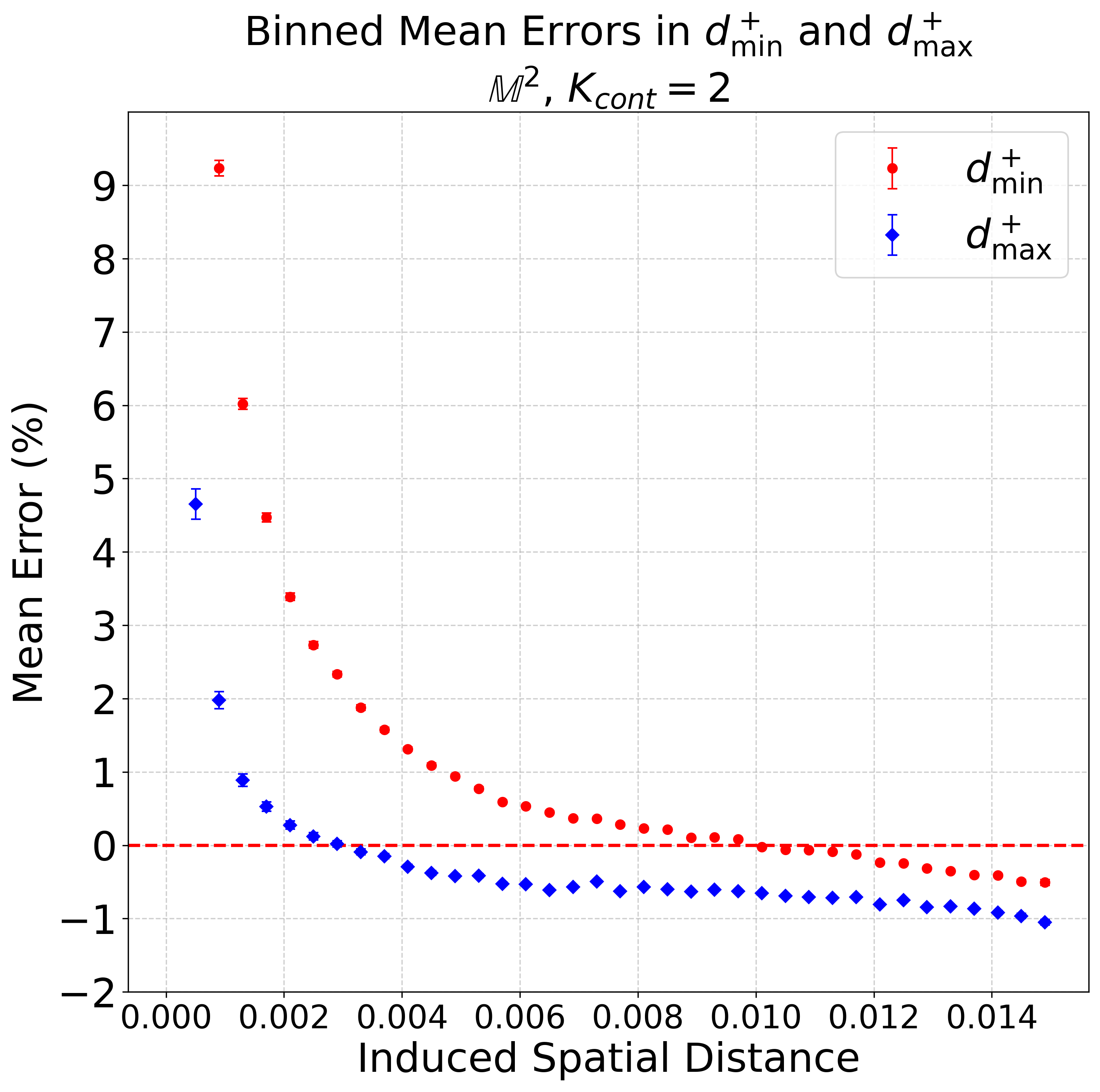} 
		\end{subfigure} 
		\begin{subfigure}{.24\textwidth}
			\includegraphics[width=\linewidth]{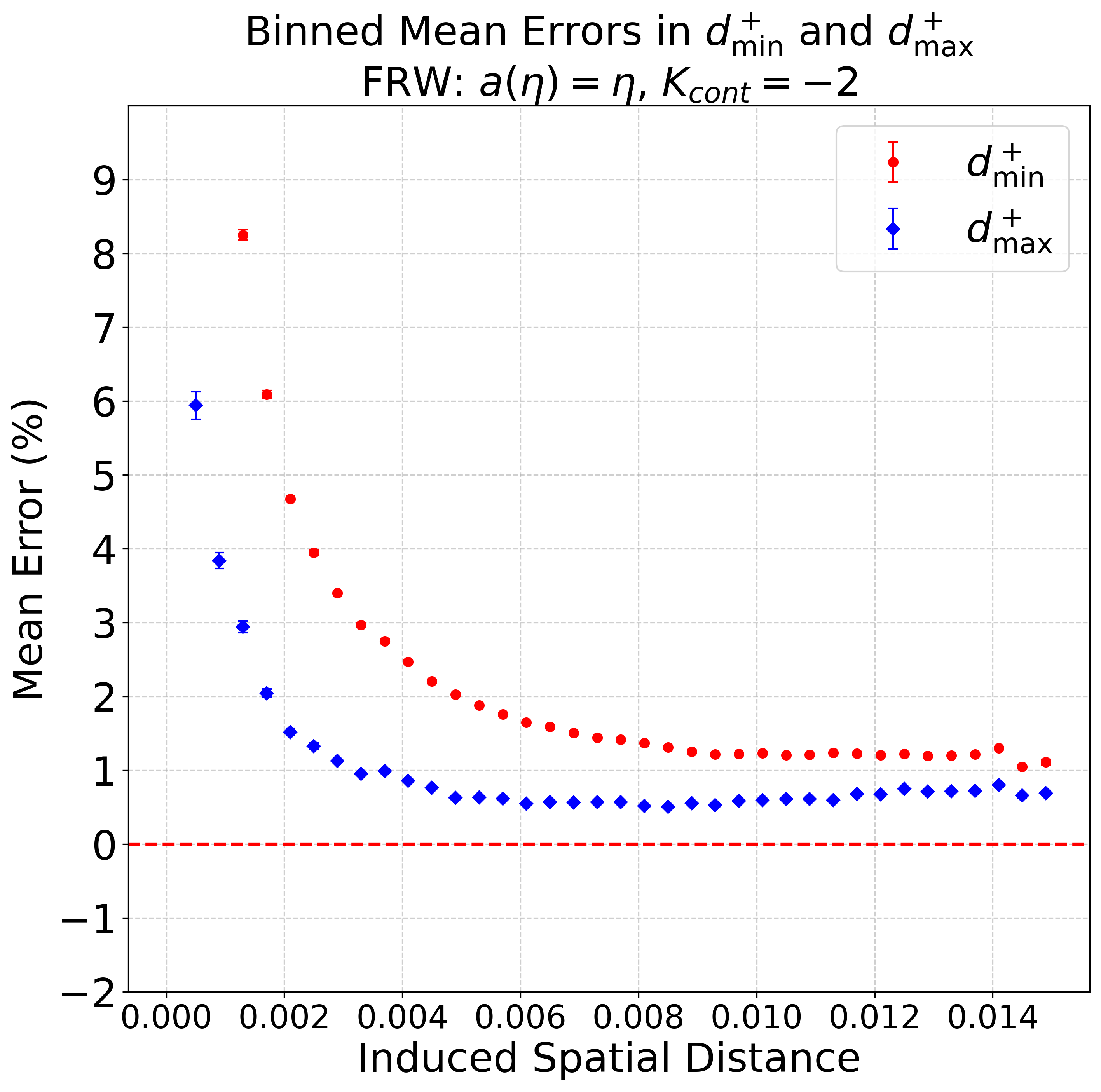} 
		\end{subfigure} 
		\begin{subfigure}{.24\textwidth}
			\includegraphics[width=\linewidth]{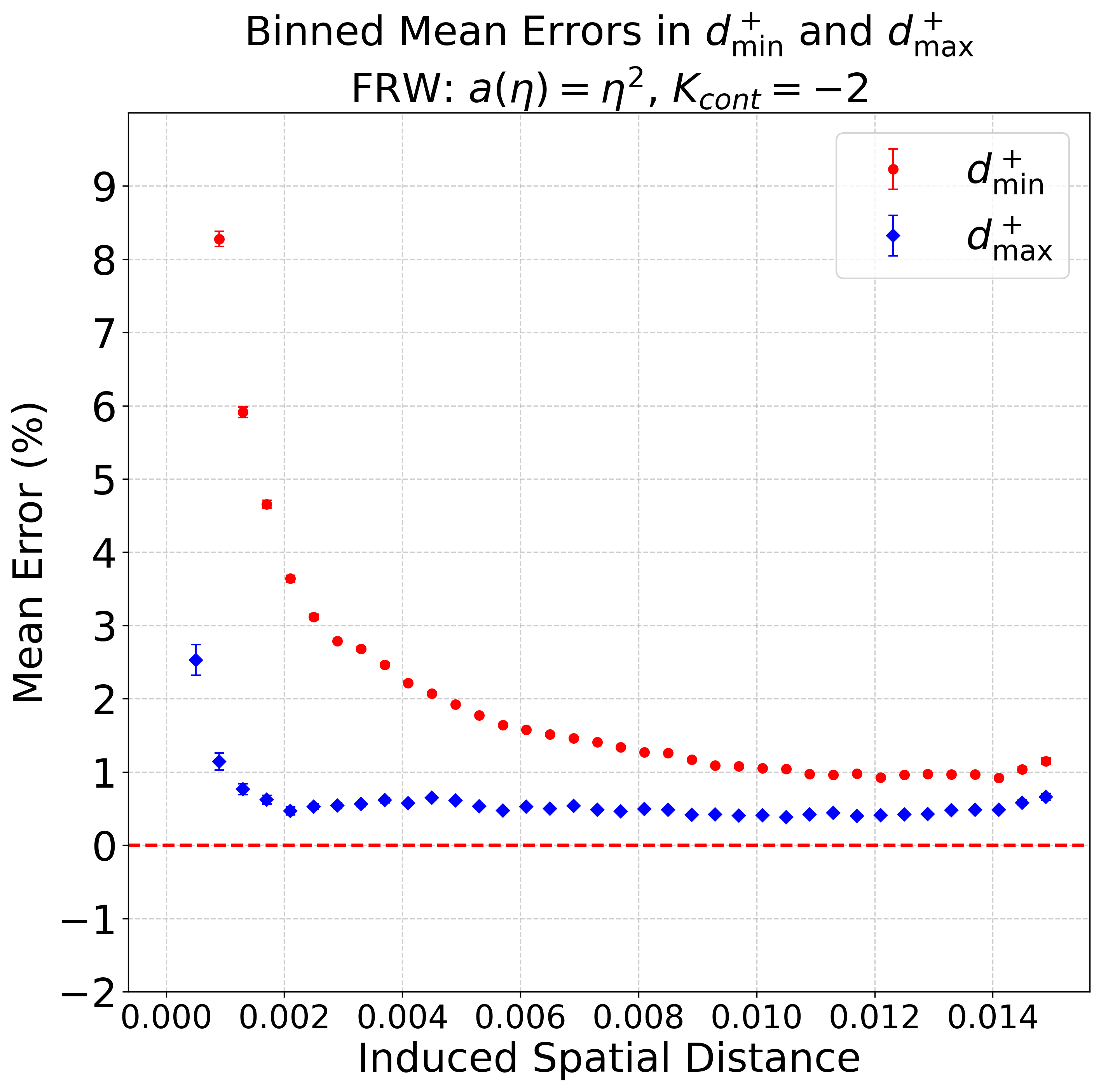} 
		\end{subfigure} 
		\begin{subfigure}{.24\textwidth}
			\includegraphics[width=\linewidth]{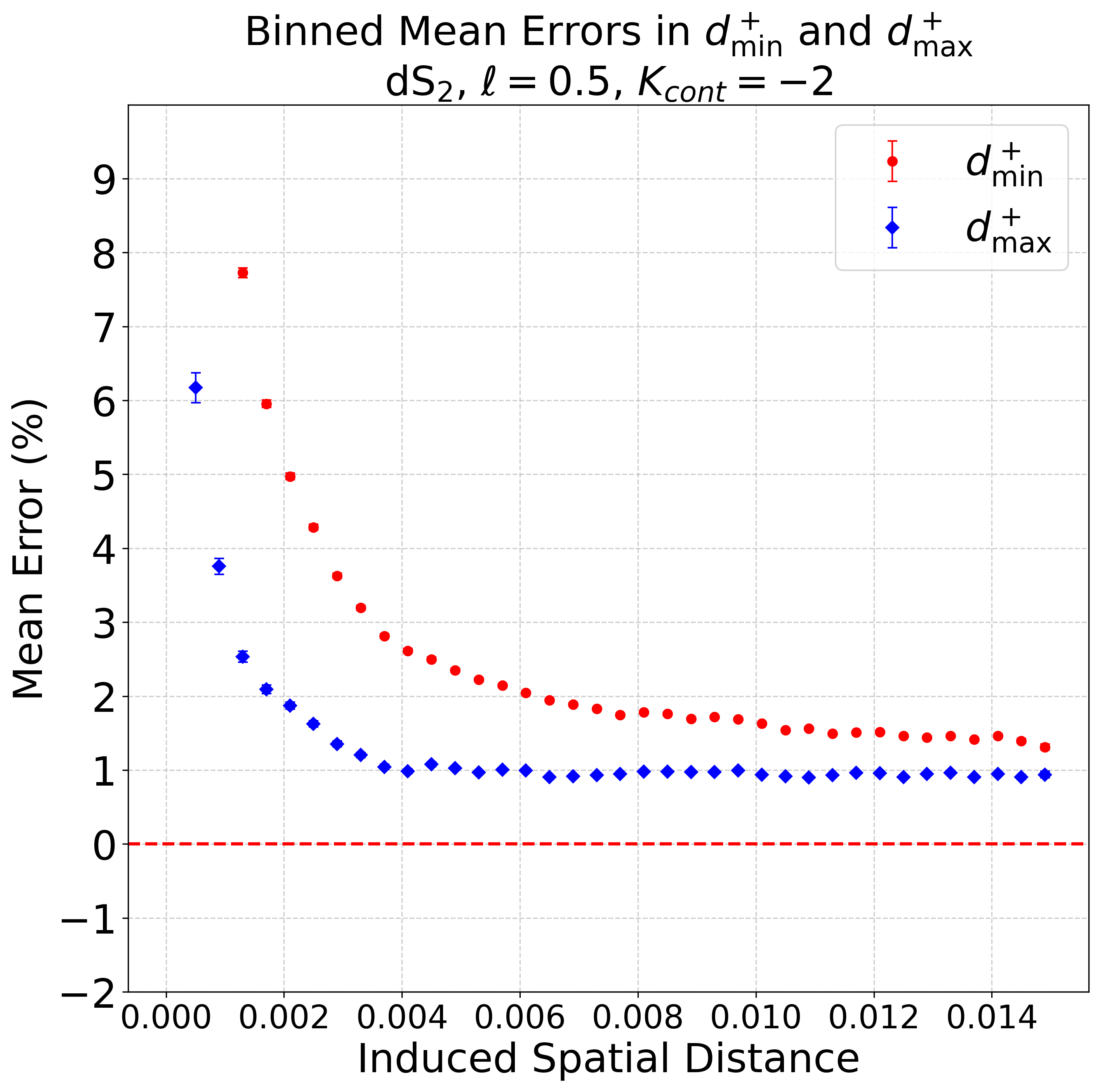} 
		\end{subfigure}
		\caption{Binned average errors in $\dmin^+$ and $\dmax^+$ across geometries in  $\dimm = 2$ and $|K|=2$.}
		\label{BinnedPlotsd+2D.fig} \end{center} 
\end{figure}

\begin{figure}[H]
	\begin{center} 
		\begin{subfigure}{.24\textwidth}
			\includegraphics[width=\linewidth]{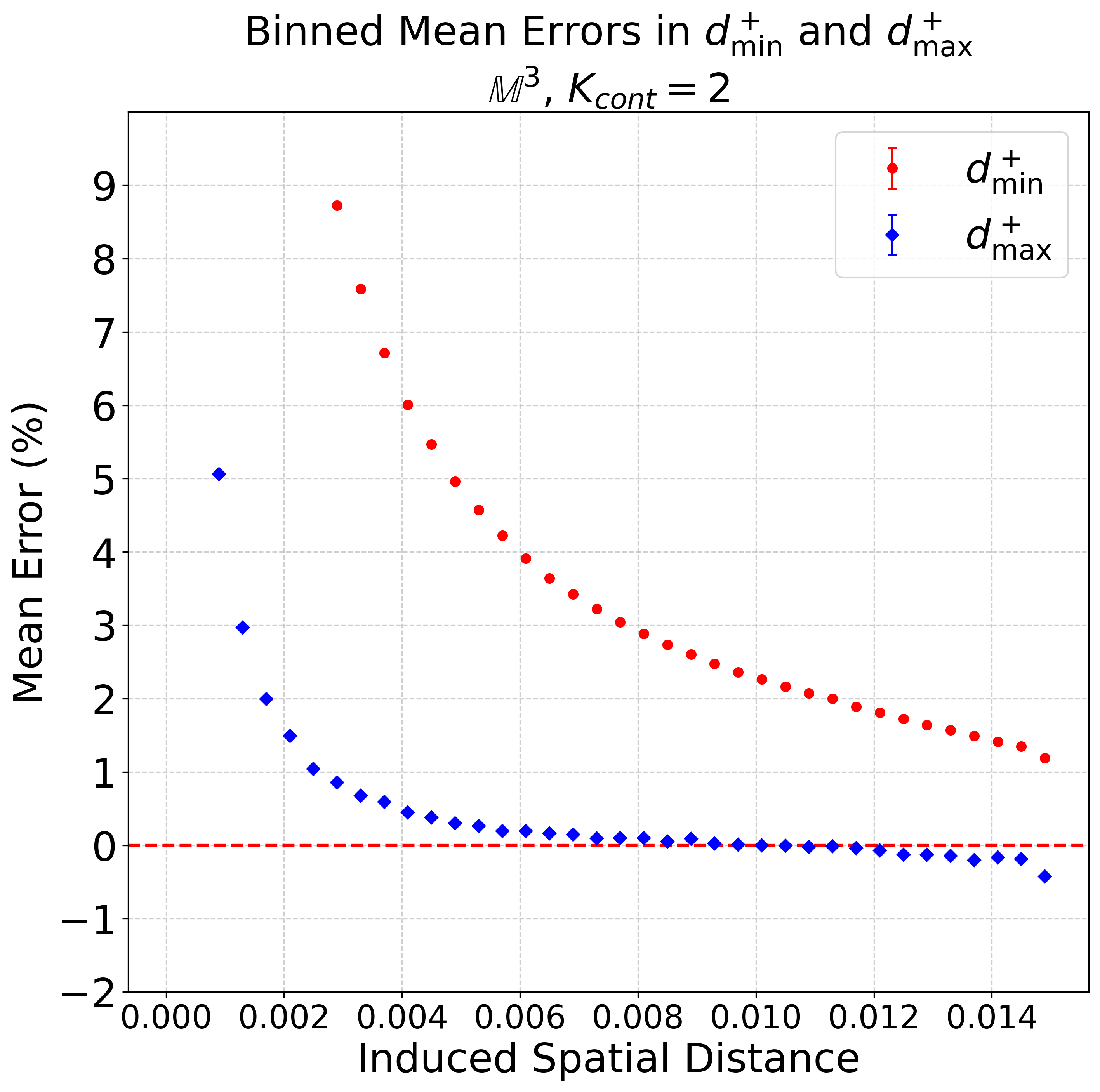} 
		\end{subfigure} 
		\begin{subfigure}{.24\textwidth}
			\includegraphics[width=\linewidth]{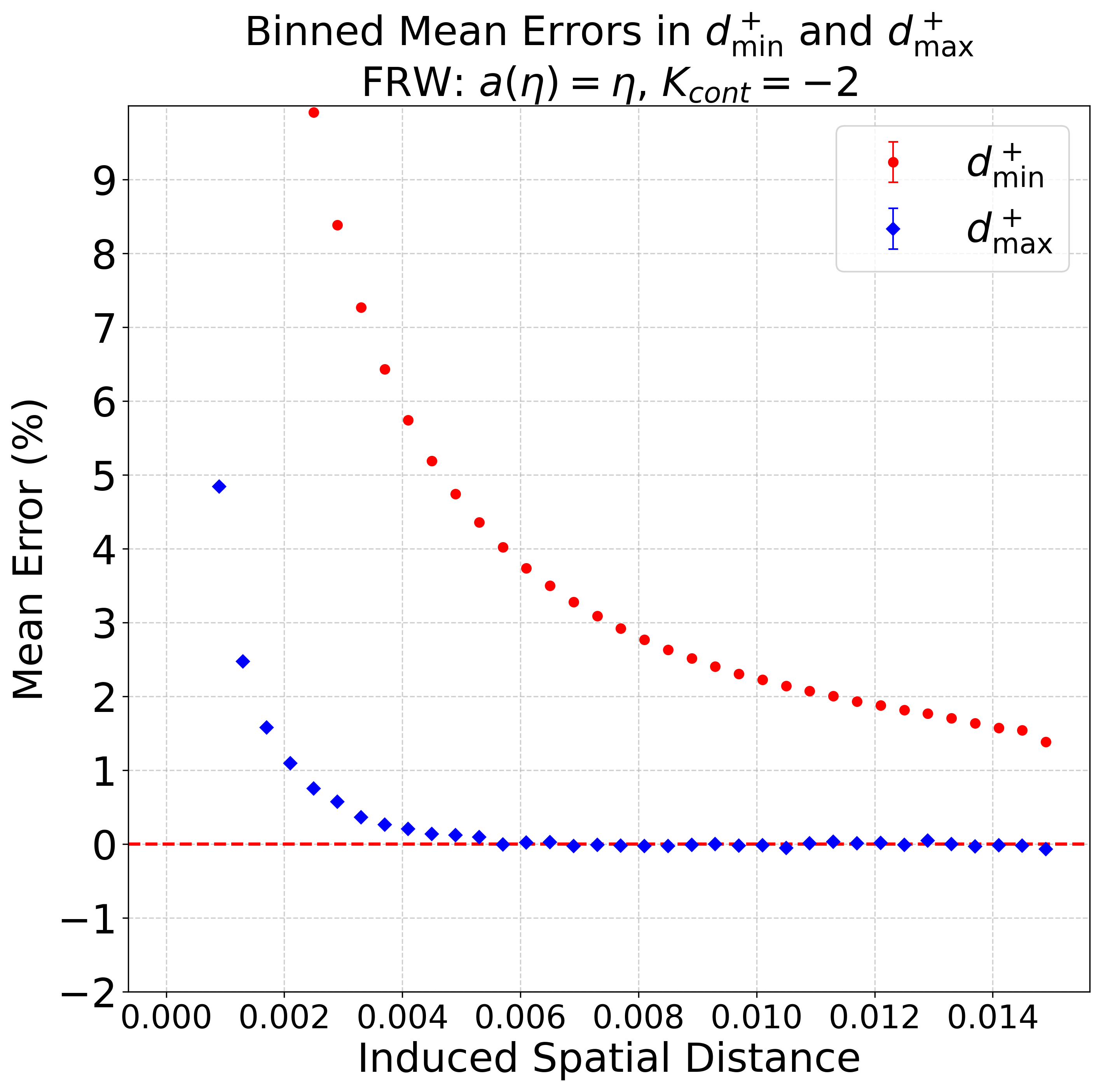} 
		\end{subfigure} 
		\begin{subfigure}{.24\textwidth}
			\includegraphics[width=\linewidth]{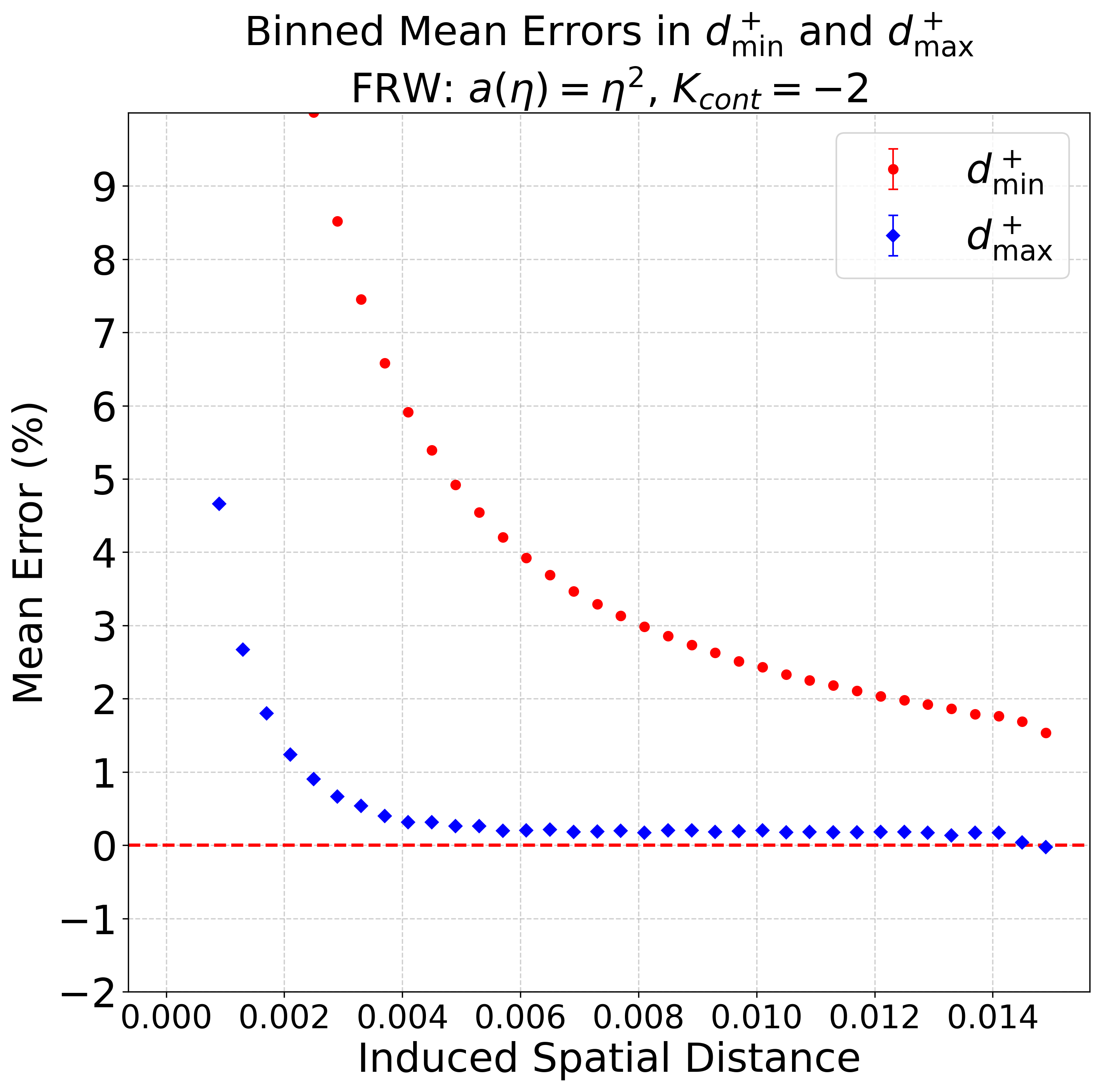} 
		\end{subfigure} 
		\begin{subfigure}{.24\textwidth}
			\includegraphics[width=\linewidth]{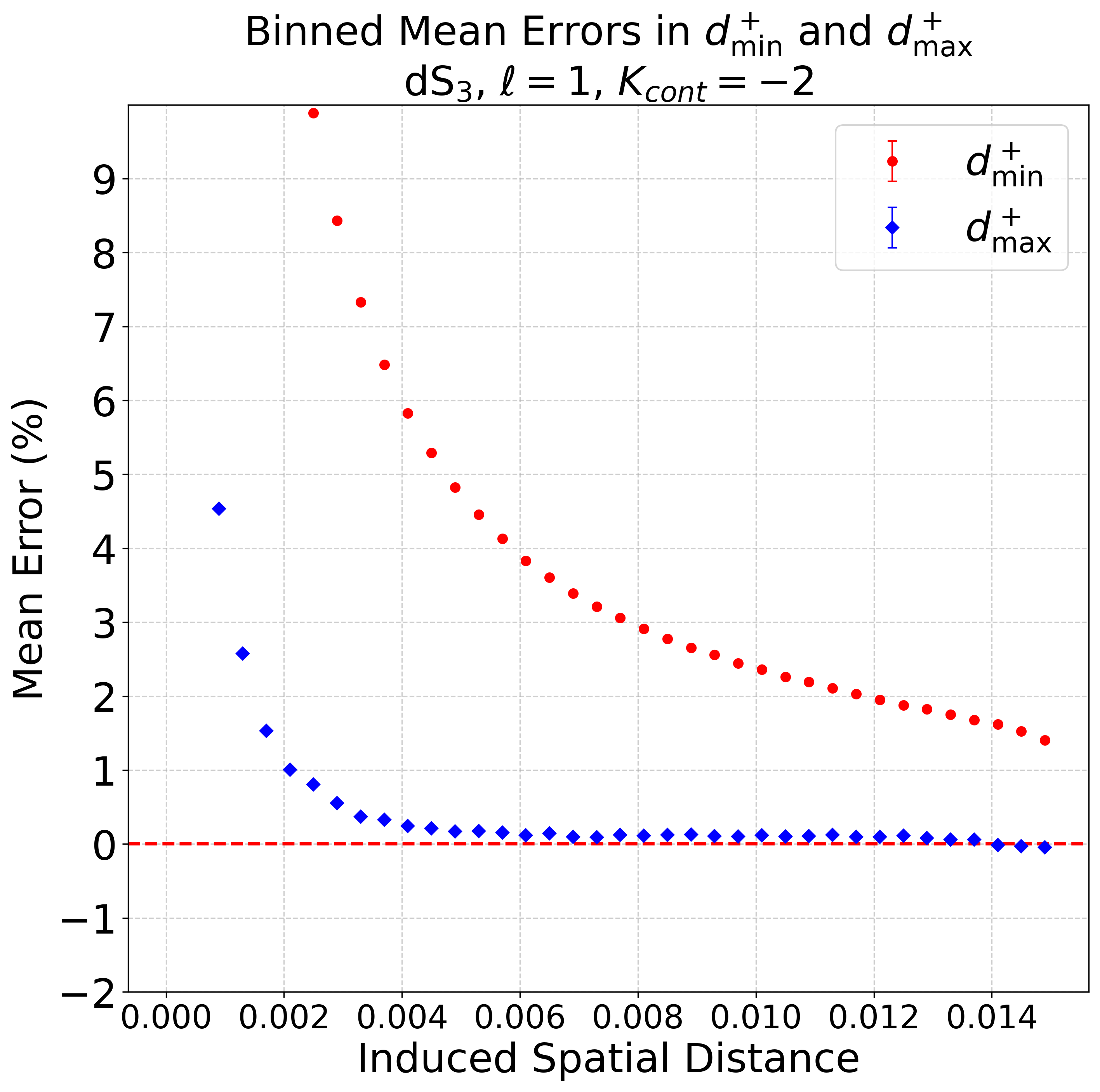} 
		\end{subfigure}
		\caption{Binned average errors in $\dmin^+$ and $\dmax^+$ across geometries in  $\dimm = 3$ and $|K| = 2$.}
		\label{BinnedPlotsd+3D.fig} \end{center} 
\end{figure}

\begin{figure}[H]
\begin{center} 
	\begin{subfigure}{.24\textwidth}
			\includegraphics[width=\linewidth]{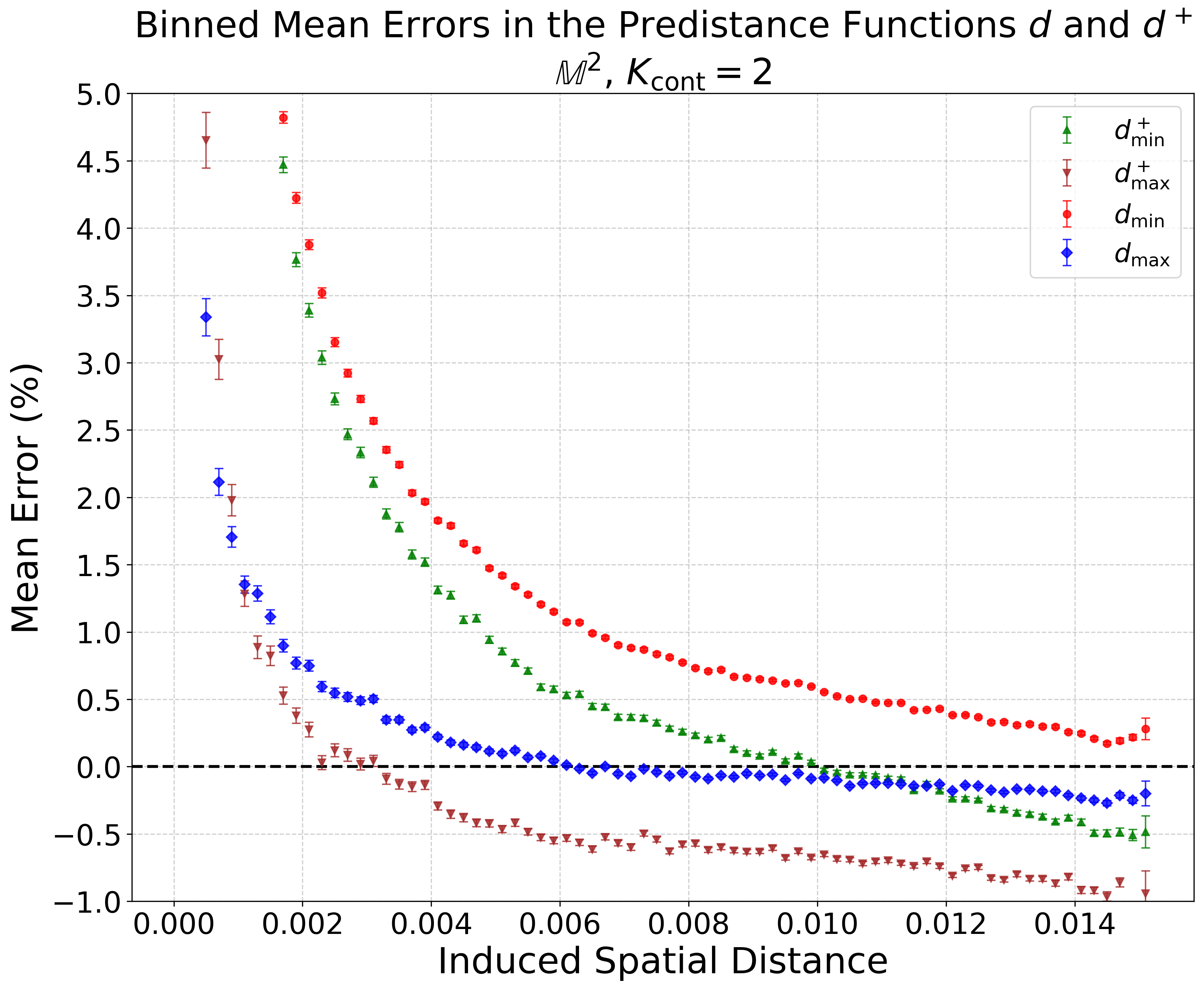} 
		\end{subfigure} 
	\begin{subfigure}{.24\textwidth}
			\includegraphics[width=\linewidth]{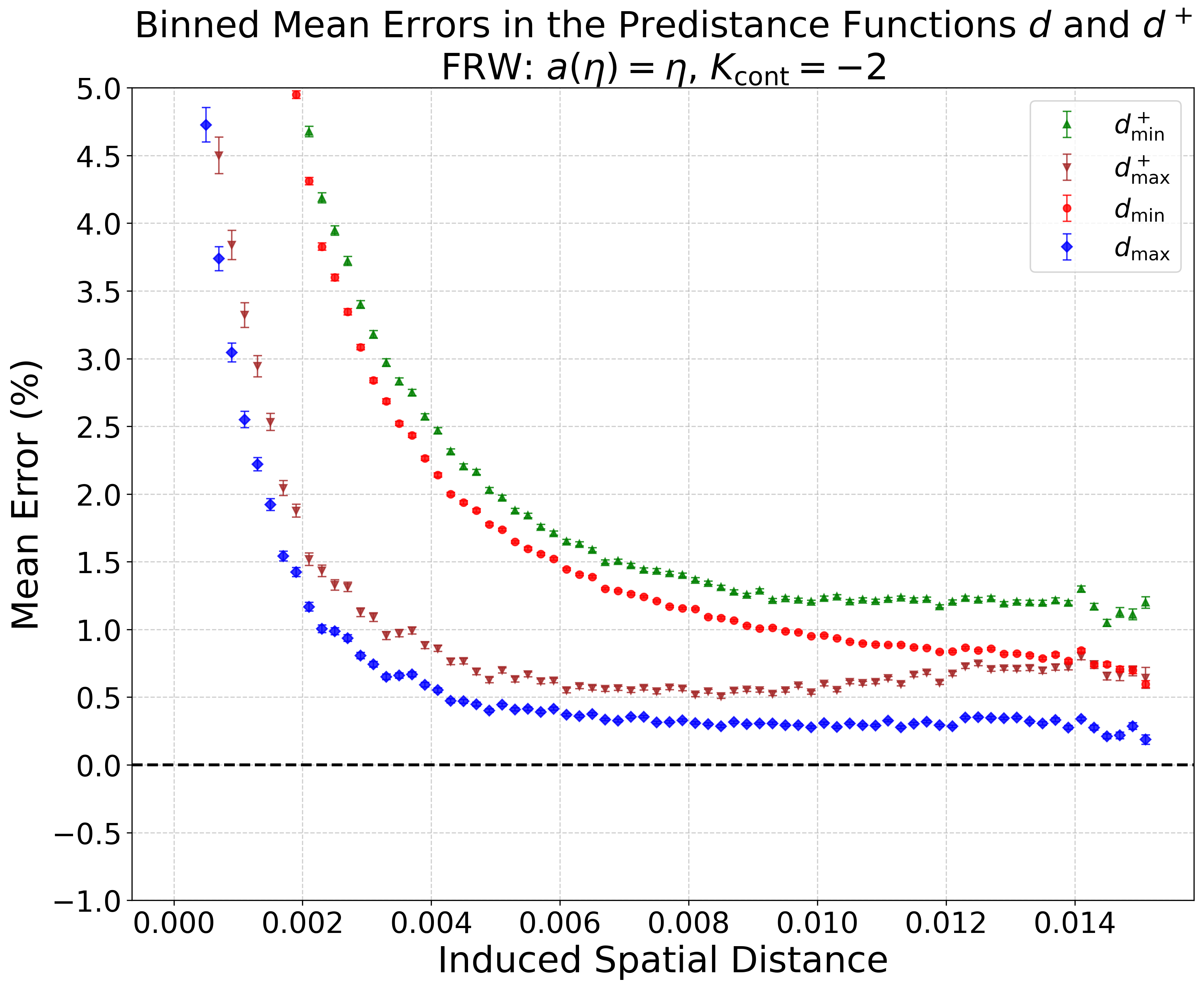} 
		\end{subfigure} 
	\begin{subfigure}{.24\textwidth}
			\includegraphics[width=\linewidth]{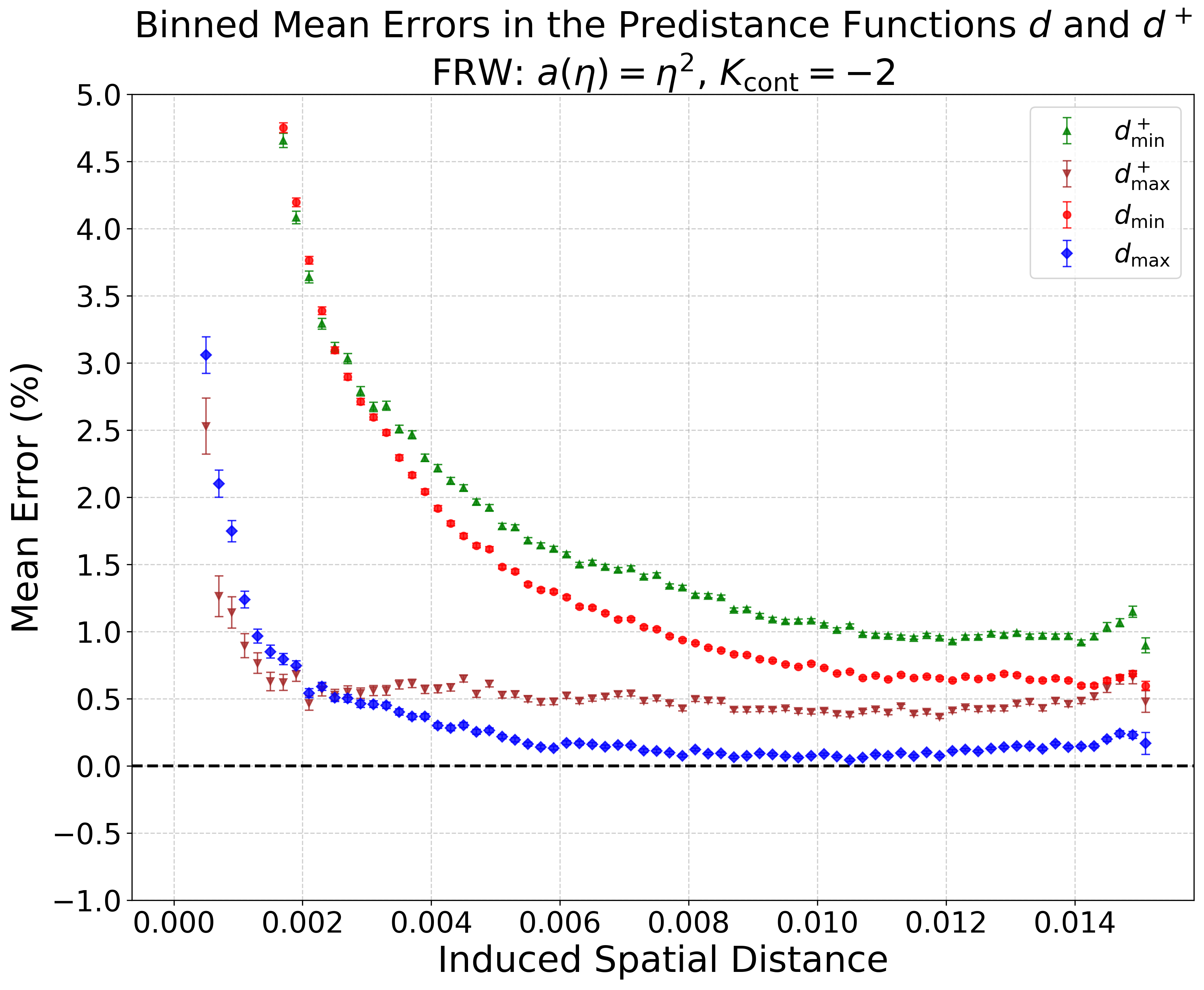} 
		\end{subfigure} 
	\begin{subfigure}{.24\textwidth}
			\includegraphics[width=\linewidth]{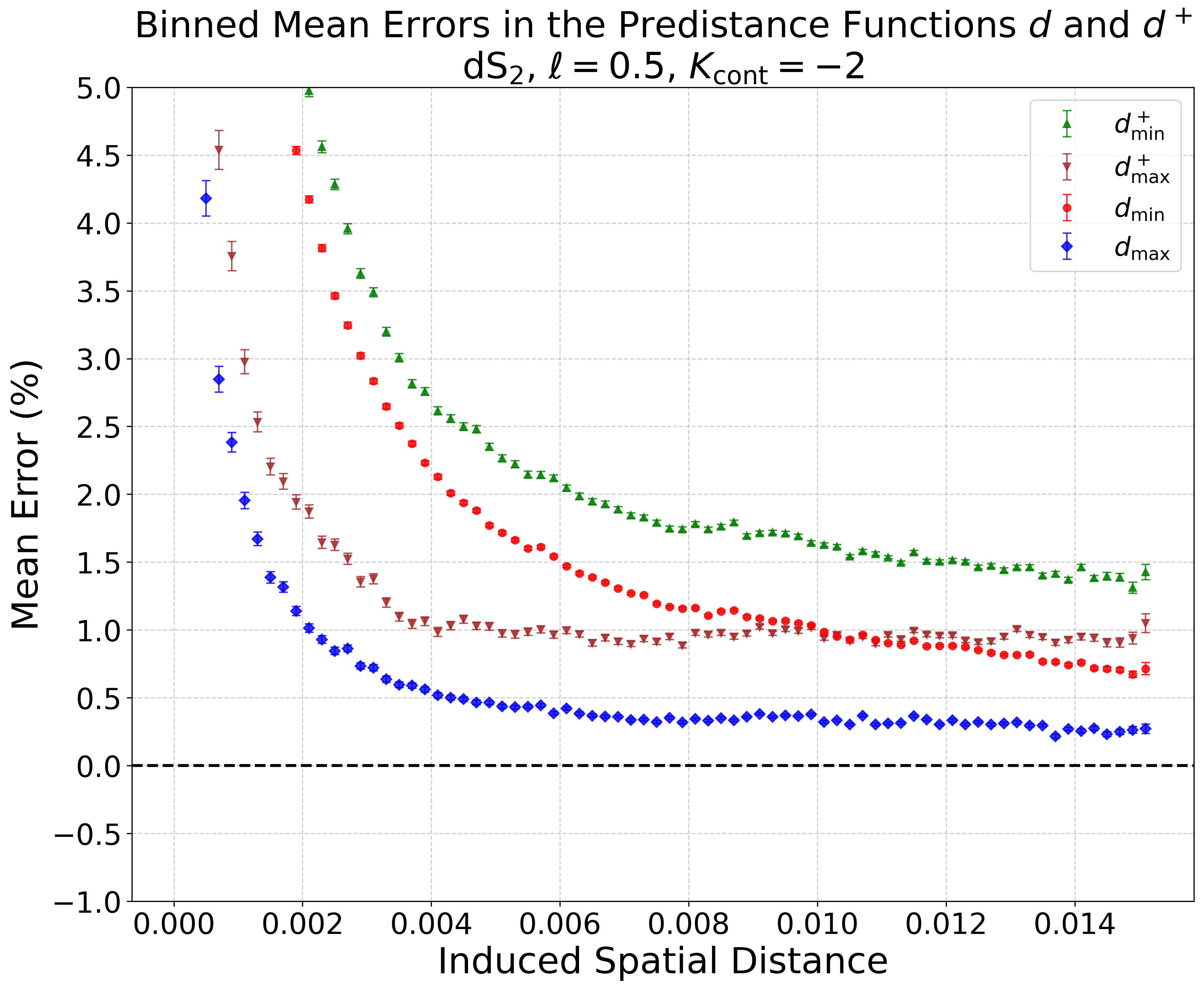} 
		\end{subfigure}
	\caption{Comparison of $\dmin$ , $\dmin^+$ , $\dmax$ , $\dmax^+$ across geometries in $\dimm = 2$ and $|K| = 2$.}
	\label{dvsd+2D.fig} \end{center} 
\end{figure}

\begin{figure}[H]
	\begin{center} 
	\begin{subfigure}{.24\textwidth}
		\includegraphics[width=\linewidth]{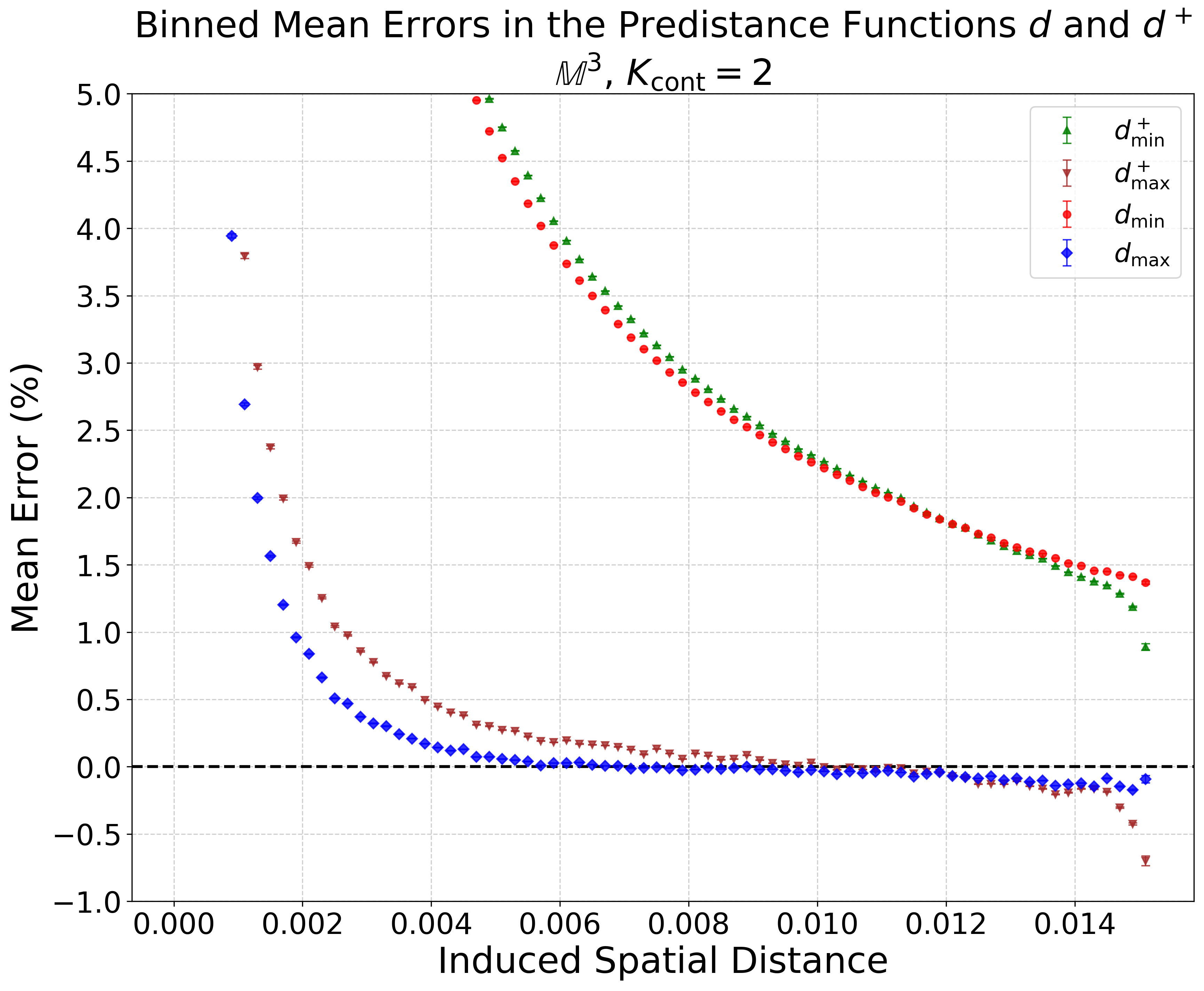} 
	\end{subfigure} 
	\begin{subfigure}{.24\textwidth}
		\includegraphics[width=\linewidth]{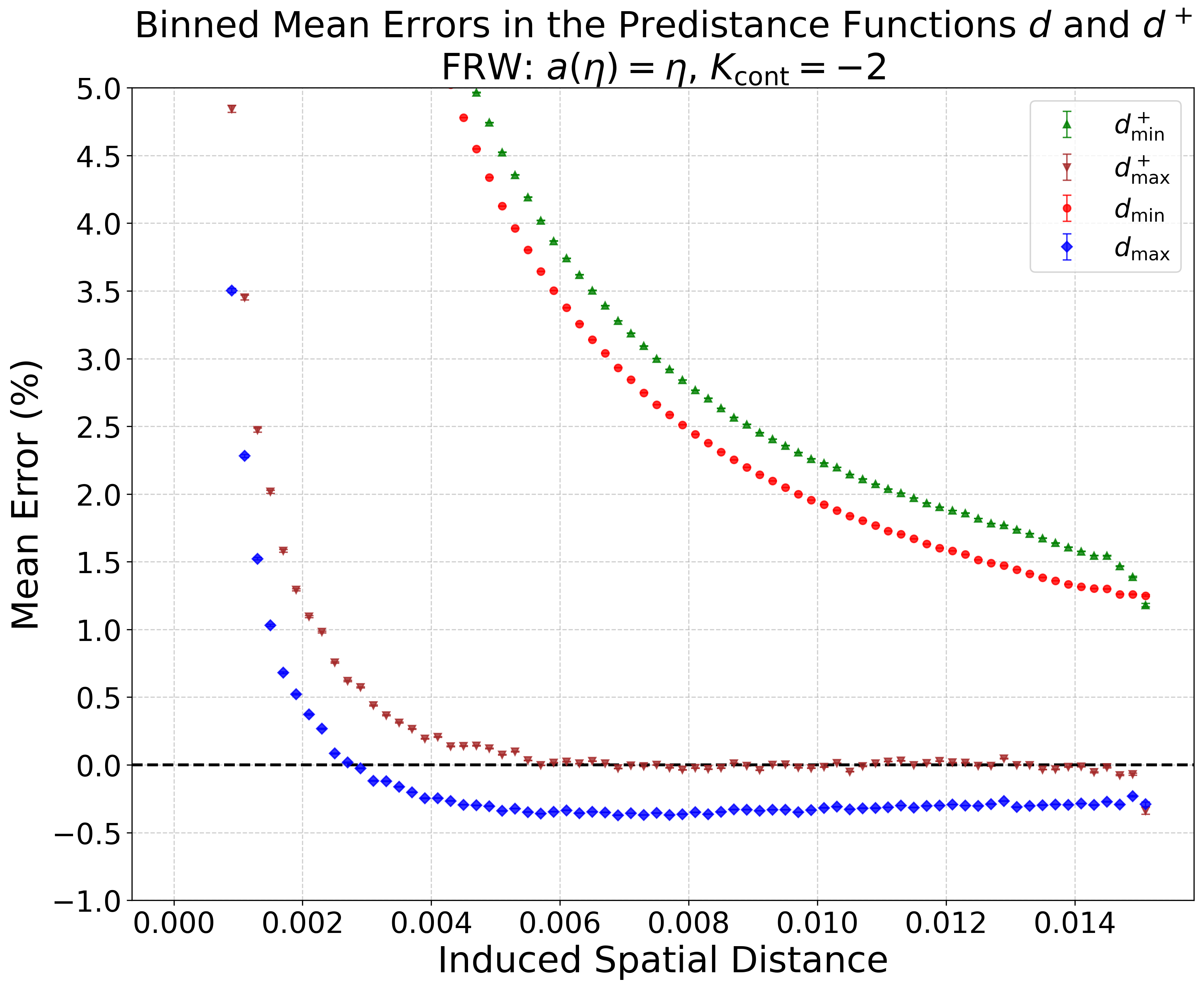} 
	\end{subfigure}
	\begin{subfigure}{.24\textwidth}
		\includegraphics[width=\linewidth]{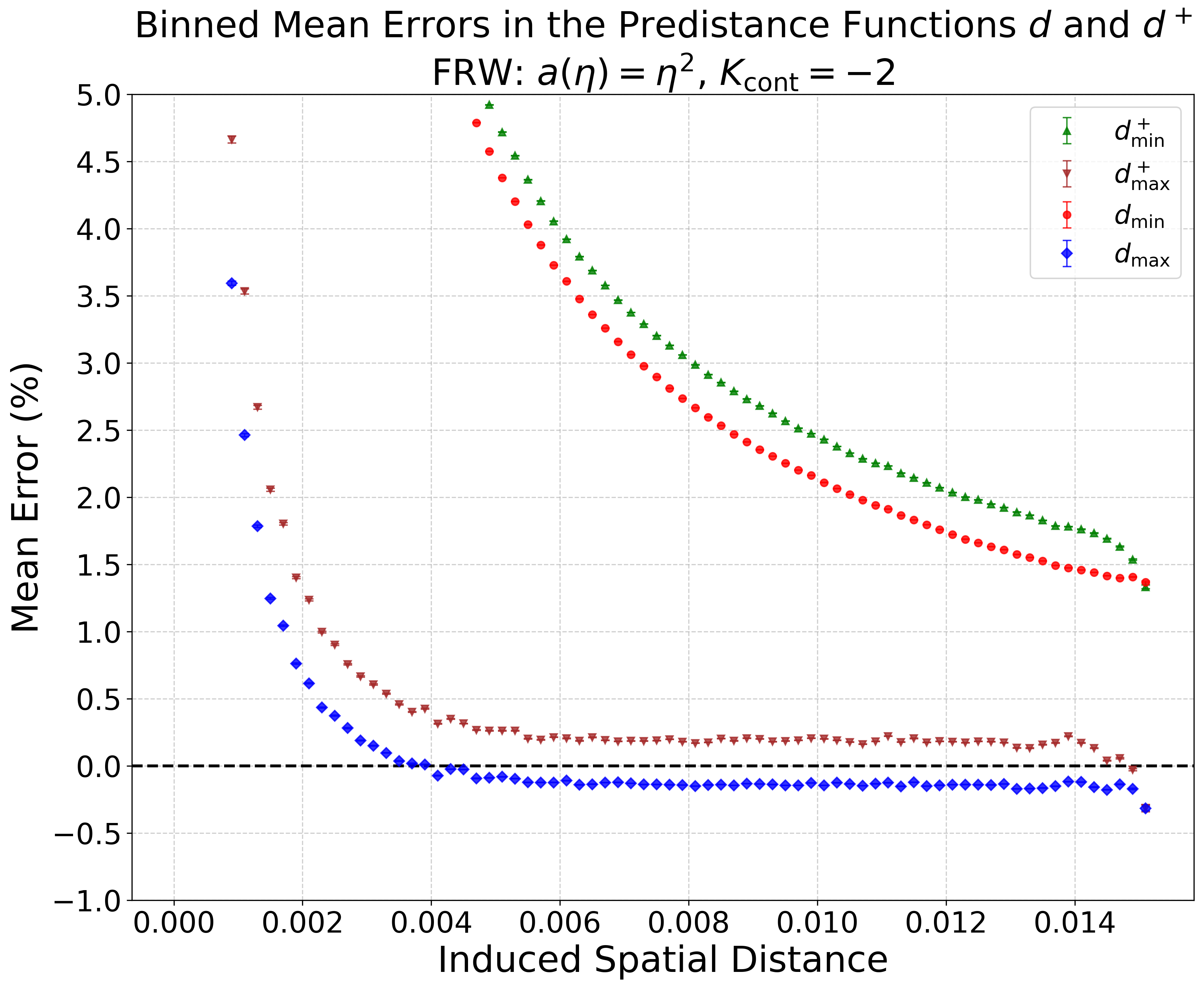} 
	\end{subfigure}
	\begin{subfigure}{.24\textwidth}
		\includegraphics[width=\linewidth]{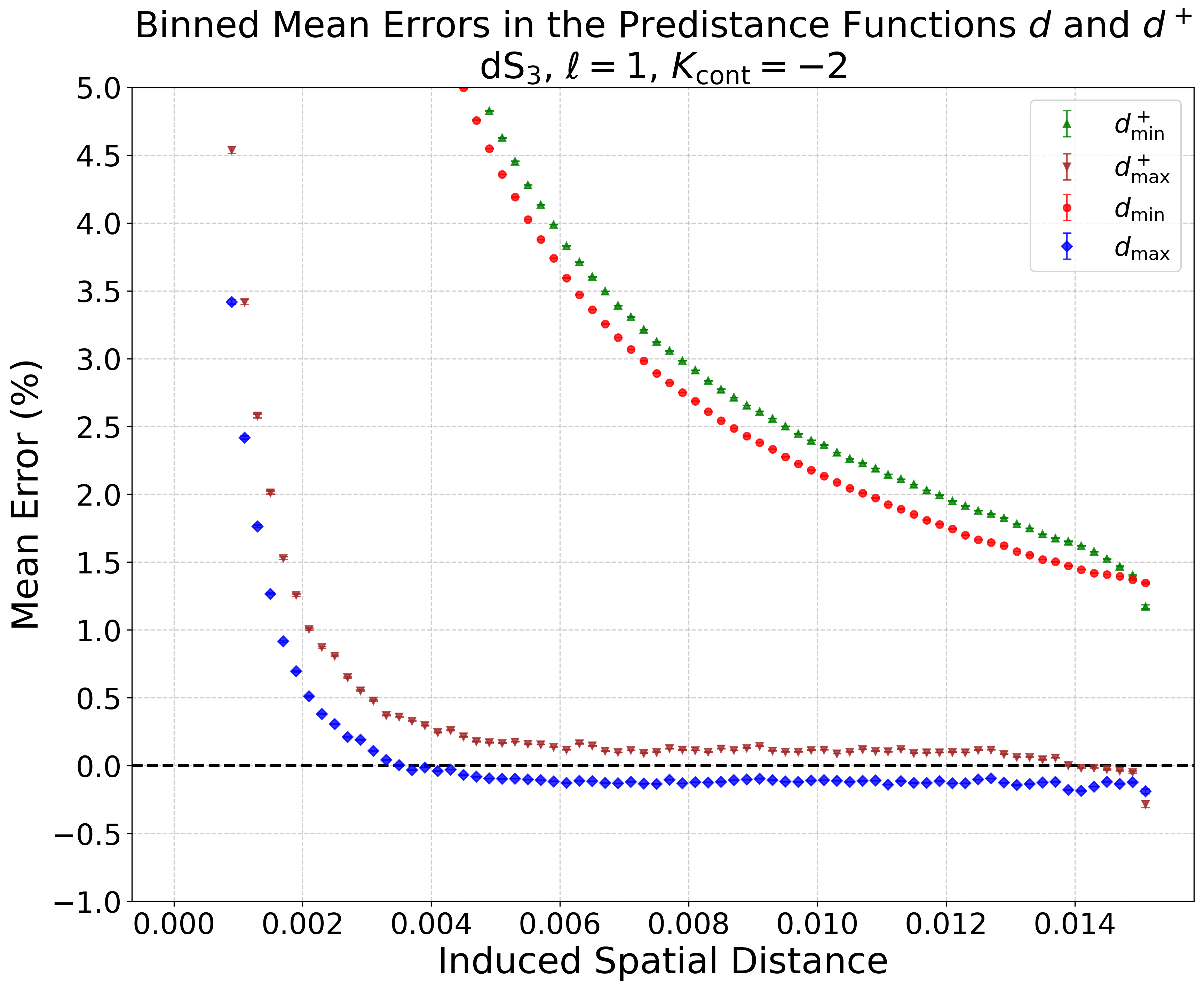} 
	\end{subfigure}
	\caption{Comparison of $\dmin$ , $\dmin^+$ , $\dmax$ , $\dmax^+$ across geometries in  $\dimm = 3$ and $|K| = 2$.}
	\label{dvsd+3D.fig} \end{center} 
\end{figure}

In Fig. \ref{BinnedPlotsd+2D.fig} and \ref{BinnedPlotsd+3D.fig} we show the binned average errors for $\dmin^+$ and $\dmax^+$ for the other geometries at the same sprinkling densities. We use spatial distance bins of width $2\times10^{-4}$.  We  see that there is an underestimation for $K>0$ and an overestimation for $K<0$ in $\dmax^+$ at large separations. This is stronger in $\dimm=2$ than in $\dimm=3$.    In  Figs. \ref{dvsd+2D.fig} and \ref{dvsd+3D.fig} we show a comparison of the symmetric  $\dmin, \dmax$ and asymmetric  $\dmin^+, \dmax^+$ constructions for all these geometries. At small separations, where the continuum induced spatial distance $\delta \sim 0.001 - 0.016$ we see that $\dmax$ and $\dmax^+$ have mean errors under $1\%$. However, for $K = \pm 2$, the errors in $\dmax^+$ are relatively less stable, with the underestimation increasing with distance for $K>0$, and overestimation increasing with distance for $K<0$. $\dmax$ reduces the errors to less than $0.5\%$ in $\dimm = 2$ and less than $0.25\%$ in $\dimm = 3$, and the errors are more stable with increasing distances. A reason for the discrepancy for positive and negative $K$ values even for $\dmax$ could be our default choice that  $\cA$ lies above $\Sigma$.   

Overall It is clear that $\dmax^+$  and $\dmax$ do much  better than  $\dmin^+$  and $\dmin$,  with $\dmax$ having  the smallest errors.  We will henceforth  focus our attention on  $\dmax$, while sometimes comparing it with $\dmin$.  

Fixing the values of $R$ and $K$ to be $\pm 2 $ in the sprinkling regions as we have done, as well as the sprinkling density $\rho$,  determines the maximum radius in $\Sigma$ to be $\sim 0.2$  in units of $R$, since we are limited by the largest $N$ values due to computational constraints.  As we have mentioned earlier, the maximum $N$ values we consider in the causal diamonds are about $2\times 10^5$ in $\dimm=2$ and $10^6$ in $\dimm=3$.    In general we  also need to satisfy the curvature requirement that $
{R \ll \rho^{\frac{2}{d}}}$.   

However, since $R\delta^2 << 1 $ is satisfied even for  larger $\delta$, it is useful to examine the behaviour of $\dmax$  as a function of $\dcont$ at larger values. A larger $\delta$ value is also helpful  for calculating  the various curvature invariants.  When $\delta$ is too small,  the inverse relation means that the errors  in $R$ become  very large.  However, keeping $\rho$ constant for larger regions   means increasing $N$ considerably especially in $\dimm=3$. This is computationally expensive. Instead we calculate these quantities at lower densities, while still  satisfying  the curvature requirement.   

\begin{figure}[H]
	\begin{center} 
		\begin{subfigure}{.24\textwidth}
			\includegraphics[width=\linewidth]{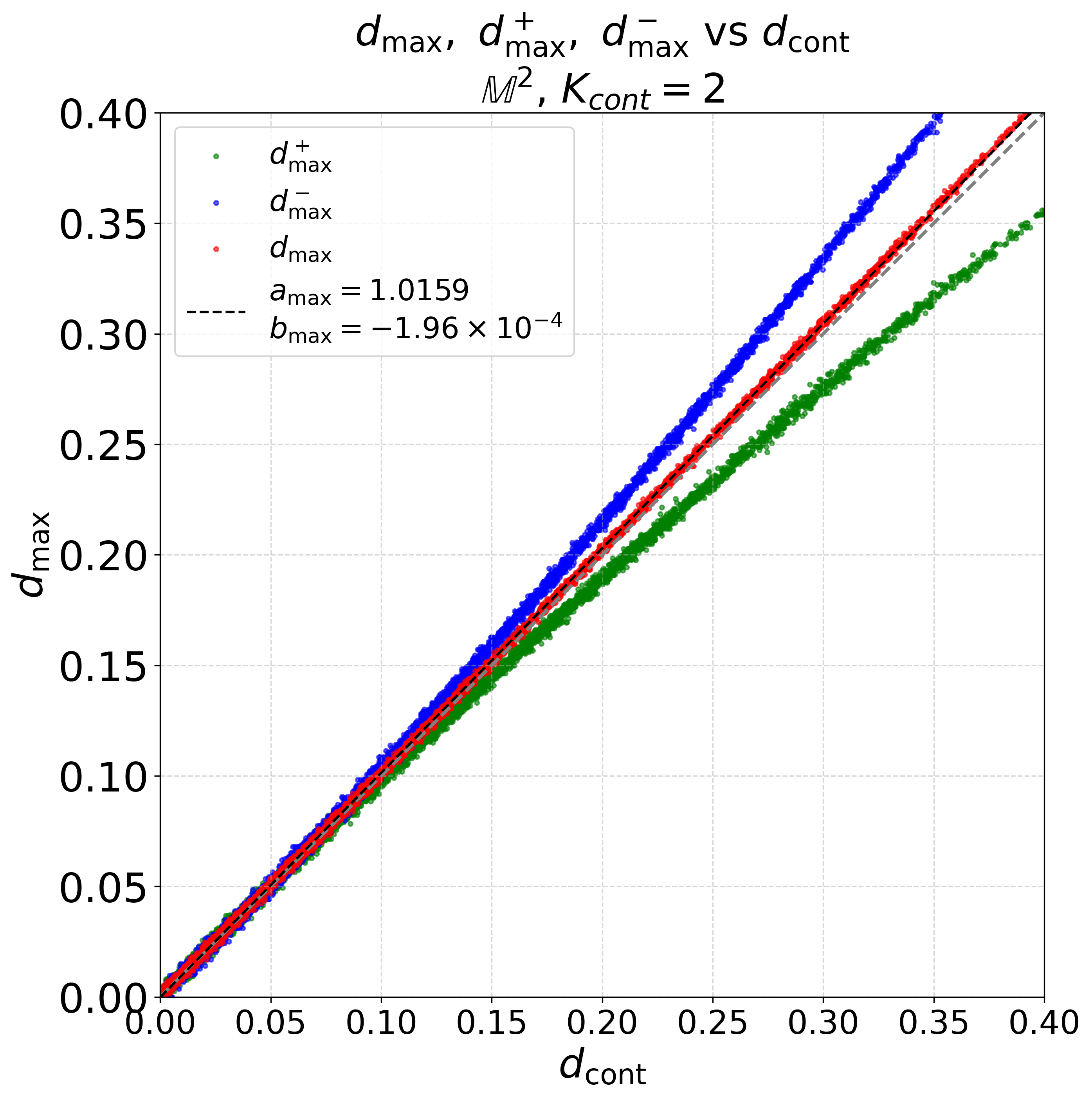} 
		\end{subfigure}
		\begin{subfigure}{.24\textwidth}
			\includegraphics[width=\linewidth]{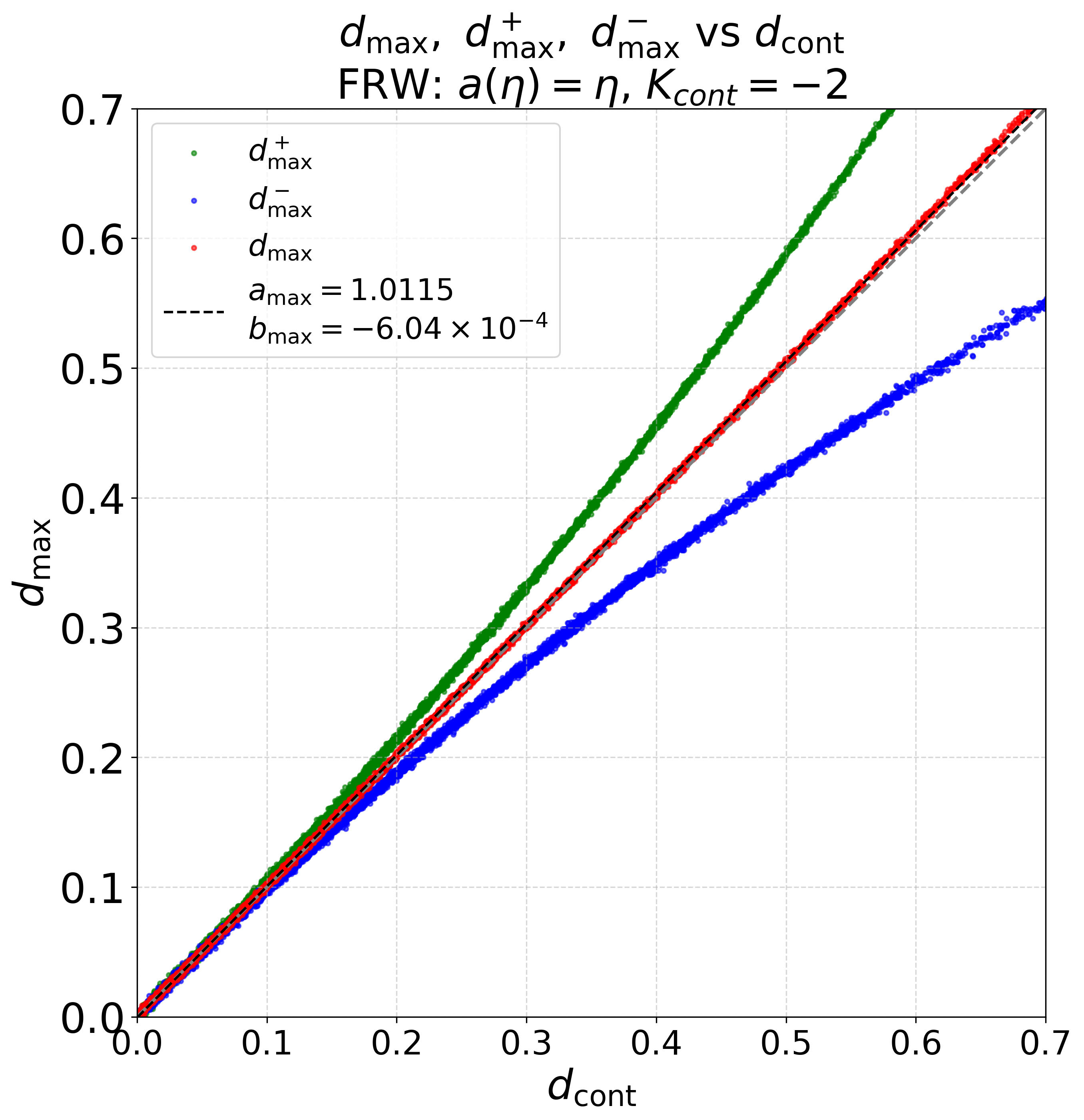} 
		\end{subfigure}
		\vspace{0.3cm}
		\begin{subfigure}{.24\textwidth}
			\includegraphics[width=\linewidth]{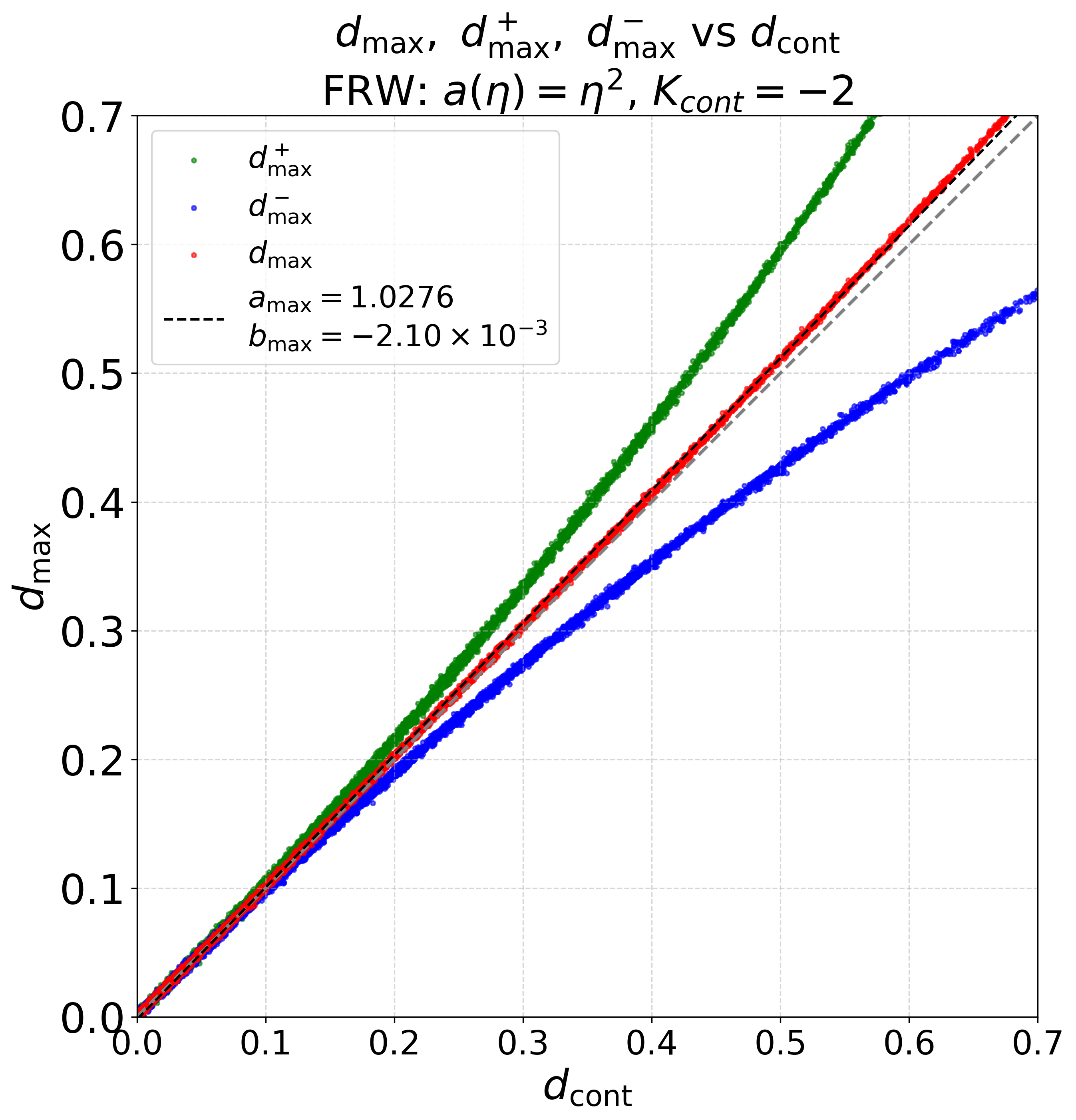} 
		\end{subfigure}
		\begin{subfigure}{.24\textwidth}
			\includegraphics[width=\linewidth]{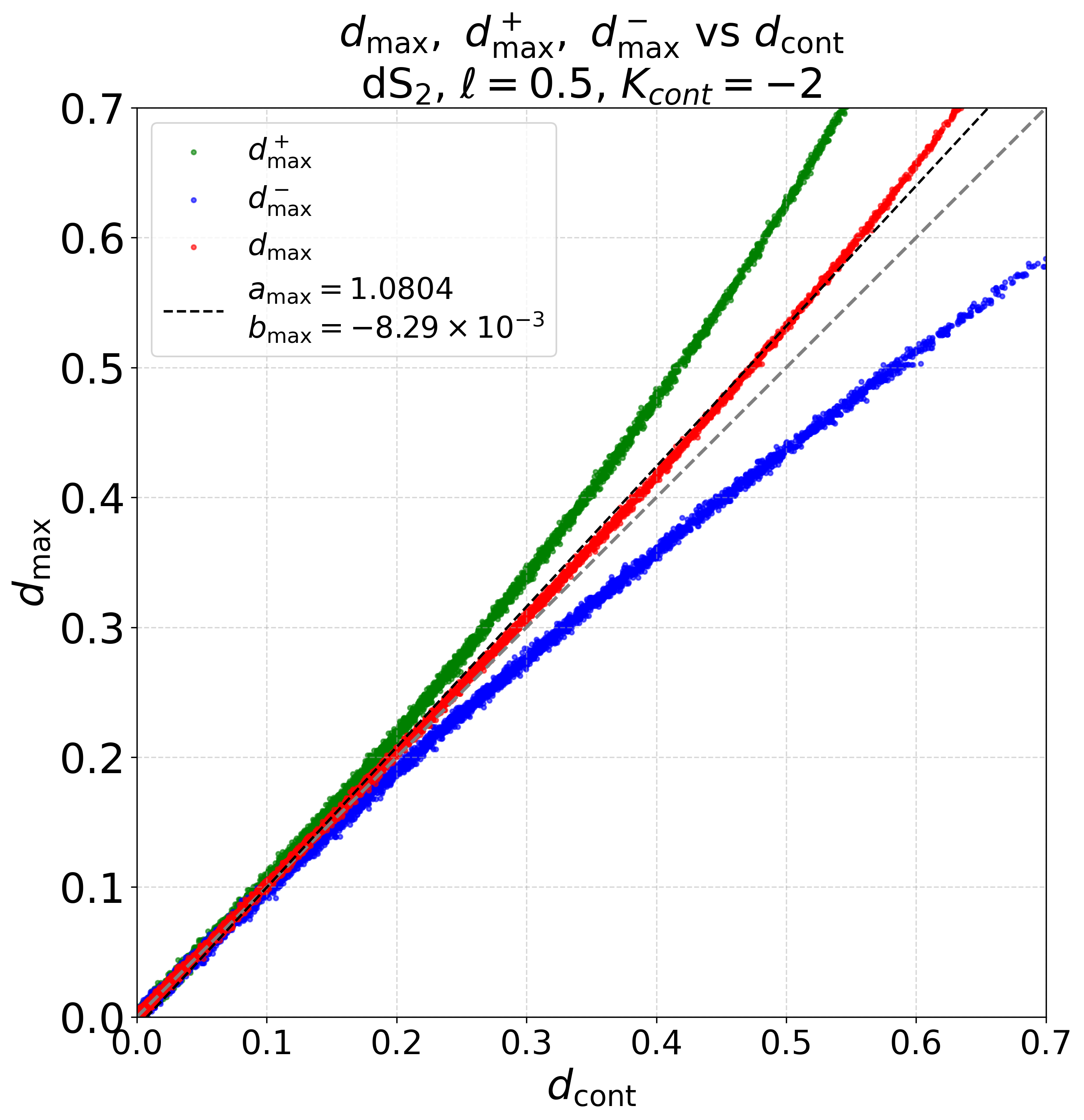} 
		\end{subfigure}
		\caption{ $\dmax^\pm$ and $\dmax$ as a function of $\dcont$ at $\dcont < 0.8$ in units of $R^{-\frac{1}{2}}$ distances across geometries with $\rho = 6 \times 10^5$ in $\dimm=2$. The linear fitting $\dmax = a_\maxx\dcont + b_\maxx$ is displayed. At large separations $\dmax$ overestimates $\dcont$, and there is a departure from linearity.}
		\label{largedistancedmindmaxdcont2d.fig} 
	\end{center} 
\end{figure}

\begin{figure}[H]
	\begin{center} 
		\begin{subfigure}{.24\textwidth}
			\includegraphics[width=\linewidth]{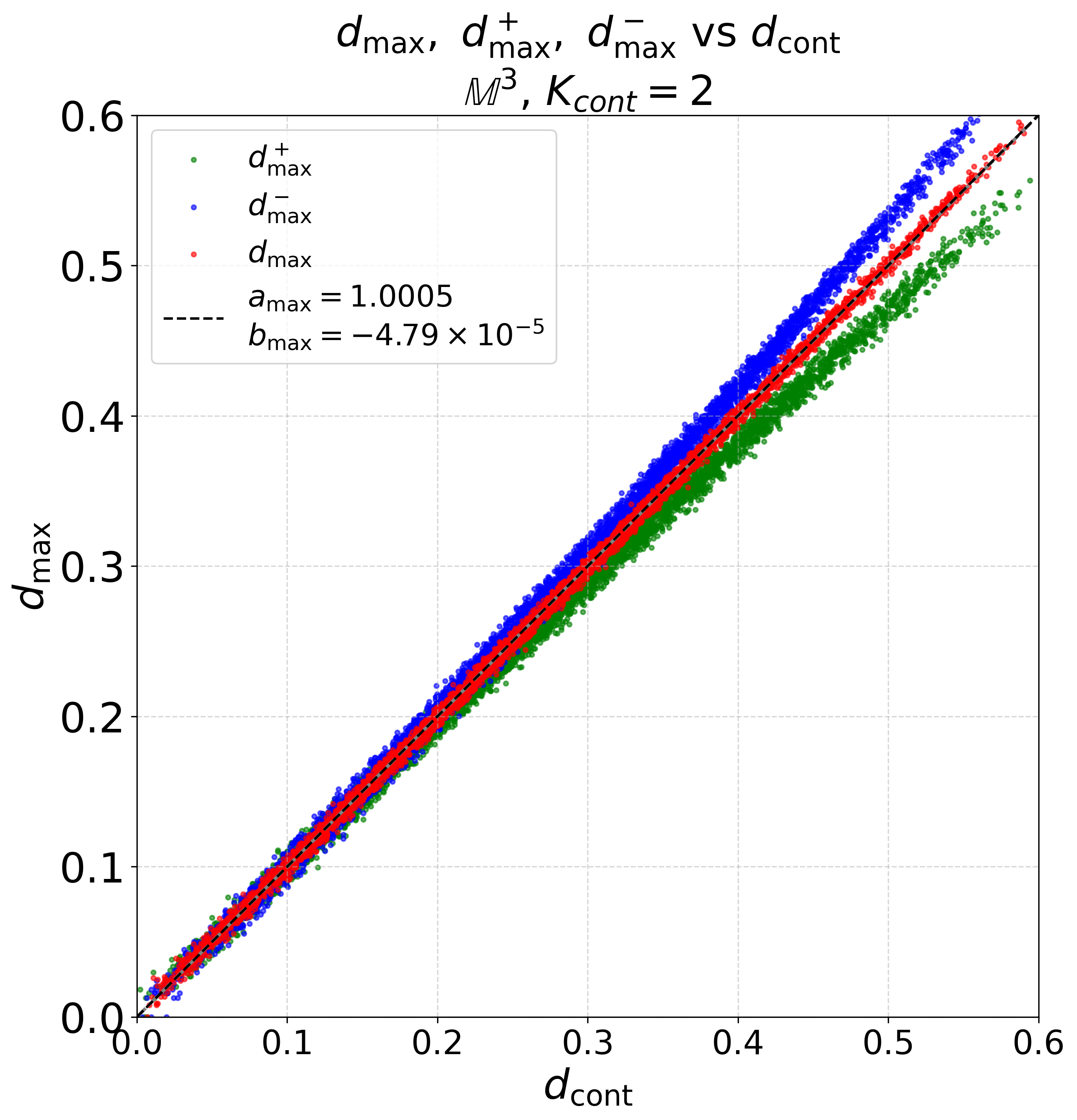} 
		\end{subfigure}
		\begin{subfigure}{.24\textwidth}
			\includegraphics[width=\linewidth]{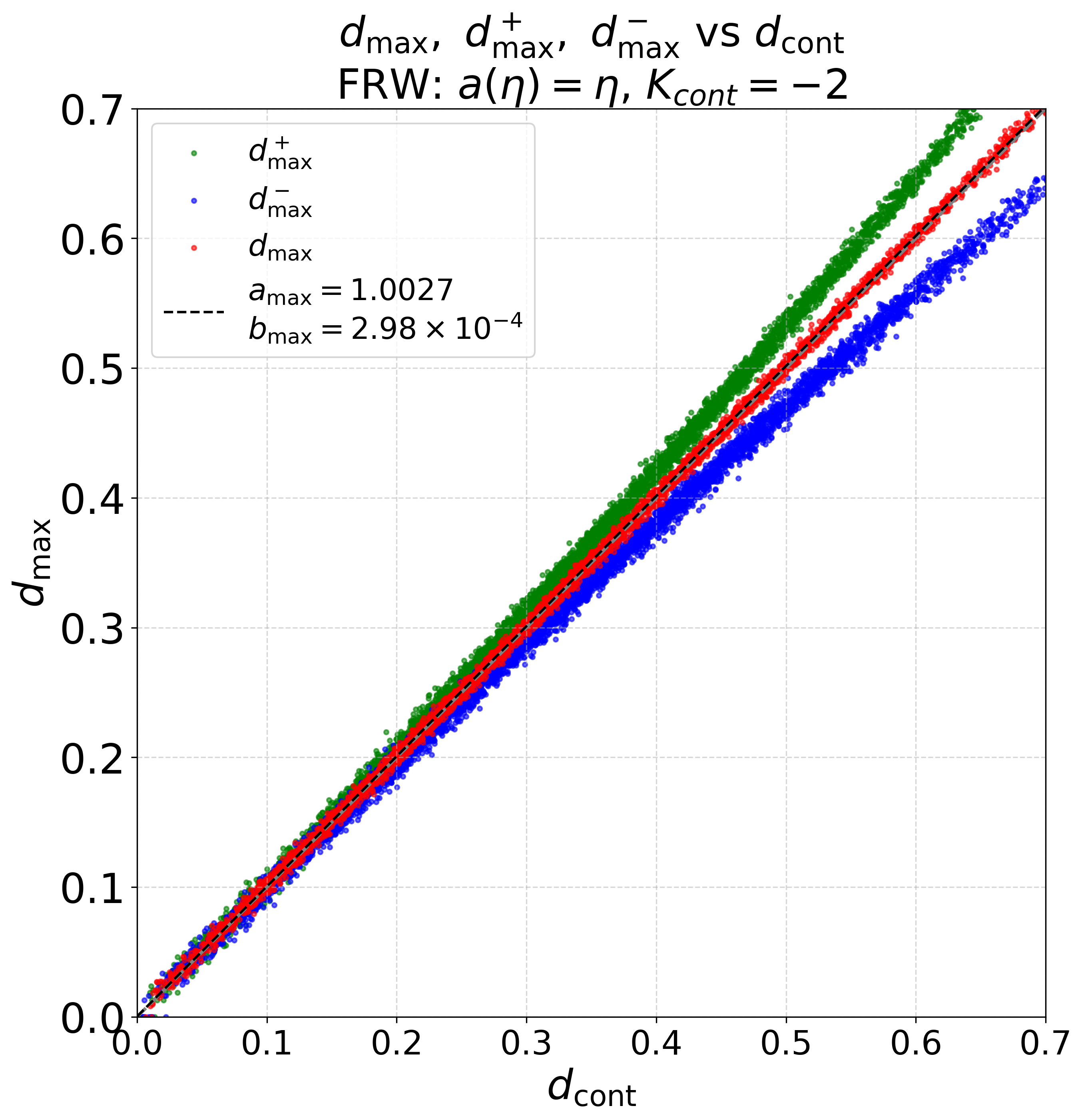} 
		\end{subfigure}
		\vspace{0.3cm}
		\begin{subfigure}{.24\textwidth}
			\includegraphics[width=\linewidth]{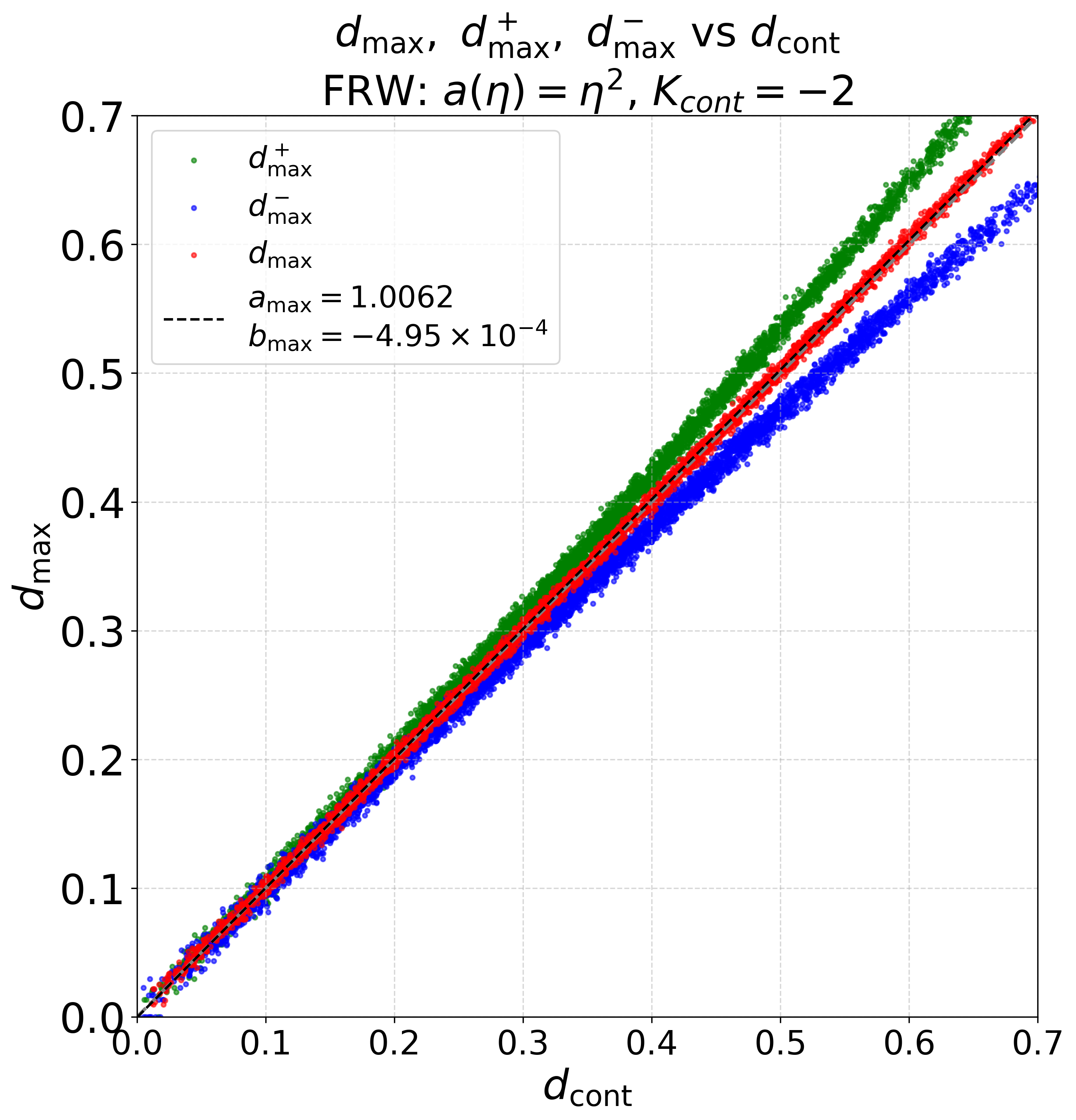}
		\end{subfigure}
		\begin{subfigure}{.24\textwidth}
			\includegraphics[width=\linewidth]{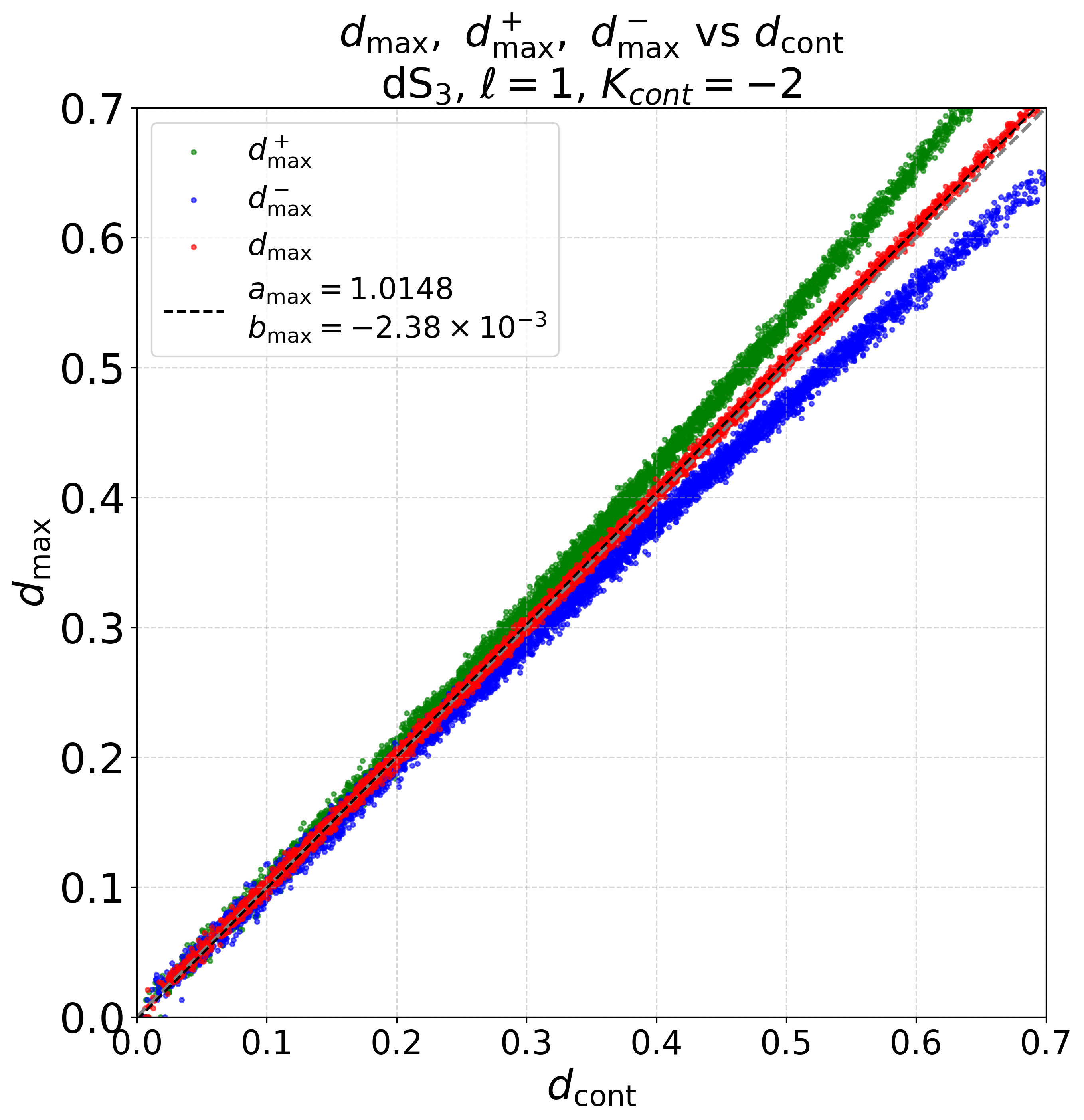} 
		\end{subfigure}
		\caption{ $\dmax^\pm$ and $\dmax$ as a function of $\dcont$ at $\dcont < 0.8$ in units of $R^{-1/2}$ distances across geometries with $\rho = 3.8 \times 10^6$ in $\dimm=3$. The linear fitting $\dmax = \amax \dcont + \bmax$ is displayed. At large separations $\dmax$ overestimates $\dcont$. This overestimation is lesser than in $\dimm = 2$.}
		\label{largedistancedmindmaxdcont3d.fig} 
	\end{center} 
\end{figure}

\begin{figure}[H]
	\begin{center} 
	\begin{subfigure}{.24\textwidth}
		\includegraphics[width=\linewidth]{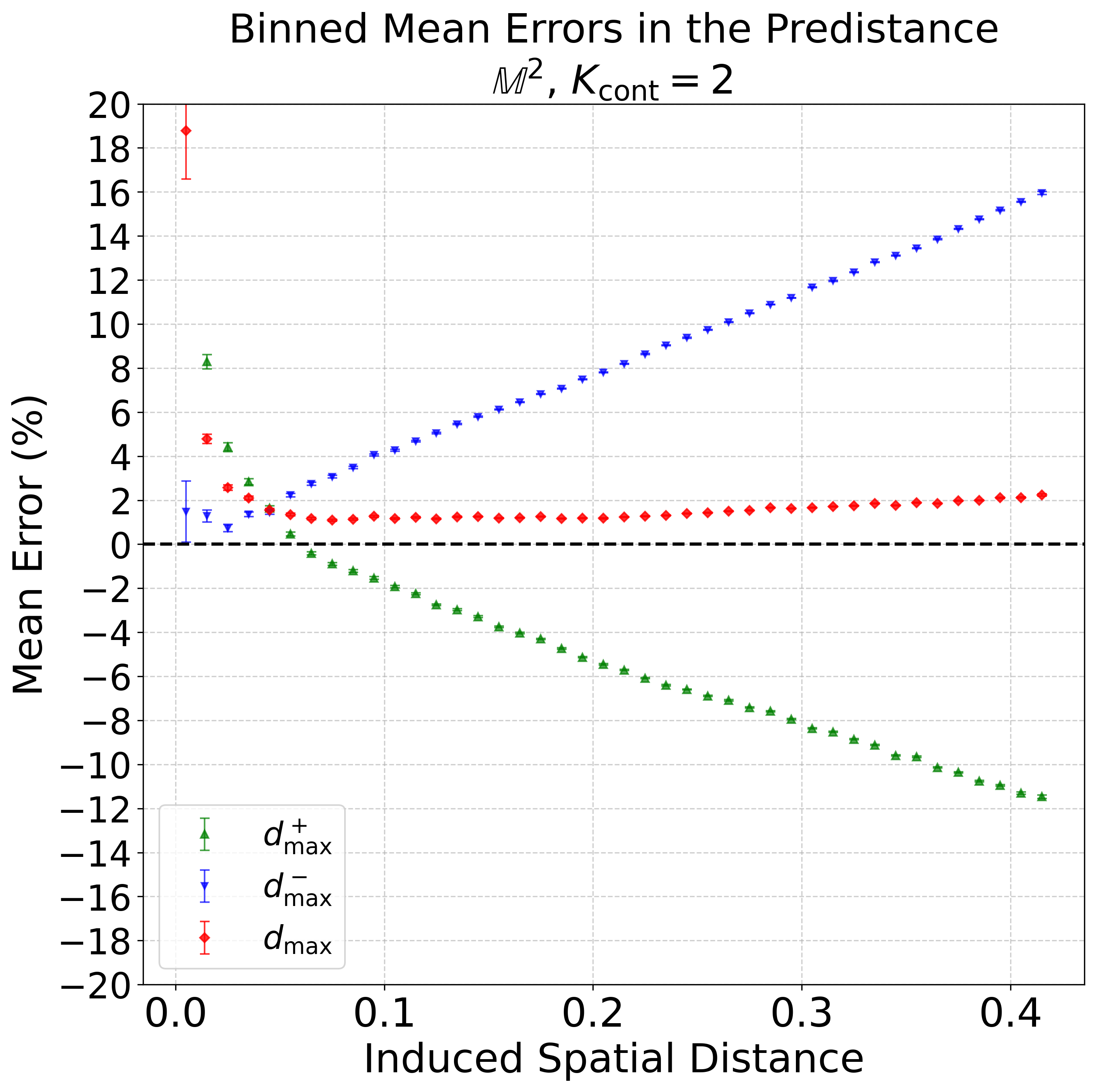} 
	\end{subfigure}
	\begin{subfigure}{.24\textwidth}
		\includegraphics[width=\linewidth]{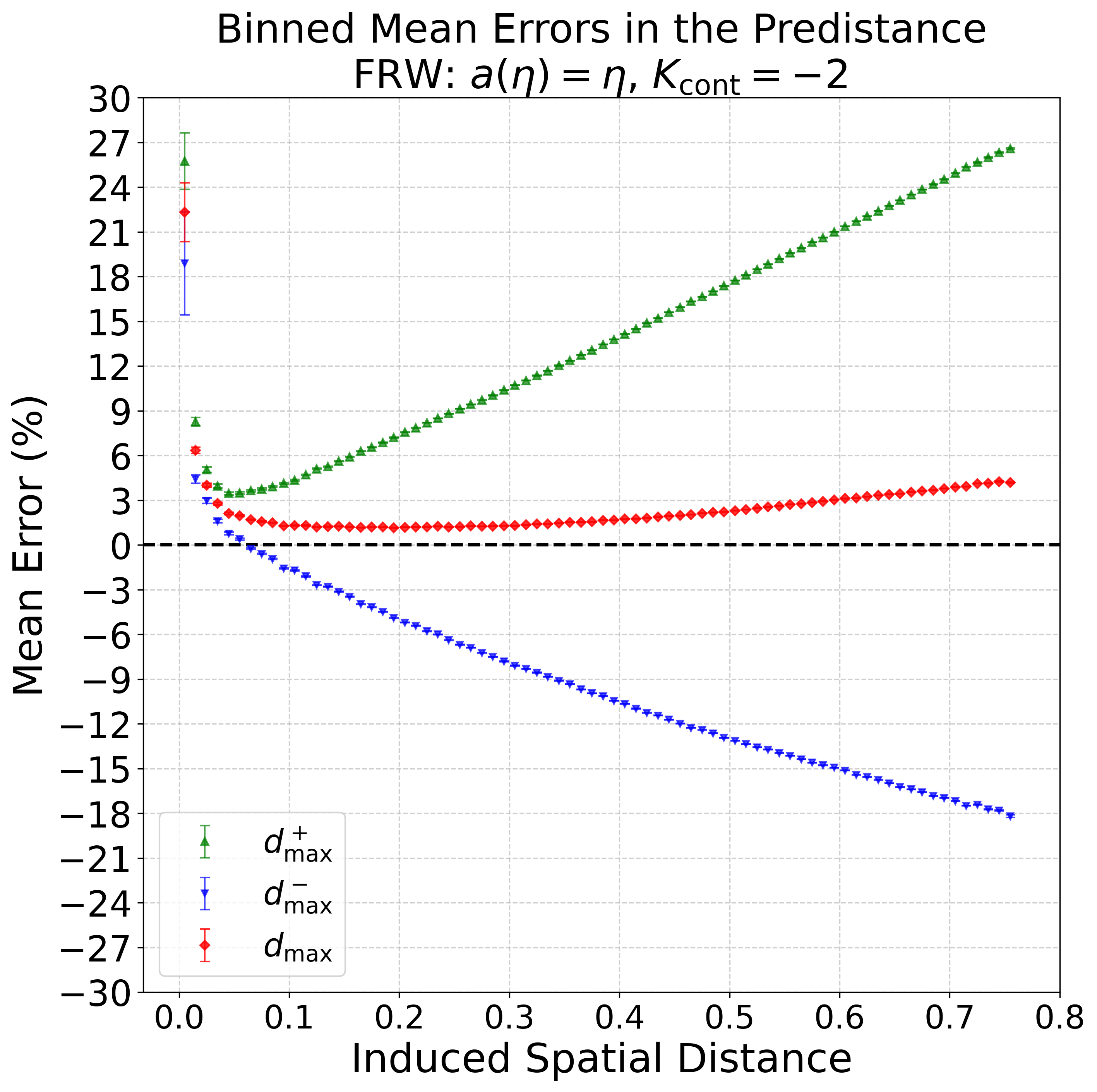} 
	\end{subfigure}
    \vspace{0.3cm}
	\begin{subfigure}{.24\textwidth}
		\includegraphics[width=\linewidth]{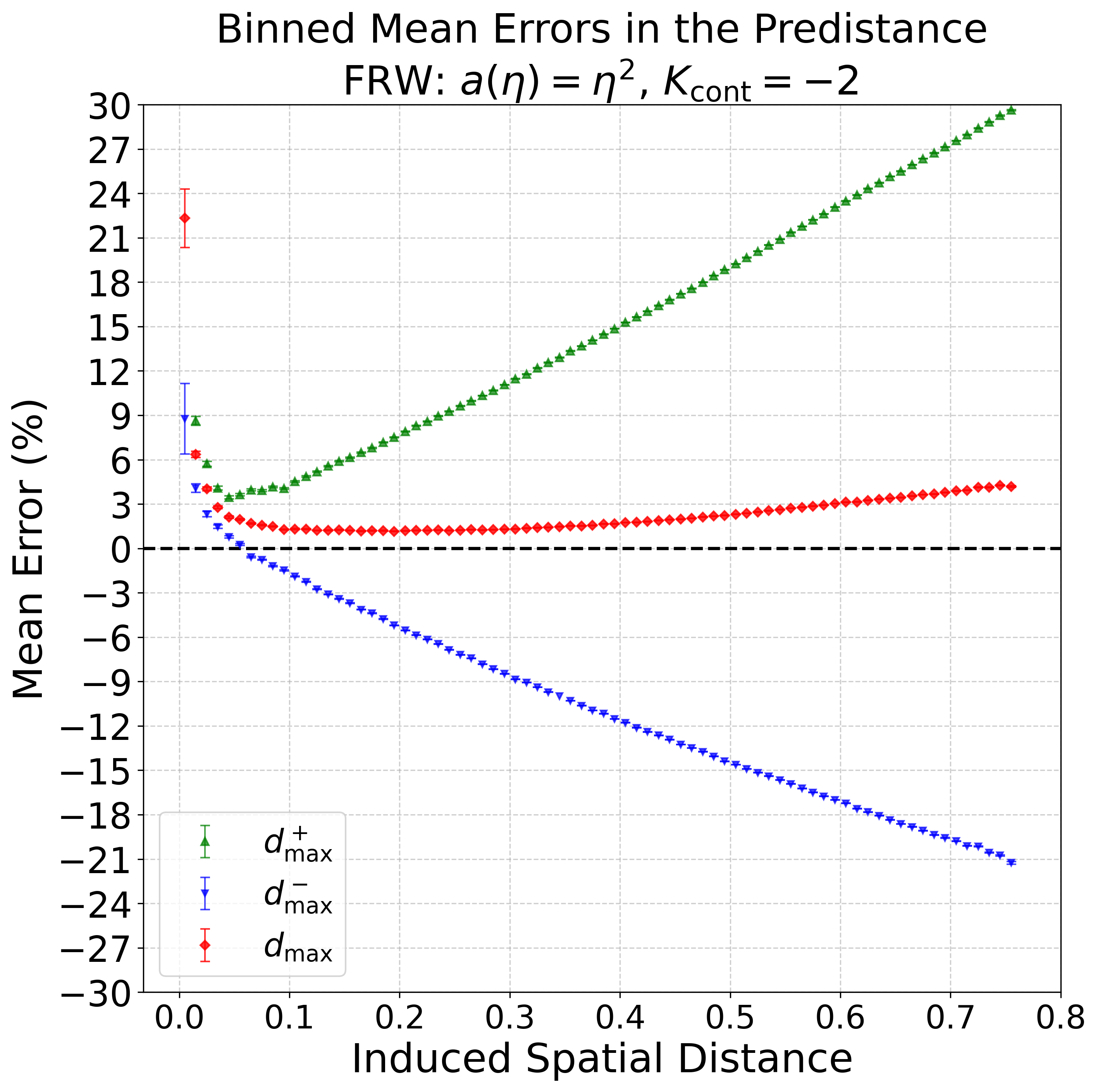} 
	\end{subfigure}
	\begin{subfigure}{.24\textwidth}
		\includegraphics[width=\linewidth]{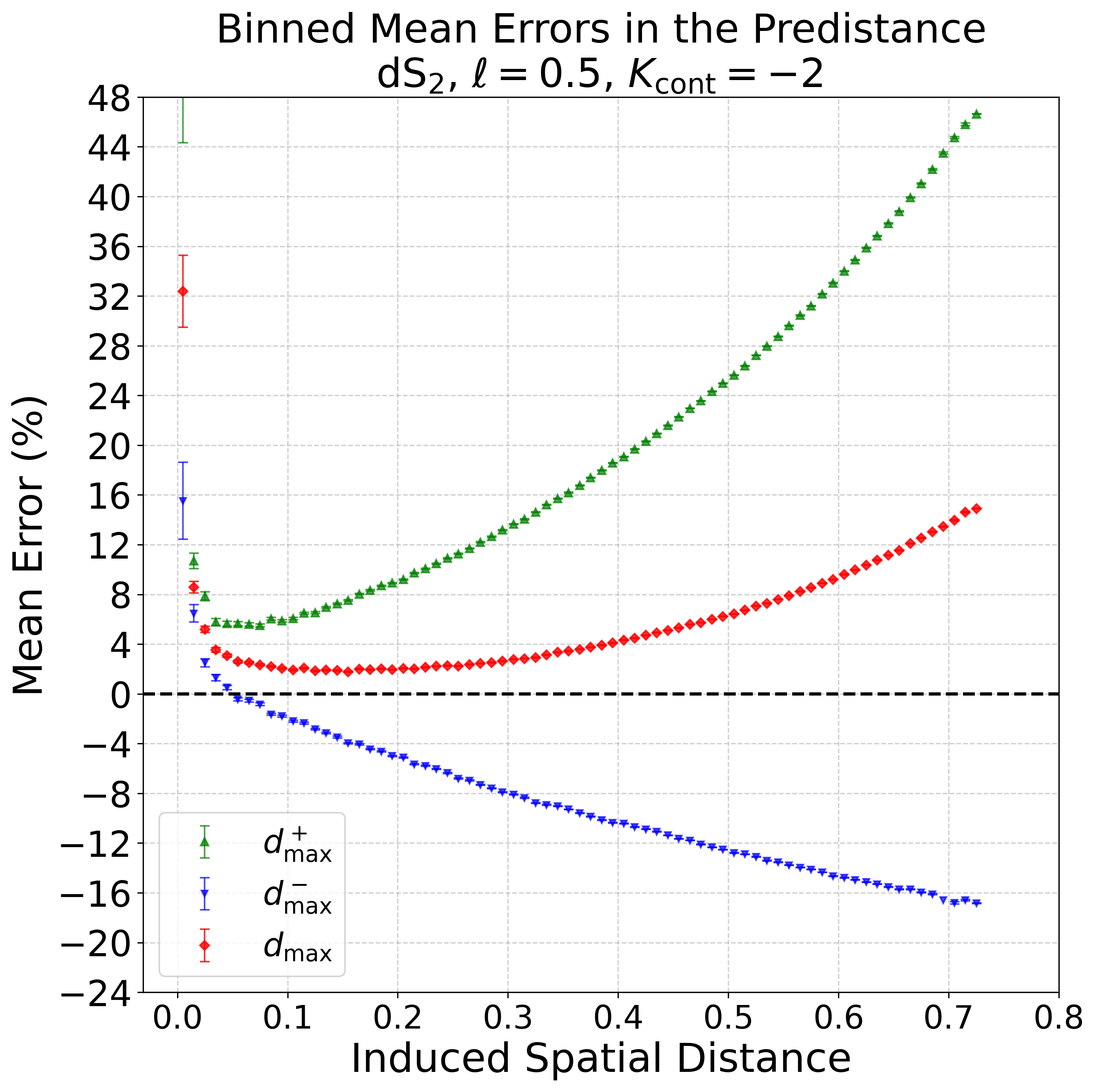} 
	\end{subfigure}
	\caption{Behaviour of $\dmax^\pm$ and $\dmax$ at $\delta < 0.8$ in units of $R^{-1/2}$, with   $\rho=6\times10^5$  in $\dimm=3$. } 
	\label{binnedsymmetriclarged2d.fig}
	\end{center} 
	
\end{figure}

\begin{figure}[H]
\begin{center} 
	\begin{subfigure}{.24\textwidth}
		\includegraphics[width=\linewidth]{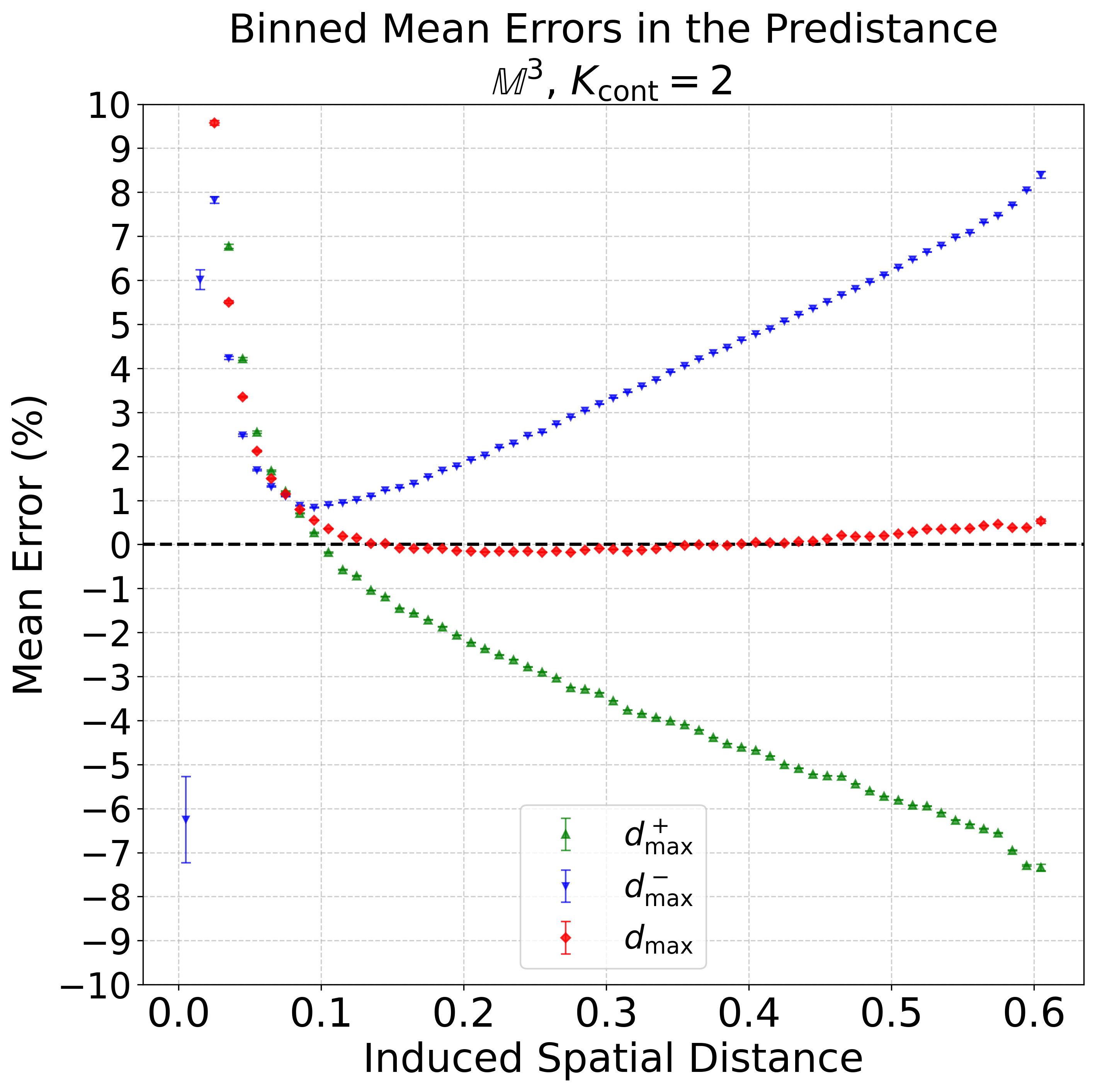} 
	\end{subfigure}
	\begin{subfigure}{.24\textwidth}
		\includegraphics[width=\linewidth]{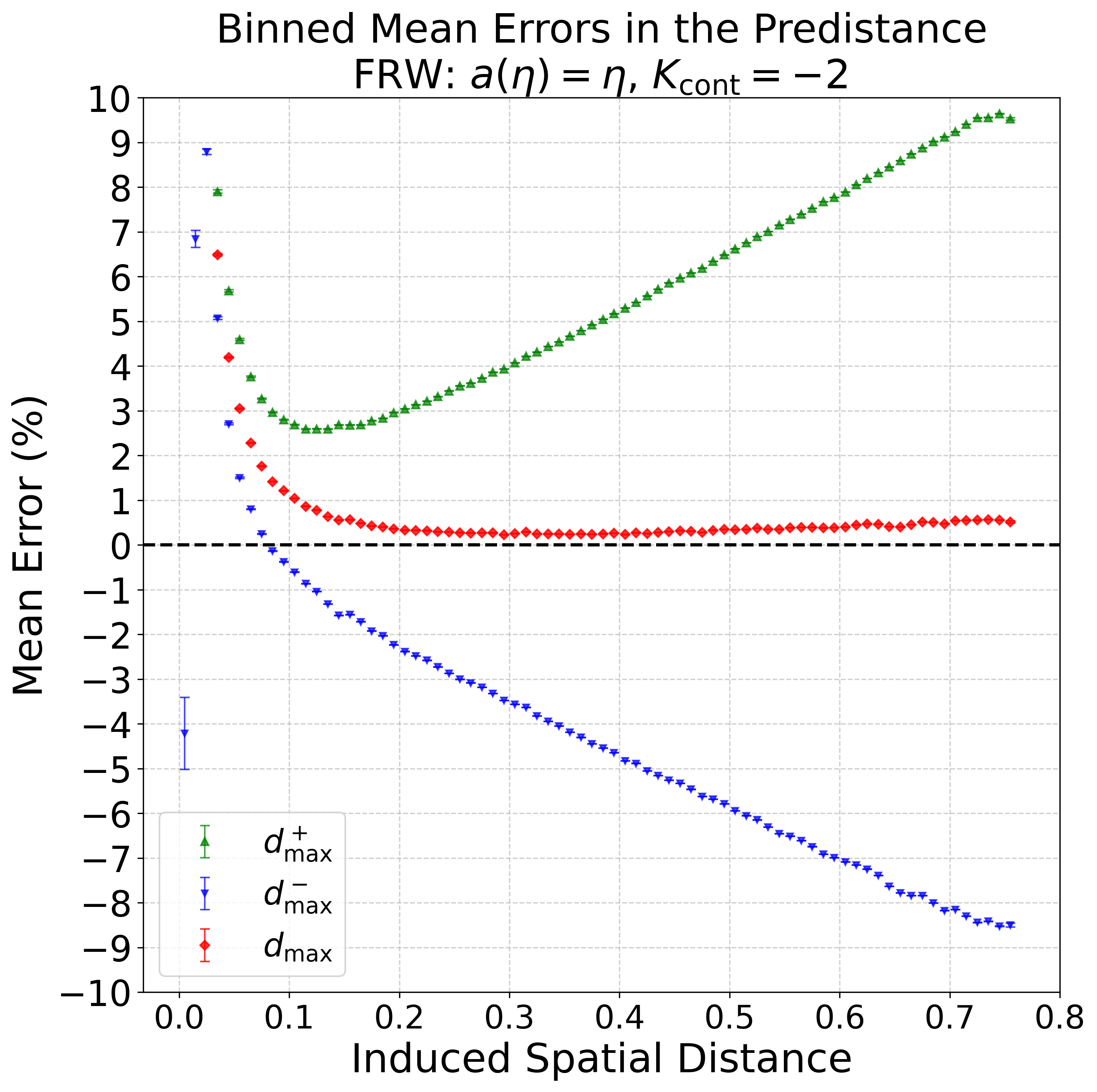} 
	\end{subfigure}
    \vspace{0.3cm}
	\begin{subfigure}{.24\textwidth}
		\includegraphics[width=\linewidth]{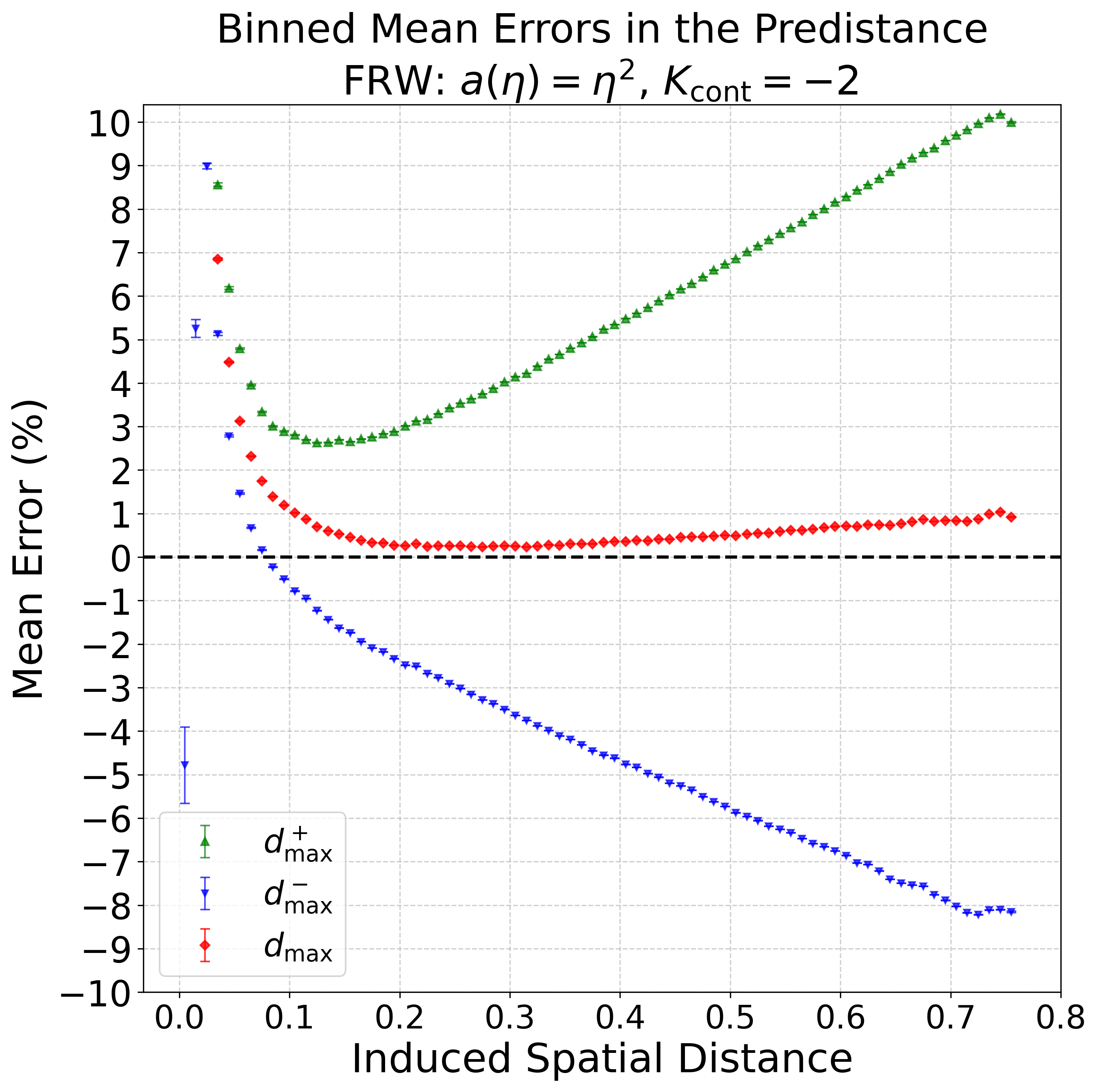} 
	\end{subfigure}
	\begin{subfigure}{.24\textwidth}
		\includegraphics[width=\linewidth]{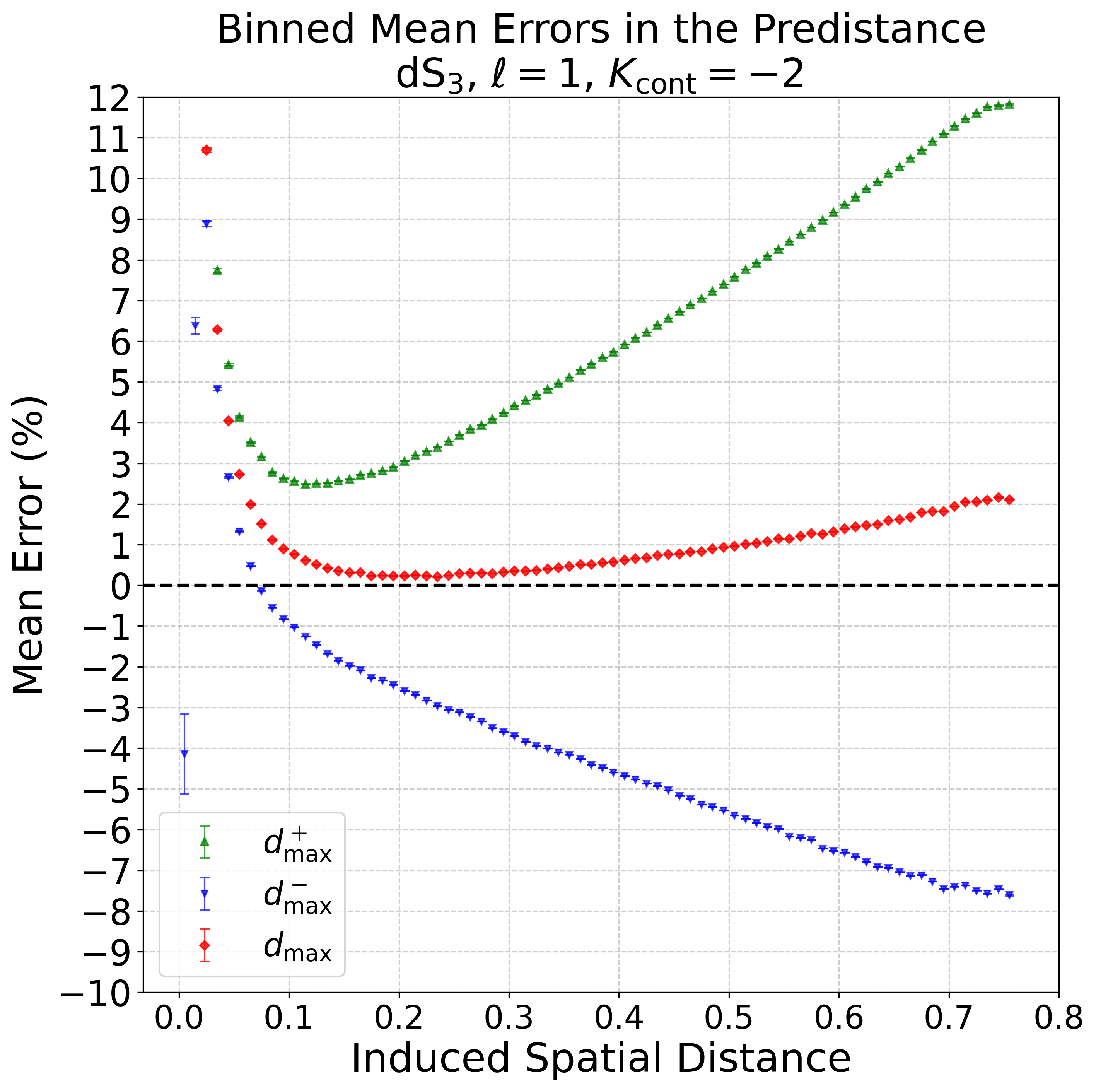} 
	\end{subfigure}
	\caption{Behaviour of $\dmax^\pm$ and $\dmax$ at $\delta < 0.8$ in units of $R^{-1/2}$, with   $\rho=3.8\times10^6$  in $\dimm=3$.}
		\label{binnedsymmetriclarged3d.fig}  \end{center} 
\end{figure}

Figs. \ref{largedistancedmindmaxdcont2d.fig} and \ref{largedistancedmindmaxdcont3d.fig}  show  $\dmax^\pm$ and $\dmax$ as a function of $\dcont$ at these larger distances, while Figs \ref{binnedsymmetriclarged2d.fig} and \ref{binnedsymmetriclarged3d.fig}, show the \% errors,  for all geometries with $K = \pm2$, for $\delta \sim 0.1 - 0.8$. These are simulated at a sprinkling density $\rho = 6\times 10^5$ in $\dimm = 2$ and $\rho = 3.8 \times 10^6$ in $\dimm=3$.  As is evident, symmetrization reduces the errors drastically, with the errors in $\dmax$ being within $2\%$ even when the errors in $\dmax^+$ are as large as $15\%$. While the  magnitude of errors in $\dmax^+$ rapidly increases with $\dcont$  the errors in $\dmax$ are relatively stable. However, even at separations close to the curvature scale the deviations  become significant  due to higher order corrections in the volume function Eqn. \eqref{eq:volrmin}.

\begin{figure}[H]
	\begin{center} 
		\begin{subfigure}{.4\textwidth}
			\includegraphics[width=\linewidth]{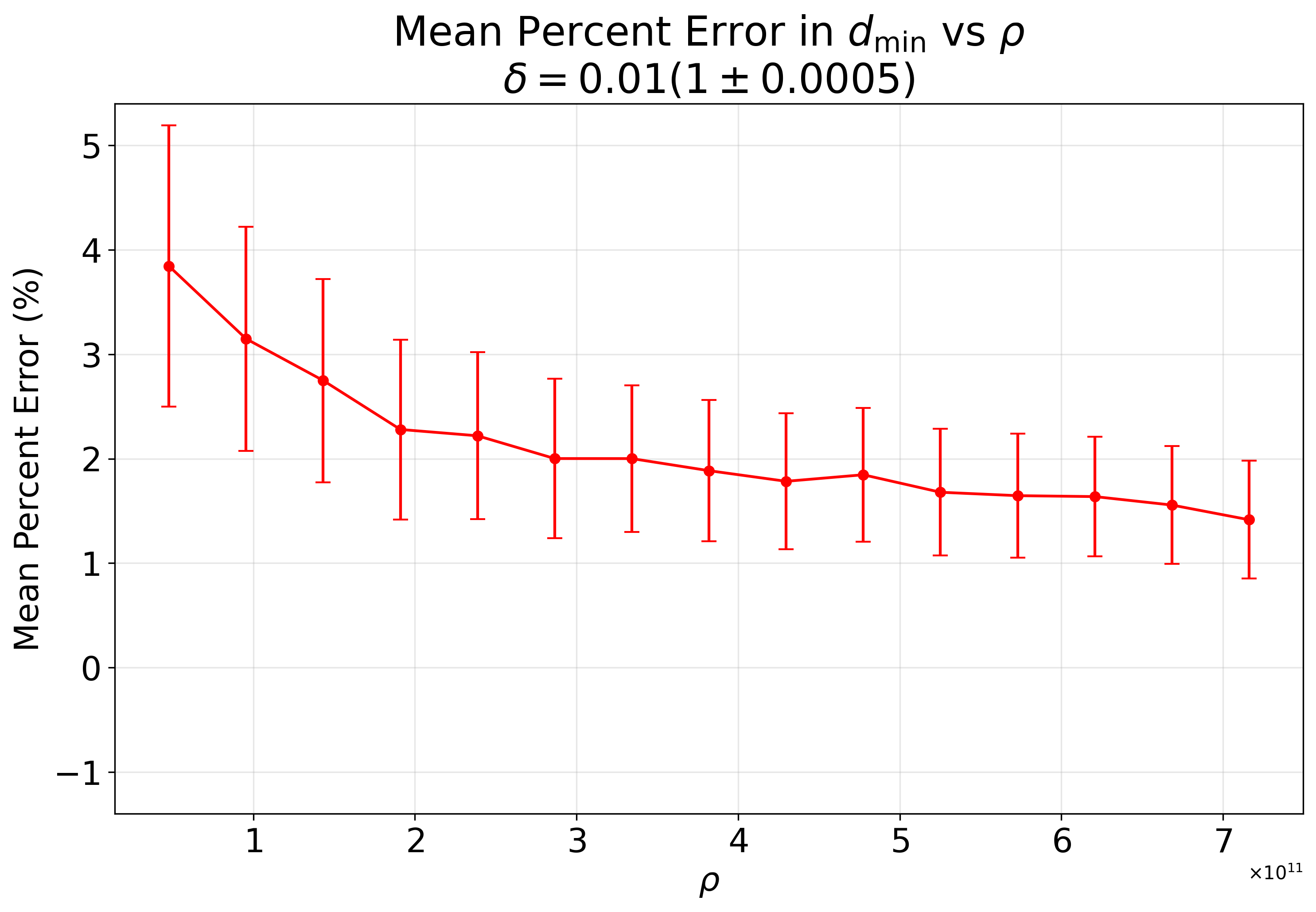}
		\end{subfigure}\hspace{1cm}
		\begin{subfigure}{.4\textwidth}
			\includegraphics[width=\linewidth]{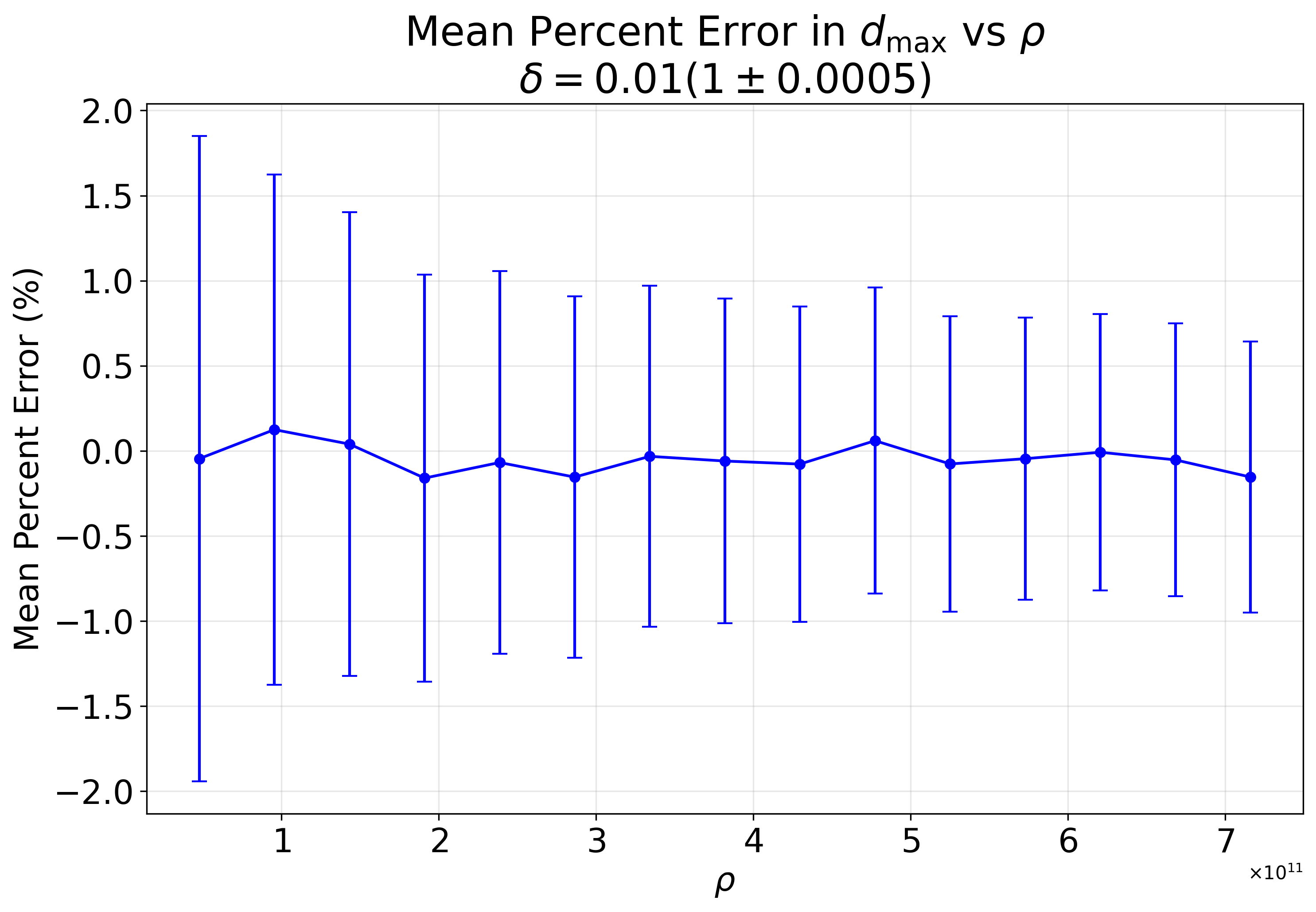}
		\end{subfigure} 
		\caption{The figure shows the error in $\dmin$ and $\dmax$  as a function of {\ $\rho $ } for Case 1(a) and
			$\dimm=3$ at a fixed distance $\delta=0.01(1  \pm 0.0005) $. The error in $\dmin$ reduces with density while that in $\dmax$ appears approximately be constant. This suggests that the densities that we are considering are sufficient  for these calculations. }
		\label{errorvsrho.fig} 	
	\end{center} 
\end{figure}

In the simulations above we have fixed the density  of the sprinkling as described above,  a choice limited by practical computing limitations.  As in all numerical simulations, however,  it is important to know the dependence of the results on  $\rho$ and check for  finite size effects. Fig. \ref{errorvsrho.fig} shows how the error in $\dmin, \dmax$  changes with $\rho$ at a fixed value of the continuum separation $\delta$.  The mean error  in $\dmin$ reduces with $\rho$ as desired, suggesting that we need higher $\rho$ to find better accuracy, while that in $\dmax$    appears quite stable at these values of $\rho$, which suggests that our choices of  $\rho$  for the simulations is reasonable.    

\begin{figure}[H]
	\begin{center}
		\includegraphics[width=0.4\linewidth]{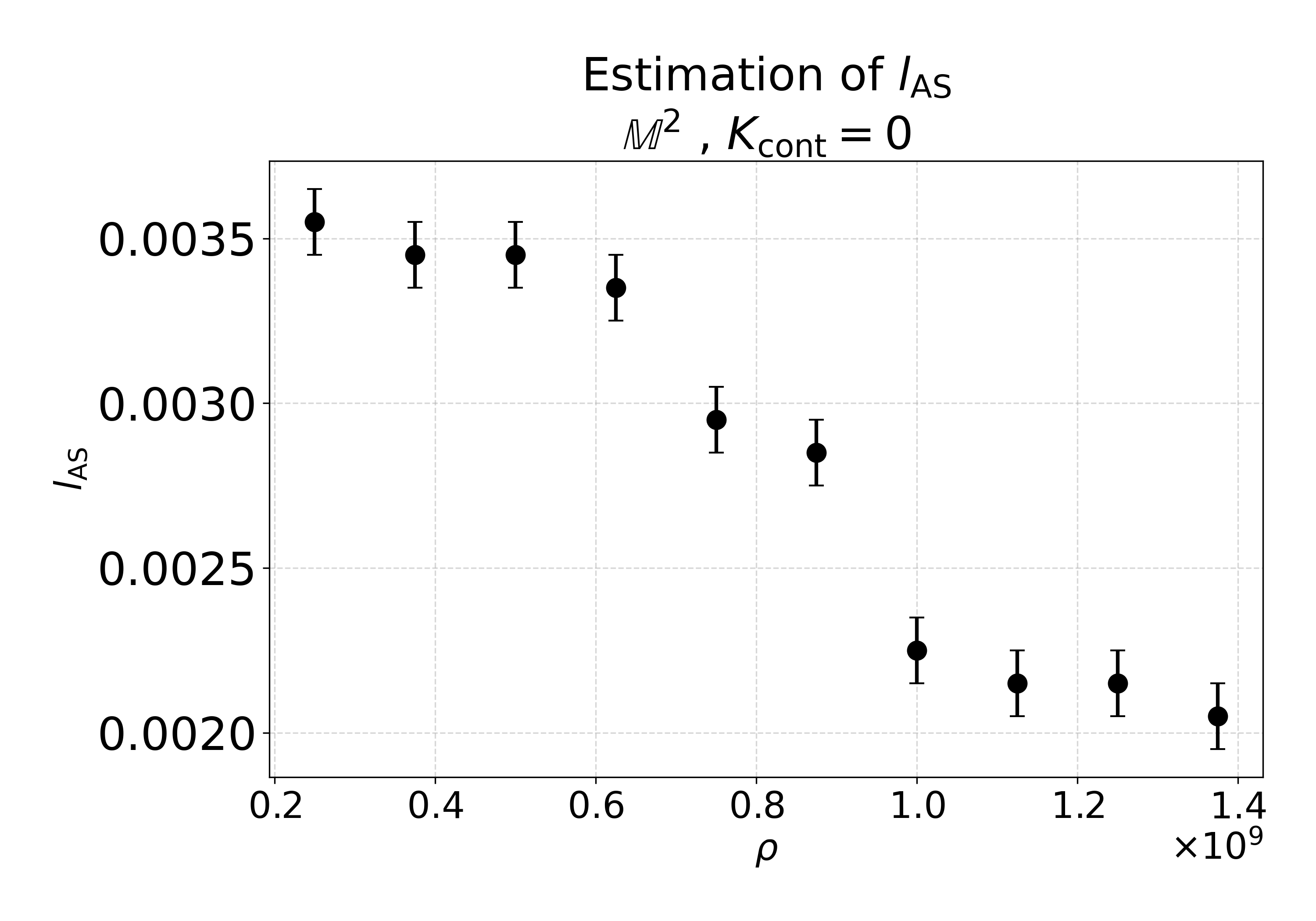}
		\caption{Estimation of $\las$ as a function of $\rho$ in $\mink^2$, with a $K=0$ hypersurface. We use the criteria that the maximum absolute error in $\dmax$ with respect to $\dcont$ in a bin of width $10^{-4}$ is less than $5\%$. }
		\label{lasvsrho.fig}
	\end{center}
\end{figure}

The region  $ \delta < \las$ is qualitatively fairly easy  to  identify, but one needs a robust criterion for determining $\las$, preferably intrinsically.  One option is to use the errors with respect to the continuum distance $\dcont$ as in the plots in Figs. \ref{scatterpdflatflatfut.fig}-\ref{dvsd+3D.fig}, and declare, for example,  that an error above $5 \%$ determines the upper bound of  $\las$. In Fig. \ref{lasvsrho.fig}, we see an estimation of $\las$ as a function of $\rho$ for case 1(a) in $\dimm=2$. 

\begin{figure}[H]
	\begin{center} 
		\begin{subfigure}{.3\textwidth}
			\includegraphics[width=\linewidth]{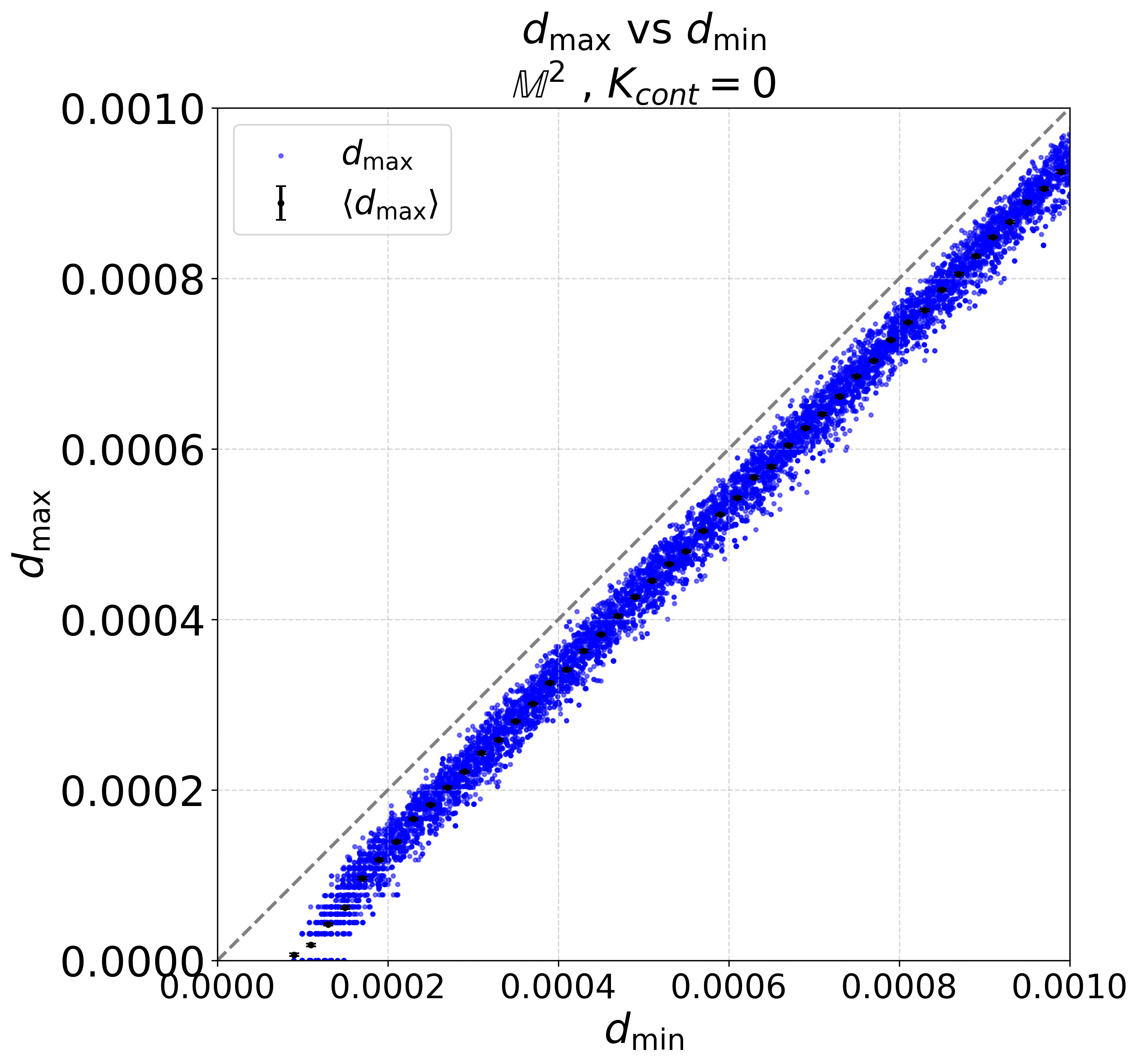}	
		\end{subfigure} \hspace{1cm}
		\begin{subfigure}{.3\textwidth}
			\includegraphics[width=\linewidth]{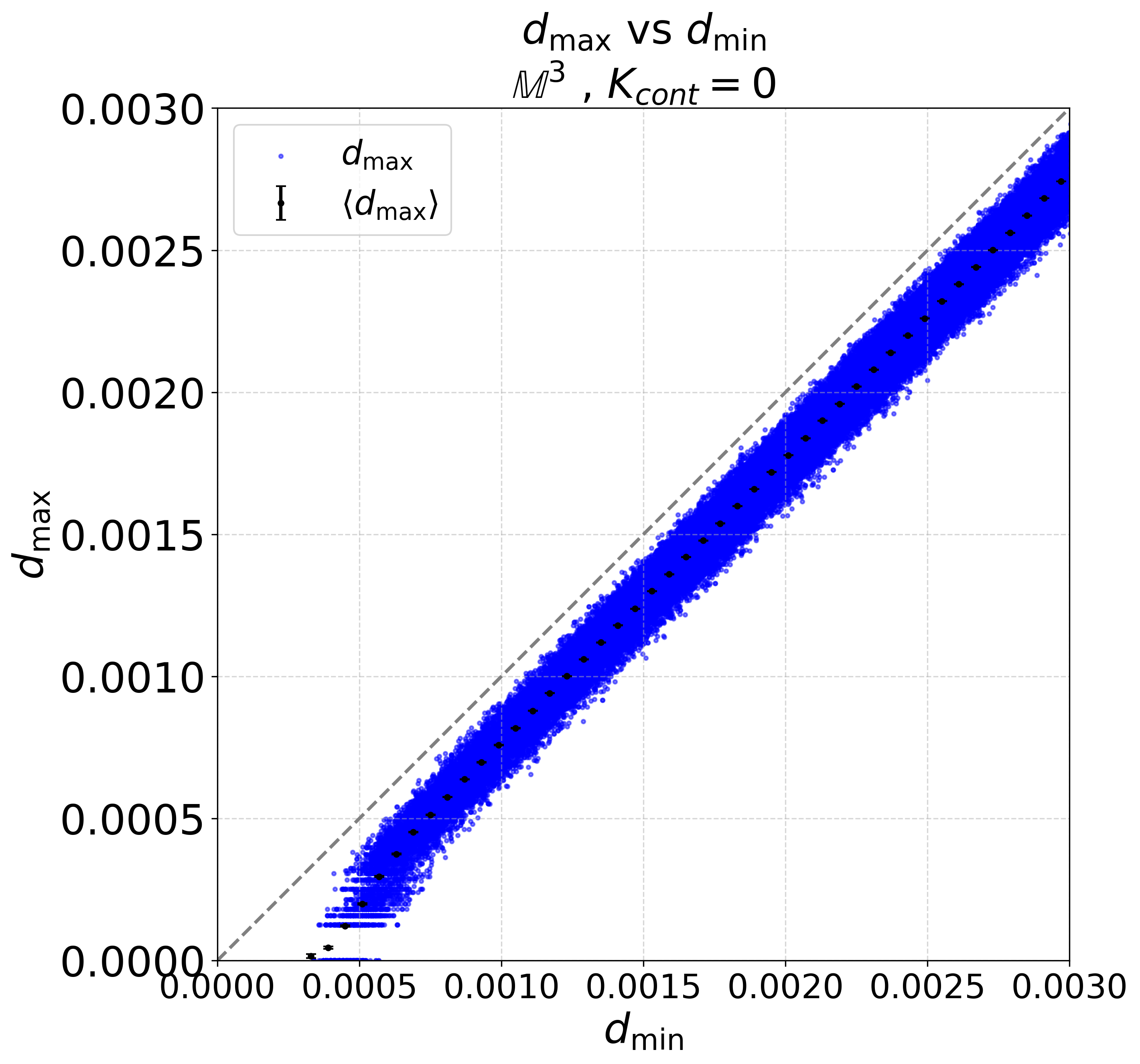}	
		\end{subfigure}
		\caption{Comparison of $\dmin$ and $\dmax$ for  Case 1(a) in $\dimm = 2,3$. At very small values there is a large mismatch between the two, but at larger values the relationship is  approximately linear.}
		\label{dmaxdmin.fig} 	
	\end{center} 
\end{figure}

A more intrinsic way  that we can use with two distinct discrete predistance functions, however, is to compare $\dmax$ with $\dmin$, namely find the error of the former with respect to the latter.  In Figs. \ref{dmaxdmin.fig}  we see that  for small values, the mismatch between the two is significant, but at larger values $\dmax $ is approximately a linear function of $\dmin$. The transition to linearity can therefore could also  used as a marker of $\las$.  
  
\subsubsection{Stepping into the Light (SIL) Algorithm}\label{sil.ssec}

In general, the shortest paths between two vertices in a  graph can be calculated  using the optimising Djisktra's algorithm, which would seem the natural choice for estimating the distance from the predistance on $\cA$. However, as discussed in  \cite{esv,fleurthesis} one can improve the search efficiency considerably by \enquote{stepping into the light} (SIL). Given that the predistance on $\cA$ is obtained from the future or past causal structure, it contains  additional information that is not available in  a general graph.  

For $e,e' \in \cA$, let $\emin^+$  be the volume minimising element in $\fut(e) \cap \fut(e')$, i.e., with the smallest value of $\vmin \equiv \past(\emin^+) \cap \fut(\cA)$. Define the {\sl beam} 
\begin{equation}
    B_{\cA}(e,e')^+ \equiv \past(\emin^+) \cap \cA.  
\end{equation}
Using   the continuum as a guide, it is clear that the shortest path  between $e$ and $e'$ cannot lie outside  $B_{\cA}(e,e')$  since this would only increase the distance.  
This means that  our algorithm does not need to  consider paths that lie \enquote{outside the light}. Using this principle at every step, this reduces the set of possible paths considerably,  making the algorithm very efficient. 

Let us begin with a path $\gamma\equiv \{e, e_1, e'\}$ where  $e_1 \in B_{\cA}(e,e')^+$. Now, the shortest path from $e_1$ to $e'$, must  in turn only lie within $B_{\cA}(e_1,e')^+$. Thus at every intermediate step, the same principle can be  applied, reducing the set of possible paths. Using any of our predistance functions $d$, this  allows us to write the distance between two elements $e,e' \in \cA$ as a recurrence relation
\begin{equation}
	D(e,e') = \inf_{e_k \in B_{\cA}(e,e')^+}(d(e,e_k) + D(e_k,e')). 
\end{equation}
In this work, we find that storing the intermediate distances $D(e_i,e_j)$,  results in a significant speedup in the algorithm. Our current algorithms show the following speed up: roughly for 400 vertices, the old SIL program took upto a full day, Djisktra's algorithm 7 hours and ours, 1 hour.  For simplicity, we only include our results in  $\dimm=2$. 

\begin{figure}[H]
	\begin{center} 
		\begin{subfigure}{.35\textwidth}
			\includegraphics[width=\linewidth]{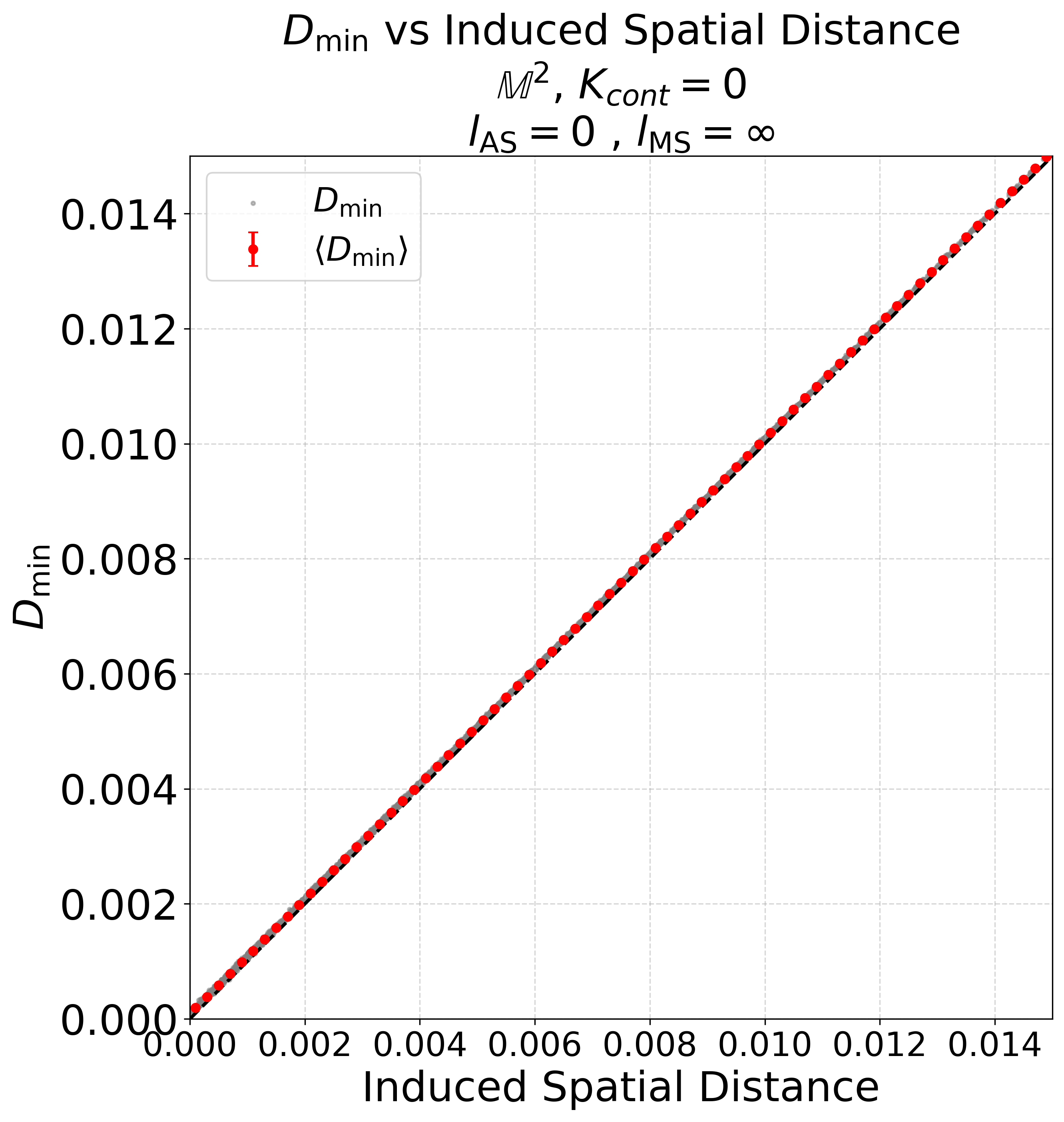}
		\end{subfigure} \hspace{1cm}
		\begin{subfigure}{.35\textwidth}
			\includegraphics[width=\linewidth]{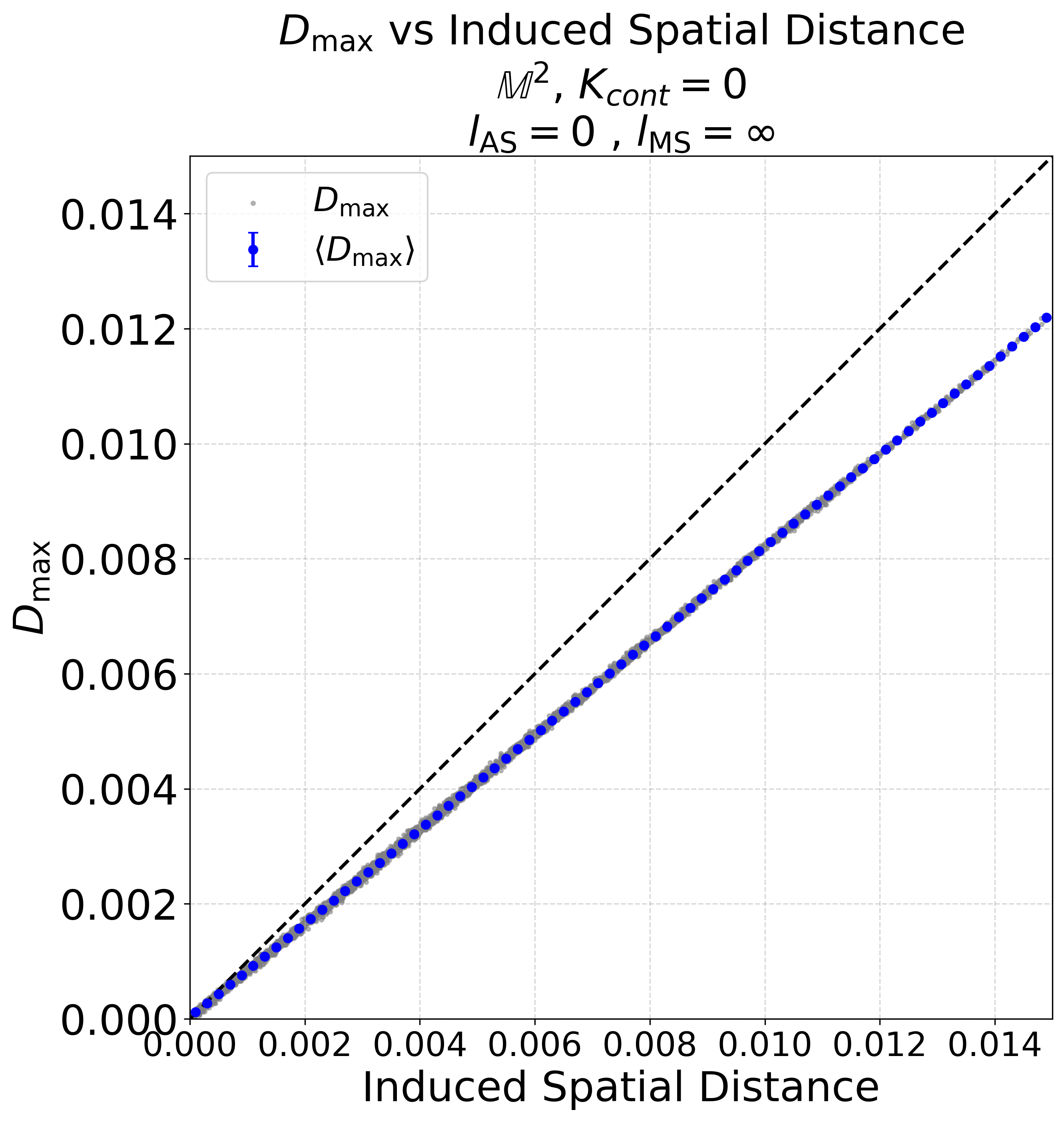}		
		\end{subfigure}
		\caption{$\Dmin$ and $\Dmax$ vs $\dcont$ for $\las = 0$ in $\mink^2$, $K=0$. Without a lower cut-off for $\las$, there is a large underestimation in $\Dmax$. }
		\label{DminDmaxlas0.fig} 	
	\end{center} 
\end{figure}

In practice, however, this does not suffice, especially for the predistance $\dmax$ where there is a significant underestimation of the continuum predistance at scales $ \leq \las$. Thus the shortest path can turn out to be very far from the continuum as seen in Fig. \ref{DminDmaxlas0.fig}.  One therefore needs to admit only those  paths for which  $d(e_i,e_j) > \las$. Moreover, since even in the continuum, the validity of the predistance function as an approximating distance function is limited to the RNN, we also require that $d(e_i,e_j) < \lms$. 

\begin{figure}[H]
	\begin{center}
		\begin{subfigure}{.24\textwidth}
			\includegraphics[width=\linewidth]{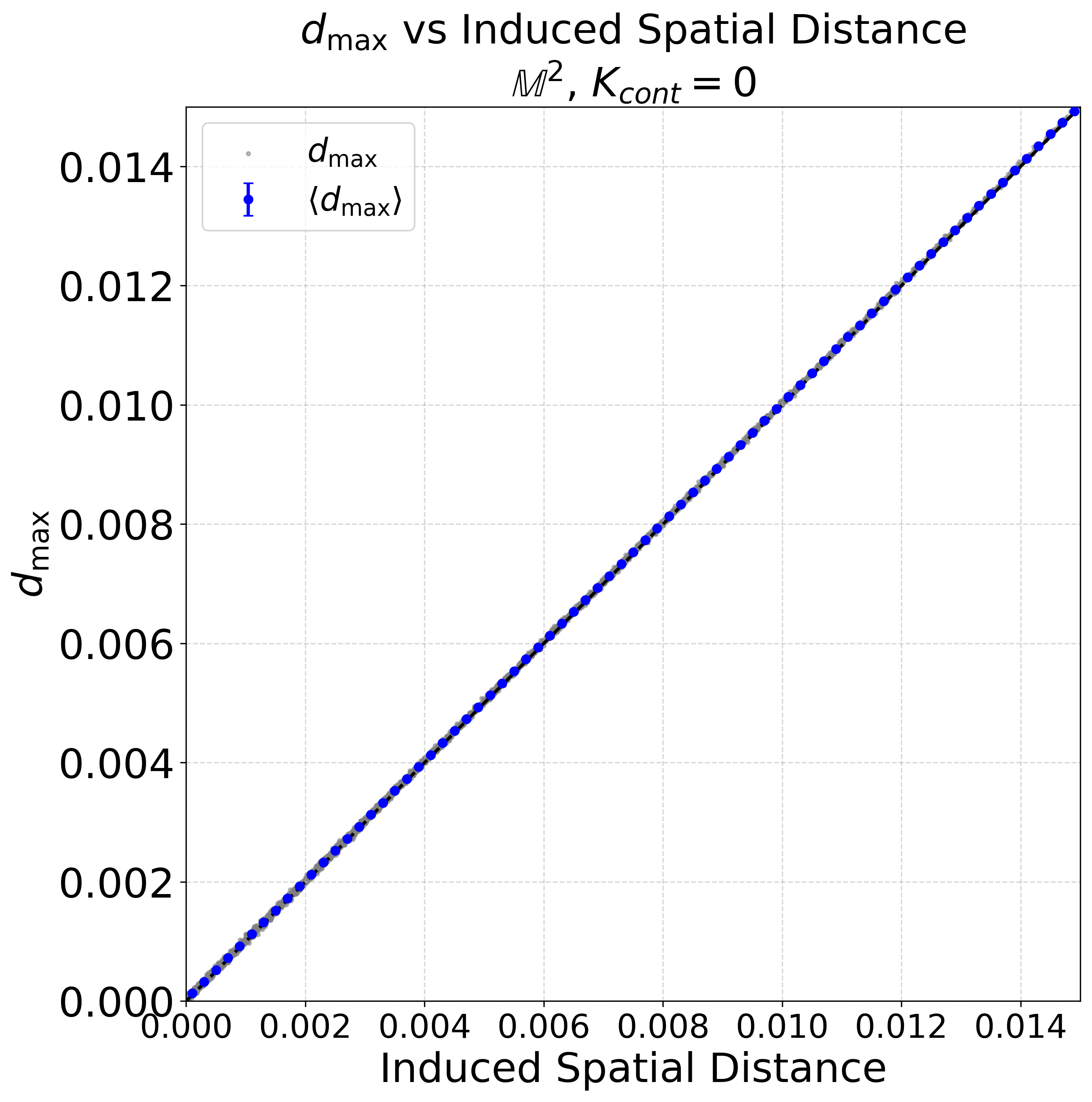} 
		\end{subfigure}
		\begin{subfigure}{.24\textwidth}
			\includegraphics[width=\linewidth]{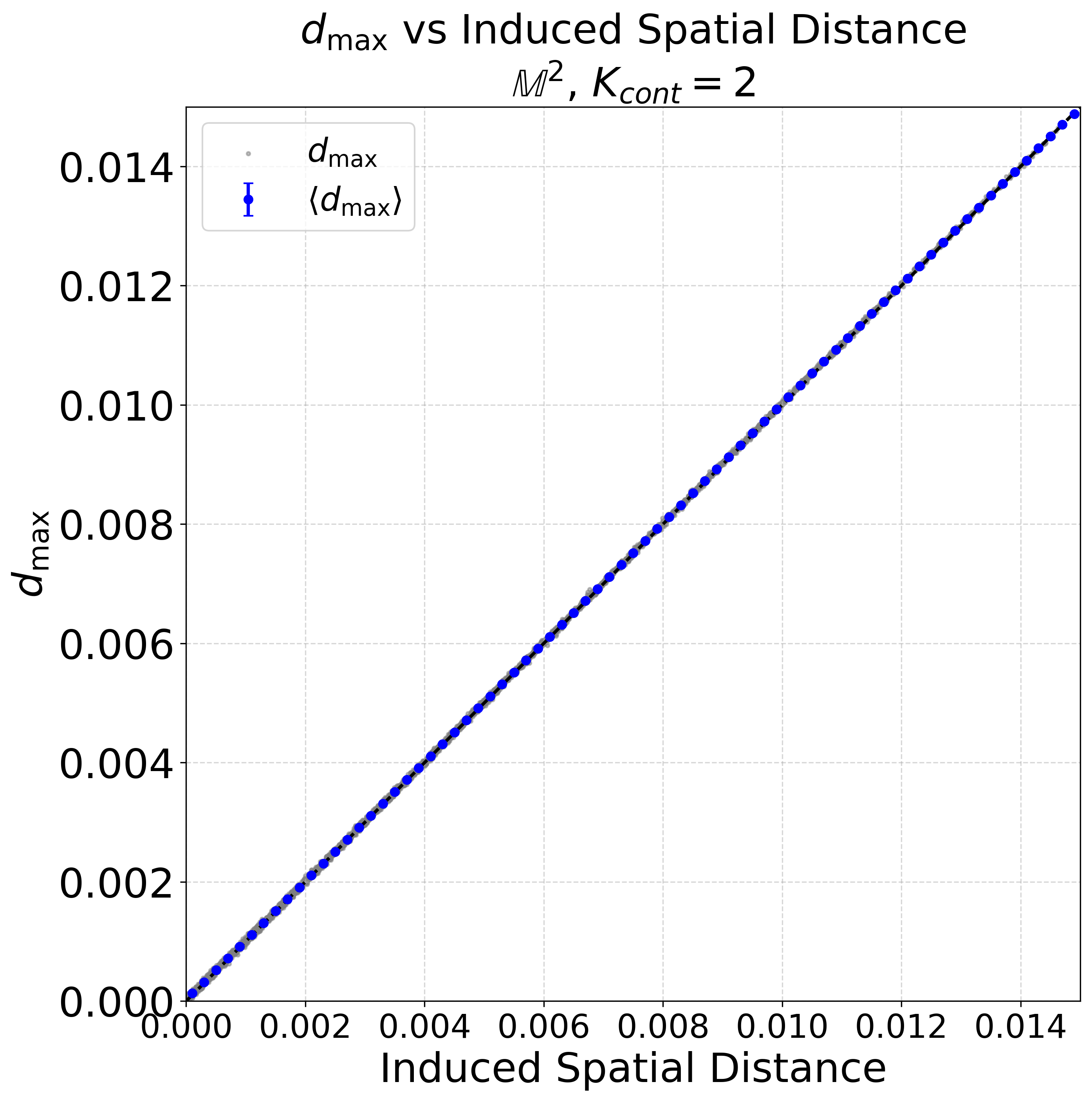} 
		\end{subfigure}
		\begin{subfigure}{.24\textwidth}
			\includegraphics[width=\linewidth]{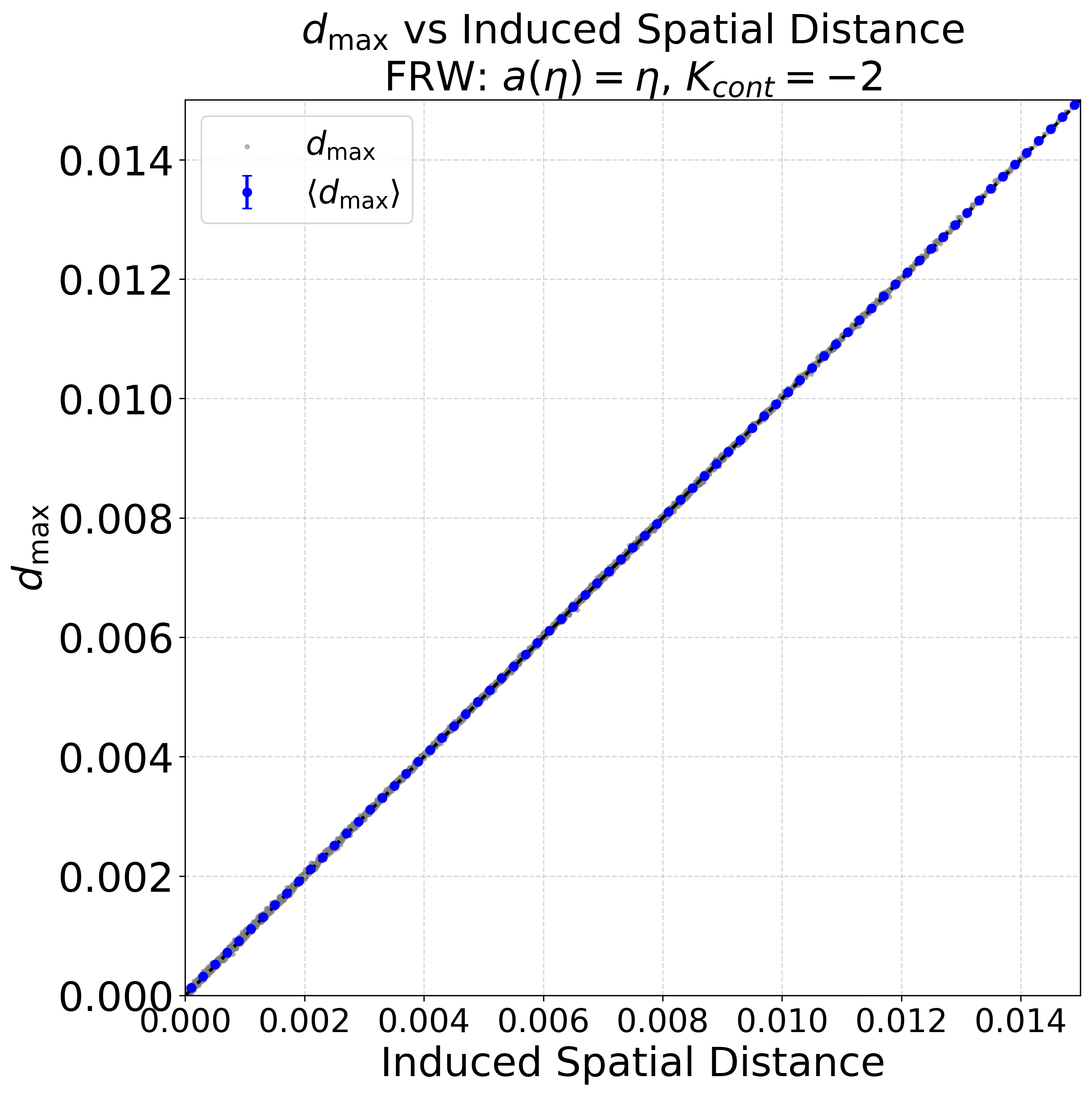} 
		\end{subfigure}
		\begin{subfigure}{.24\textwidth}
			\includegraphics[width=\linewidth]{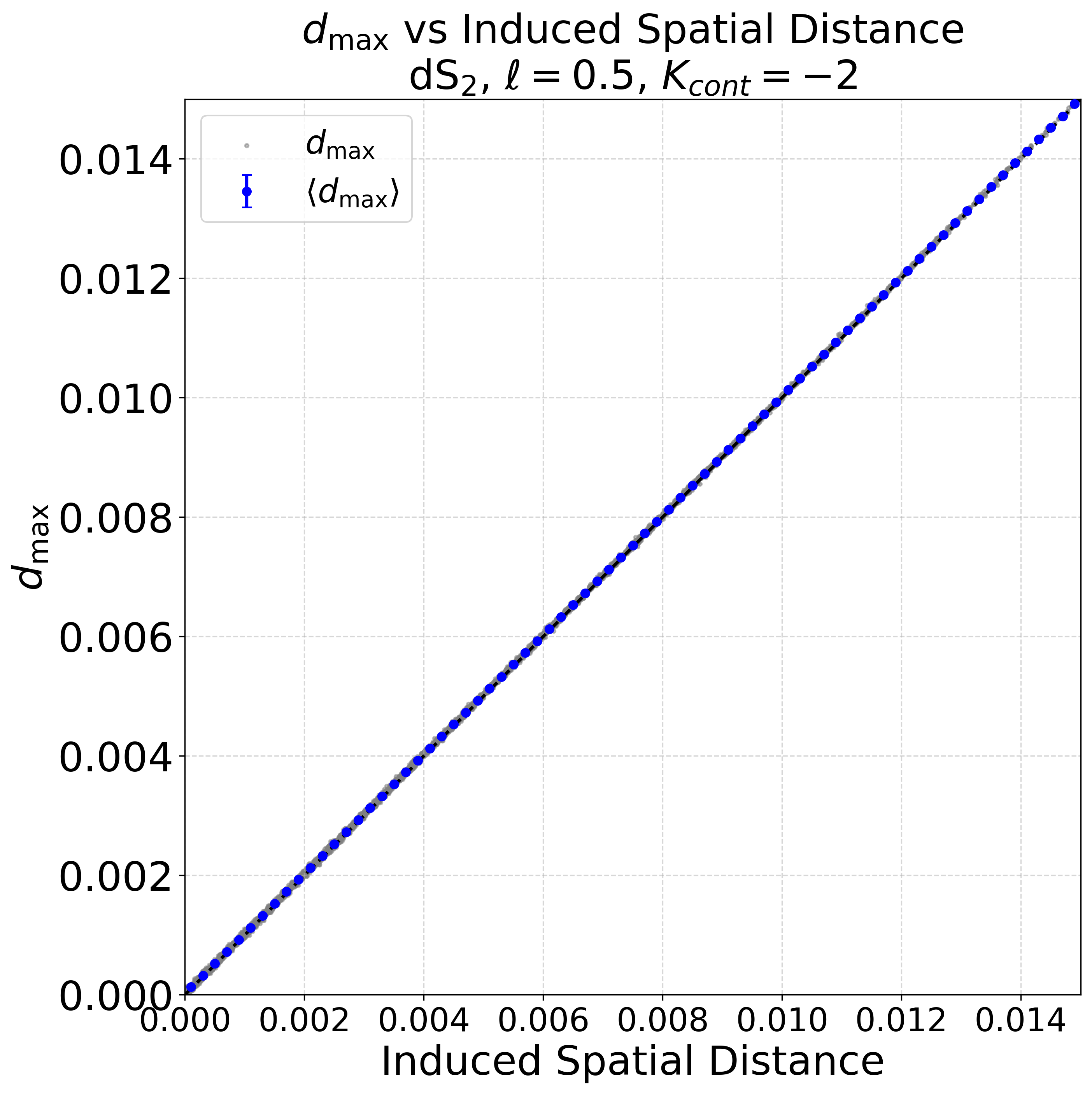} 
		\end{subfigure}
		\begin{subfigure}{.24\textwidth}
			\includegraphics[width=\linewidth]{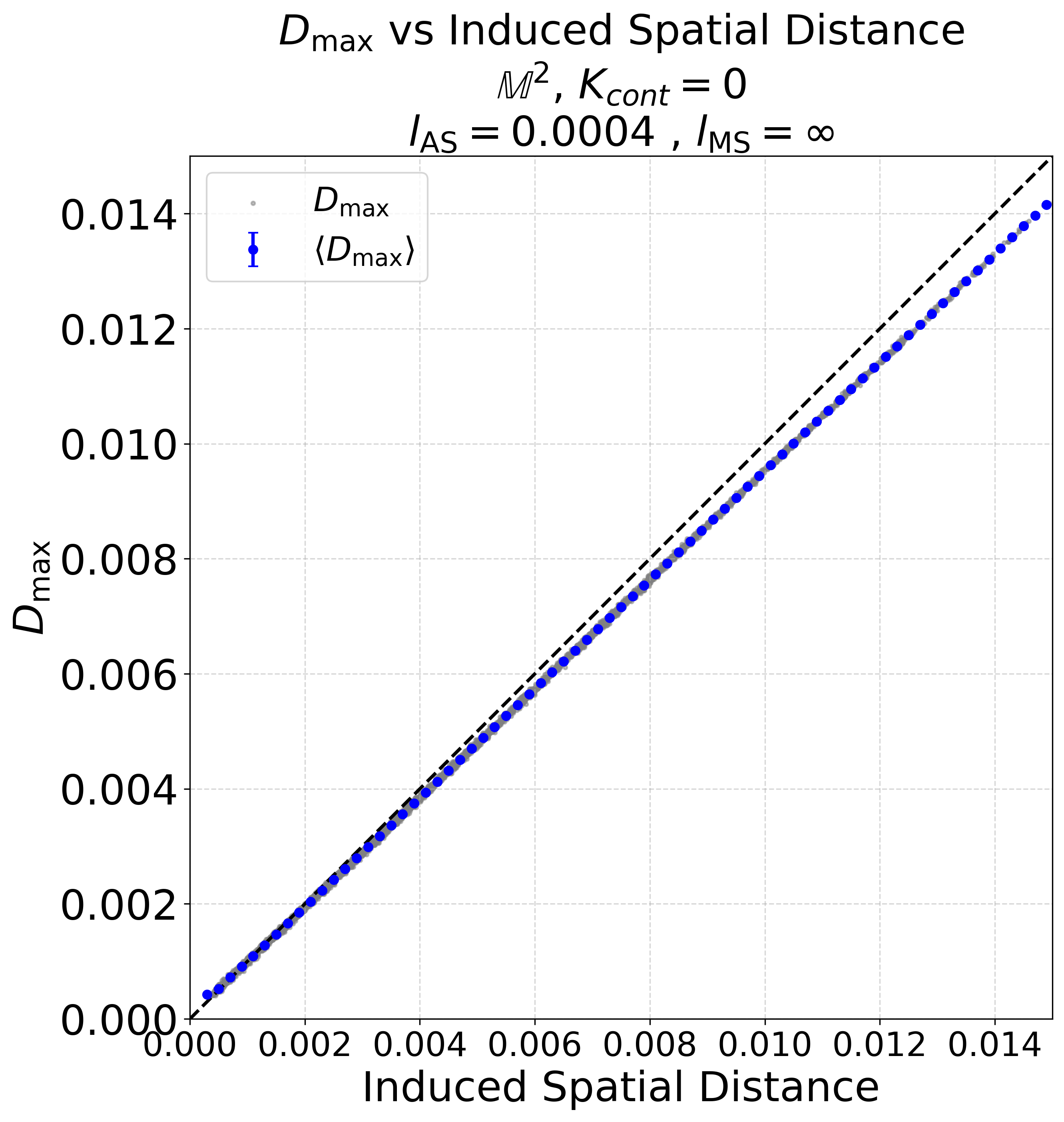} 
		\end{subfigure}
		\begin{subfigure}{.24\textwidth}
			\includegraphics[width=\linewidth]{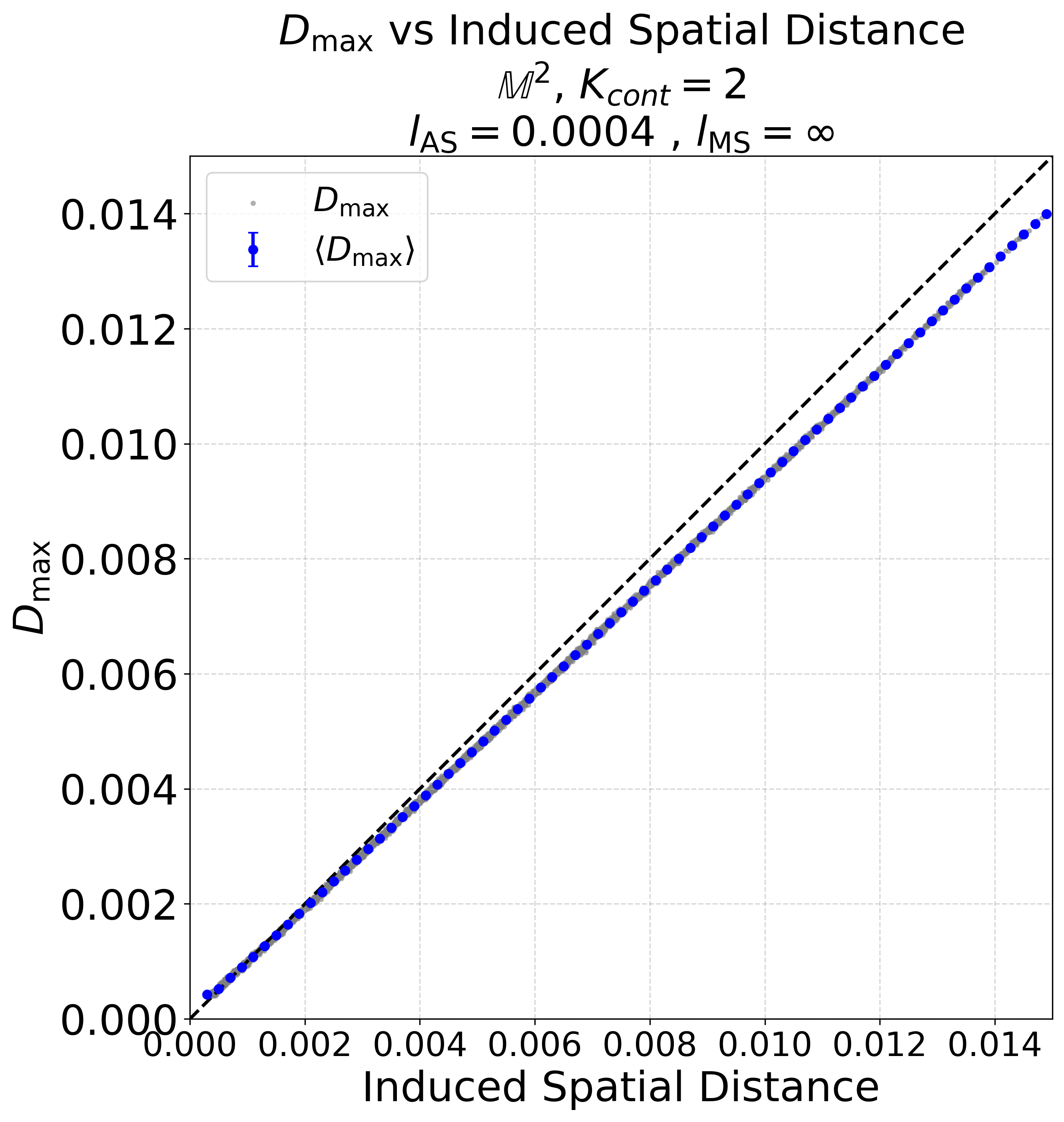} 
		\end{subfigure}
		\begin{subfigure}{.24\textwidth}
			\includegraphics[width=\linewidth]{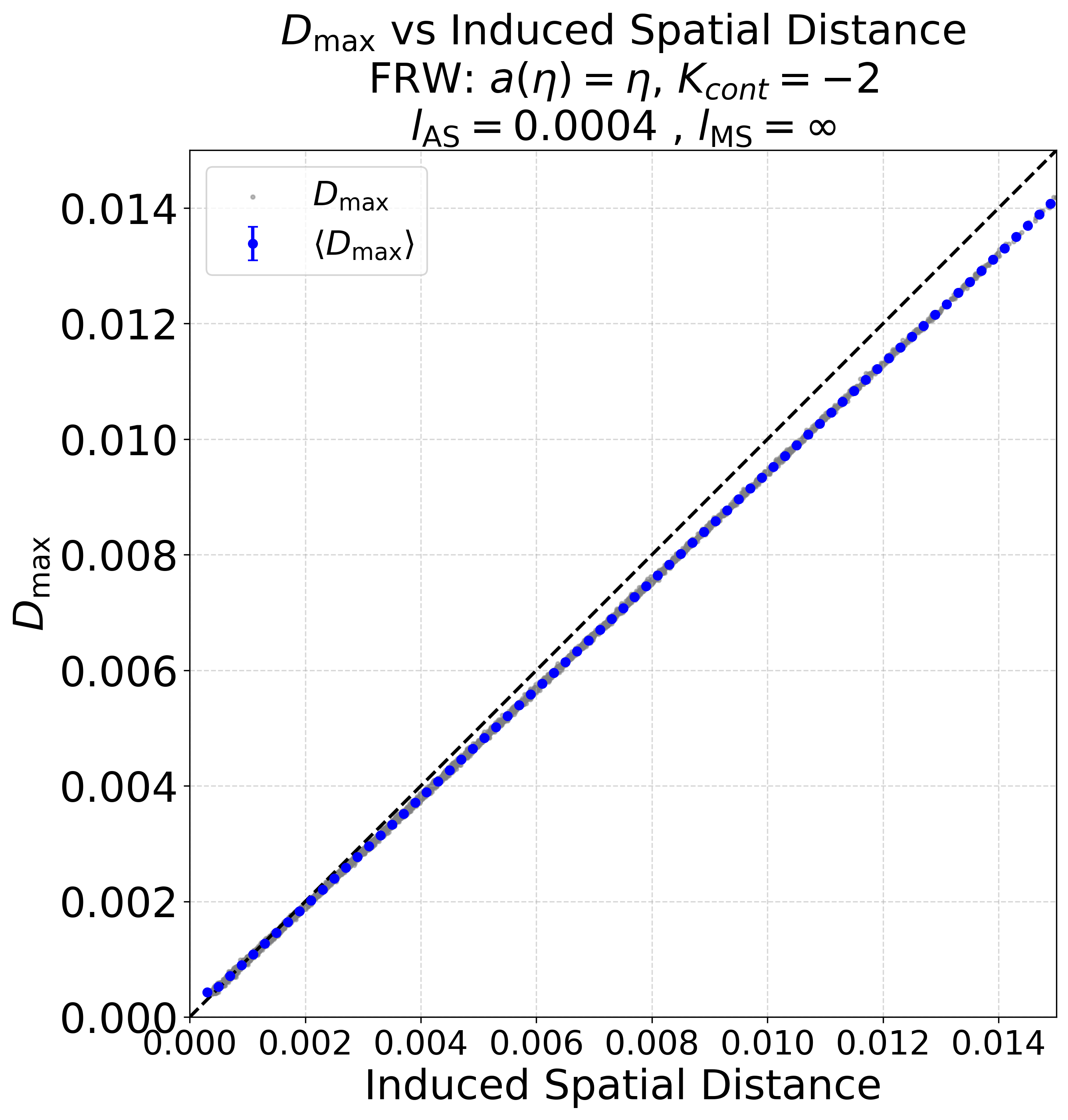} 
		\end{subfigure}
		\begin{subfigure}{.24\textwidth}
			\includegraphics[width=\linewidth]{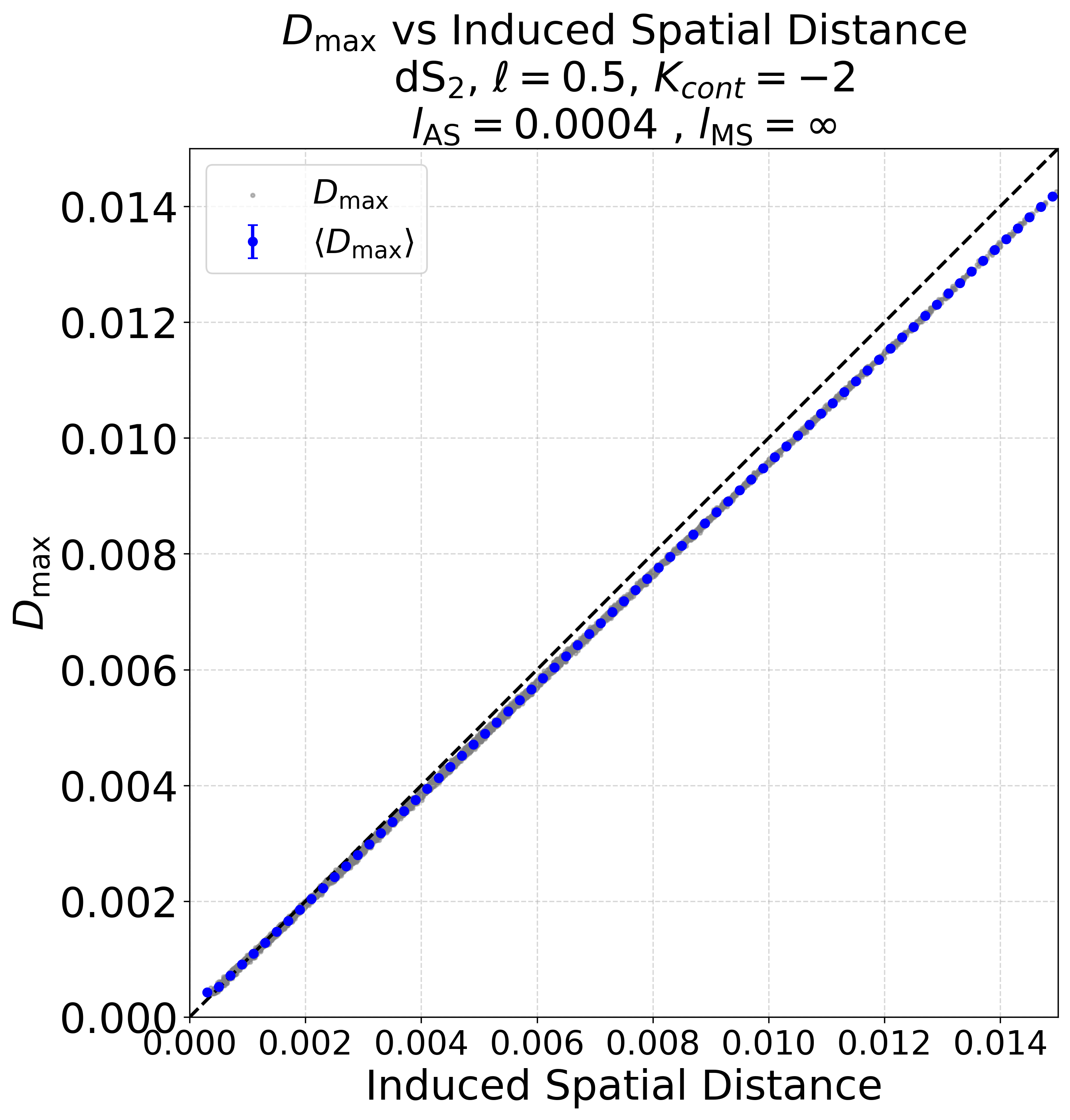} 
		\end{subfigure}
		\begin{subfigure}{.24\textwidth}
			\includegraphics[width=\linewidth]{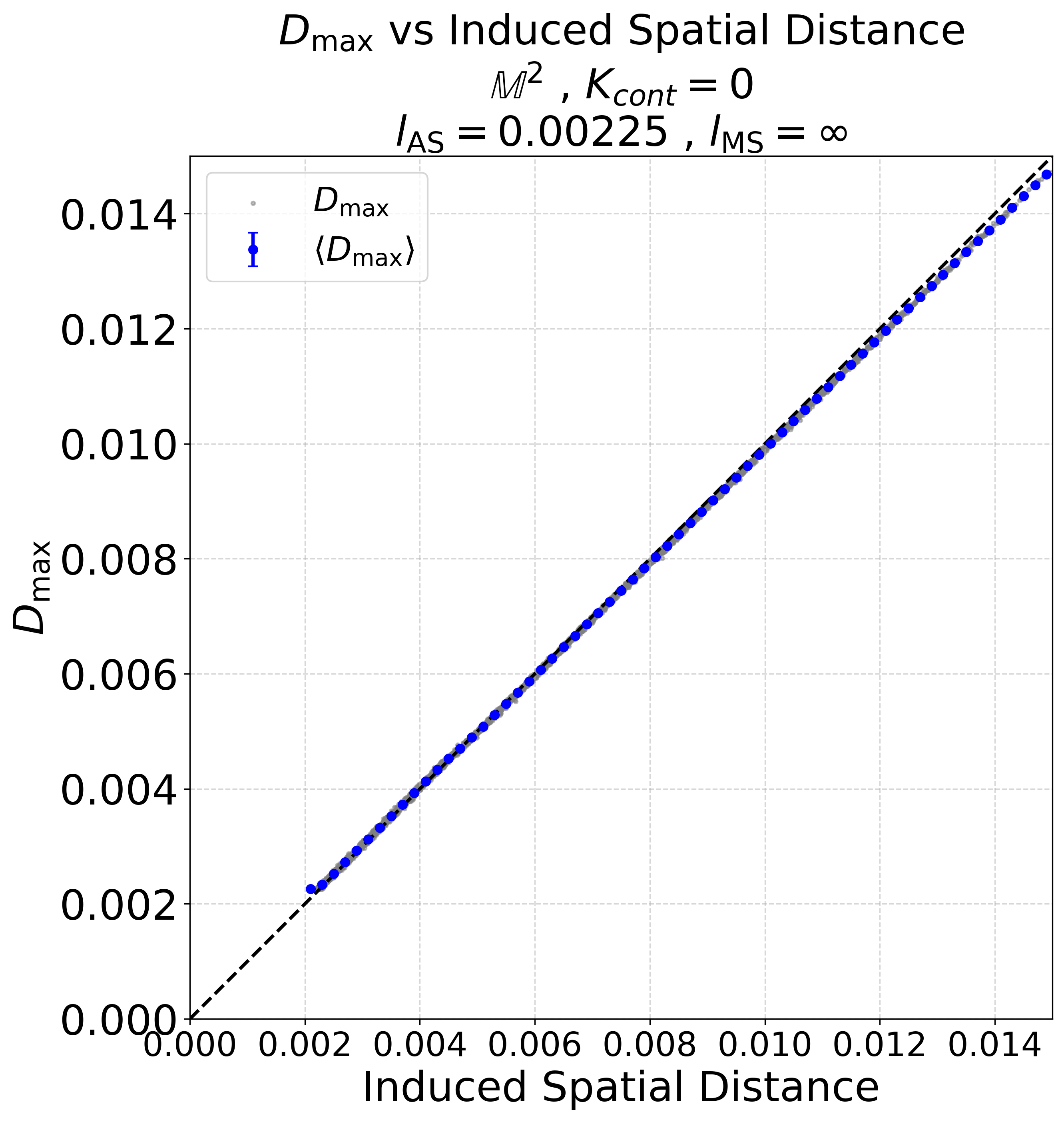} 
		\end{subfigure}
		\begin{subfigure}{.24\textwidth}
			\includegraphics[width=\linewidth]{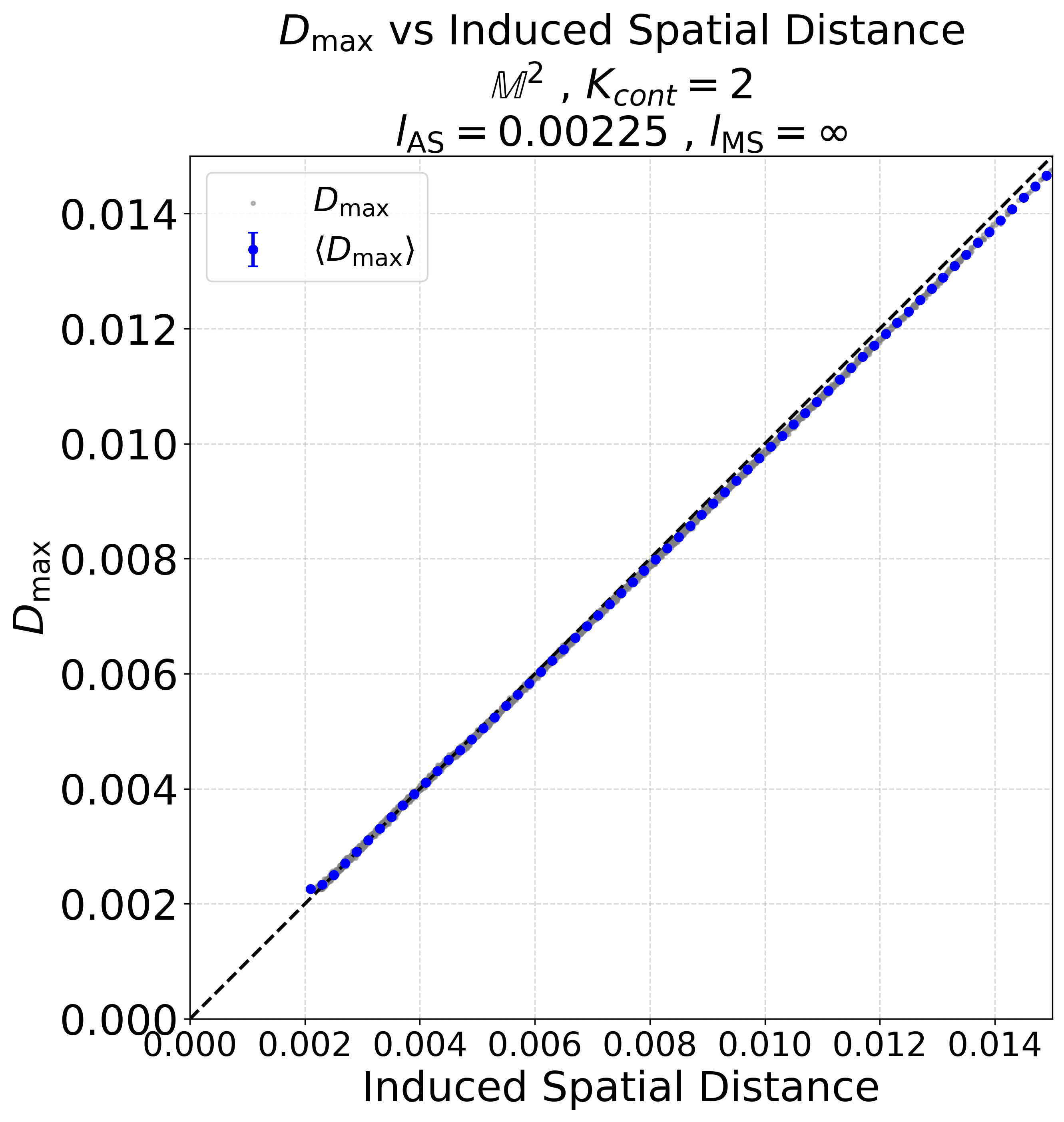} 
		\end{subfigure}
		\vspace{0.3cm}
		\begin{subfigure}{.24\textwidth}
			\includegraphics[width=\linewidth]{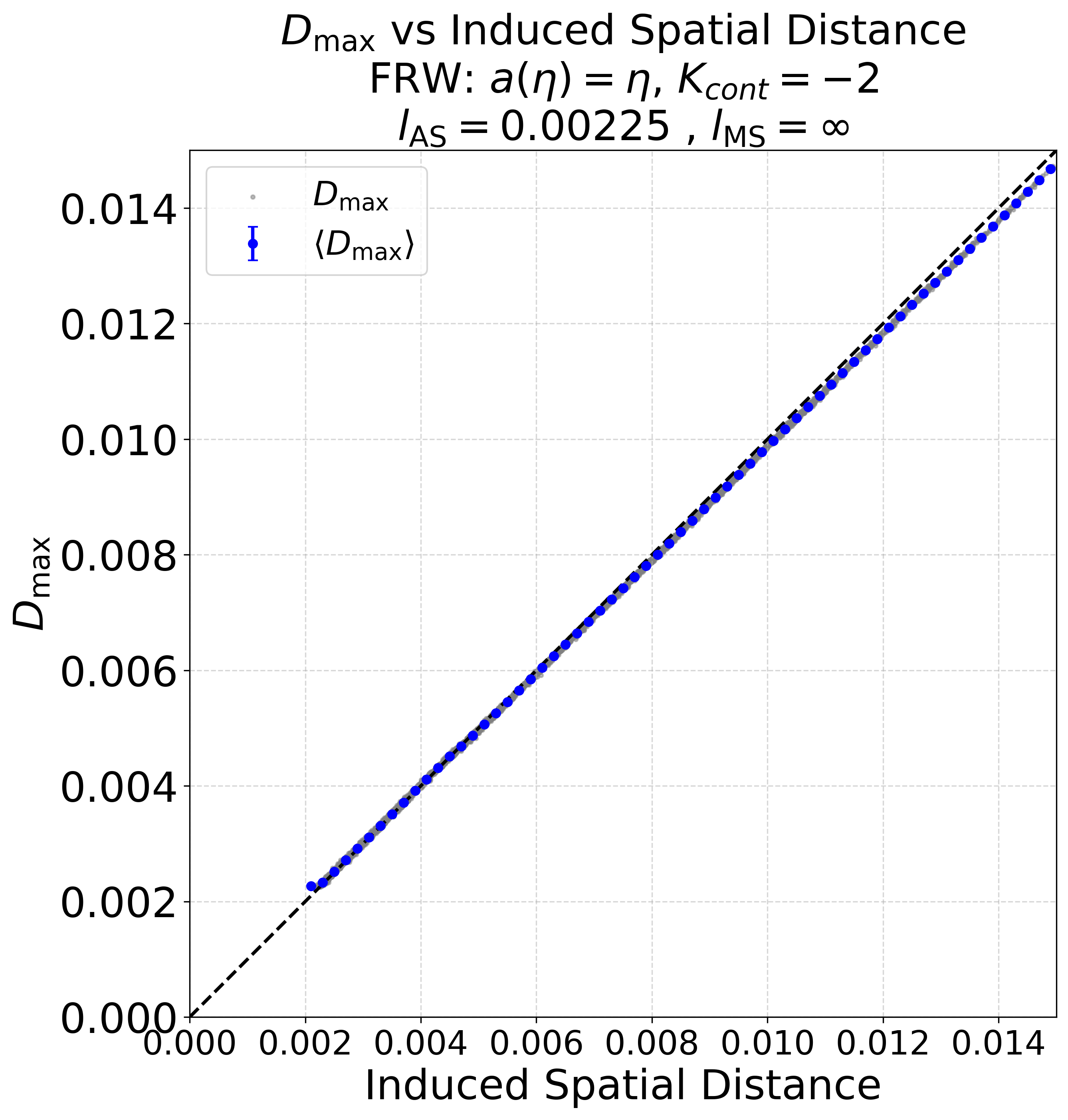} 
		\end{subfigure}
		\begin{subfigure}{.24\textwidth}
			\includegraphics[width=\linewidth]{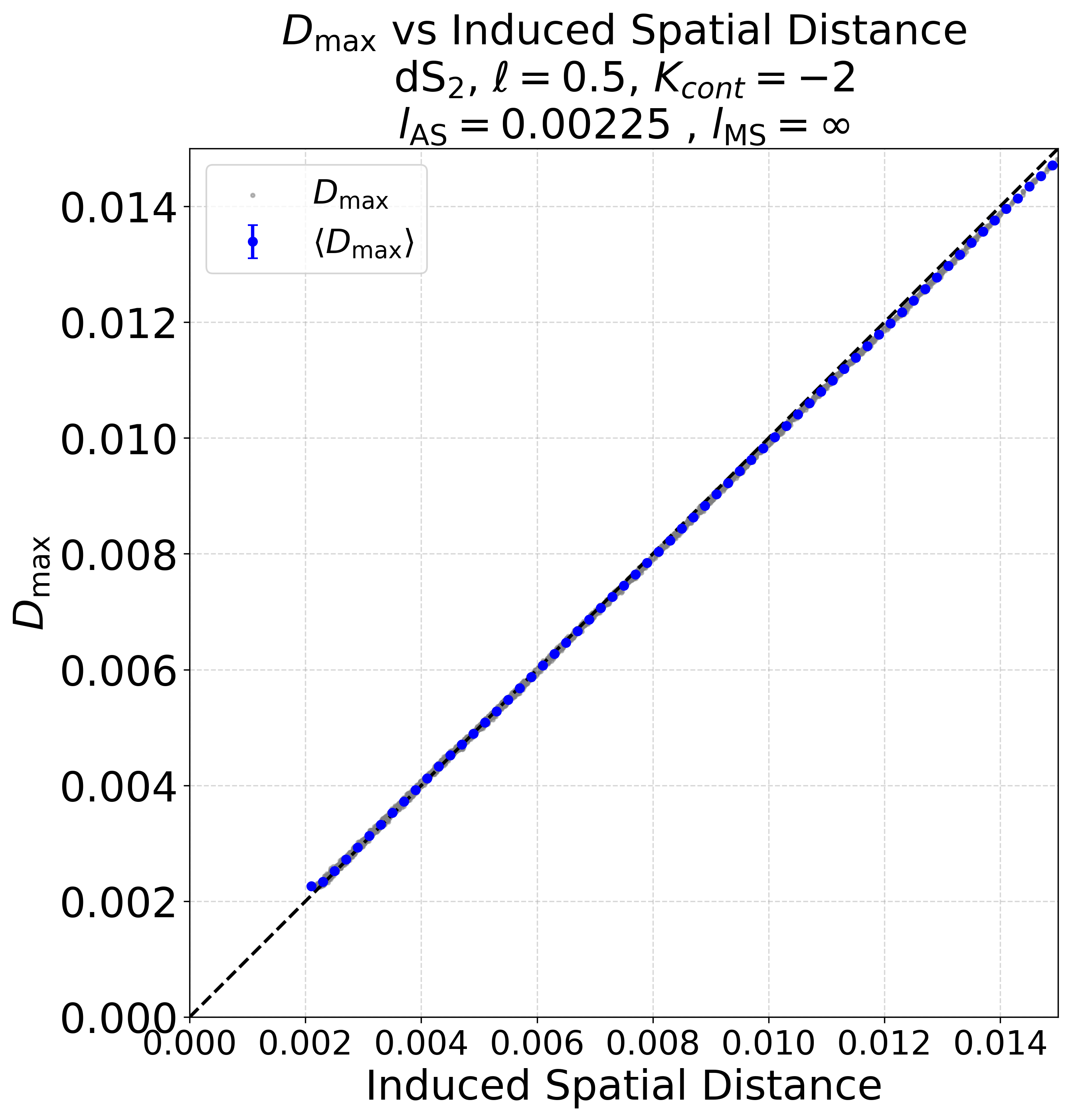} 
		\end{subfigure}
	\end{center}	
	\caption{$\dmax$ and $\Dmax$ as a function of $\dcont$ for $\las = 0.0004$ and $\las = 0.00225$. We see that there is an overall underestimation in the distance function, and this is more pronounced for the smaller $\las$.}
	\label{Dmaxvsdcont.fig}
\end{figure}

In Figs. \ref{Dmaxvsdcont.fig} we show $\Dmax$  as a function of $\dcont$, for choices of $\las = 0.0004$ and $\las = 0.00225$. We see that there is an underestimation in $\Dmax$, and this underestimation is more significant for the smaller $\las = 0.0004$. This is because there is a larger underestimation of the continuum distance by $\dmax$ at $\las = 0.0004$ than at $\las = 0.00225$.  

We have put the remaining figures from these simulations in the Appendix \ref{extrafigs.app}. Fig. \ref{Dminvsdcont.fig}    shows that unlike $\Dmax$  the $\Dmin$
 behaviour is similar to that of  $\dmin$, for both values of $\las$.  In other words, because of the larger overestimation and the much rarer  underestimation, the shortest path is in fact closer to that of the continuum and thus consistent with the results of \cite{esv}.    We also  calculate $\Dmin$ and $\Dmax$ at larger separations of $\delta\leq 0.8$, where there are curvature effects. In Figs. \ref{Dmaxvsdcontlarged.fig} and \ref{Dminvsdcontlarged.fig}, $\Dmax$ and $\Dmin$ are shown at larger distances where $\delta \sim 0.1-0.8$ for $\las = 0.15$ and a mesoscale $\lms = 0.36$. In the cases with $K=\pm2$, $\dmin$ and $\dmax$ overestimate $\dcont$, and this overestimation increases with separation for $\delta > \lms$.   For these cases, we see that the minimization reduces this overestimation, with $\Dmin$ and $\Dmax$ being closer to $\dcont$ than $\dmin$ and $\dmax$.

\subsubsection{Induced Spatial Volume  Estimators}\label{{volume.ssec}}

\begin{figure}[H]
	\centering
	\includegraphics[width=0.4\linewidth]{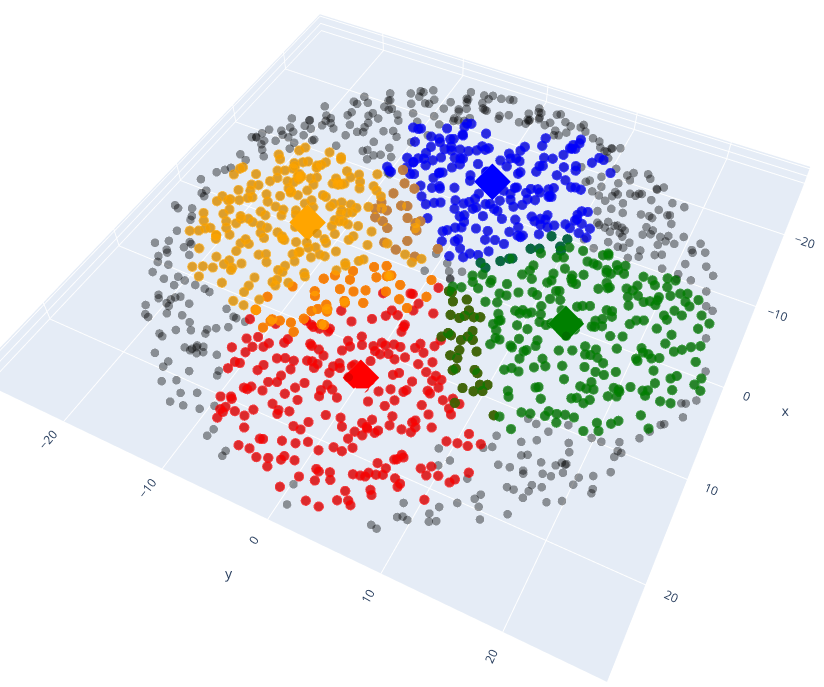}
	\caption{Example of $\cB_\delta$ for fixed $\delta$  in $\cA$ using $\dmax$ for Case (1) (a) and $\dimm=3$.}
	\label{openballs.fig}
\end{figure}

We can now use the predistance functions $\dmin$ and $\dmax$ to define open balls of fixed radius $\cB_\delta$ in $\cA$.  These calculations are non-trivial only for $\dimm \geq 3 $ and hence our simulations are limited to $\dimm=3$.  In order to sample over a large number of balls we choose multiple centers from a given sprinkling, such that they lie far enough from the edges of the sprinkling region. Fig. \ref{openballs.fig}, shows an example of 4 balls constructed with $\dmax$ on $\cA$.

\begin{figure}[H] 
	\centering
	\includegraphics[width=0.3\linewidth]{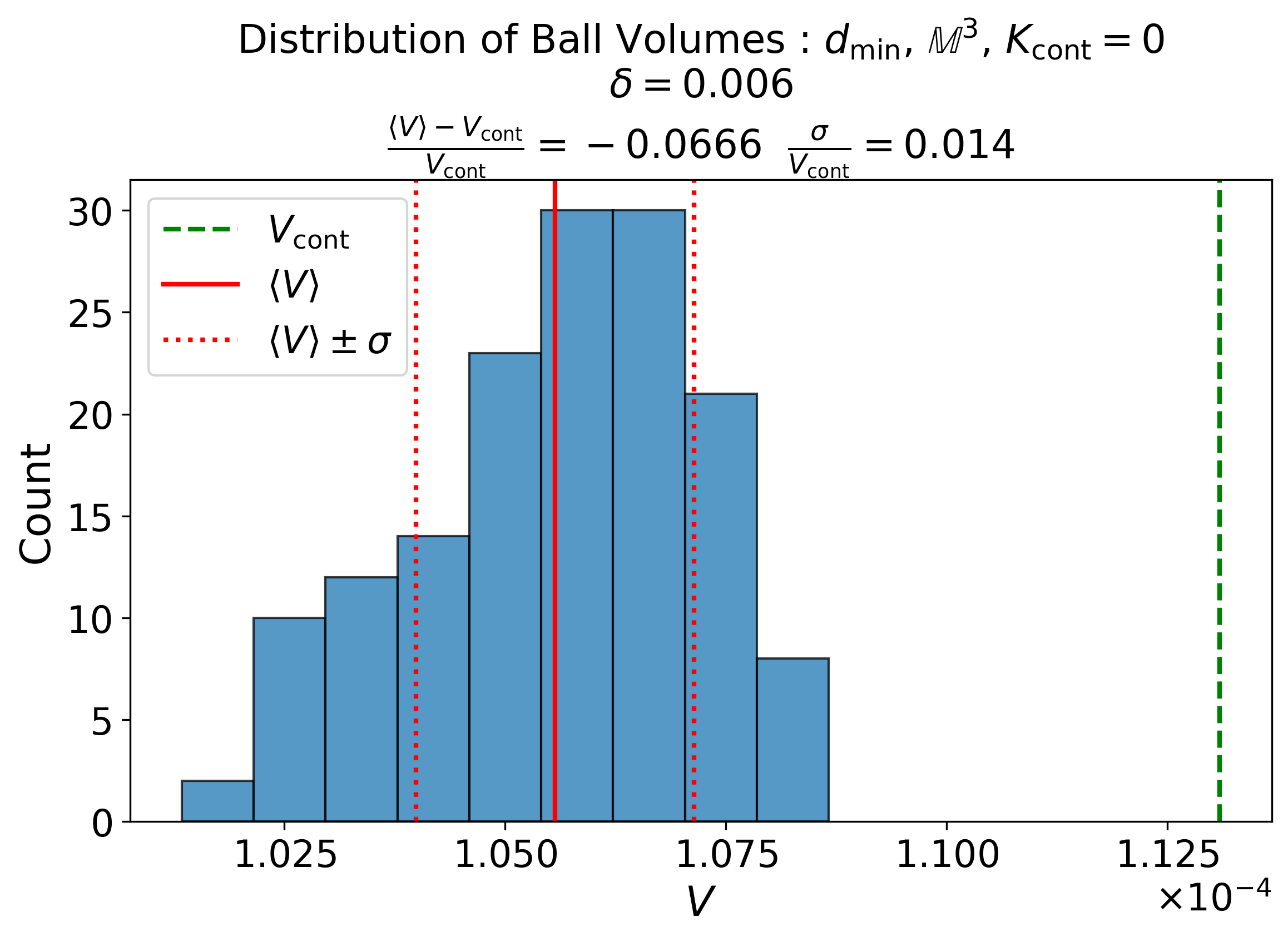}
	\qquad 
	\includegraphics[width=0.3\linewidth]{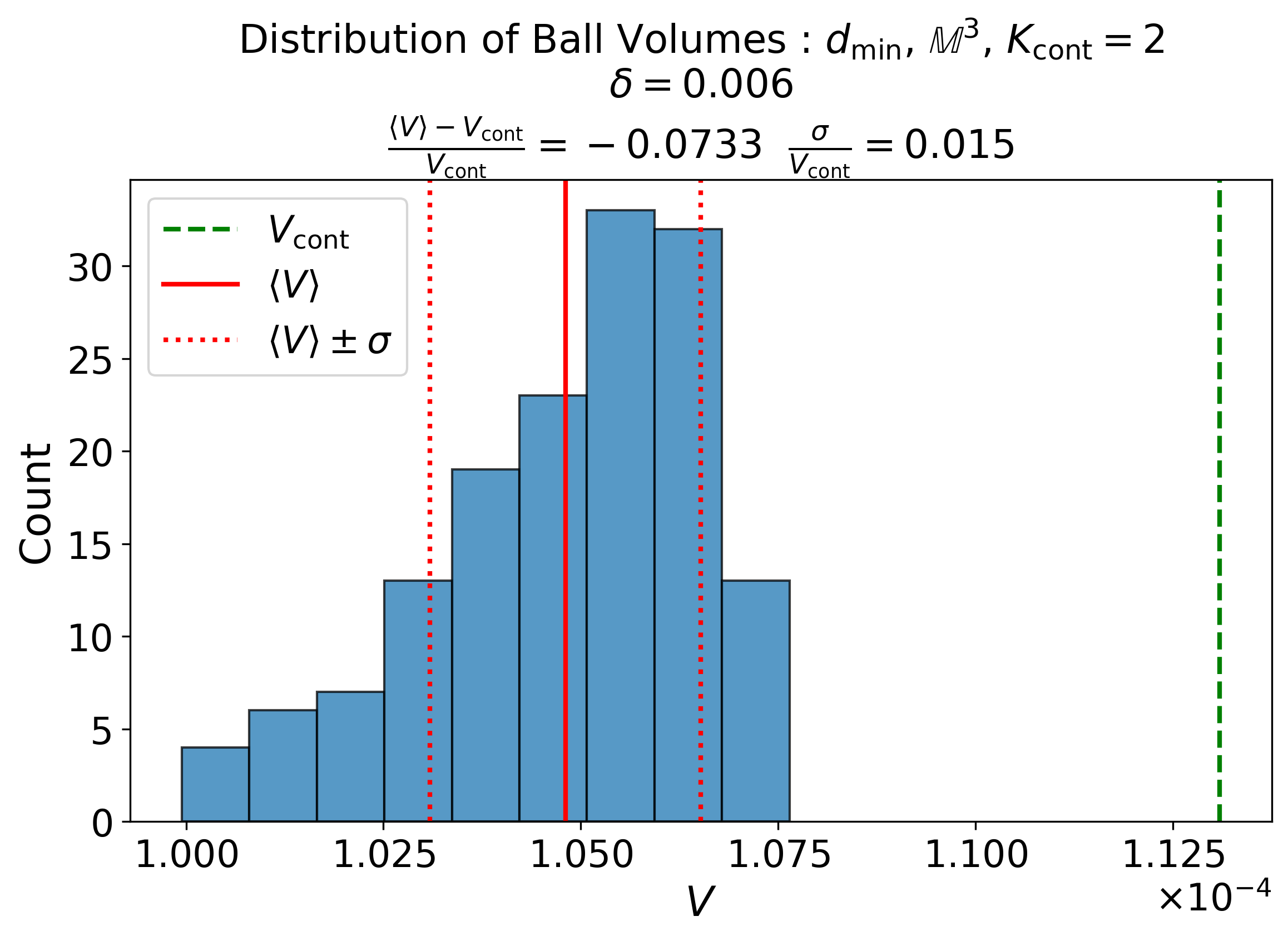}
	\includegraphics[width=0.3\linewidth]{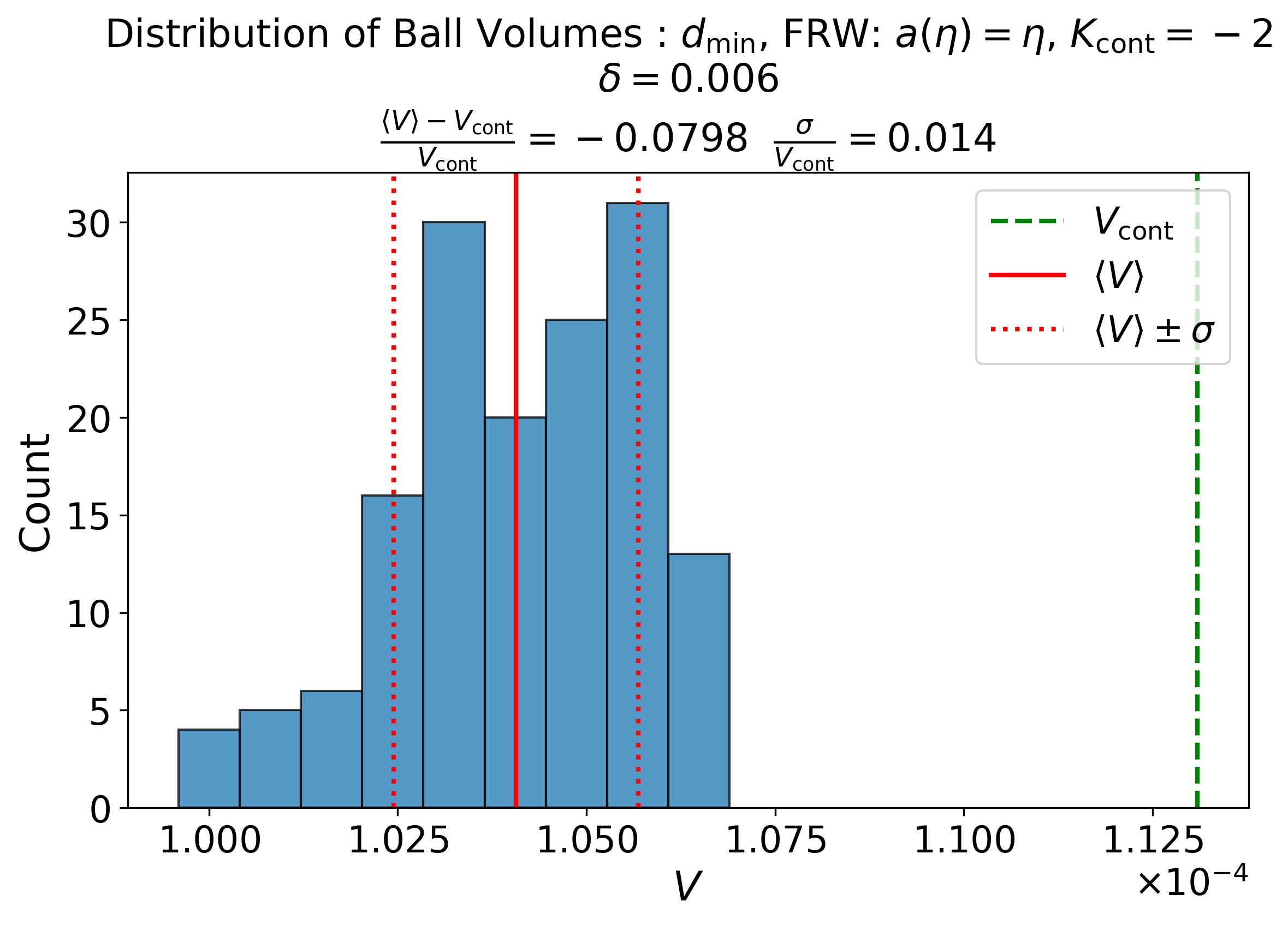}
	\qquad 
	\includegraphics[width=0.3\linewidth]{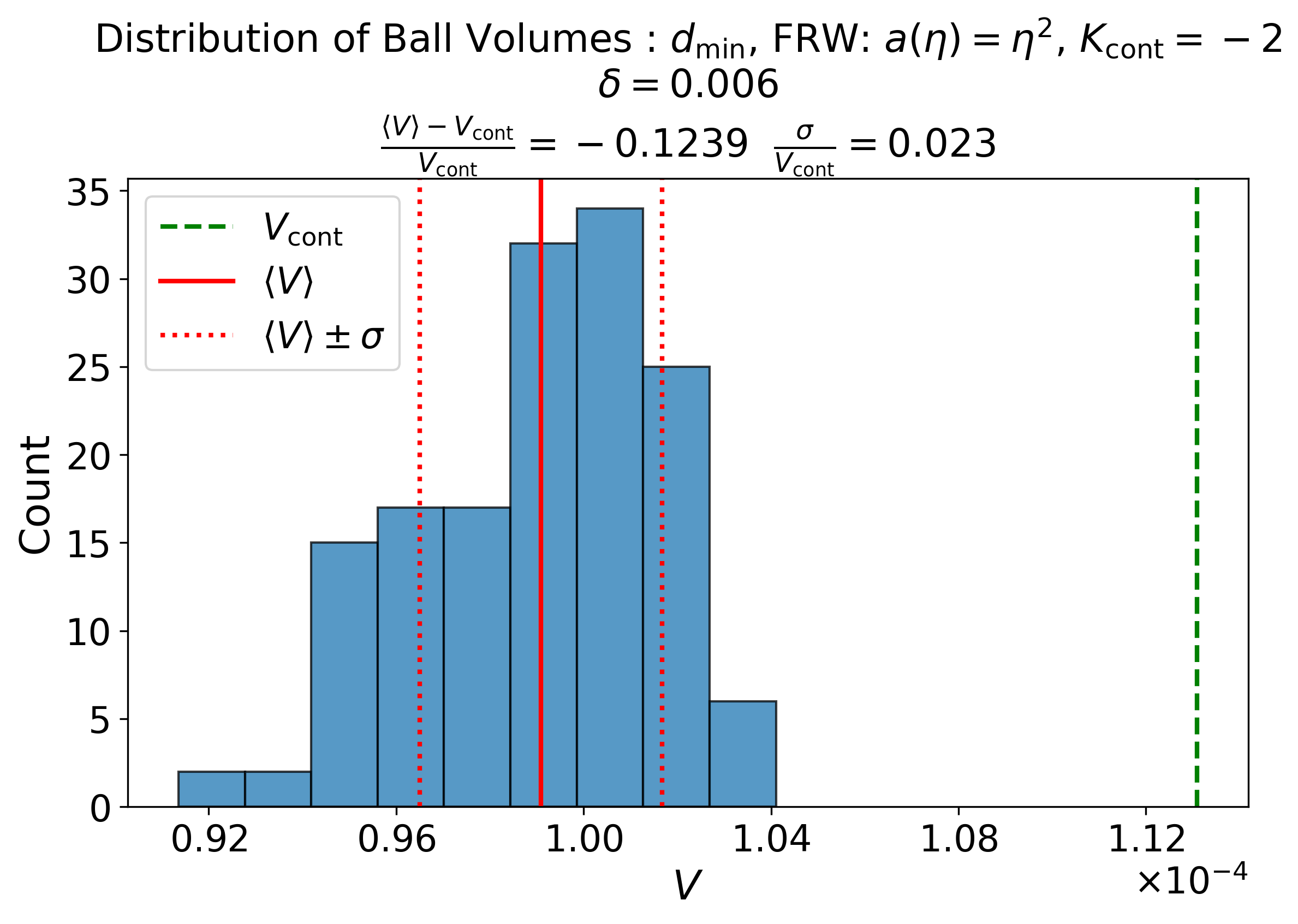}
	\includegraphics[width=0.3\linewidth]{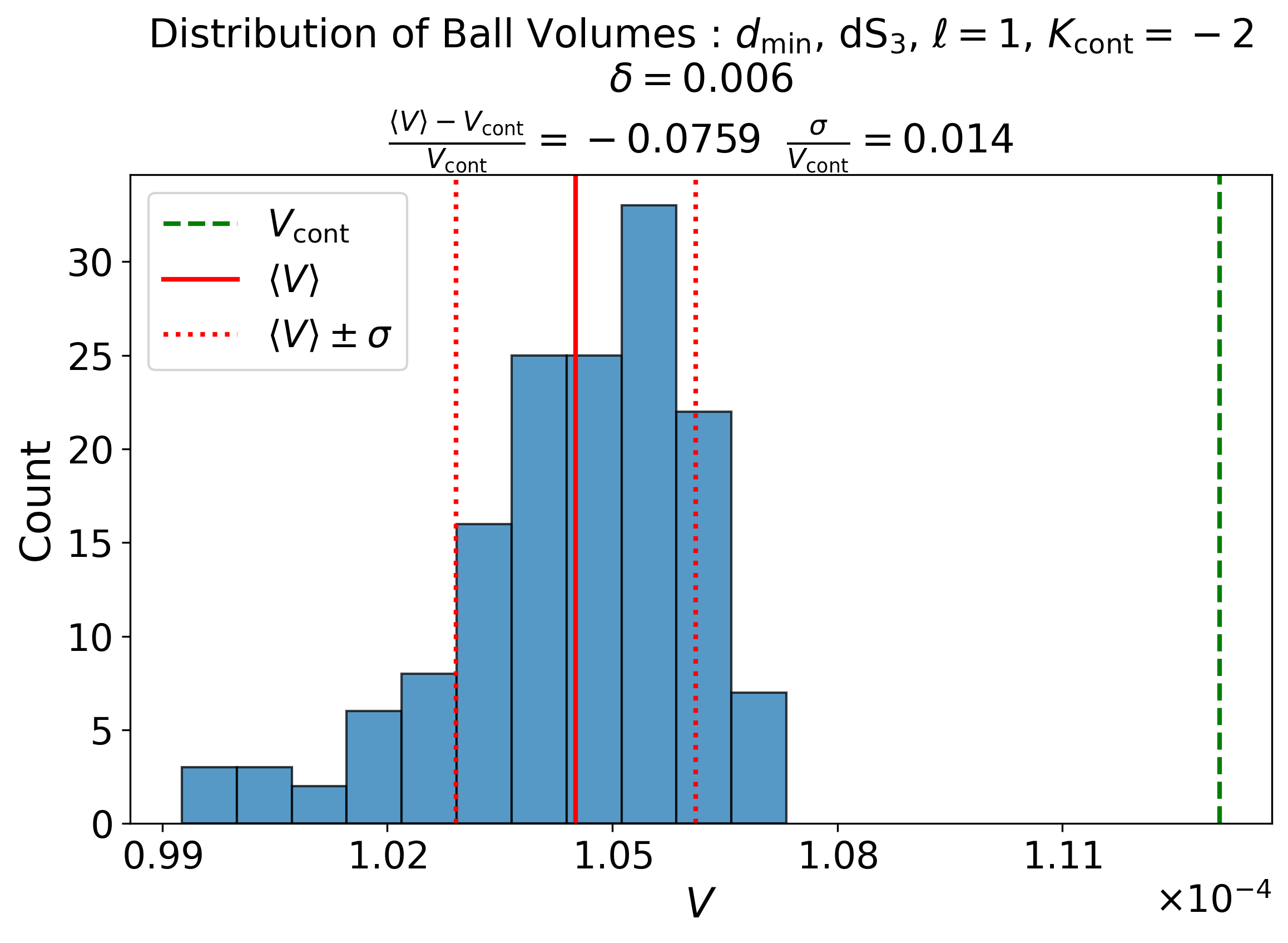}
	\qquad 
	\caption{Discrete volume estimations over $150$ samples of $\cB_\delta$  using $\dmin$.}
	\label{Voldmin.fig} 
\end{figure}

\begin{figure}[H] 
	\centering
	\includegraphics[width=0.3\linewidth]{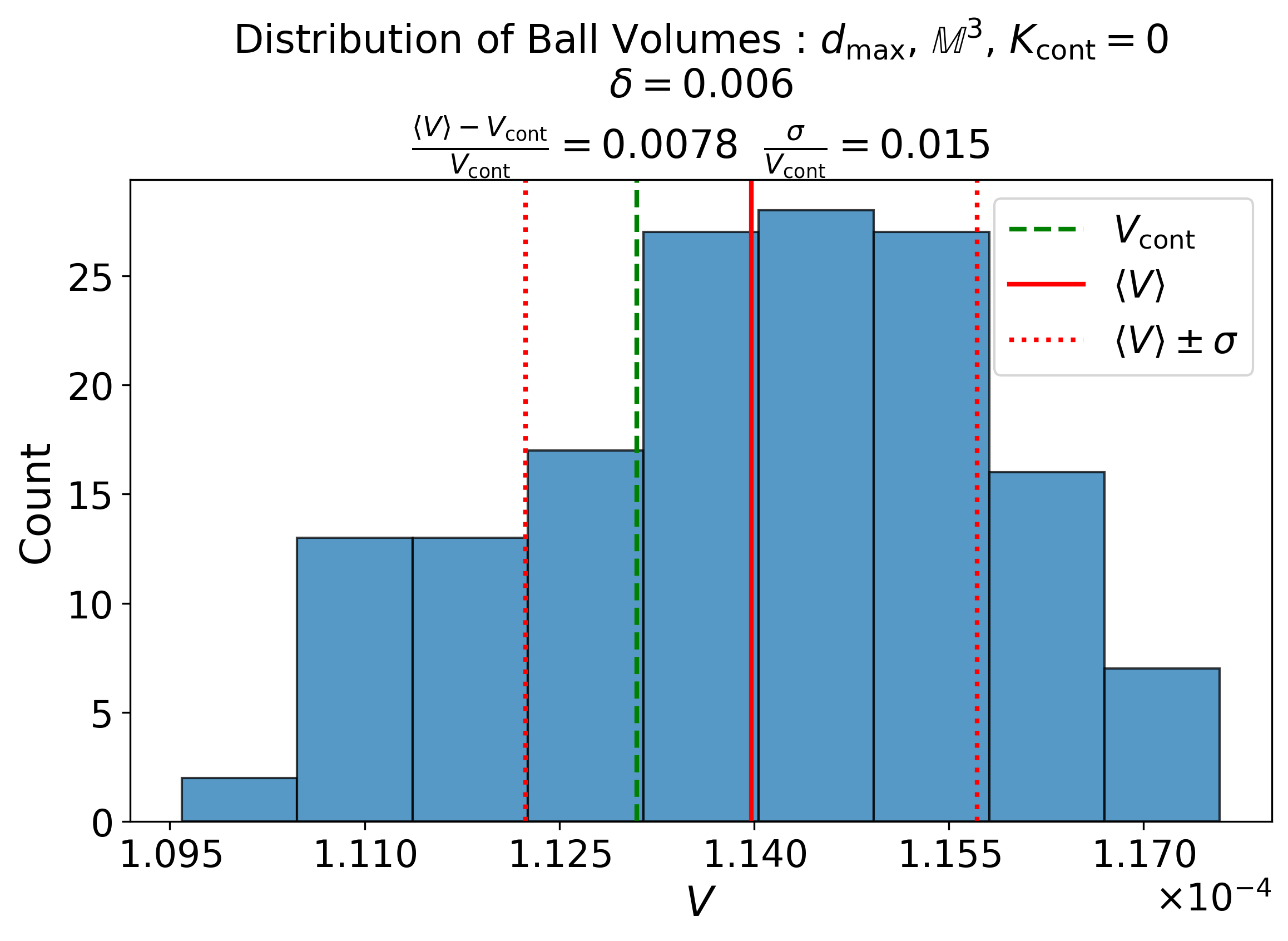}
	\qquad 
	\includegraphics[width=0.3\linewidth]{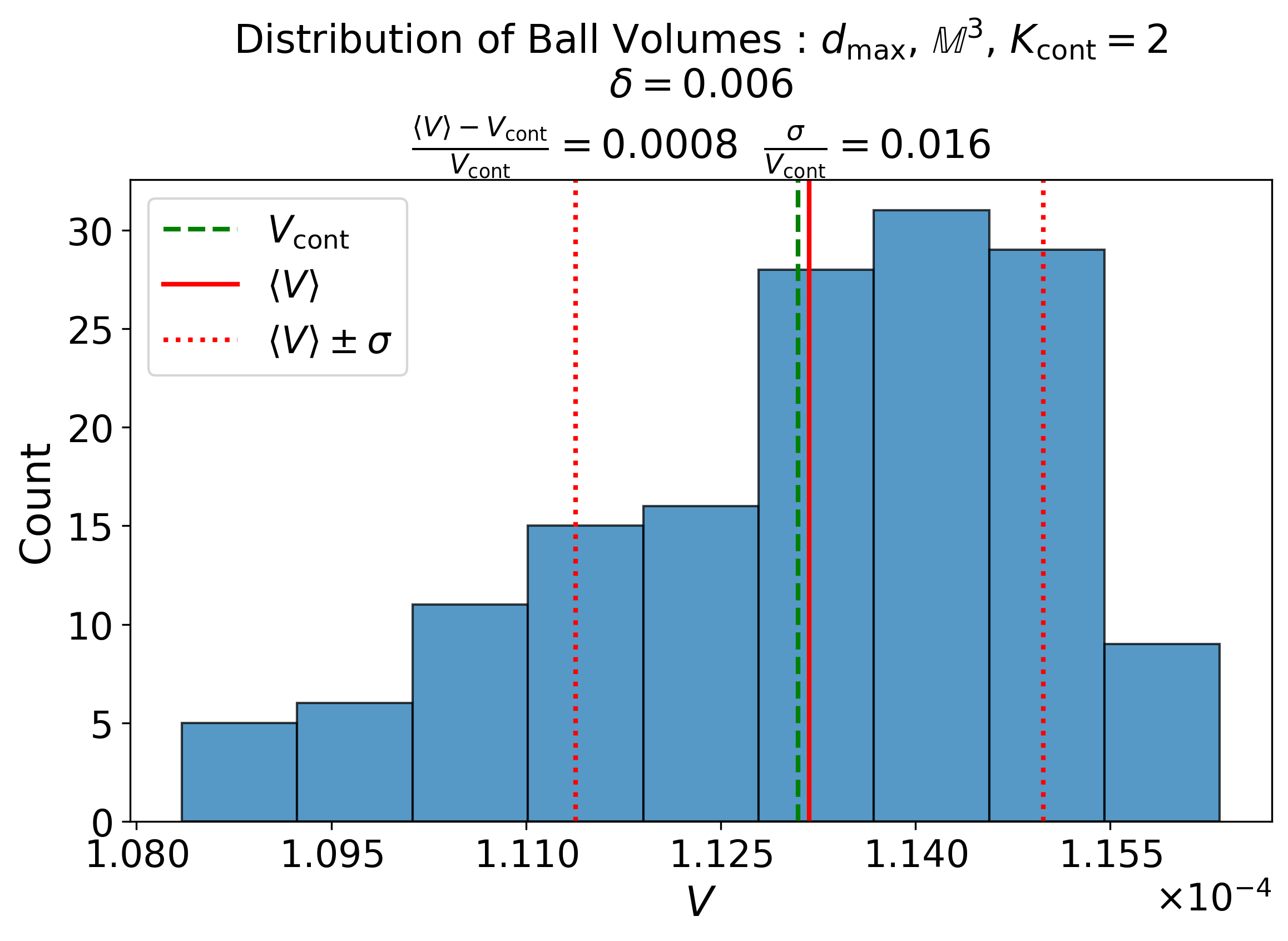}
	\includegraphics[width=0.3\linewidth]{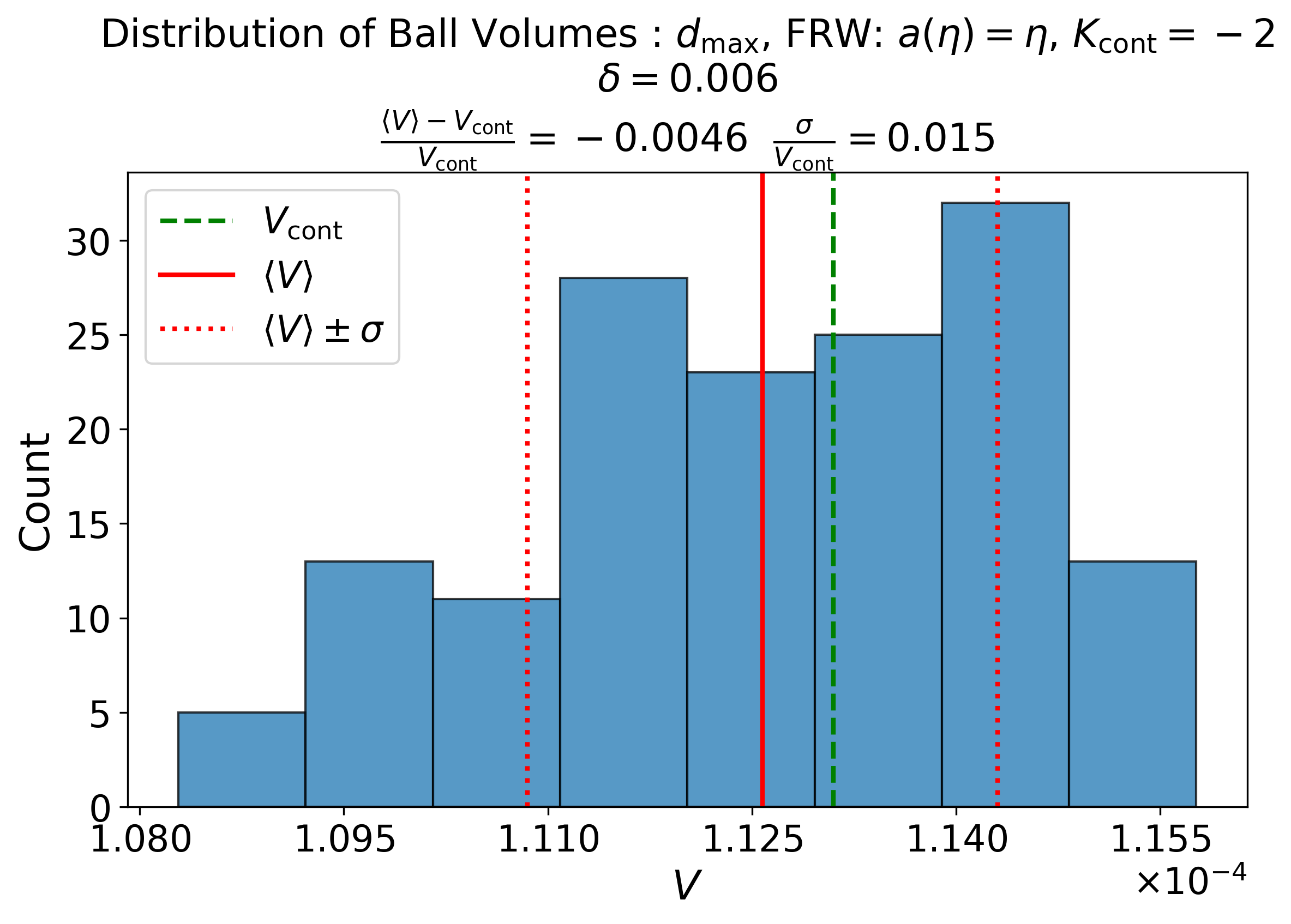}
	\qquad 
	\includegraphics[width=0.3\linewidth]{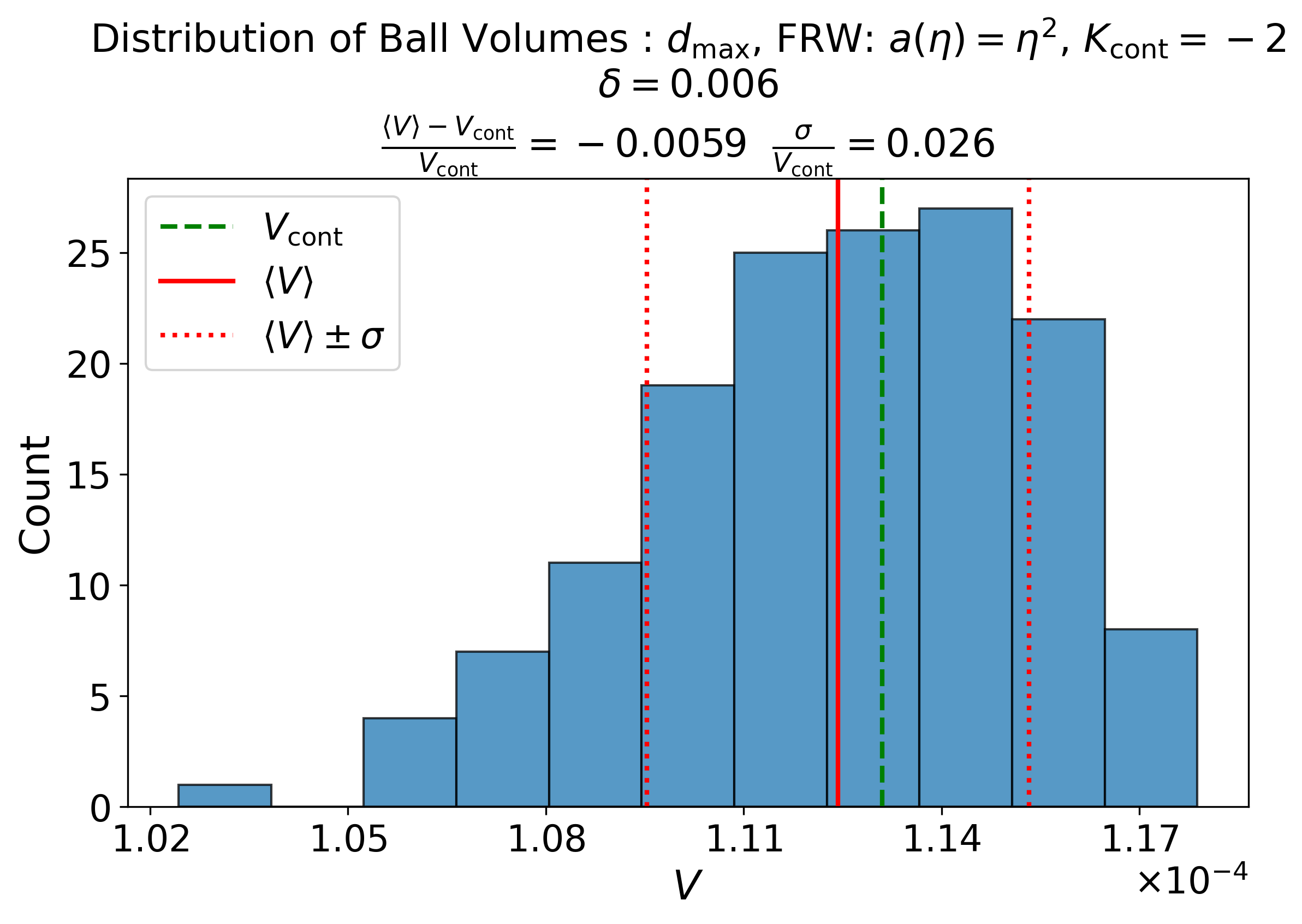}
	\includegraphics[width=0.3\linewidth]{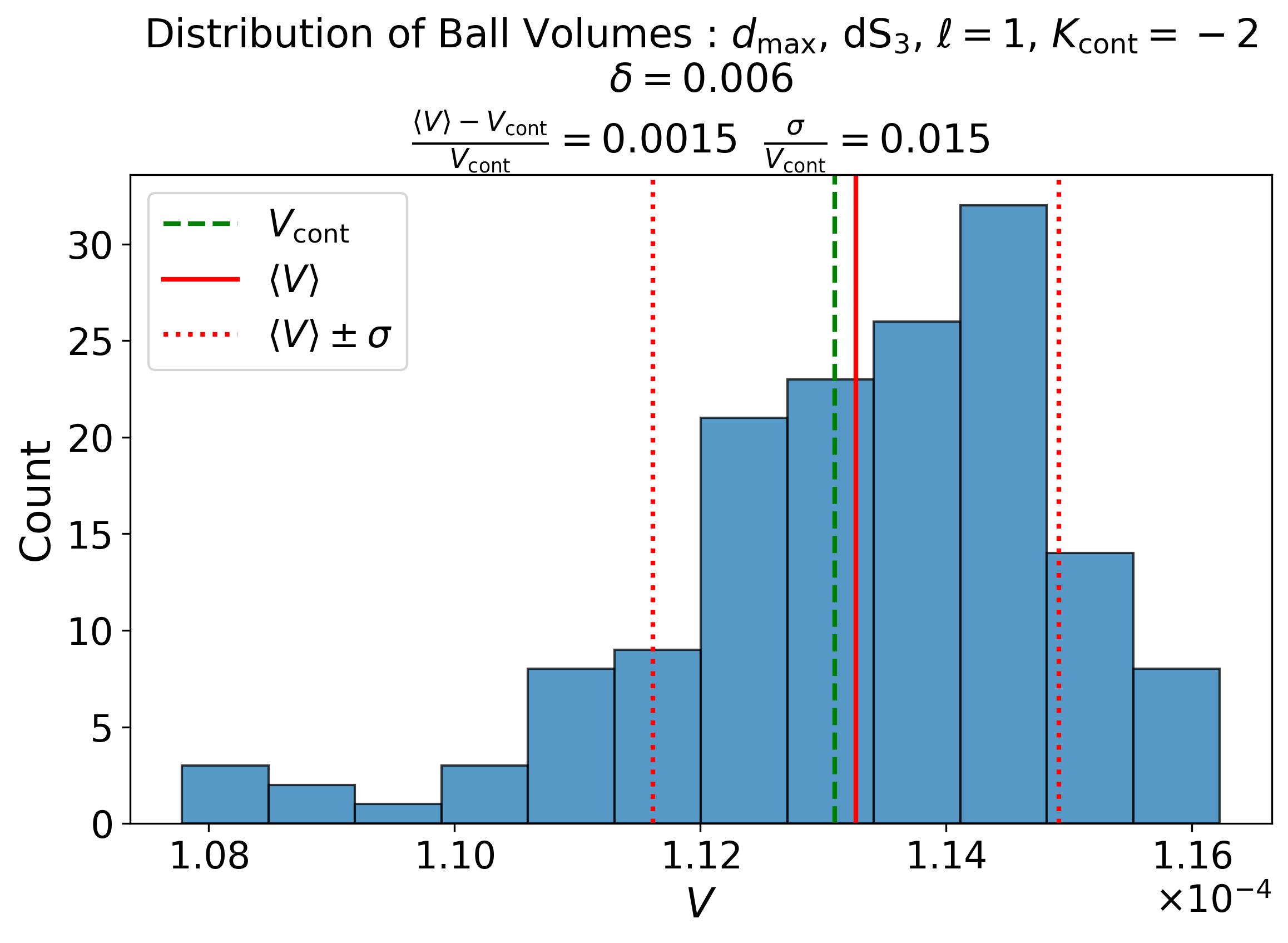}
	\qquad 
	\caption{Discrete volume estimations over $150$ samples of $\cB_\delta$  using $\dmax$.}
	\label{Voldmax.fig} 
\end{figure}

We calculate the volume $V \equiv \vol(\delta)$ of these open balls using Eqn. \eqref{eq:volestimator}, for a fixed ball radius $\delta = 0.006$, averaging over balls defined on $150$  centres using both $\dmin$ and $\dmax$.  The centers are chosen randomly on $\cA$ but away from the boundary to prevent edge effects.  We show the distribution of these volumes in Figs. \ref{Voldmin.fig}, \ref{Voldmax.fig}, using  $\dmin $ and $\dmax$, along with a comparison  with the continuum induced spatial volume $V_{\cont}$ of a  ball of radius $\delta$. We find that for $\dmin$  there is a systematic  underestimation in the discrete volume ranging from $6\%$ to $12\%$, while for  $\dmax$ not only is the distribution more centered about the continuum value, but  it  estimates it  more accurately,  with  errors within  {$0.8\%$}.  

\subsubsection{Induced Spatial Curvature Estimator} \label{ricci_num.ssec}

\begin{figure}[H]
	\centering
	\begin{subfigure}{0.3\textwidth}
		\includegraphics[width=\linewidth]{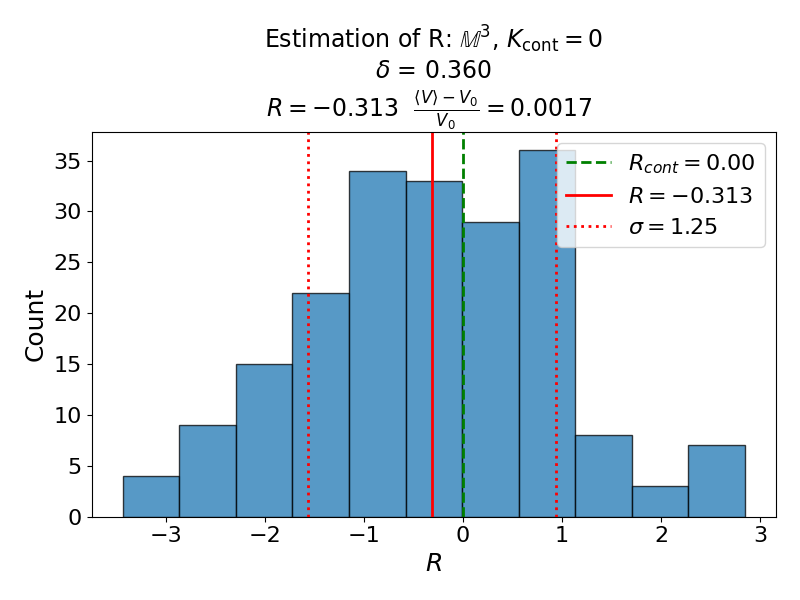}   
	\end{subfigure}
	\begin{subfigure}{0.3\textwidth}
		\includegraphics[width=\linewidth]{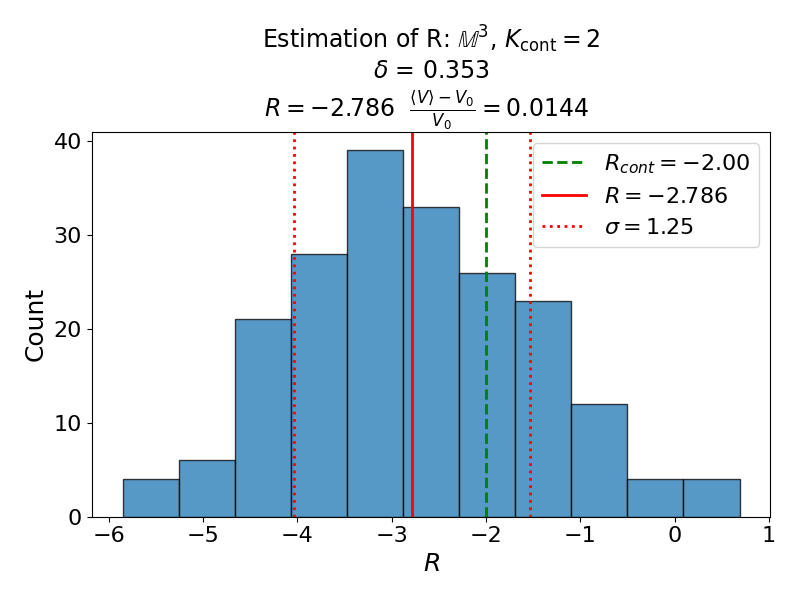} 
	\end{subfigure}
	\begin{subfigure}{0.3\textwidth}
		\includegraphics[width=\linewidth]{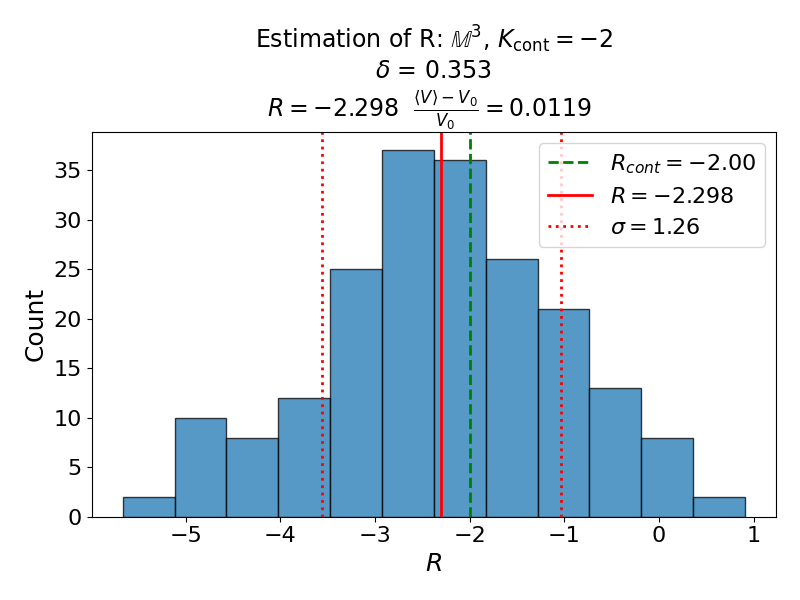} 
	\end{subfigure}
	\begin{subfigure}{0.3\textwidth}
		\includegraphics[width=\linewidth]{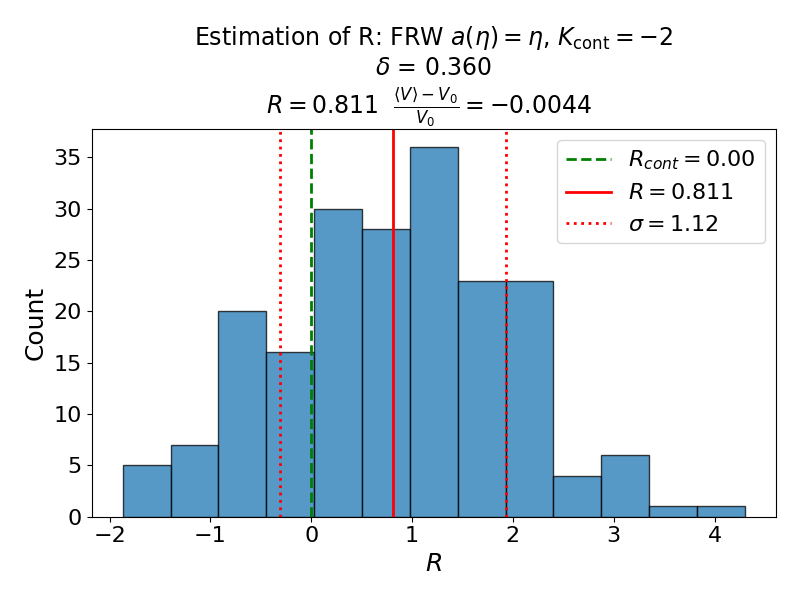} 
	\end{subfigure}
	\begin{subfigure}{0.3\textwidth}
		\includegraphics[width=\linewidth]{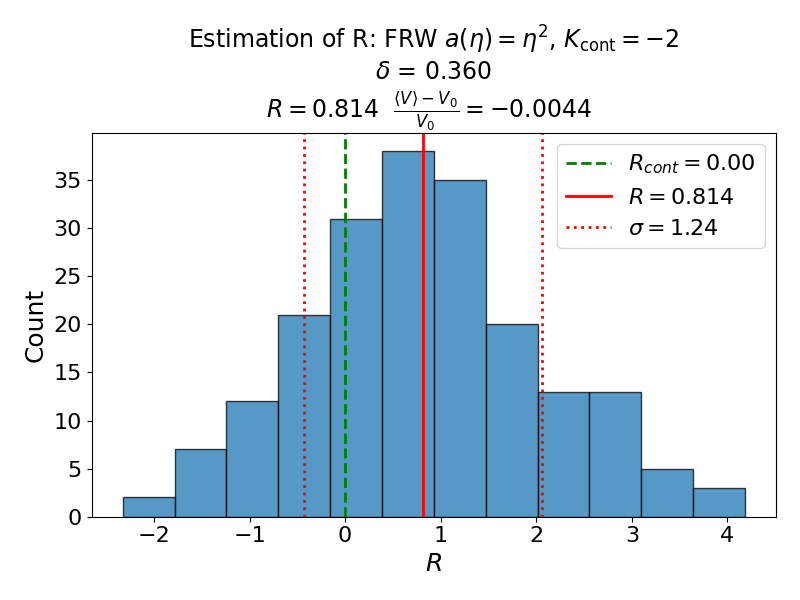} 
	\end{subfigure}
	\begin{subfigure}{0.3\textwidth}
		\includegraphics[width=\linewidth]{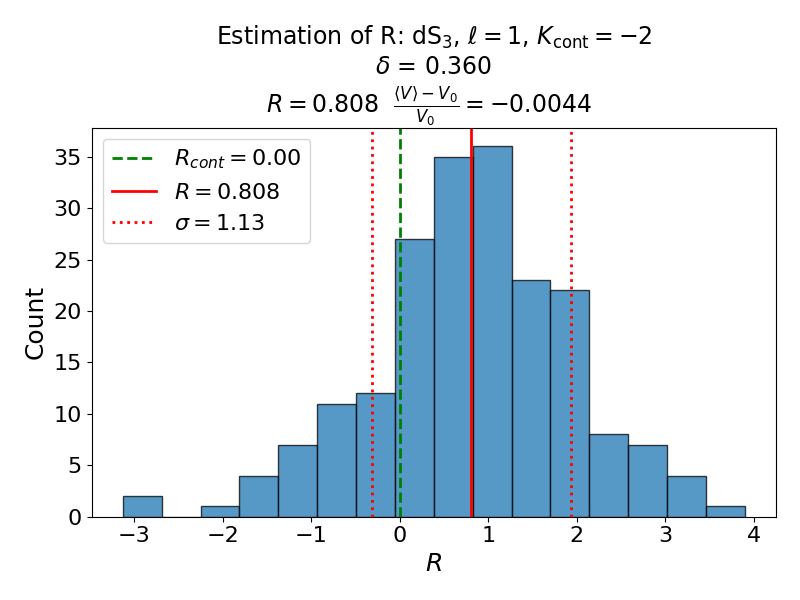} 
	\end{subfigure}
	\caption{Estimation of R using a continuum ball radius for the various geometries. These simulations were carried out at a density of $\rho \sim 6.8 \times 10^6$ and averaged over $200$ realizations.}
	\label{R_spatial.fig}
\end{figure}

In this section, we obtain estimates of the induced spatial Ricci scalar, from sprinklings into a cylindrical region or \enquote{collar neighbourhood} of $\Sigma$,  with an open ball of radius $\delta$ as the base. This value of $\delta$ is the continuum value of the radius of the sprinkling region. We use this value of $\delta$ along with the volume estimations calculated using $|\cA|$ in Eqn. \eqref{eq:curvestimator}, to calculate $R$. The simulations are carried out at a sprinkling density $\rho \sim 6.8 \times 10^6$ for a ball radius $\delta \sim 0.36$, and the curvature distributions are acquired for $200$ sprinklings. Fig. \ref{R_spatial.fig} shows the distributions of $R$ across sprinklings and the mean values obtained. These estimations are in reasonable agreement with the continuum, but have errors of $15\% - 39\%$ in the cases where $\Sigma$ has non-zero intrinsic curvature.  For dS and FRW spacetimes, where $\Sigma$ has zero intrinsic curvature, the estimates of $R$ are larger than that of $\mink^3, K=0$.

In these simulations we have used the  $\dcont=0.36$ for $\delta$, rather than  $\dmax$,  since  from Figs.  \ref{largedistancedmindmaxdcont3d.fig} and \ref{binnedsymmetriclarged3d.fig}, $\dmax$ estimates $\dcont = 0.036$ within a percentage error for all geometries.  However, it is important to estimate the cumulative errors in  $R$ is since it is itself determined by $\vol(\delta)=V$, and its fluctuations, and also by $\dmax$ and its fluctuations.  A simple calculation shows that this error is  approximately  as the sum of the error in  $V$ and  twice that of the error in  $\dmax$.

\subsubsection{Estimator for the trace of the Extrinsic Curvature}\label{k.ssec} 

We now use the construction proposed in \cite{bdjs} to compute the trace of the extrinsic curvature. As discussed in Section \ref{K.ssec} we can do this construction intrinsically by starting with  $\cA$, and  constructing  layers the $\cA_k^\pm$ starting from $\cA$.   However,   for simplicity we have used  $\Sigma$ to separate  the causal set into its future and its past as in \cite{bdjs}.   Because of the  layering, moreover, it is more  appropriate to  use a \enquote{collar neighbourhood} of $\Sigma$ rather than a  causal diamond. We thus consider cylindrical regions of the same set of spacetimes we have considered so far, to generate the causal sets. 

\begin{figure}[H]
	\centering
	\includegraphics[width=0.3\linewidth]{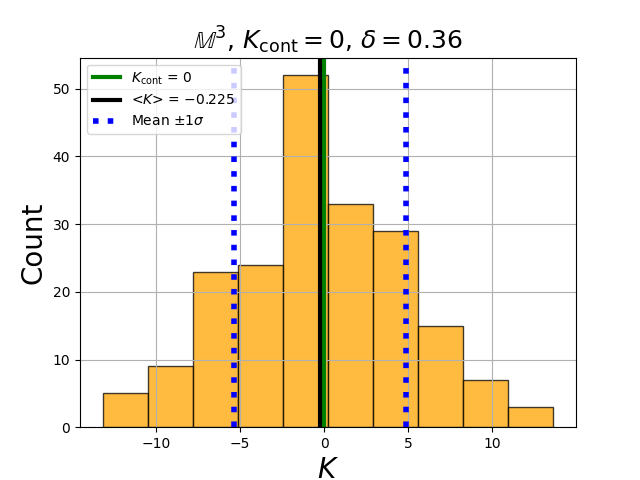}
	\includegraphics[width=0.3\linewidth]{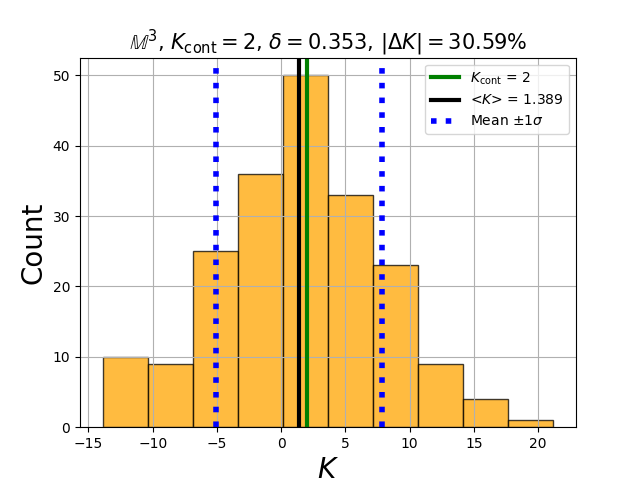}
	\includegraphics[width=0.3\linewidth]{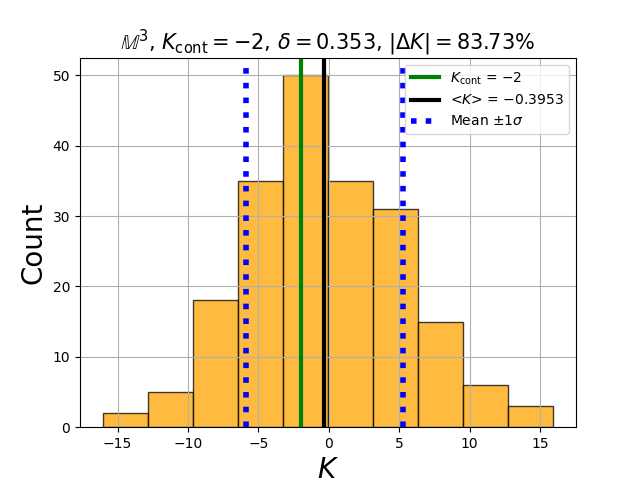}
	\includegraphics[width=0.3\linewidth]{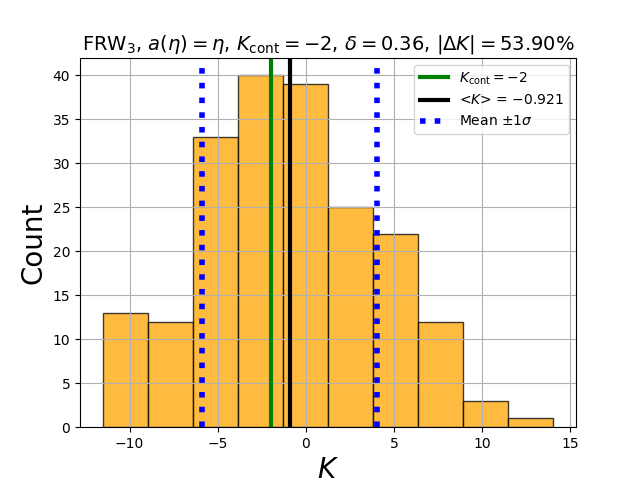}
	\includegraphics[width = 0.3\linewidth]{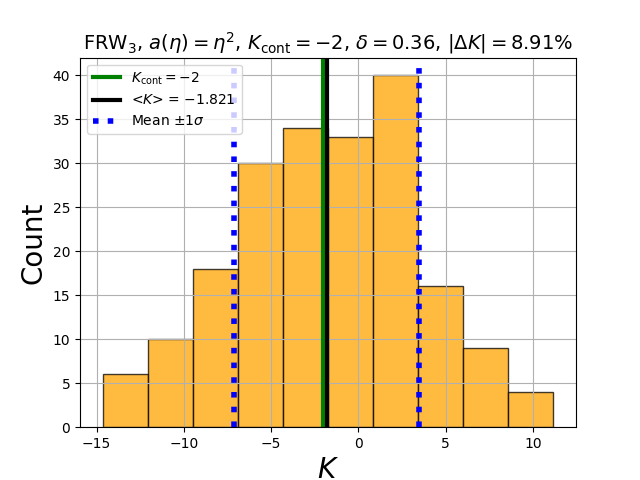}
	\includegraphics[width = 0.3\linewidth]{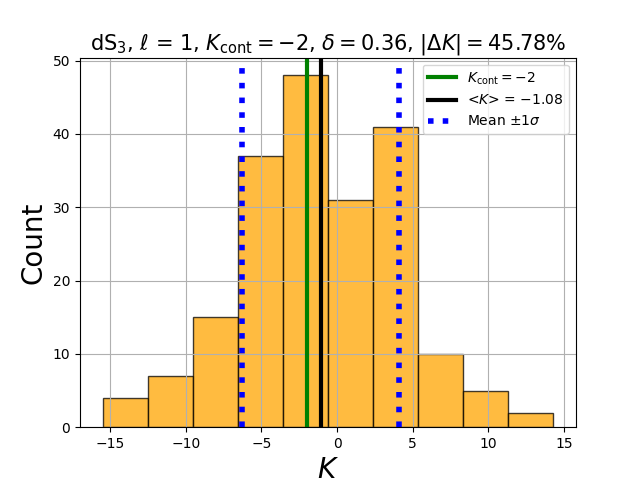}
	\caption{Distribution for  $K$ for all geometries computed using two layers in  either the past or the future of  $\cA$ using 200 sprinklings. $\Sigma$ is a ball of radius $\delta \sim 0.36$. The density of the sprinkled points in all cases is $\rho \sim 6.8 \times 10^6$}
	\label{K_2layers.fig}
\end{figure}

\begin{figure}[H]
	\centering
	\includegraphics[width=0.3\linewidth]{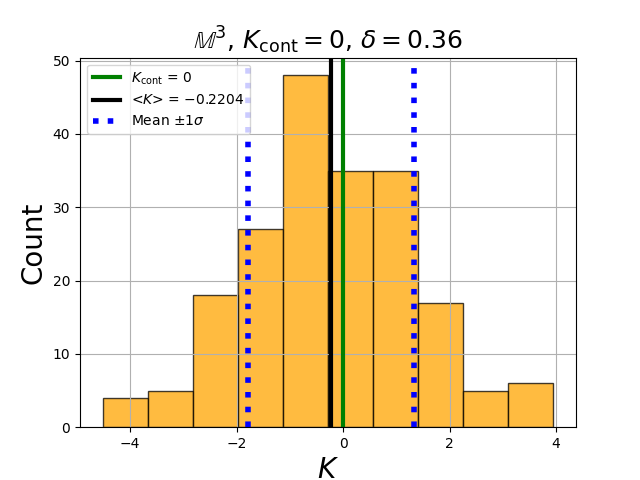}
	\includegraphics[width=0.3\linewidth]{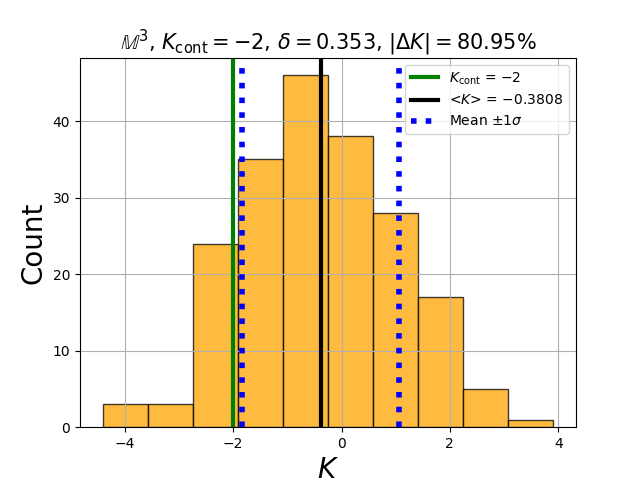}
	\includegraphics[width=0.3\linewidth]{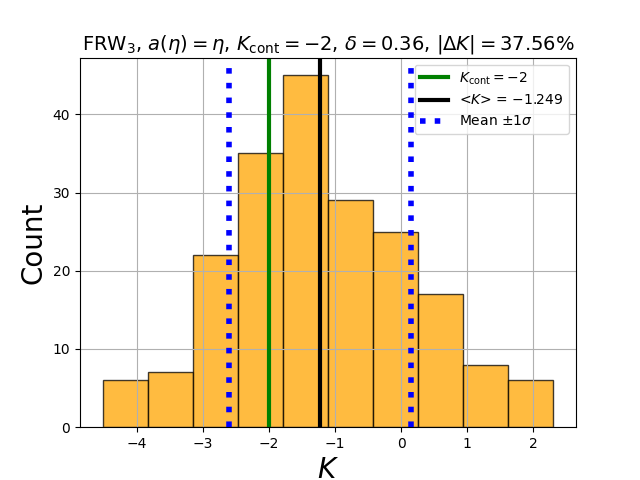}
	\includegraphics[width = 0.3\linewidth]{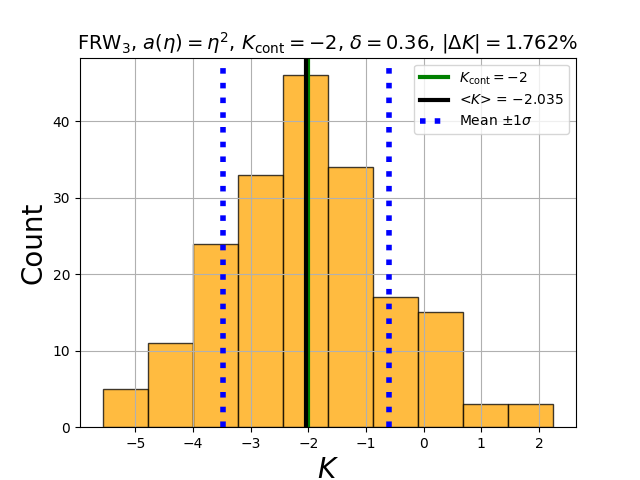}
	\includegraphics[width = 0.3\linewidth]{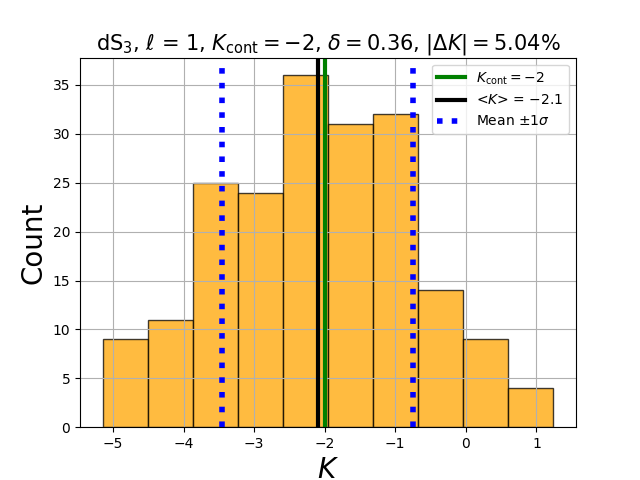}
	\caption{Distribution for $K$ for all geometries computed using two layers from one in the past and the other in the future of  $\cA$ using 200 sprinklings. $\Sigma$ is a ball of radius $\delta \sim 0.36$. The density of the sprinkled points in all cases is  $\rho \sim 6.8 \times 10^6$.}
	\label{K_2layers_symmetric.fig}
\end{figure}

We consider $\Sigma$ to be a ball of radius $\delta \sim 0.36$, and take  $\rho \sim 6.8 \times 10^6$. 
We use the simplest set of estimators,  Eqn. \eqref{eq: Ktwolayers} of $K$.   We considers two layers either to the future or the past of $\Sigma$ or one to the future and one to the past.  Fig. \ref{K_2layers.fig} shows the distribution in $K$ over  200 sprinklings. The estimates for Case 1(b) show the largest error in the mean value. In Fig. \ref{K_2layers_symmetric.fig} we display the distribution of $K$ computed for 200 sprinklings using two layers: one to the future and one to the past of $\Sigma$. Again, with Case 1(b) we observe a large error in the mean value. However, for the remaining cases we observe a noticeable decrease in the error, especially with Case 2 and Case 3(b) with less than $5.5\%$ error in their mean values. 

One of the reasons for these large errors could be precisely the choice of these low values of $k=0$  and $k=1$. These were chosen for numerical simplicity. However, since the elements of  $\cA_1^+$ for example have only one element in their past, upto and including $\cA$, one would expect that $|\cA_1^+|$ has large fluctuations. Even if we were to choose just two layers, it would be preferable to use larger $k$  values since the relative error  for a discrete  volume  $k$ region decreases  as $\frac{1}{\sqrt{k}}$.     However, due to computational constraints, in this work we have only chosen  $k=0, 1$.  

\subsubsection{Estimator for the Gauss-Codazzi relation}  

We can now insert the numerical simulations for the induced spatial curvature $R$ and the extrinsic curvature $K$ into the traced form of the Gauss-Codazzi formula, for the constant curvature spacetimes of Case 1 $\mink^3$ and Case 2 $\mathrm{dS}_3$. 

\begin{figure}[H]
	\centering
	\includegraphics[width = 0.32\linewidth]{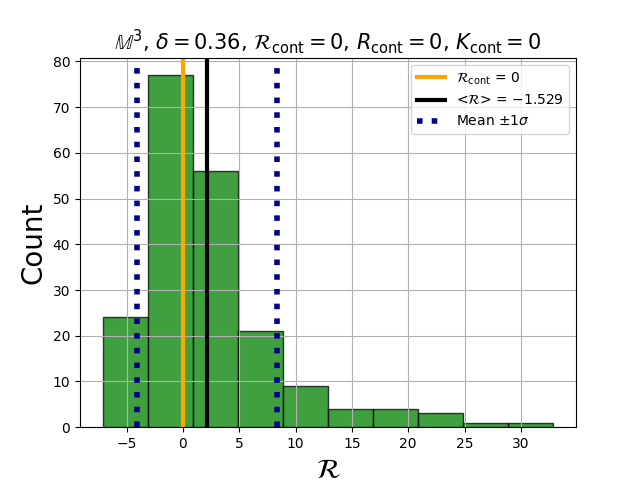}
	\includegraphics[width = 0.32\linewidth]{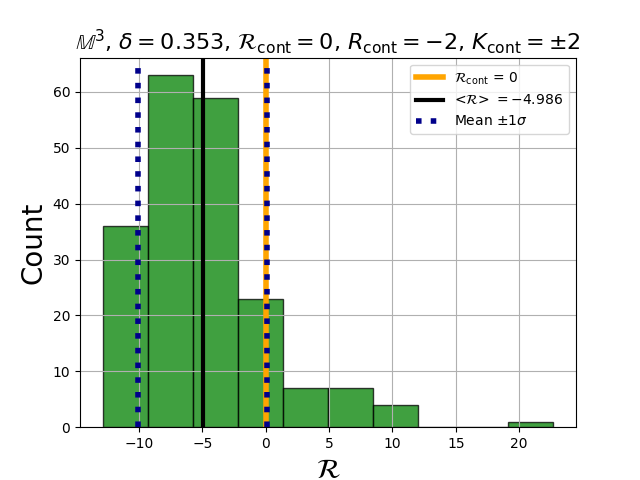}
	\includegraphics[width = 0.32\linewidth]{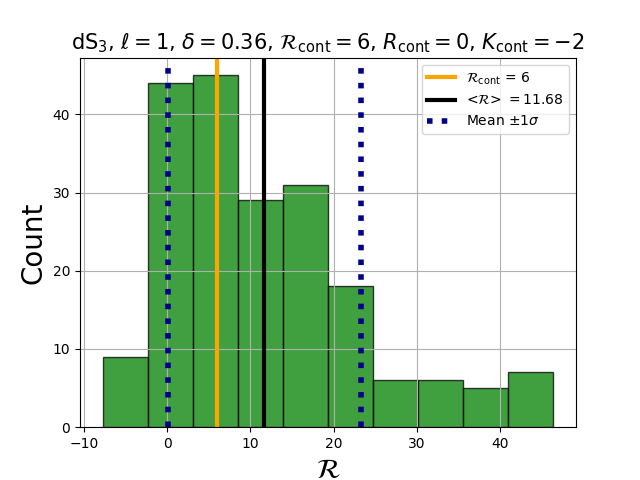}
	\caption{Distribution for the spacetime curvature $\mathcal{R}$ computed using the traced form of the Gauss-Codazzi equation for constant curvature spacetimes Case 1 and Case 2 using 200 sprinklings. For all cases, $\delta \sim 0.36$. The distribution of the extrinsic curvature $K$ used to compute $\mathcal{R}$ is computed using one layer to the future and one to the past of $\Sigma$ as displayed in Fig. \ref{K_2layers_symmetric.fig}. The density for all cases is  $\rho \sim 6.8 \times 10^6$. }
	\label{GC_R_spacetime.fig}
\end{figure}

In Fig. \ref{GC_R_spacetime.fig} we display the distributions of the spacetime curvature $\mathcal{R}$ over 200 sprinklings, again with $\delta \sim 0.36$ and $\rho \sim 6.8 \times 10^6$. In order to insert the estimate for $K$ we have two choices as seen in Fig. \ref{K_2layers.fig} and Fig. \ref{K_2layers_symmetric.fig}. We use the latter which gives a better distribution and estimation for $\mathcal{R}$ than when the former choice is used. However, the estimation is overall weak, perhaps attributed to the errors in both $R$ and $K$. 

\section{Discussion}\label{discussion.sec}

Continuum-like causal sets are known for their non-locality.  This means that $\cA$ is less like a Cauchy hypersurface than a Cauchy \enquote{sieve}  -- a large number  of boosted link relations are not  mediated by elements in $\cA$, but pass \enquote{through} it.  It  would therefore seem impossible to encode initial data on $\cA$, since it is not strictly a summary of its past, unlike its continuum counterpart $\Sigma$, in a globally hyperbolic spacetime.    On the other hand, we do expect that since the  causal set is approximated by  the continuum spacetime, that the initial value construction  of GR should emerge at  scales much larger than the discreteness scale.  One could argue that the  boosted links do not contribute significantly to the  loss of initial data, but this heuristic if correct, should be substantiated by estimates of the amount of  violation.  

In this work we begin with an estimation of the  trace form of the  Gauss-Codazzi relation for a limited class of geometries.  Moreover, as we have pointed out, for such initial continuum vacuum data  we can define the simplified initial value constraints on a thickened inextendible antichain which is approximated by the Cauchy hypersurface $\Sigma$.  While our simulations are limited in their accuracy, our proposal  is a  tentative first  step in estimating  quantum-induced  violation of classical predictability in general relativity.

\section*{Acknowledgements: }  SS was supported in part by the ANRF MATRICS grant, MTR/2023/000831 as well as the WISER
Indo-German grant, IGSTC/WISER 25/P124-SS5876-AE5909/64/2025-26. She would like to thank Astrid Eichhorn  for discussions during the early stages of this work. We acknowledge National Supercomputing Mission (NSM) for providing computing
resources of ‘PARAM UTKARSH’ at CDAC Knowledge Park Bangalore, which is implemented
by C-DAC and supported by the Ministry of Electronics and Information Technology (MeitY)
and Department of Science and Technology (DST), Government of India. 
\appendix 
\section{Distance Plots from Section \ref{sil.ssec}}  \label{extrafigs.app} 
This section contains the remaining Figs. from Section \ref{sil.ssec} that show the behaviour of the distance function using $\dmin$ and $\dmax$ for different choices of $\dcont$ as well as $\las$.    

\begin{figure}[H]
	\begin{center}
		\begin{subfigure}{.24\textwidth}
			\includegraphics[width=\linewidth]{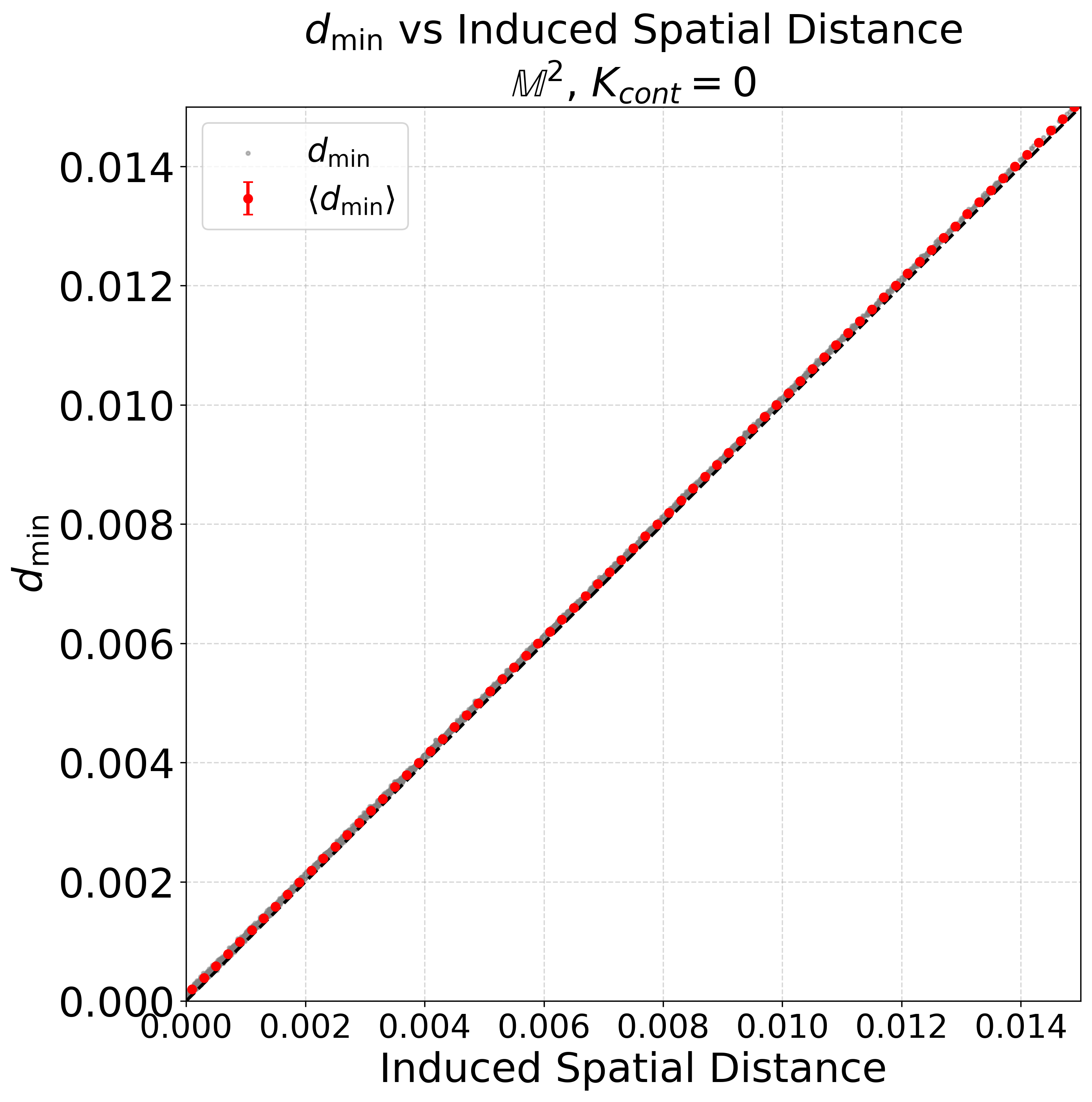} 
		\end{subfigure}
		\begin{subfigure}{.24\textwidth}
			\includegraphics[width=\linewidth]{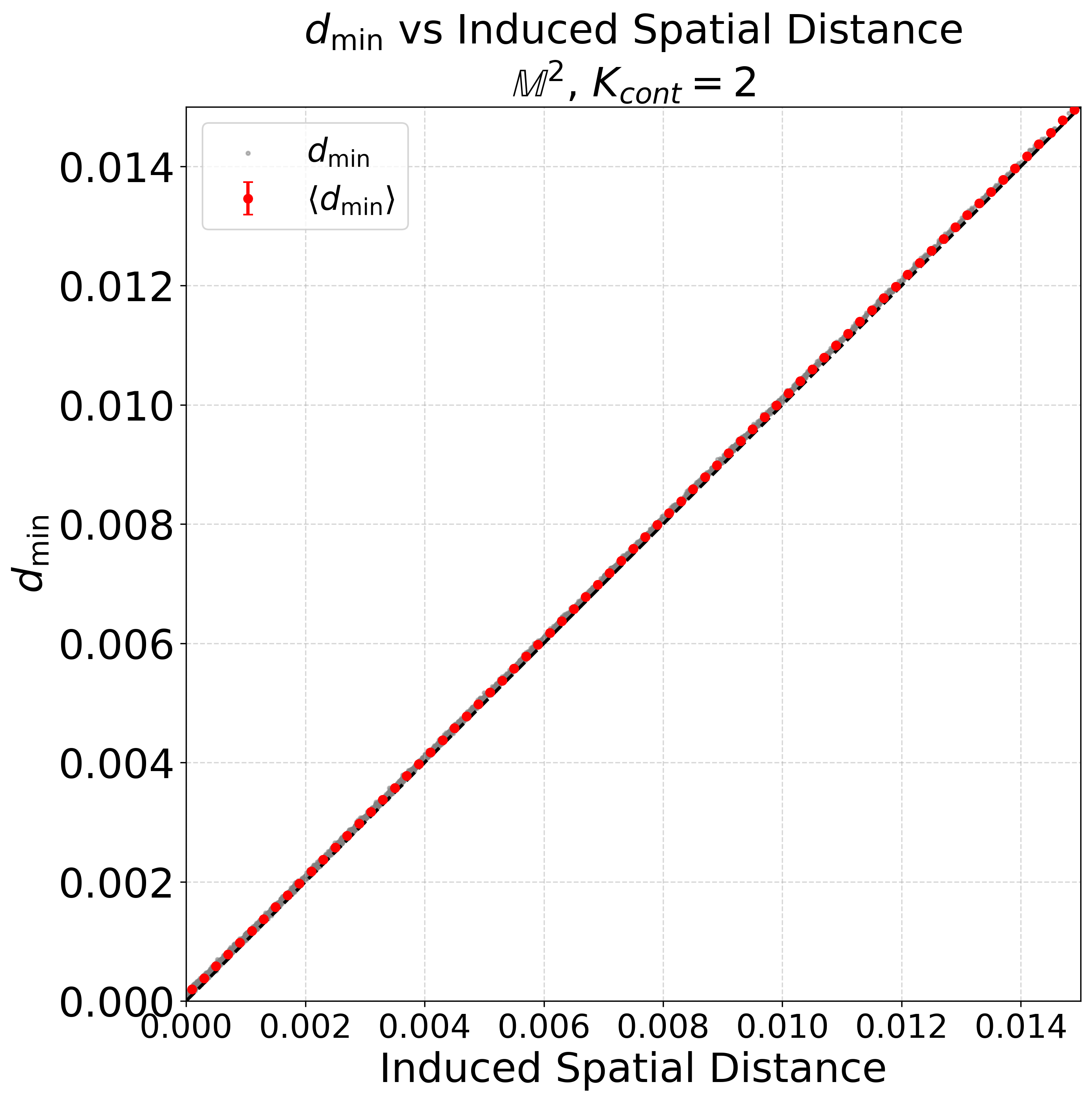} 
		\end{subfigure}
		\begin{subfigure}{.24\textwidth}
			\includegraphics[width=\linewidth]{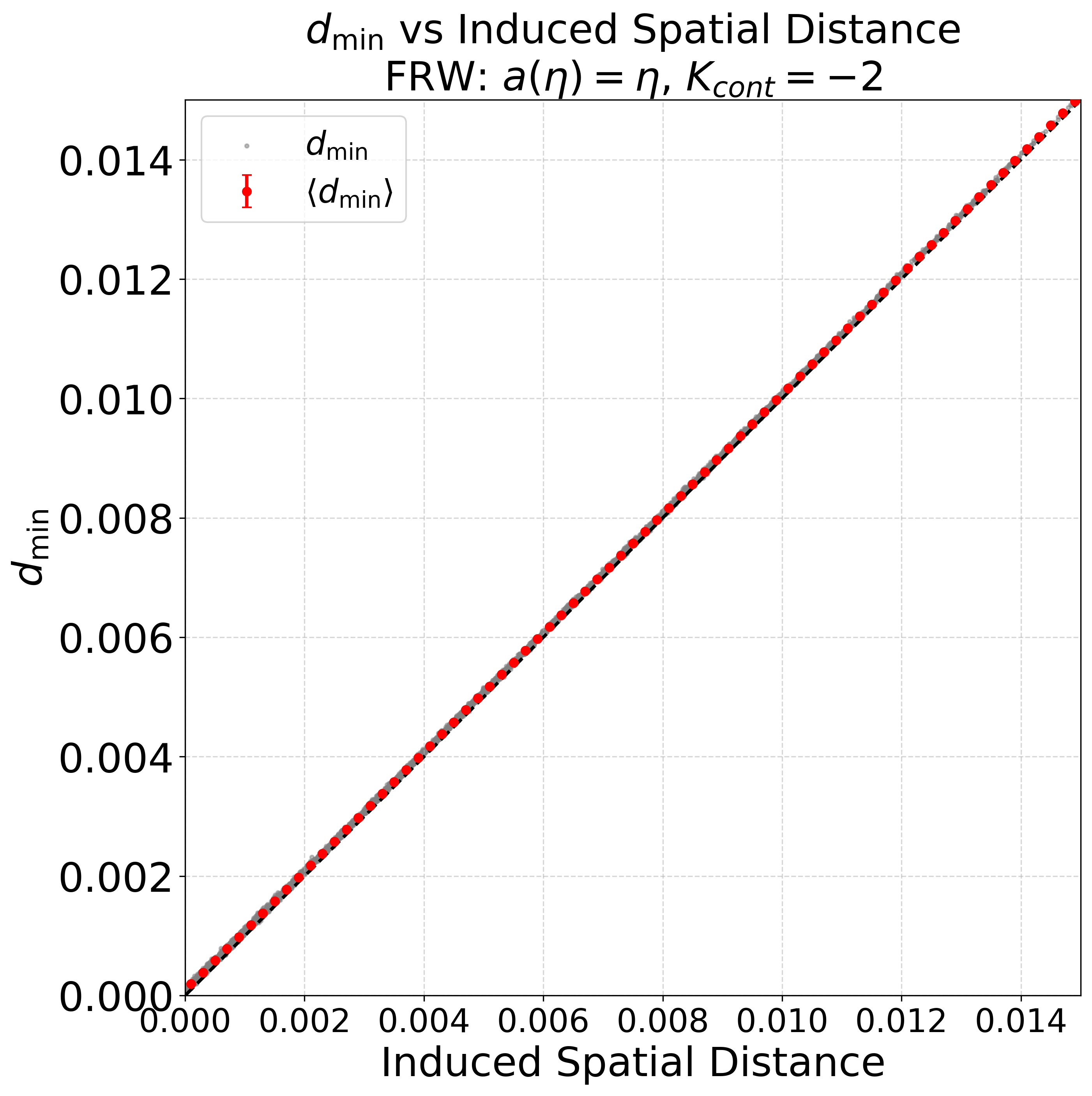} 
		\end{subfigure}
		\begin{subfigure}{.24\textwidth}
			\includegraphics[width=\linewidth]{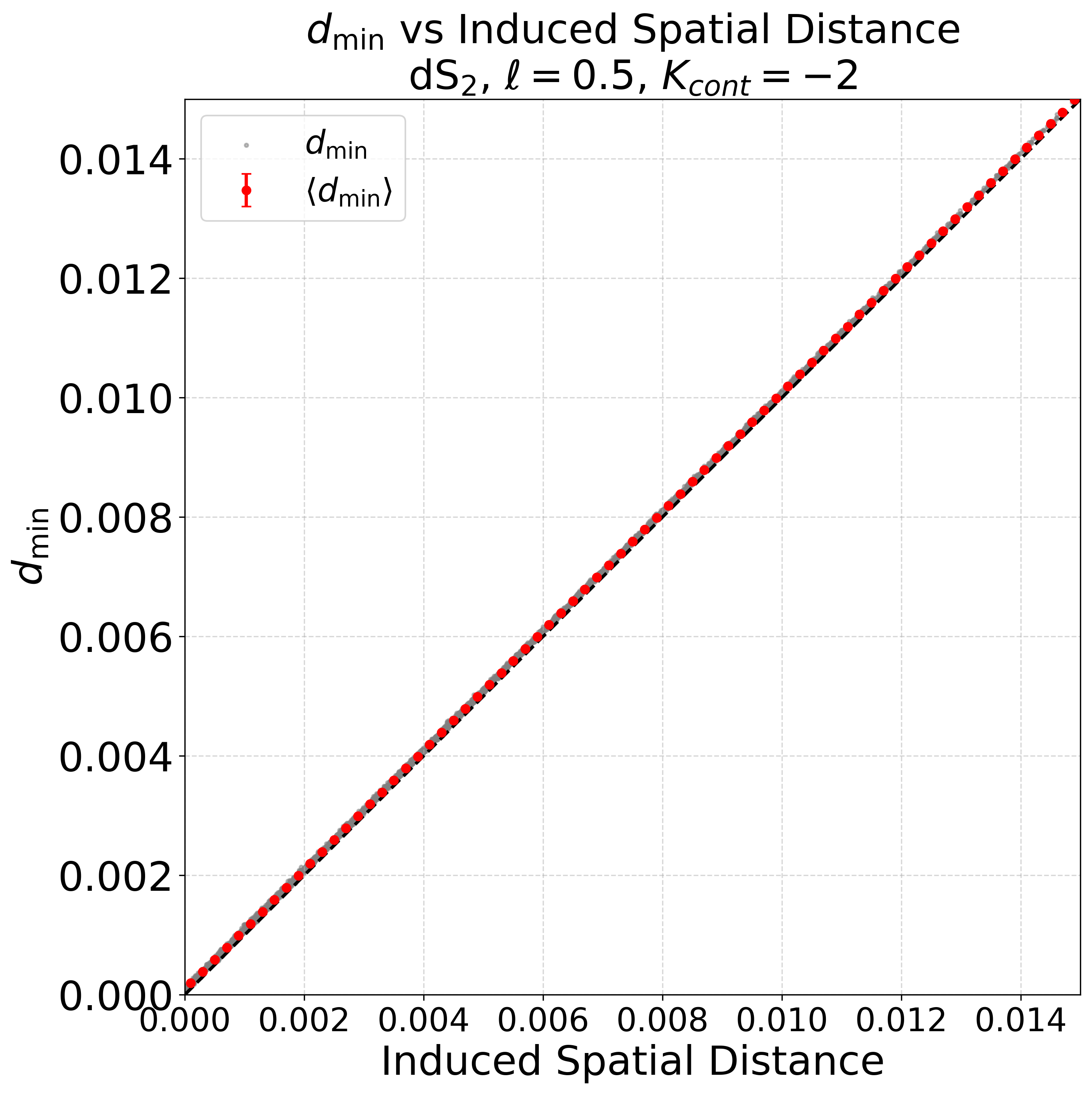} 
		\end{subfigure}
		\begin{subfigure}{.24\textwidth}
			\includegraphics[width=\linewidth]{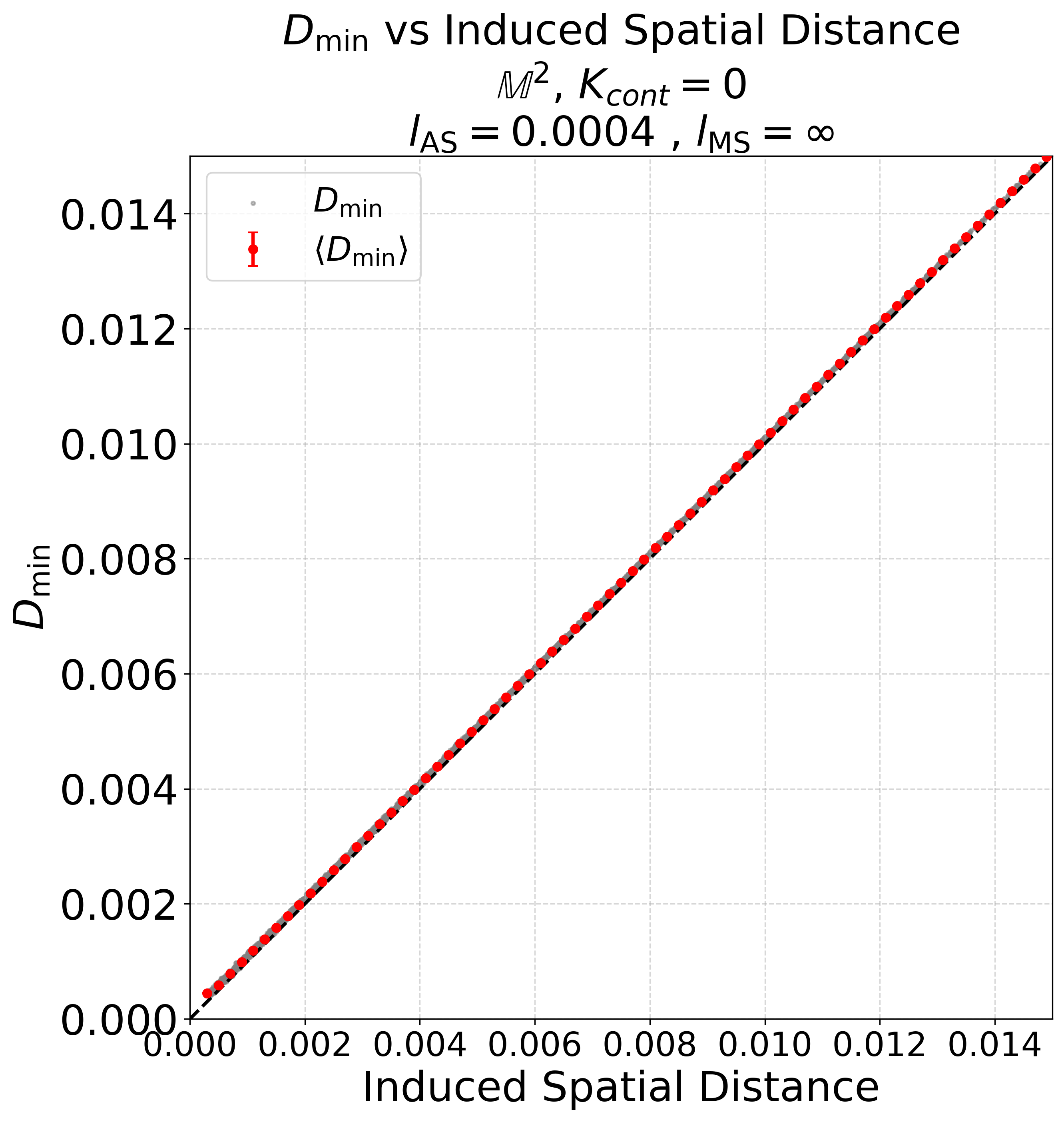} 
		\end{subfigure}
		\begin{subfigure}{.24\textwidth}
			\includegraphics[width=\linewidth]{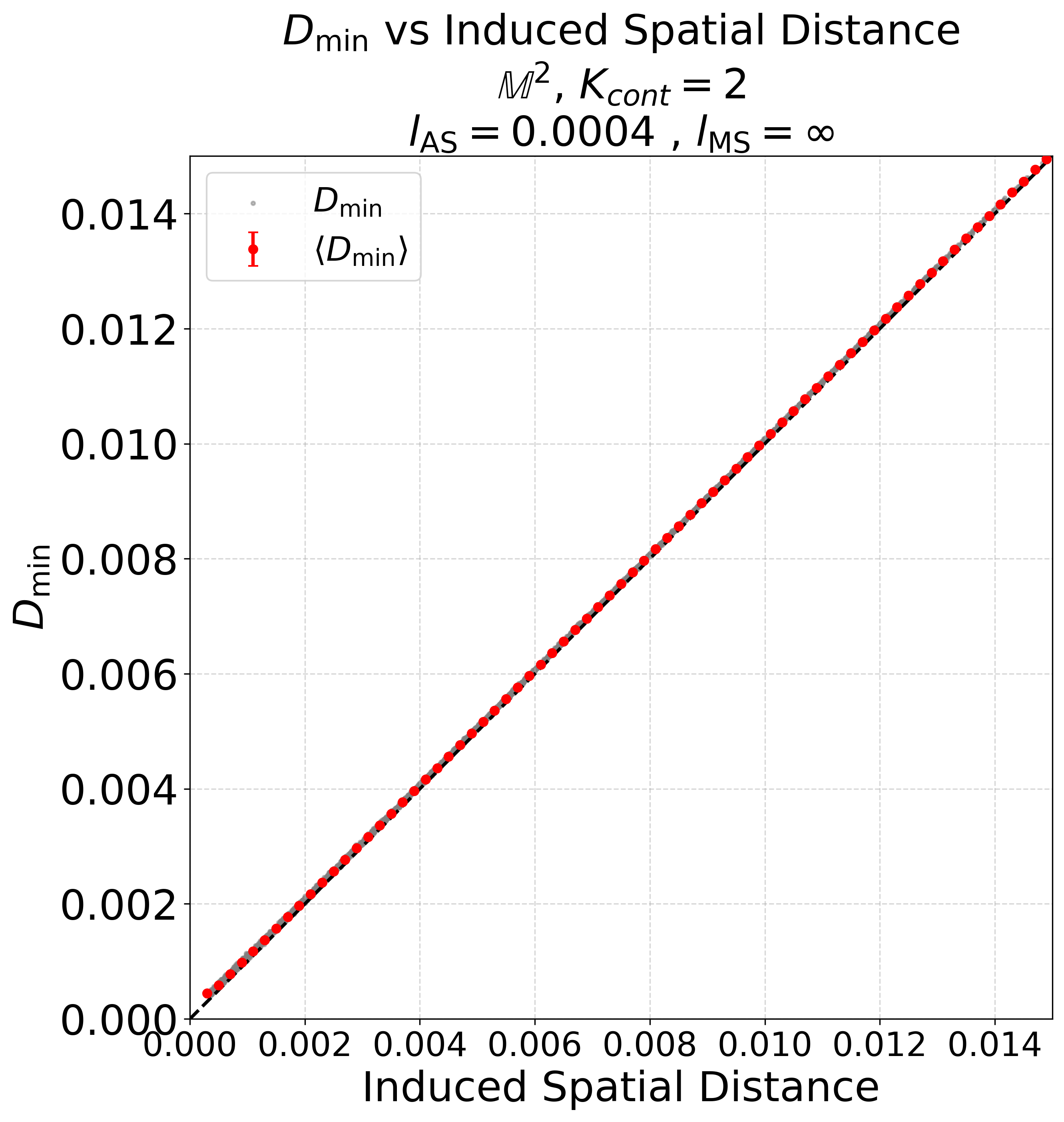} 
		\end{subfigure}
		\begin{subfigure}{.24\textwidth}
			\includegraphics[width=\linewidth]{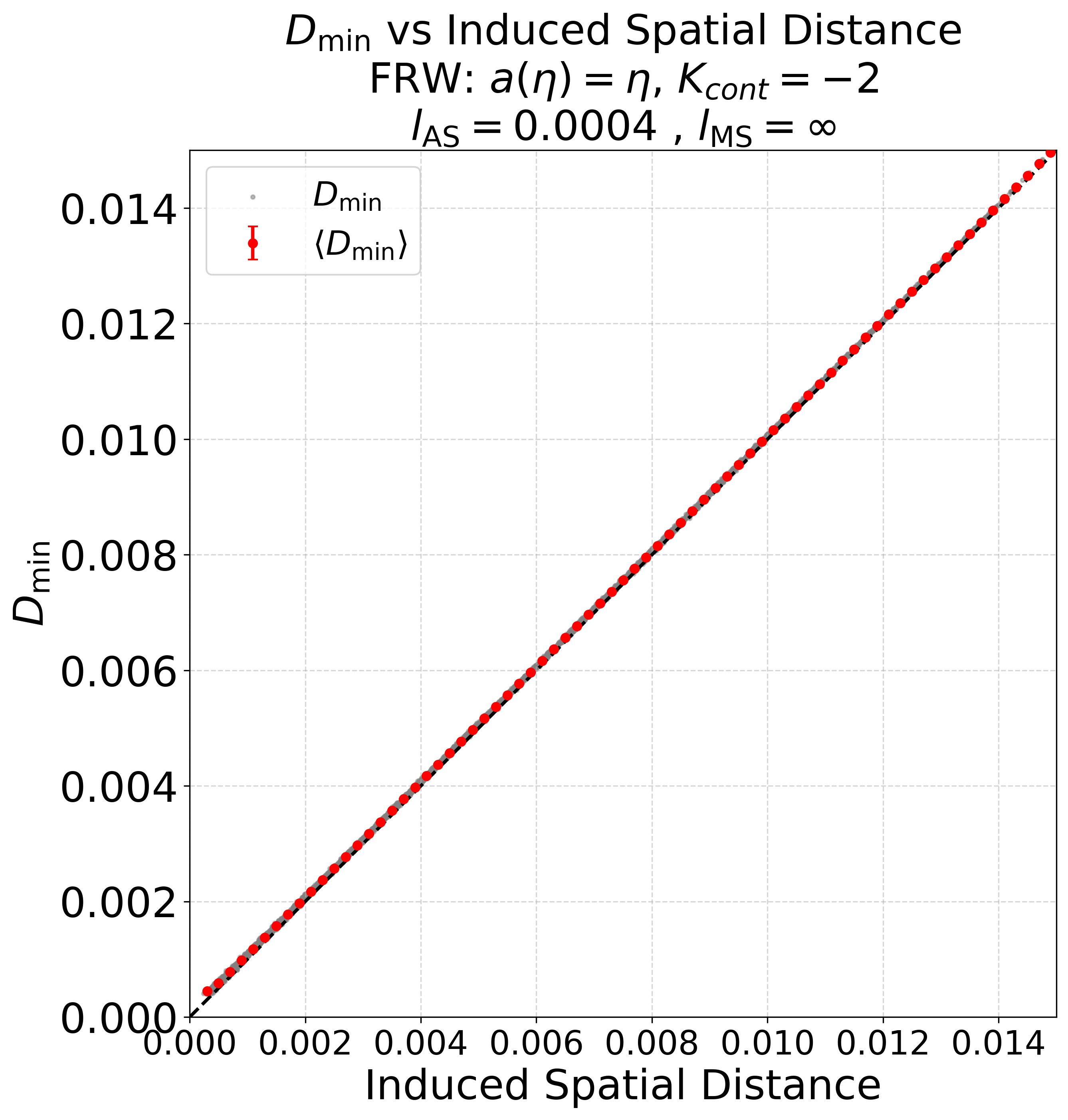} 
		\end{subfigure}
		\begin{subfigure}{.24\textwidth}
			\includegraphics[width=\linewidth]{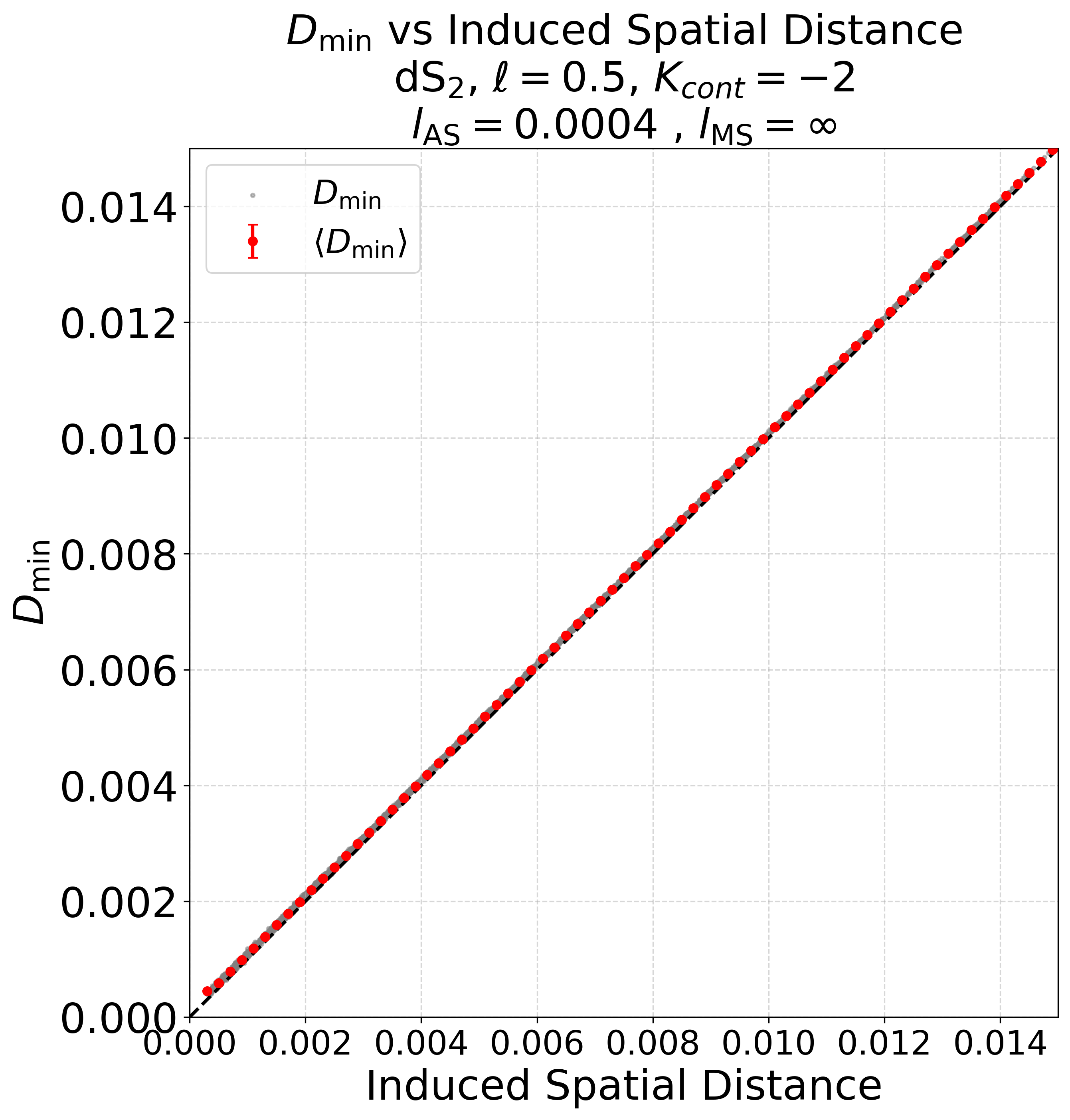} 
		\end{subfigure}
		\begin{subfigure}{.24\textwidth}
			\includegraphics[width=\linewidth]{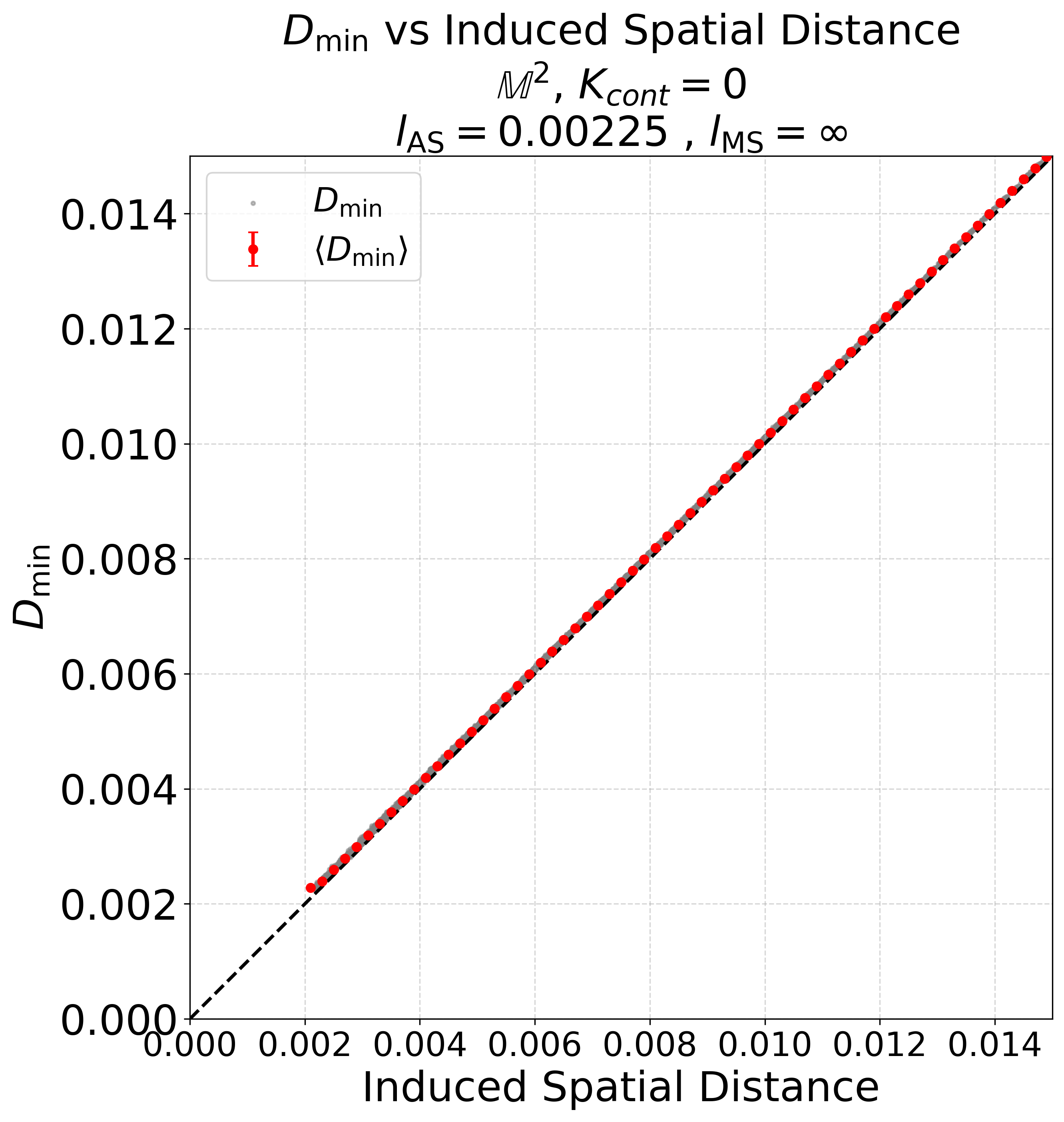} 
		\end{subfigure}
		\begin{subfigure}{.24\textwidth}
			\includegraphics[width=\linewidth]{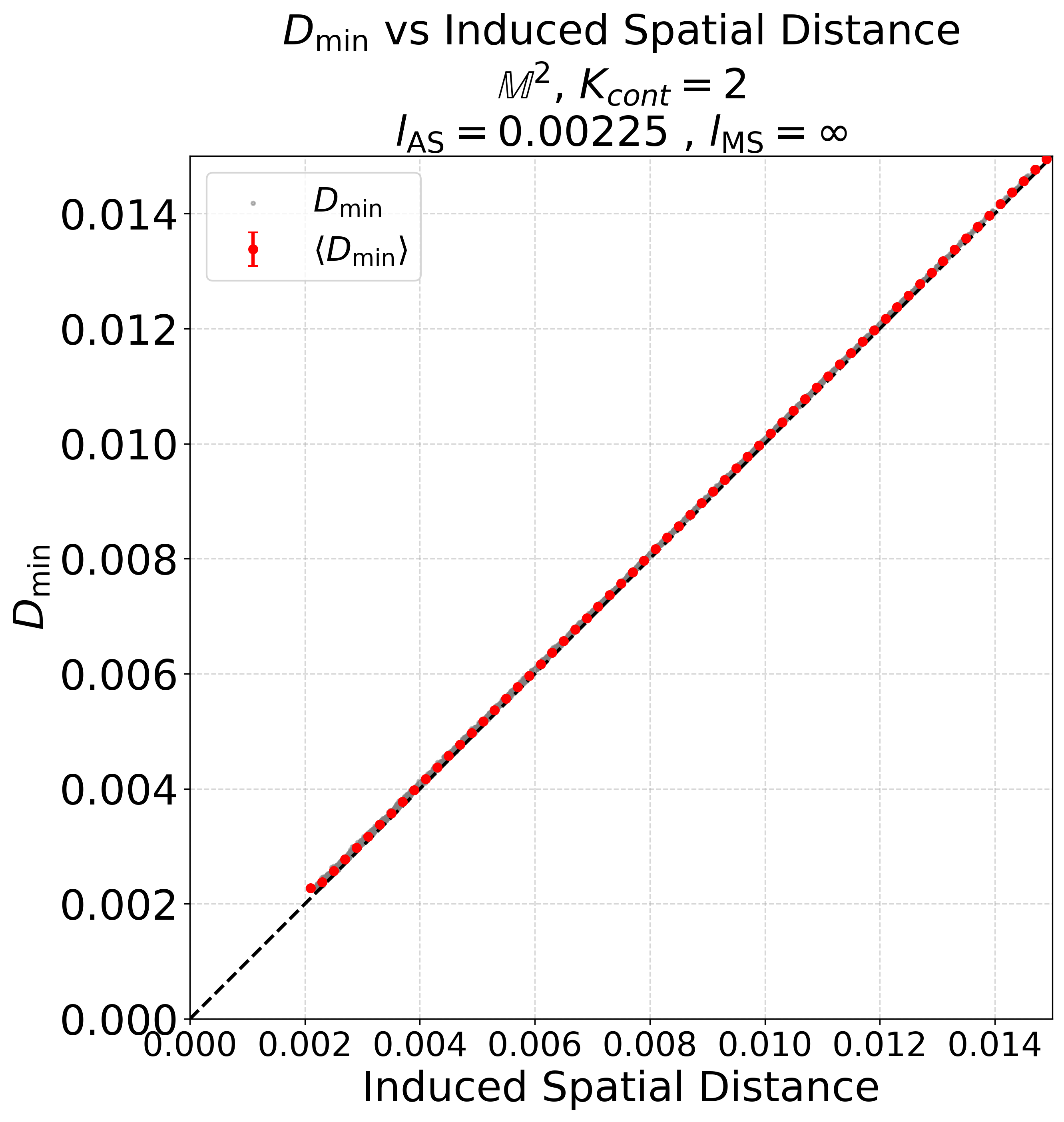} 
		\end{subfigure}
		\vspace{0.3cm}
		\begin{subfigure}{.24\textwidth}
			\includegraphics[width=\linewidth]{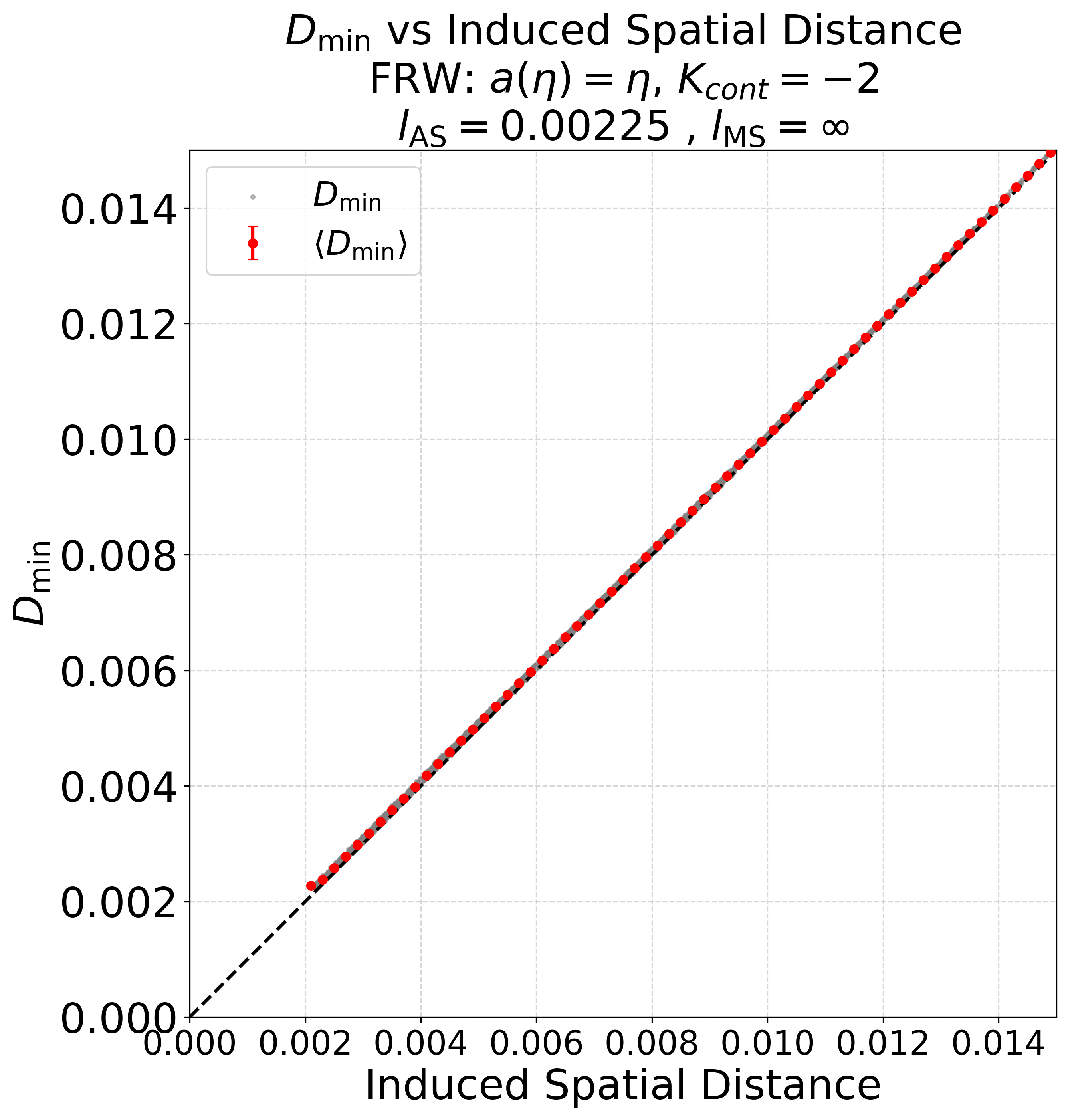} 
		\end{subfigure}
		\begin{subfigure}{.24\textwidth}
			\includegraphics[width=\linewidth]{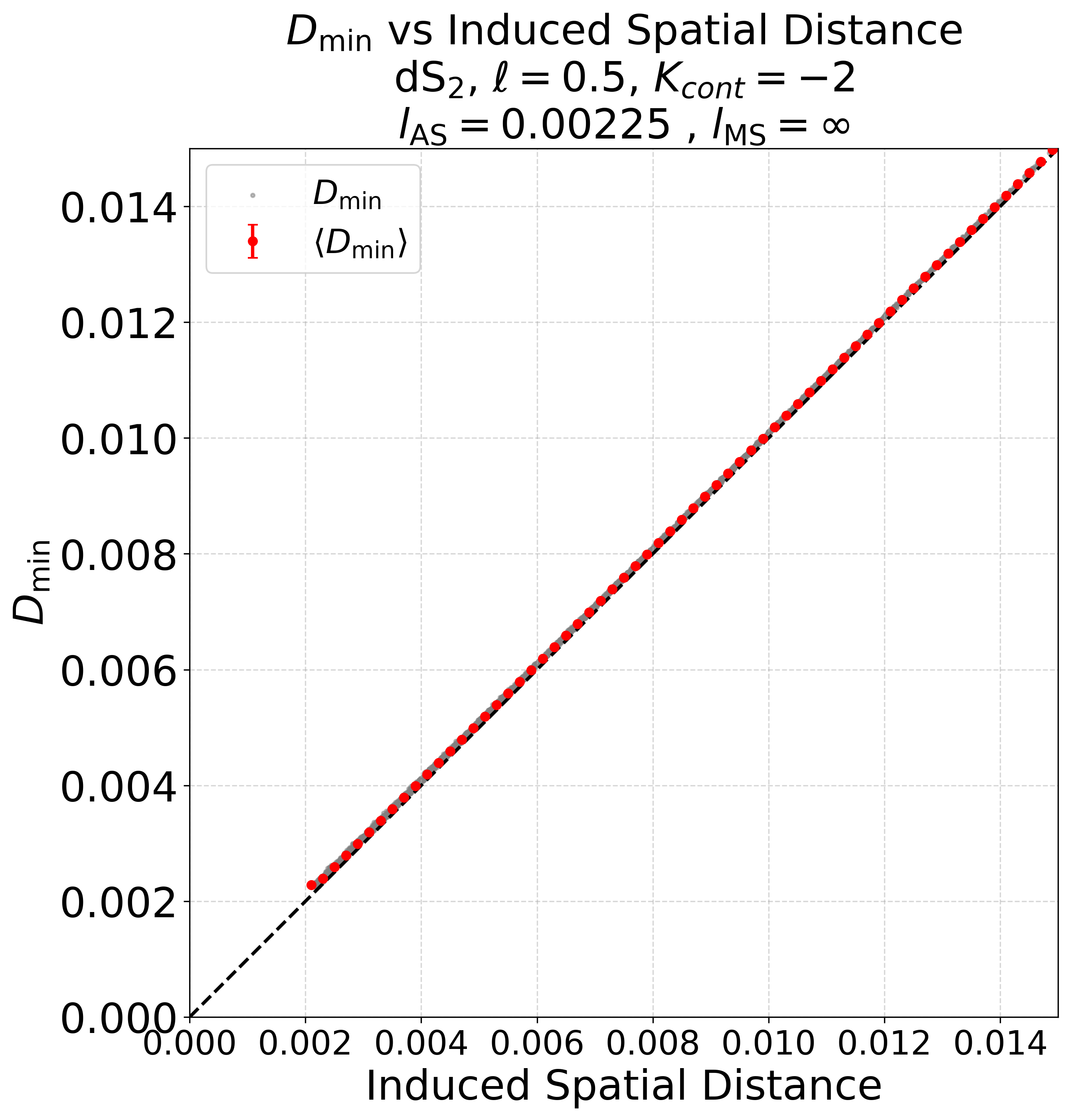} 
		\end{subfigure}
	\end{center}	
	\caption{$\dmin$ and $\Dmin$ as a function of $\dcont$ for $\las = 0.0004$ and $\las = 00225$.}
	\label{Dminvsdcont.fig}
\end{figure}

\begin{figure}[H]
	\begin{center}
		\begin{subfigure}{.24\textwidth}
			\includegraphics[width=\linewidth]{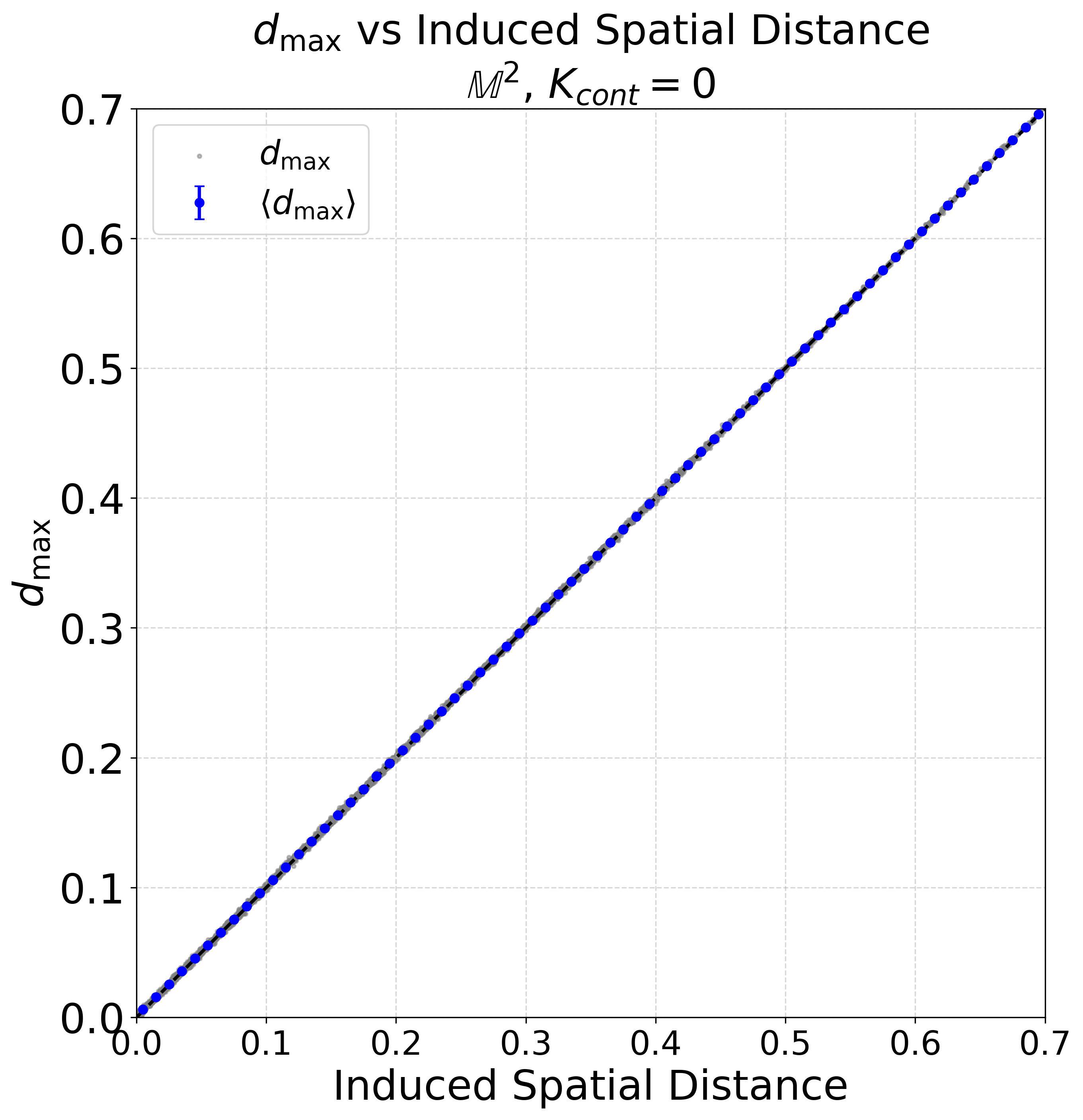} 
		\end{subfigure}
		\begin{subfigure}{.24\textwidth}
			\includegraphics[width=\linewidth]{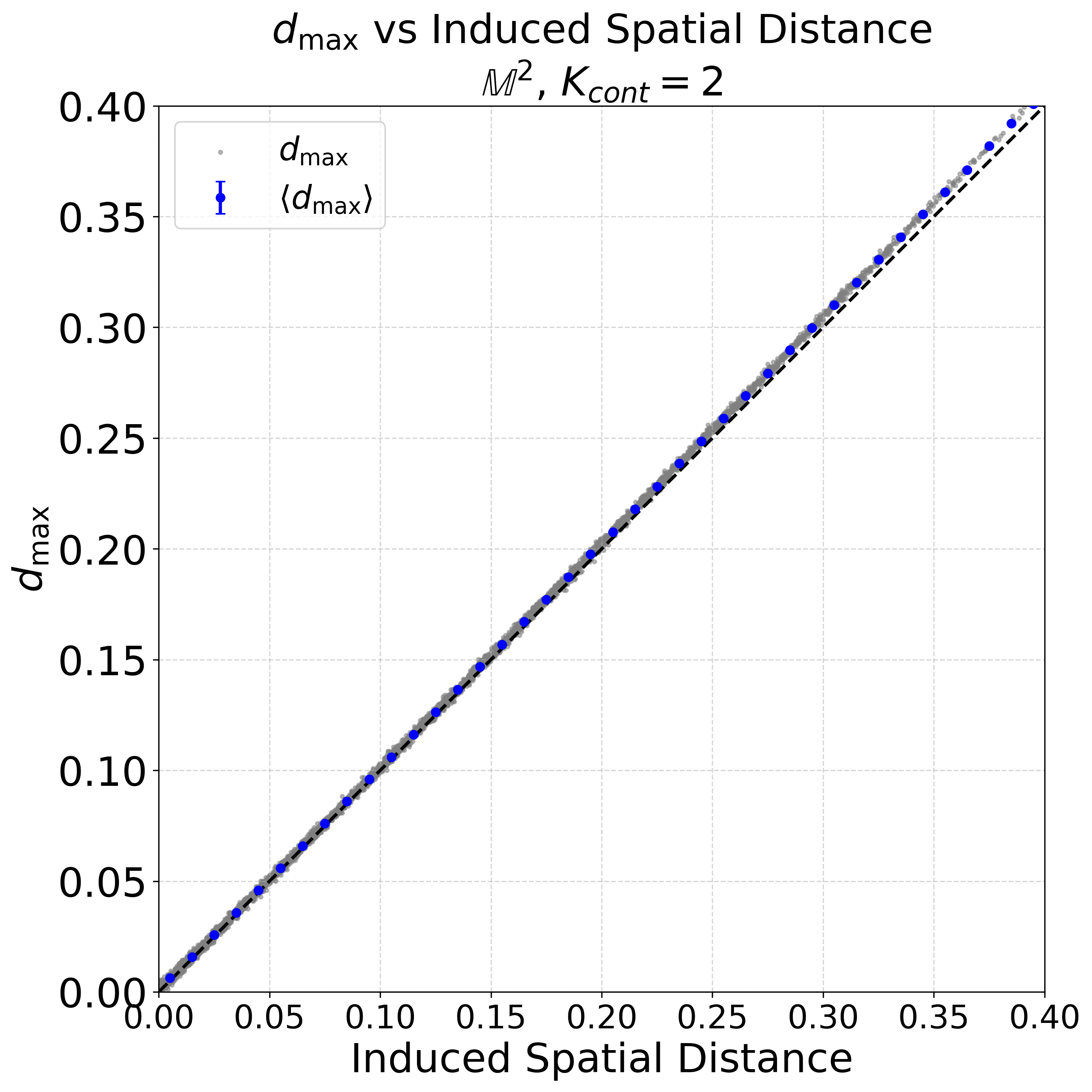} 
		\end{subfigure}
		\begin{subfigure}{.24\textwidth}
			\includegraphics[width=\linewidth]{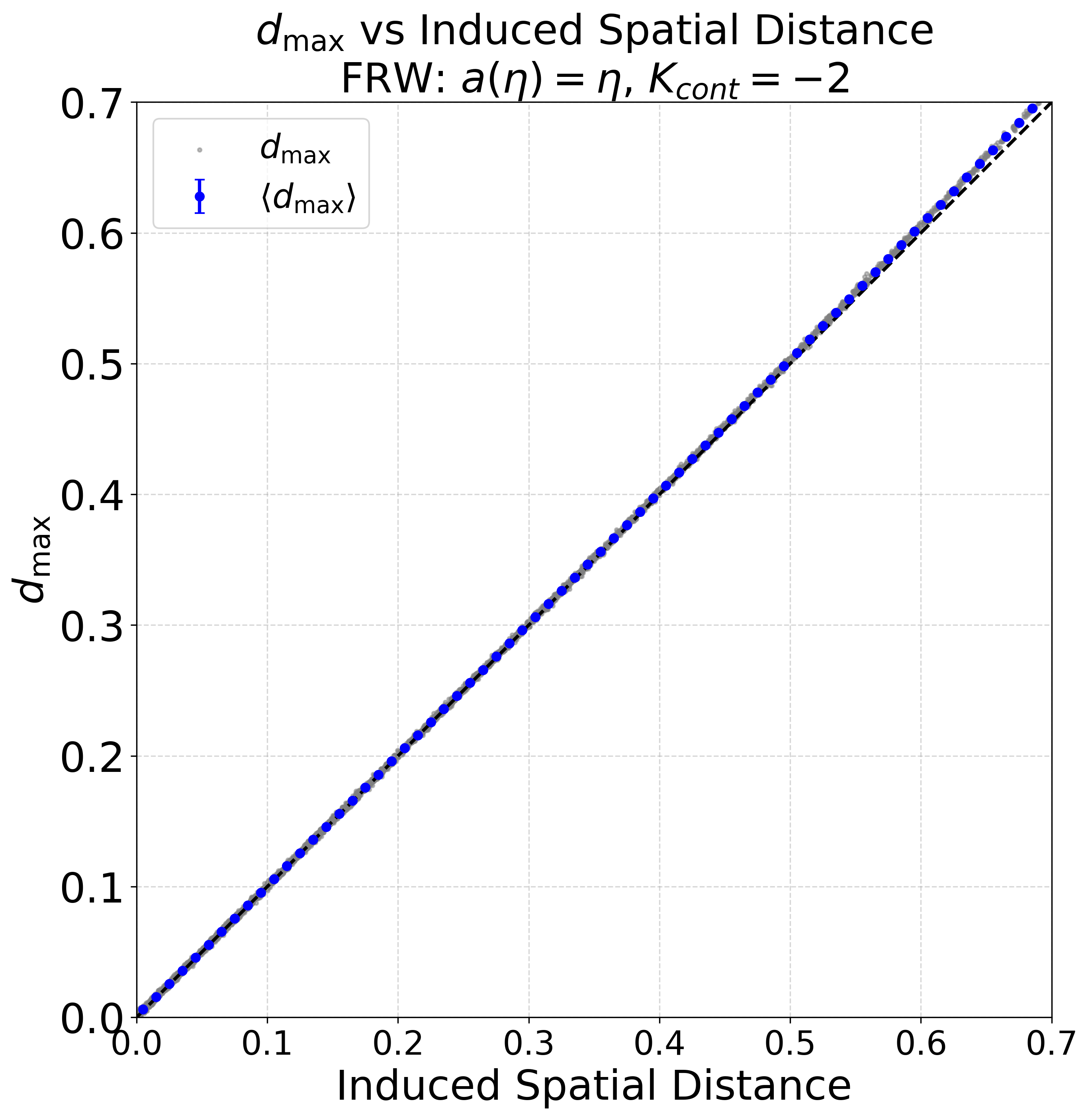} 
		\end{subfigure}
		\begin{subfigure}{.24\textwidth}
			\includegraphics[width=\linewidth]{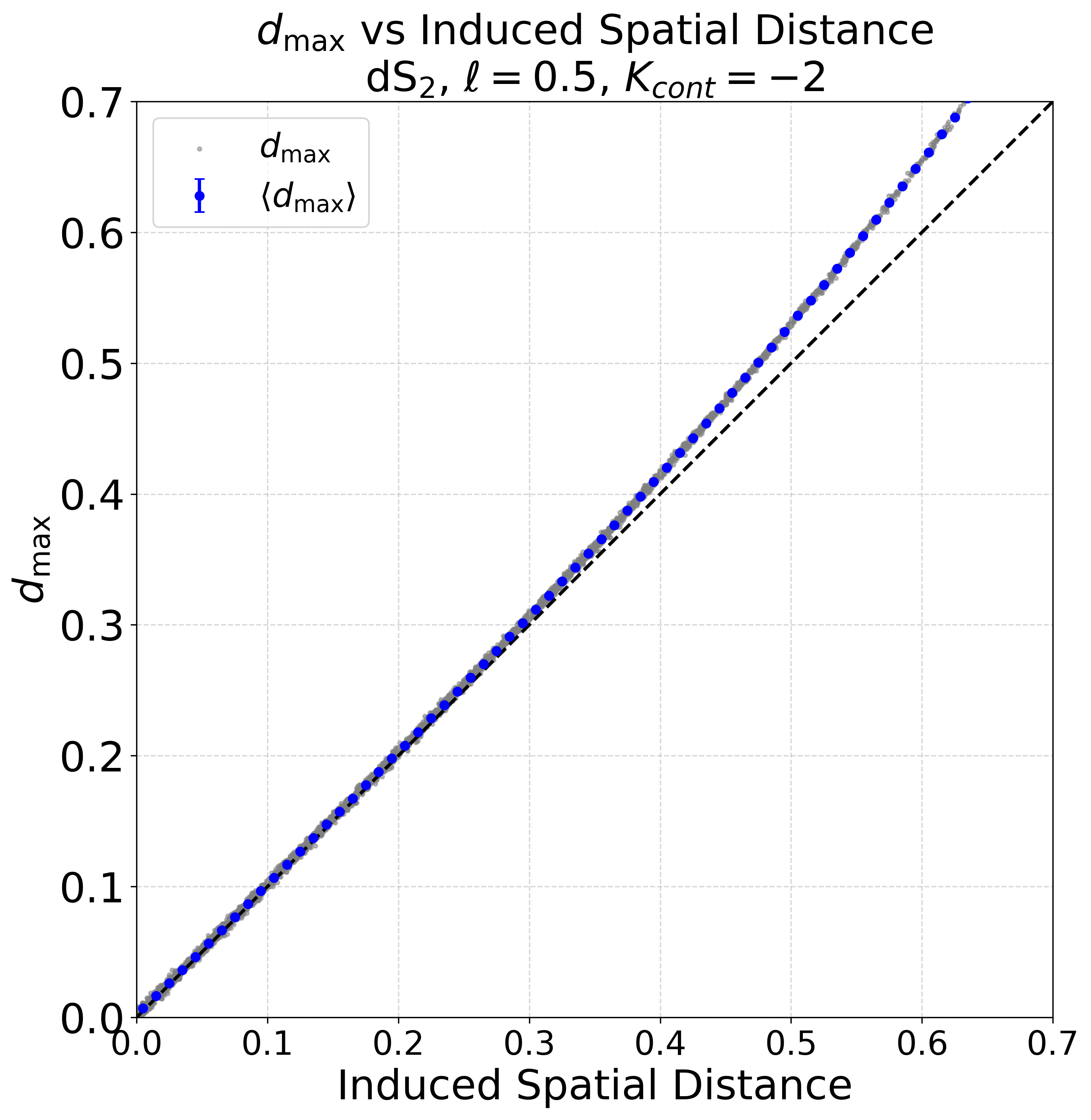} 
		\end{subfigure}
		\begin{subfigure}{.24\textwidth}
			\includegraphics[width=\linewidth]{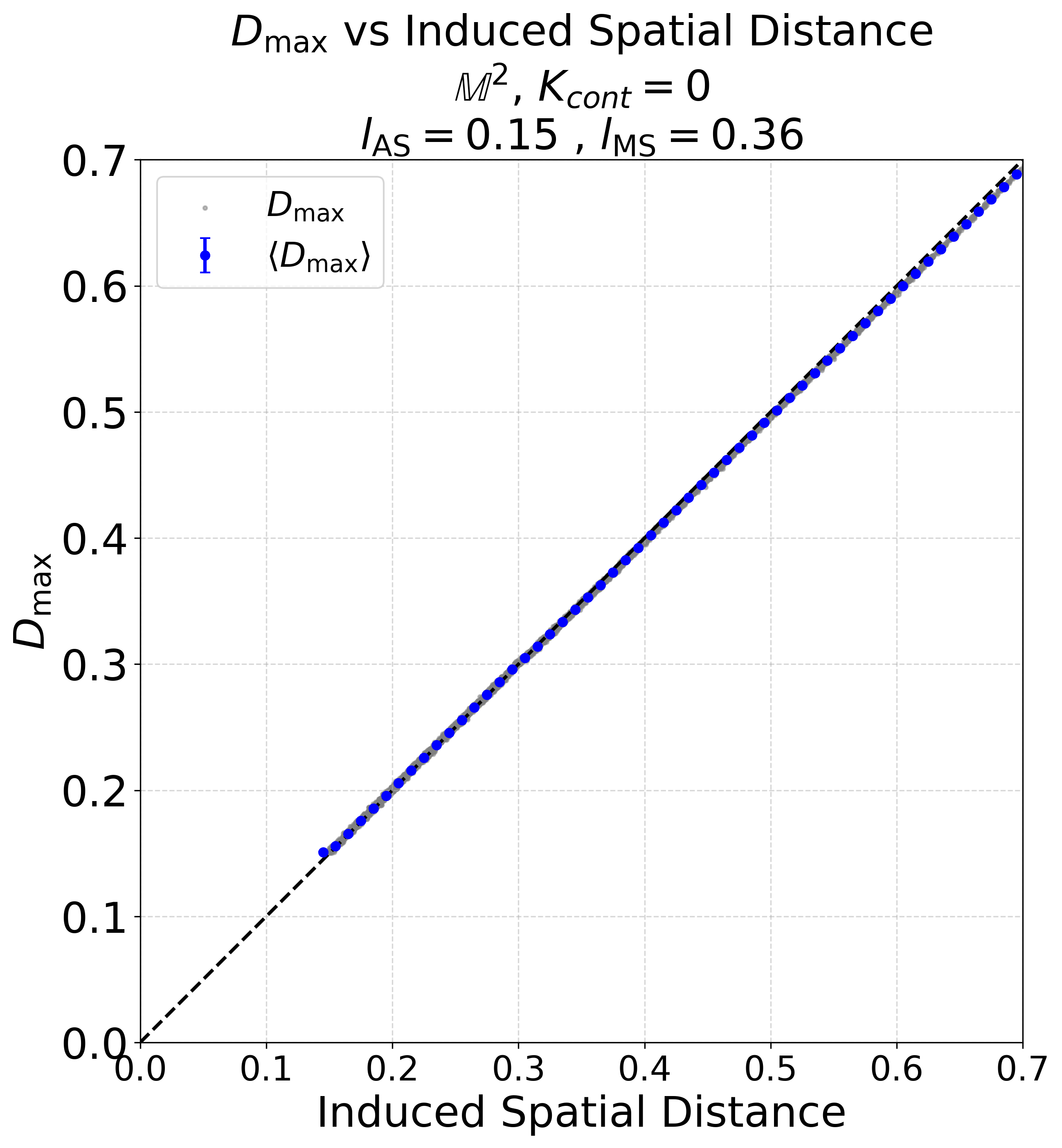} 
		\end{subfigure}
		\begin{subfigure}{.24\textwidth}
			\includegraphics[width=\linewidth]{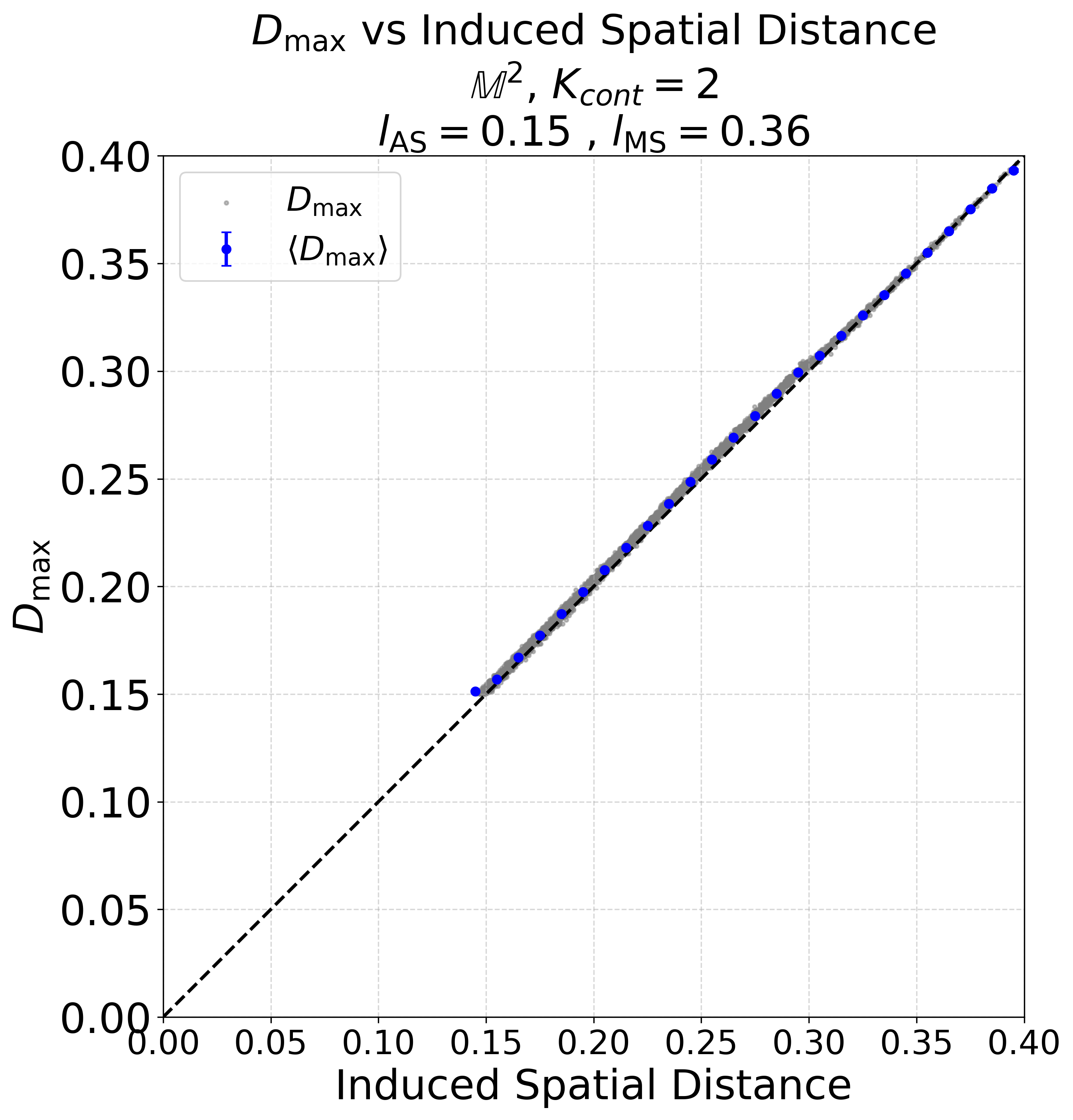} 
		\end{subfigure}
		\begin{subfigure}{.24\textwidth}
			\includegraphics[width=\linewidth]{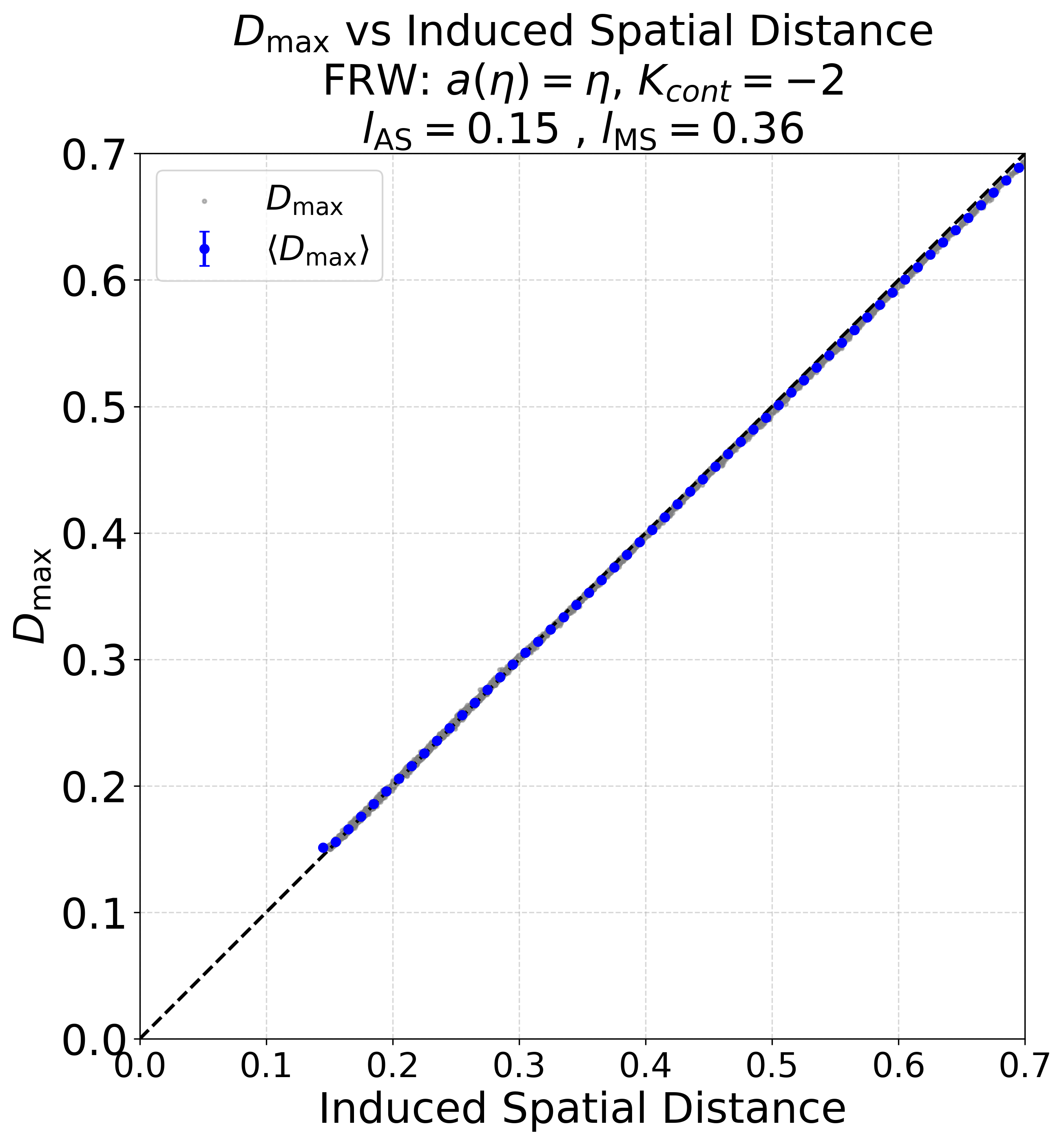} 
		\end{subfigure}
		\begin{subfigure}{.24\textwidth}
			\includegraphics[width=\linewidth]{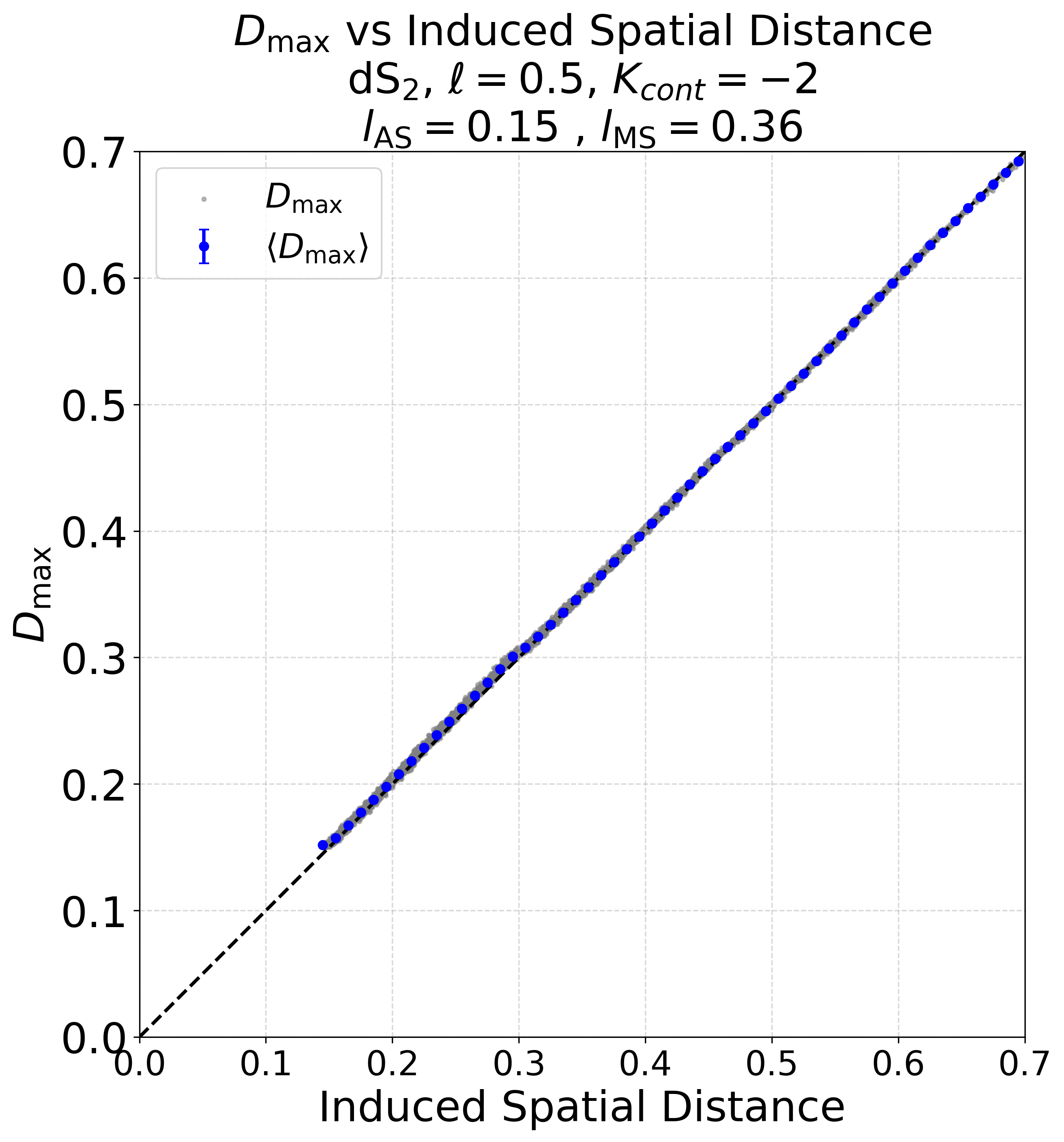} 
		\end{subfigure}
	\end{center}	
	\caption{$\dmax$ and $\Dmax$ as a function of $\dcont \leq 0.4$ for $\las = 0.15$ and $\lms = 0.36$.}
	\label{Dmaxvsdcontlarged.fig}
\end{figure}

\begin{figure}[H]
	\begin{center}
		\begin{subfigure}{.24\textwidth}
			\includegraphics[width=\linewidth]{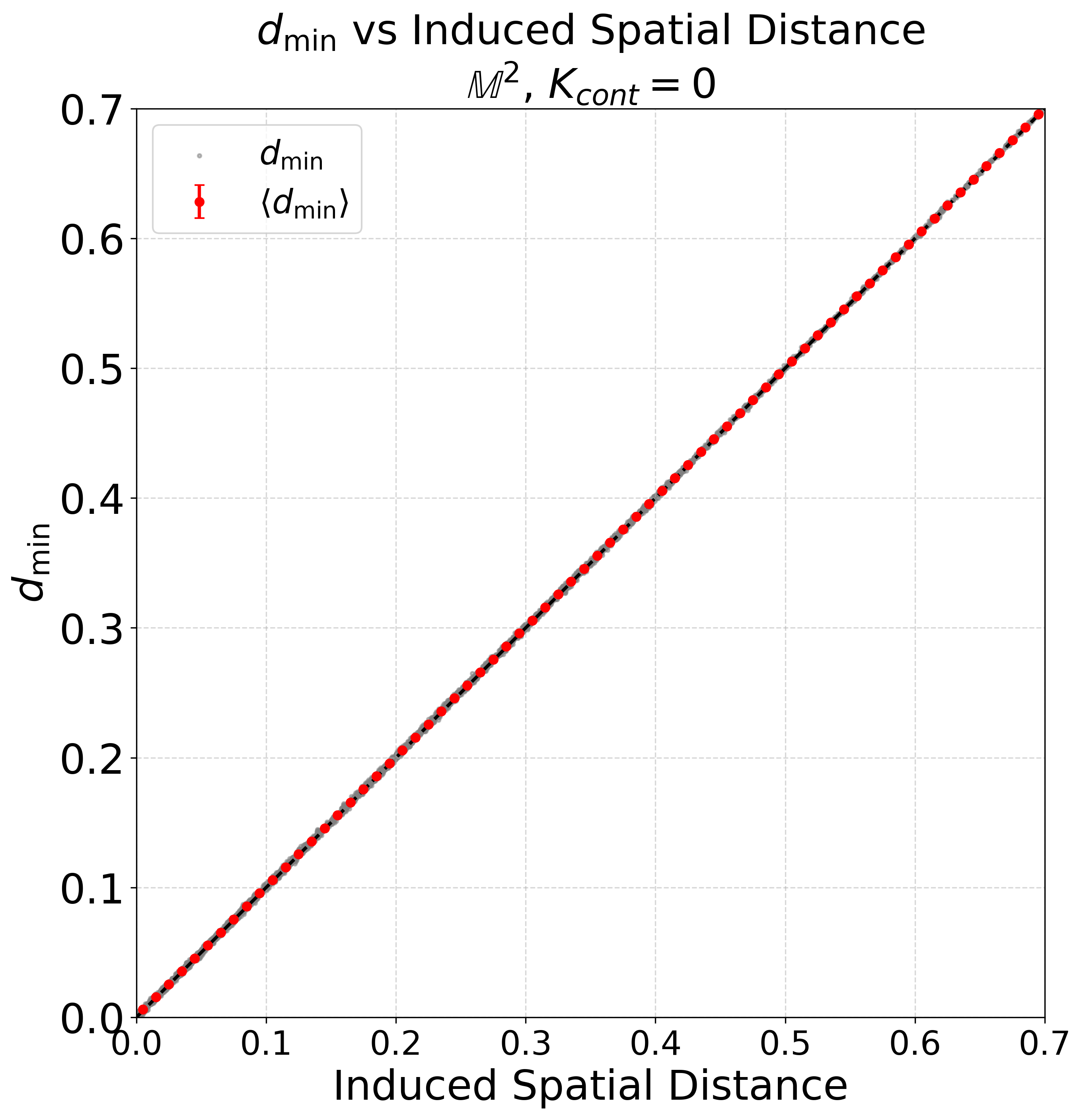} 
		\end{subfigure}
		\begin{subfigure}{.24\textwidth}
			\includegraphics[width=\linewidth]{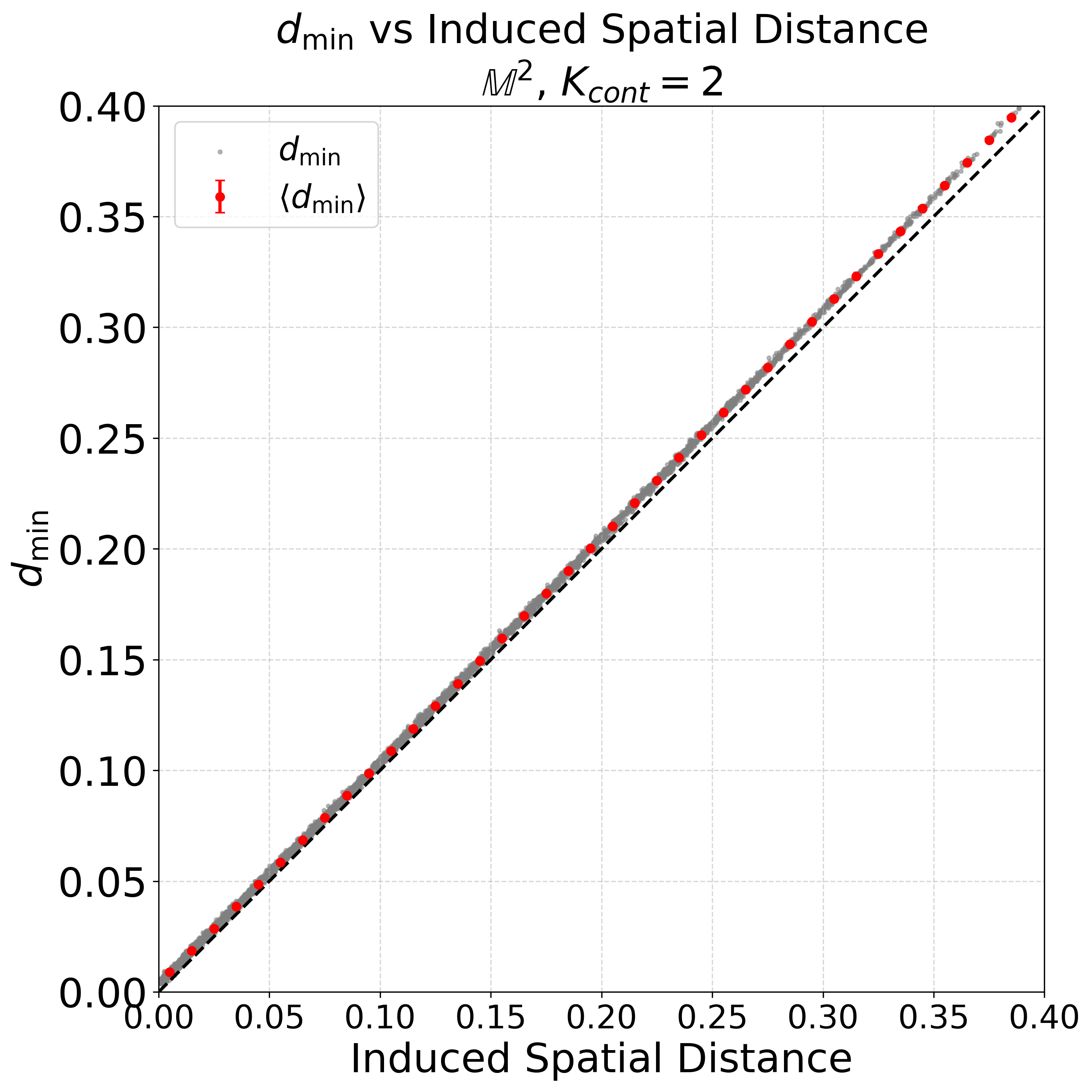} 
		\end{subfigure}
		\begin{subfigure}{.24\textwidth}
			\includegraphics[width=\linewidth]{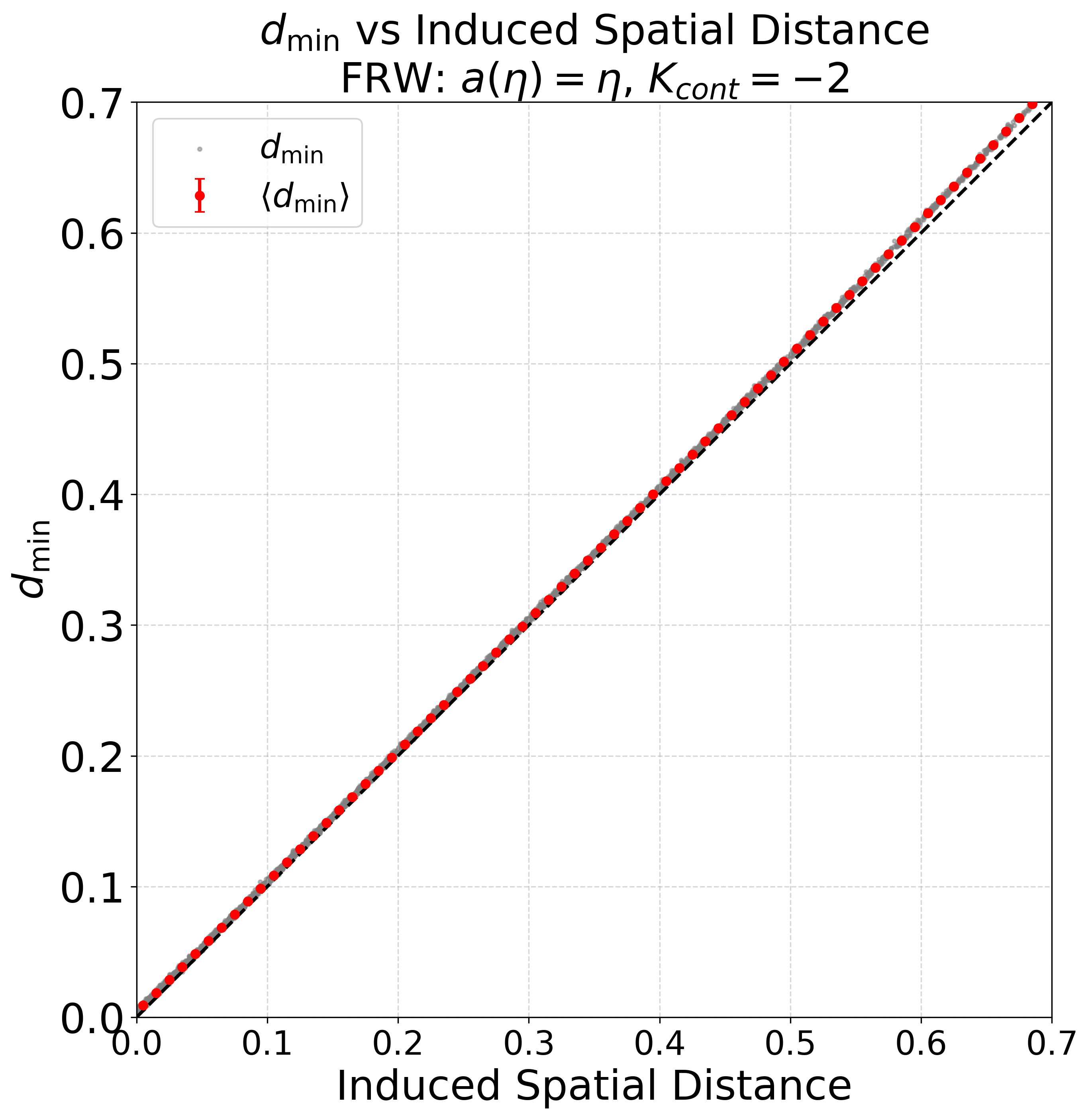} 
		\end{subfigure}
		\begin{subfigure}{.24\textwidth}
			\includegraphics[width=\linewidth]{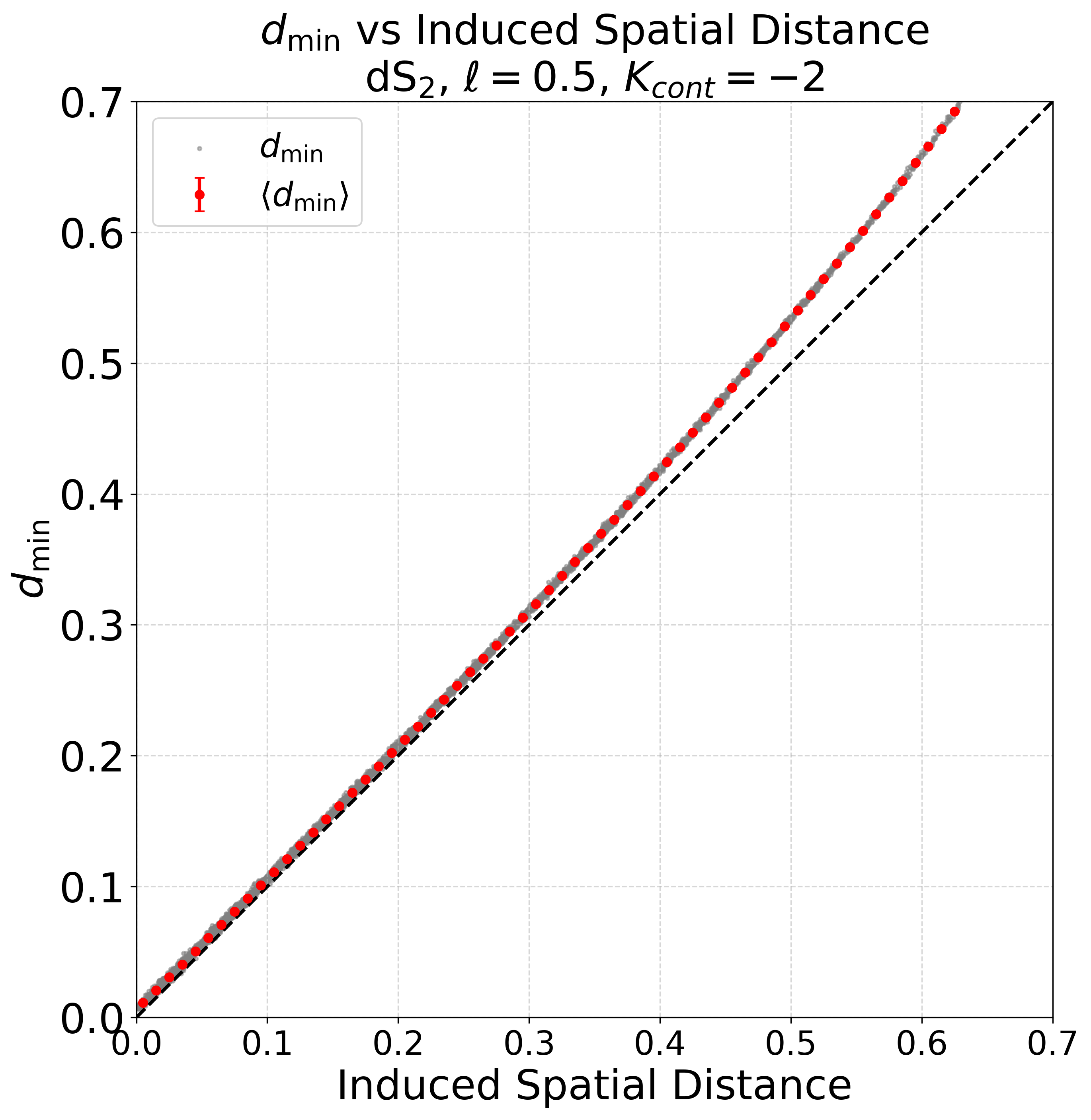} 
		\end{subfigure}
		\begin{subfigure}{.24\textwidth}
			\includegraphics[width=\linewidth]{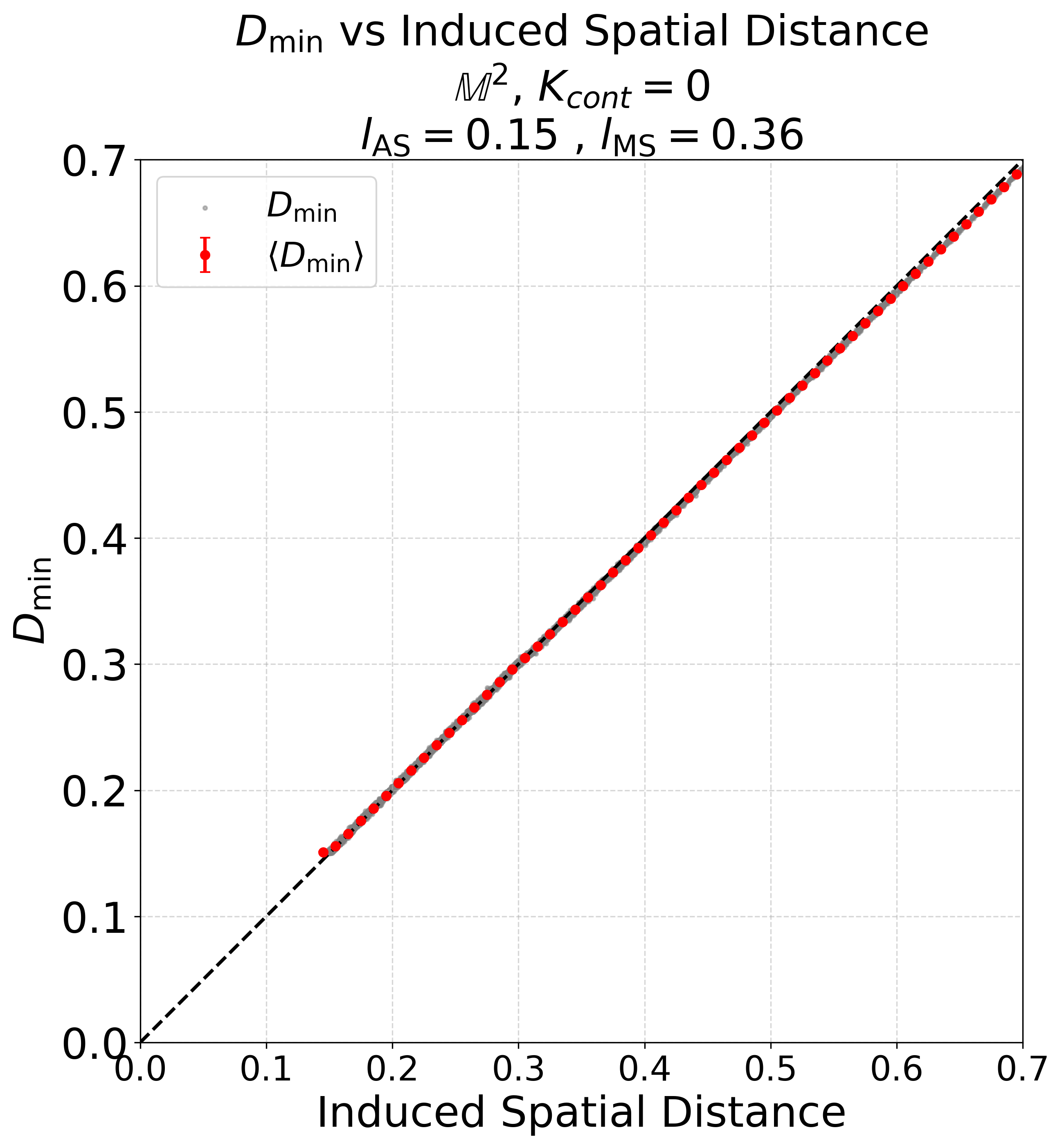} 
		\end{subfigure}
		\begin{subfigure}{.24\textwidth}
			\includegraphics[width=\linewidth]{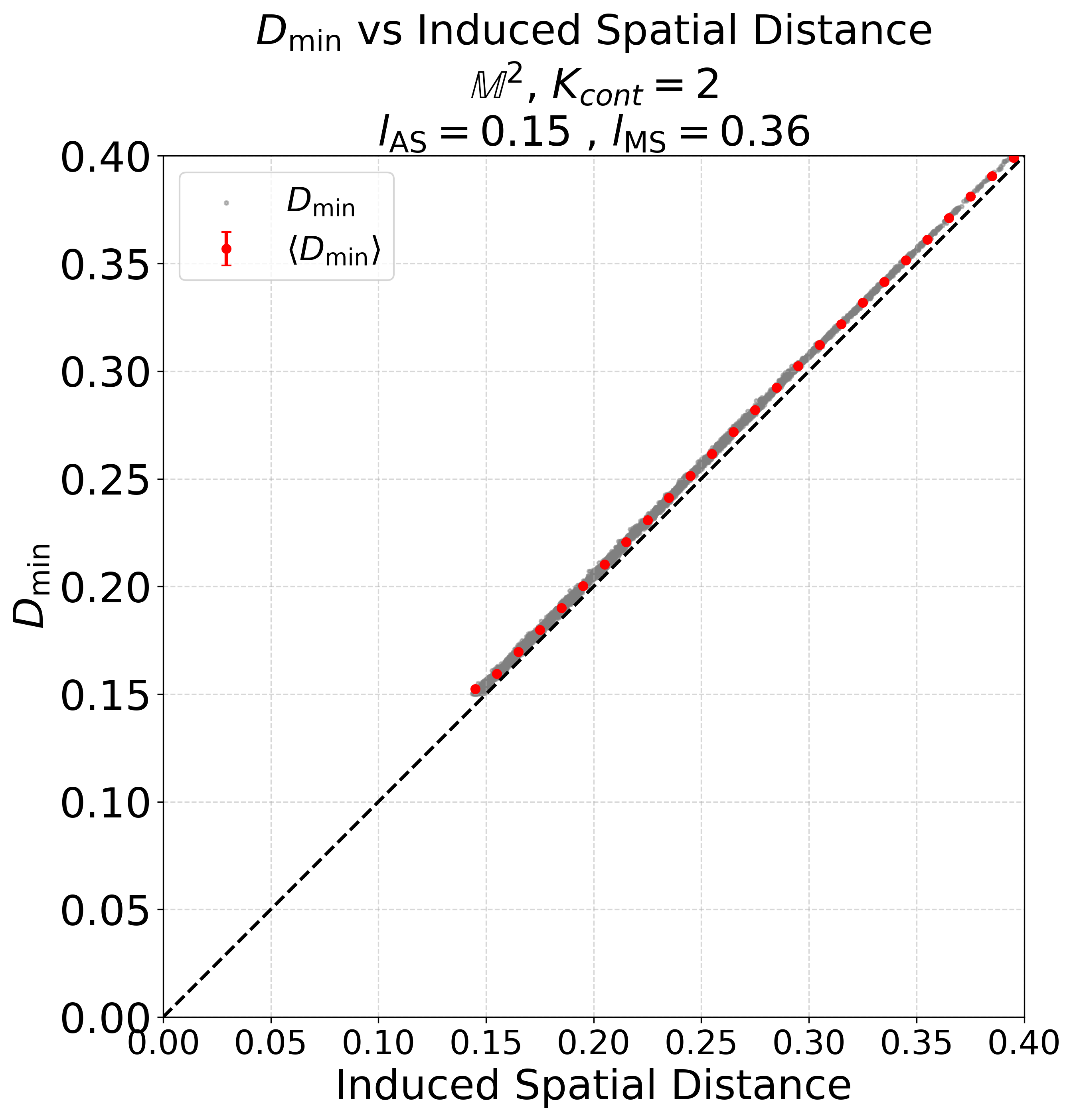} 
		\end{subfigure}
		\begin{subfigure}{.24\textwidth}
			\includegraphics[width=\linewidth]{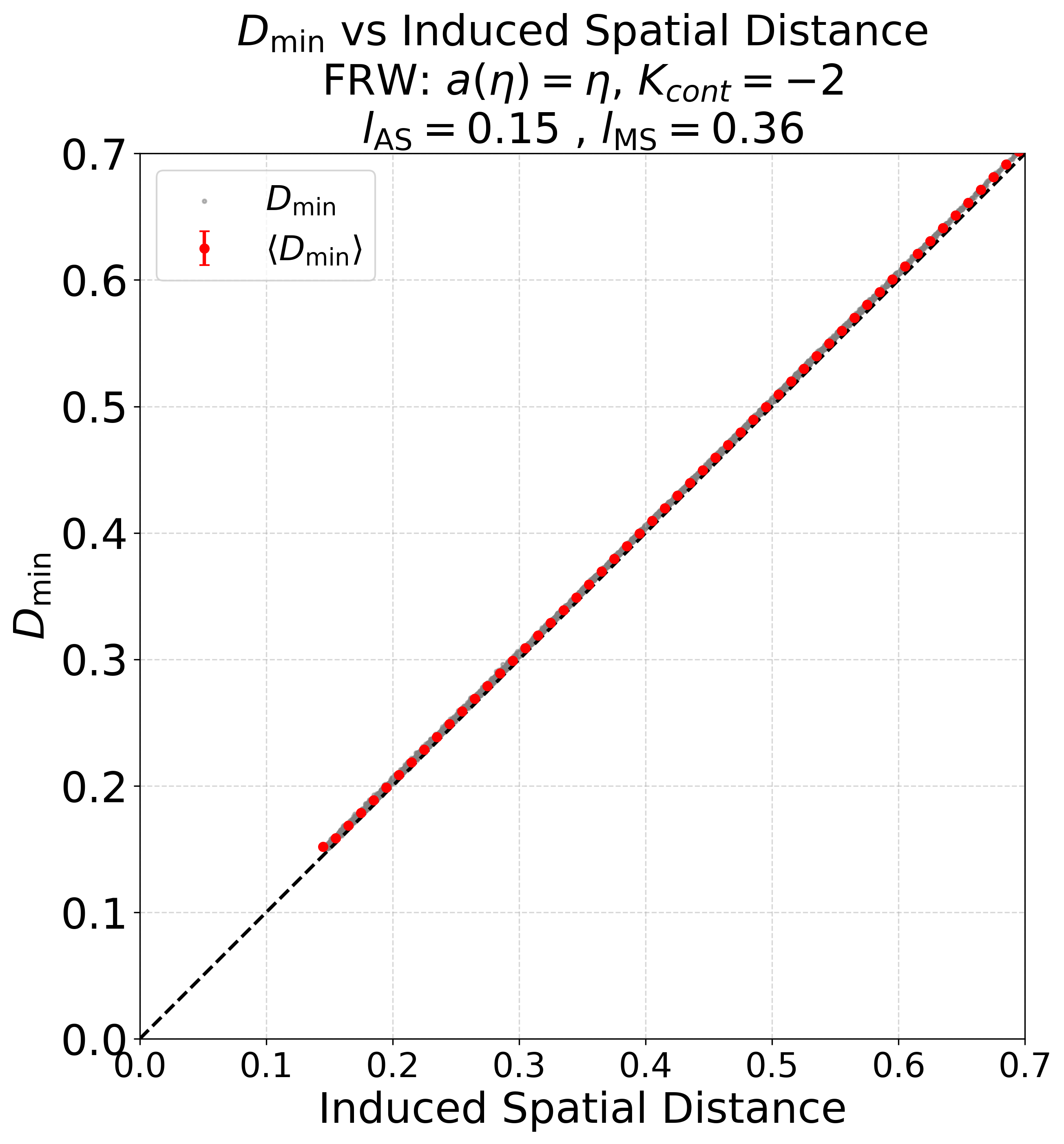} 
		\end{subfigure}
		\begin{subfigure}{.24\textwidth}
			\includegraphics[width=\linewidth]{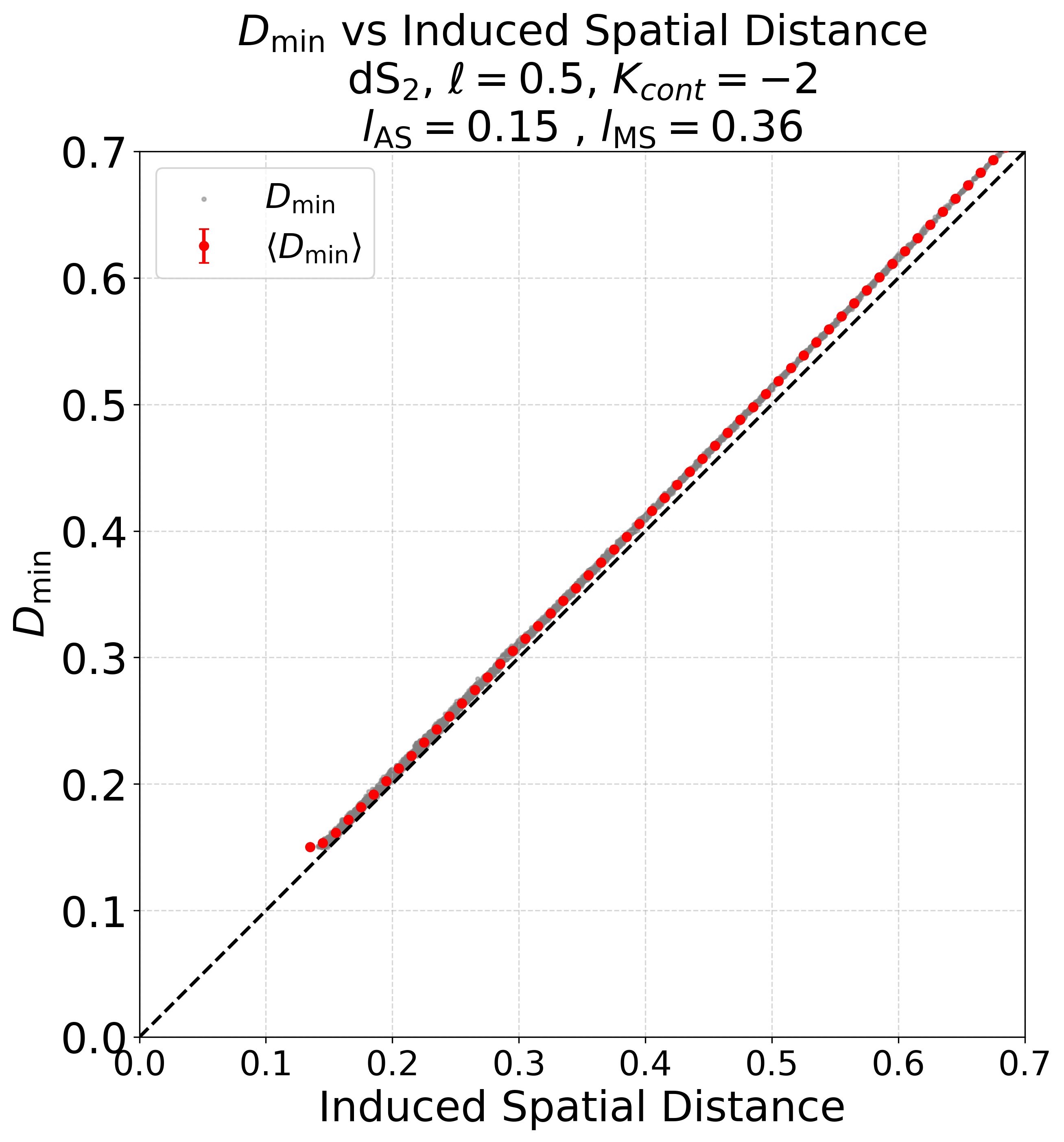} 
		\end{subfigure}
	\end{center}	
	\caption{$\dmin$ and $\Dmin$ as a function of $\dcont \leq 0.4$ for $\las = 0.15$ and $\lms = 0.36$.}
	\label{Dminvsdcontlarged.fig}
\end{figure}

\bibliographystyle{ieeetr}
\bibliography{references} 

\end{document}